%% file: Main.tex
\documentclass[svgnames, x11names, dvipsnames,12pt, draftclsnofoot, onecolumn]{IEEEtran}

\input{PKG}

\makeatletter
\patchcmd{\@maketitle}
{\addvspace{0.5\baselineskip}\egroup}
{\addvspace{-.5\baselineskip}\egroup}
{}
{}

\usepackage[letterpaper,bindingoffset=0.2in,
left=.7in,right=.7in,top=.9in,bottom=1.1in,
footskip=.2in]{geometry}

\begin{document}

	\title{Broadcast Identification}

	\author{
		\vspace{4mm}
		\IEEEauthorblockN{\fontsize{13}{14}\selectfont Mohammad Javad Salariseddigh} \\
		\vspace{6mm}
		\IEEEauthorblockA{\fontsize{11.5}{12}\selectfont Technical University of Darmstadt}\vspace{8mm}
		\\
	\tcbox[enhanced, frame hidden, colback=gray!5, boxrule=0pt, arc=8mm,
	left=8mm, right=8mm, top=2mm, bottom=7mm,
	overlay={
		\node[inner sep=0pt] (orn) at ([yshift=4mm]frame.south)
		{\pgfornament[width=38mm, color=gray!70]{88}};
		\draw[gray!70, line width=0.4pt]
		(orn.west) -- ++(-40mm,0)
		(orn.east) -- ++(40mm,0);
	}]{%
		\makebox[141mm]{
			\fontsize{12}{14}\selectfont
			\color{blau_2b}%
			\begin{tabular}{@{}c@{}}
				Dedicated to \textbf{Salman the Persian} (b. unknown; d. 656 CE ;reputed age 300+ years), \\The Omniscient Knower of All Open Problems, Their Solutions, and All Their Proofs, \\ Be They Finite or Infinite
			\end{tabular}%
		}%
	}
}

	\maketitle

	\begin{abstract}
		We study deterministic identification over the two-receiver physically
		degraded discrete memoryless broadcast channel under maximal type-I and
		type-II error probabilities and a per-codeword input-cost constraint. We
		develop a two-level superposition code based on packing through
		expurgation. Cloud centers, carrying the weaker receiver's message, are
		drawn uniformly from a type class, and satellites, carrying the stronger
		receiver's message, from the corresponding conditional type classes.
		Successive expurgation enforces linear Hamming separation while retaining
		at least half of the cloud and satellite indices, except with doubly
		exponentially small probability. The resulting packing bounds are
		determined by the entropies $H(U)$, $H(X|U)$, and $H(X)$ rather than by
		mutual informations. We further derive an outer bound on the identification
		capacity region, showing that the weaker receiver's ability to distinguish
		channel inputs limits its own message rate, while that of the stronger
		receiver limits the sum rate.
	\end{abstract}

	\section{Introduction}
	
	In Shannon's transmission problem \cite{S48}, the decoder must determine which message
	was sent. In the \emph{identification} (ID) problem of Ahlswede and
	Dueck~\cite{AhlswedeDueck1989}, a receiver interested in a particular message
	need only decide whether that message was sent. It can therefore make an error in two
	ways: by missing its message (type-I) or by accepting it when another message
	was sent (type-II). With randomized encoding, the number of identifiable
	messages on a discrete memoryless channel (DMC) grows doubly exponentially in
	the blocklength, and the largest achievable second-order rate equals the
	Shannon capacity~\cite{AhlswedeDueck1989,HanVerdu1992}. Ahlswede and Dueck~\cite{AhlswedeDueck1989} proved achievability and a soft
	converse, and Han and Verd\'u~\cite{HanVerdu1992} established the strong
	converse. Randomization is essential to this behavior, since with
	deterministic encoders the number of messages on such a channel grows only
	exponentially~\cite{AhlswedeCai1999,Salariseddigh_IT}. \emph{Deterministic}
	identification (DI) is nevertheless attractive. It requires no local
	randomness at the encoder, the codebook is a fixed set of sequences, and the
	error criteria are evaluated for each codeword rather than on average over
	the encoder's randomization. The price is a smaller message set, but, as
	we show below, one governed by \emph{entropies} of the input rather than by
	mutual information.
	
	For the two-receiver discrete memoryless broadcast channel (DM-BC), the
	transmitter sends one ID message to each receiver, and each receiver tests
	only for a message of its own. The randomized setting was initiated by
	Verboven and van der Meulen~\cite{VerbovenVanDerMeulen1990}, who also treated
	deterministic BCs, followed by Bilik and Steinberg~\cite{BilikSteinberg2001}
	for degraded BCs and by Ahlswede~\cite{Ahlswede2008} for general BCs.
	Under the weaker \emph{semi-average} error criterion, where each receiver's
	errors are averaged over the other receiver's message, Bracher and
	Lapidoth~\cite{BracherLapidoth2017} characterized the ID capacity region as
	$\bigcup_{P_X}\{R_1\le I(X;Y_1),\,R_2\le I(X;Y_2)\}$, with no auxiliary
	variable. There, the other receiver's message acts as a source of
	randomness, so deterministic encoders suffice. Under the \emph{maximal-error}
	criterion, which demands reliability for every message pair, the problem is
	substantially harder. The exact region of the general DM-BC is open and a deterministic encoder has no randomness to
	exploit.
	
	This paper studies deterministic identification over the two-receiver
	\emph{physically degraded} DM-BC under maximal type-I and type-II errors and
	a per-codeword input-cost constraint. Receiver~1 (the stronger one) tests for
	the message pair $(i_1,i_2)$, and receiver~2 tests only for $i_2$. The
	structural assumption that makes the problem tractable is that the channel
	rows are pairwise distinct. Any two inputs that the receiver can tell apart
	are then separated by a fixed amount in output distribution, and a
	Hamming-distance separation of codewords translates into exponentially small
	overlap of the corresponding decoding regions.
	
	\paragraph{Why superposition coding.}
	In the transmission problem for degraded BCs, superposition
	coding~\cite{Cover1972,Bergmans1973} is optimal: a cloud center $U^n$ carries
	the weak receiver's message, and satellites $X^n$ around each cloud center
	carry the strong receiver's message. Receiver~1 can decode the cloud
	because it is stronger. The same architecture is natural for DI, but the
	roles of its ingredients change. Because the decoders are \emph{tests} on
	candidate messages rather than message recoveries, codewords need only be
	\emph{distinguishable}, not decodable. The relevant resource is therefore the
	number of codewords that can be packed with prescribed Hamming separation
	within a type class, which is governed by entropy rather than by mutual
	information. Superposition then organizes the packing hierarchically: clouds are
	packed in $\mathbbmss T(Q_U^{(n)})$, and satellites are packed within the
	conditional type classes of their clouds.
	
	\paragraph{Contributions.}
	\begin{enumerate}
		\item \textbf{Two-level superposition packing by expurgation.}
		We construct a constant-composition superposition code. Cloud centers are
		drawn uniformly from $\mathbbmss T(Q_U^{(n)})$ and satellites uniformly from
		$\mathbbmss T(Q_{X|U}^{(n)}\mid\fu_{i_2})$, where the joint $n$-types
		$Q_{UX}^{(n)}$ converge to a target $P_{UX}$ with strict cost slack, so that
		\emph{every} codeword meets the cost constraint deterministically.
		Cloud and satellite expurgation then enforce Hamming separations
		$n\epsilon_U$ and $n\epsilon_X$, respectively. For all sufficiently
		large $n$, the resulting code retains at least half of the cloud and satellite
		indices, and the probability that expurgation fails is doubly exponentially
		small (Theorem~\ref{Th.Packing}). The separation conditions hold for
		\emph{all} retained pairs of satellites, whether or not they share a cloud.
		This ``packing by expurgation'' avoids covering and typical-set
		arguments, and it applies to any sufficiently small $\epsilon_U,\epsilon_X$.
		
		\item \textbf{A pentagonal packing region in entropies.}
		The achievable rates are
		\begin{equation*}
			R_2<H(U)-3\theta_U,\qquad
			R_1<H(X|U)-3\theta_X,\qquad
			R_1+R_2<H(X)-3\theta_X,
		\end{equation*}
		where the back-off terms $\theta_U,\theta_X$ vanish as $\epsilon_U,
		\epsilon_X\to0$ (Fig.~\ref{Fig.InnerRegion}). Superposition coding for
		transmission yields a mutual-information region. Here, $H(U)$, $H(X|U)$, and
		$H(X)$ take their place. The sum-rate constraint is active exactly when
		$H(X)<H(U)+H(X|U)$, i.e., when $H(U|X)>0$. In that case, the cloud
		and satellite populations overlap in the sense that distinct
		$(u,x)$ pairs share the same $x$-marginal type, so the product of the
		two codebook sizes cannot be packed.
		
		\item \textbf{Decoders and error analysis.}
		Receiver~2 tests joint typicality of its output with the cloud center.
		Receiver~1 uses \emph{simultaneous nonunique decoding} on the triple
		$(\fu,\fx,\fy_1)$: it never needs to recover the cloud index, which is
		exactly what permits the weaker receiver's message to be ignored. Type-I
		errors vanish exponentially, uniformly over all messages and codebook
		realizations, by Hoeffding's inequality. Type-II errors are controlled
		through a cardinality bound on the intersection of conditional typical sets
		for sequences at Hamming distance $n\epsilon$, which uses distinct rows of the
		effective channel $W^*_{Y_2|U}$. The probabilities are evaluated under the
		actual channel, not the effective one.
		
		\item \textbf{Converse and gap.}
		For every cost-feasible $P_X$, any achievable pair satisfies
		$R_2\le H(g(X))$ and $R_1+R_2\le H(g_1(X))$, where $g$ (resp.\ $g_1$) merges
		inputs that receiver~2 (resp.\ 1) cannot distinguish
		(Theorem~\ref{Th.OuterRefined}). The relaxation obtained by maximizing the two
		bounds separately is $\{R_1+R_2\le\mathsf C_D,\,R_2\le\mathsf C_D^{(2)}\}$.
		Choosing $U=g(X)$ gives $H(U|X)=0$, and the packing region becomes the
		rectangle $[0,H(X|g(X))]\times[0,H(g(X))]$. Together with the point
		$(H(X),0)$ obtained for constant $U$, it matches the converse except for an
		explicit triangle (Fig.~\ref{Fig.InnerVsOuter}). The inner and outer regions
		coincide at the corner points and along $R_2=0$.
	\end{enumerate}
	
	\paragraph{Discussion.}
	Three features distinguish this problem from classical superposition coding.
	First, the auxiliary variable is no longer a free tradeoff device. The
	natural choice $U=g(X)$ is the \emph{coarsest partition the weak receiver
		can resolve}, which ties the cloud structure to the channel's row structure.
	Second, there is no rate-splitting conflict. The satellite rate is limited by
	the entropy within a cloud, so the two messages compete only through the
	total packing constraint $R_1+R_2<H(X)$. Third, the two descriptions
	of the weak receiver's role are consistent: receiver~1 does not decode
	the cloud index, yet by degradedness it can test the cloud centers just as
	receiver~2 does. Distinguishing between maximal-error DI, where the encoder
	is deterministic and the region is an entropy polytope, and the
	semi-average setting of~\cite{BracherLapidoth2017}, where the region is a
	rectangle of mutual informations, shows how much the error criterion matters.
	Under maximal error, one cannot average away the interference from the other
	message, and it must be packed explicitly.

	\subsection{Organization}
	The remainder of this paper is organized as follows.
	Section~\ref{Sec.Rel_Work} reviews related work.
	Section~\ref{Sec.Sys_Mdl} introduces the notation, system model, and code definition.
	Section~\ref{sec:preliminaries} presents the channel representations and preliminary capacity bounds.
	Section~\ref{Sec.Main_Result} establishes the achievability results via superposition coding. Section~\ref{Sec.Converse} derives the outer bound and compares it with the inner bound. Finally, Section \ref{sec:conclusions} concludes the work by summarizing the key findings and discussing directions for future research.

	\subsection{Notation}
	
	\paragraph{Sets, indices, and numerical quantities.}

	We use blackboard-bold letters \(\mathbbmss{X},\mathbbmss{Y},\mathbbmss{Z},\ldots\) to denote sets, and lowercase letters \(x,y,z,\ldots\) to denote scalar values or realizations of random variables (RVs). Uppercase letters \(X,Y,Z,\ldots\) denote RVs.
	We write \(\mathbb{R}\) and \(\mathbb{R}_{+}\triangleq[0,\infty)\) for the sets of real and nonnegative real numbers, respectively. For a positive integer \(M\), define the index set
	\begin{equation}
		[\![M]\!]\triangleq\{1,2,\ldots,M\}.
		\label{eq:index-set}
	\end{equation}
	
	Throughout, all alphabets are assumed to be finite unless stated otherwise. The distribution of a RV $X$, taking values in the alphabet \(\mathbbmss{X}\), is specified by its probability mass function (pmf) \(p_X\), where
	\begin{equation}
		p_X(x)\geq 0,\qquad
		\sum_{x\in\mathbbmss{X}}p_X(x)=1.
		\label{eq:pmf}
	\end{equation}
	We denote the corresponding probability distribution by \(P_X\), with \(P_X(x)=p_X(x)\) for every \(x\in\mathbbmss{X}\). The set of all pmfs on \(\mathbbmss{X}\) is denoted by \(\mathcal P(\mathbbmss{X})\). We use \(H(X)\) and \(I(X;Y)\) to denote the entropy of \(X\) and the mutual information between \(X\) and \(Y\), respectively. Unless otherwise specified, all logarithms are to the base \(2\), and all information quantities are measured in bits.
	
	For a positive integer \(n\), we use $\fx=(x_1,x_2,\ldots,x_n)\in\mathbbmss{X}^n$ to denote a length-\(n\) sequence over \(\mathbbmss{X}\). Similarly, \(\fa\) and \(\fb\) denote sequences over their respective alphabets. A random sequence \(X^n=(X_1,X_2,\ldots,X_n)\) and its pmf \(p_{\fX}(\fx)\) are defined accordingly.

	For two sequences \(\fa=(a_1,\ldots,a_n)\) and \(\fb=(b_1,\ldots,b_n)\) of the same length, their Hamming distance is defined as
	\begin{equation}
		d_H(\fa,\fb)
		\triangleq
		\bigl|\{t\in[\![n]\!]:a_t\neq b_t\}\bigr|.
		\label{eq:hamming-distance}
	\end{equation}
	The Hamming sphere of radius \(n\epsilon\), centered at \(\fa\), is defined by
	\begin{equation}
		\mathbb S_{\epsilon}(\fa)
		\triangleq
		\left\{
		\fx\in\mathbbmss{X}^n:
		d_H(\fx,\fa)<n\epsilon
		\right\}.
		\label{eq:hamming-sphere}
	\end{equation}

	We extensively use the method of types; see, e.g., \cite[Ch. 2]{CK82} and \cite{Kramer08}. For completeness, we briefly review the relevant definitions of empirical distributions, types, type classes, and typical sets.
	
	\emph{Empirical distributions and types.} The \emph{type} (or \emph{empirical distribution}) of a sequence
	$\fx \in \mathbbmss{X}^n$ is defined as
	\begin{equation}
		\hat P_{\fx}(a)
		\triangleq \frac{N(a \mid \fx)}{n},
		\qquad a \in \mathbbmss{X},
	\end{equation}
	where
	\begin{equation}
		N(a \mid \fx)
		\triangleq \sum_{t=1}^{n} \mathbf{1}\{x_t = a\}
	\end{equation}
	denotes the number of occurrences of the symbol $a$ in the
	sequence $\fx = (x_1,\ldots,x_n)$. Here,
	$\mathbf{1}\{\cdot\}$ denotes the indicator function, defined as
	\begin{equation}
		\mathbf{1}\{x_t = a\}
		=
		\begin{cases}
			1, & \text{if } x_t = a,\\
			0, & \text{otherwise}.
		\end{cases}
	\end{equation}
	A probability distribution \(P_X\) on \(\mathbbmss X\) is called an
	\emph{\(n\)-type} if \(nP_X(a)\) is a nonnegative integer for every
	\(a\in\mathbbmss X\). The type class associated with an \(n\)-type
	\(P_X\) is defined as
	\begin{equation}
		\mathbbmss T(P_X)
		\triangleq
		\left\{
		\fx \in \mathbbmss X^n:
		\hat P_{\fx}=P_X
		\right\}.
	\end{equation}
	Given a distribution \(P_X\) on \(\mathbbmss{X}\) and \(\delta>0\), the \emph{strongly \(\delta\)-typical set} with respect to \(P_X\) is defined as
	\begin{equation}
		\mathbbmss T_\delta(P_X)
		\triangleq
		\left\{
		\fx\in\mathbbmss X^n:
		\begin{array}{ll}
			|\hat P_{\fx}(a)-P_X(a)|\leq\delta,
			& P_X(a)>0,\\
			\hat P_{\fx}(a)=0,
			& P_X(a)=0,
		\end{array}
		\quad \forall a\in\mathbbmss{X}
		\right\}.
	\end{equation}

	\emph{Joint and conditional empirical distributions.} For two sequences \((\fx,\fy)\in\mathbbmss X^n\times\mathbbmss Y^n\), their \emph{joint type} is defined as
	\begin{equation}
		\hat P_{\fx\fy}(a,b)
		\triangleq
		\frac{N(a,b \mid \fx,\fy)}{n},
		\qquad (a,b)\in\mathbbmss{X}\times\mathbbmss{Y},
	\end{equation}
	where \(N(a,b \mid \fx,\fy)\) denotes the number of indices \(i\in [\![n]\!]\) for which \((x_i,y_i)=(a,b)\).
	
	For every \(a\in\mathbbmss{X}\) such that \(N(a\mid\fx)>0\), the corresponding \emph{conditional type} is defined as
	\[
	\hat P_{\fy\mid\fx}(b\mid a)
	\triangleq
	\frac{N(a,b \mid \fx,\fy)}{N(a \mid \fx)},
	\qquad b\in\mathbbmss{Y}.
	\]
	Whenever \(\hat P_{\fx}(a)>0\), these empirical distributions satisfy
	\[
	\hat P_{\fx\fy}(a,b)
	=
	\hat P_{\fx}(a)\hat P_{\fy\mid\fx}(b\mid a).
	\]

	\emph{Conditional typical sets.} Given a joint distribution \(P_{XY}=P_XP_{Y\mid X}\), a sequence \(\fx\in\mathbbmss X^n\), and \(\delta>0\), the \emph{conditionally \(\delta\)-typical set} is defined as
	\begin{equation}
		\begin{aligned}
			\mathbbmss T_\delta(P_{Y\mid X} \mid \fx)
			\triangleq \biggl\{\fy\in\mathbbmss Y^n:\;
			&\left|\hat P_{\fy \mid \fx}(b\mid a)-P_{Y \mid X}(b \mid a)\right|
			\leq\delta
			&&\forall(a,b):P_X(a)>0,\\
			&\hat P_{\fy \mid \fx}(b \mid a)=0
			&&\forall(a,b):P_X(a)=0
			\biggr\}.
		\end{aligned}
	\end{equation}
	Here, the conditional empirical distribution for \(a\) with \(N(a\mid\fx)=0\) is immaterial, since the corresponding symbol does not occur in \(\fx\).
	
	\emph{Conditional type classes.} A conditional \(n\)-type \(Q_{Y\mid X}\) is compatible with an \(n\)-type \(P_X\) if
	\[
	nP_X(a)Q_{Y\mid X}(b\mid a)
	\in\mathbb Z_{\geq 0},
	\qquad \forall(a,b)\in\mathbbmss{X}\times\mathbbmss{Y}.
	\]
	For a fixed sequence \(\fx\in\mathbbmss T(P_X)\), the conditional type class associated with \(Q_{Y\mid X}\) is defined as
	\[
	\mathbbmss T(Q_{Y\mid X}\mid\fx)
	\triangleq
	\left\{
	\fy\in\mathbbmss Y^n:
	\hat P_{\fy\mid\fx}(b\mid a)=Q_{Y\mid X}(b\mid a),
	\quad
	\forall a\in\mathbbmss{X}\text{ with }P_X(a)>0,\ 
	\forall b\in\mathbbmss{Y}
	\right\}.
	\]
	Equivalently,
	\[
	\mathbbmss T(Q_{Y\mid X}\mid\fx)
	=
	\left\{
	\fy\in\mathbbmss Y^n:
	\hat P_{\fx\fy}(a,b)
	=P_X(a)Q_{Y\mid X}(b\mid a),
	\quad \forall(a,b)\in\mathbbmss{X}\times\mathbbmss{Y}
	\right\}.
	\]
	For every pair of compatible types \(P_X\) and \(Q_{Y\mid X}\), this conditional type class is nonempty for every \(\fx\in\mathbbmss T(P_X)\).
	
	We denote the discrete memoryless broadcast channel (DM-BC) by $\mathsf W_{\mathrm{BC}}.$

	\section{Related Work}
	\label{Sec.Rel_Work}
	
	\textcolor{blau_2b}{Foundations of identification.}
	The theory of identification via channels was introduced by
	Ahlswede and Dueck~\cite{AhlswedeDueck1989}, who established the
	identification coding theorem for single-user DMCs. With randomized encoding, the number of
	identification messages can grow doubly exponentially with the
	blocklength, in contrast to the exponential growth of the number
	of messages in conventional transmission. This fundamental
	difference established randomized identification as a distinct
	communication paradigm.
	
	\textcolor{blau_2b}{Transmission over degraded broadcast channels.}
	The classical transmission problem for broadcast channels is well
	understood in the important special case of degraded channels.
	The capacity region of the two-receiver degraded broadcast channel
	follows from the classical results on superposition coding and
	converse bounds~\cite{Cover1972,Bergmans1973,Gallager1974}.
	In particular, consider a physically degraded DM-BC satisfying the
	Markov chain $X-Y_1-Y_2$, where receiver~1 has the stronger
	channel. Its transmission capacity region is
	\begin{equation}
		\mathcal{C}_{\mathrm{trans}}
		=
		\bigcup_{P_{U,X}}
		\left\{
		(R_1,R_2):
		\begin{aligned}
			0 &\le R_1 \le I(X;Y_1|U),\\
			0 &\le R_2 \le I(U;Y_2)
		\end{aligned}
		\right\},
		\label{eq:trans_degraded}
	\end{equation}
	where the union is over all joint distributions satisfying
	$U-X-Y_1-Y_2$. Here, $U$ carries the information intended for the
	weaker receiver, while the remaining information is conveyed to
	the stronger receiver through superposition coding. Thus, the
	transmission capacity region involves an auxiliary random variable
	and a tradeoff between the rates of the two receivers. As discussed
	below, the corresponding identification problem exhibits a
	fundamentally different rate-region characterization.
	
	\textcolor{blau_2b}{Marton coding for general broadcast channels.}
	Beyond degradedness, a central single-letter inner bound is due to
	Marton~\cite{Marton1979}. It combines superposition coding with
	binning: a cloud center $U_0$ is decoded by both receivers, while
	two \emph{dependent} satellite variables $U_1$ and $U_2$ carry
	receiver-specific information. For private messages, Marton's inner bound is
	\begin{equation}
		\mathcal{R}_{\mathrm{in}}
		=
		\bigcup_{P_{U_0,U_1,U_2,X}}
		\left\{
		(R_1,R_2):
		\begin{aligned}
			0 &\le R_1 \le I(U_0,U_1;Y_1),\\
			0 &\le R_2 \le I(U_0,U_2;Y_2),\\
			R_1+R_2 &\le \min\{I(U_0;Y_1),I(U_0;Y_2)\}\\
			&\quad +I(U_1;Y_1|U_0)+I(U_2;Y_2|U_0)\\
			&\quad -I(U_1;U_2|U_0)
		\end{aligned}
		\right\}.
		\label{eq:Marton}
	\end{equation}
	The penalty $I(U_1;U_2|U_0)$ is the price of finding, through
	binning, a jointly typical codeword pair in independently generated
	codebooks. For the degraded DM-BC, setting $U_0=U$, $U_1=X$, and
	$U_2$ constant recovers~\eqref{eq:trans_degraded}. For the
	semi-deterministic case $Y_1=f(X)$, the bound is
	tight~\cite{GelfandPinsker1980}, and the capacity region is
	\begin{equation}
		\mathcal{C}_{\mathrm{sd}}
		=
		\bigcup_{P_{U,X}}
		\left\{
		(R_1,R_2):
		\begin{aligned}
			0 &\le R_1 \le H(Y_1),\\
			0 &\le R_2 \le I(U;Y_2),\\
			R_1+R_2 &\le H(Y_1|U)+I(U;Y_2)
		\end{aligned}
		\right\}.
		\label{eq:semidet}
	\end{equation}
	Liang, Kramer, and Poor showed that an apparently larger inner
	bound is equivalent to the Marton--Gelfand--Pinsker
	region~\cite{LiangKramerPoor2011}. On the converse side, a classical outer bound is that of Nair and
	El~Gamal~\cite{NairElGamal2007}:
	\begin{equation}
		\mathcal{R}_{\mathrm{out}}
		=
		\bigcup_{P_{U,V,X}}
		\left\{
		(R_1,R_2):
		\begin{aligned}
			0 &\le R_1 \le I(U;Y_1),\\
			0 &\le R_2 \le I(V;Y_2),\\
			R_1+R_2 &\le I(U;Y_1)+I(X;Y_2|U),\\
			R_1+R_2 &\le I(V;Y_2)+I(X;Y_1|V)
		\end{aligned}
		\right\}.
		\label{eq:UV}
	\end{equation}
	Broadcast channels with decoder cooperation and with privacy
	constraints have also been
	studied~\cite{GoldfeldPermuterKramer2016,GoldfeldKramerPermuter2017}.
	
	\textcolor{blau_2b}{Maximal error.}
	The extension of identification to multiuser communication was
	initiated by the first identification results for broadcast
	channels~\cite{VerbovenVanDerMeulen1990}. Randomized encoding was
	explicitly incorporated, and inner and outer bounds on the
	identification capacity region were established. These results
	demonstrated that the identification capacity region can
	substantially exceed the corresponding transmission capacity
	region, highlighting the role of randomized encoding in multiuser
	identification.
	
	In particular, for the deterministic broadcast channel, in which
	each output $Y_k$ is a deterministic function of the input $X$,
	the resulting identification capacity region is
	\begin{equation}
		\mathcal{C}_{\mathrm{det}}
		=
		\bigcup_{P_X}
		\left\{
		(R_1,R_2):
		\begin{aligned}
			0 &\le R_1 \le H(Y_1),\\
			0 &\le R_2 \le H(Y_2)
		\end{aligned}
		\right\}.
		\label{eq:VvdM}
	\end{equation}
	This characterization holds with or without feedback. In contrast
	to the corresponding transmission region, no sum-rate constraint
	involving the joint entropy of the outputs appears.
	
	For the degraded DM-BC, inner and outer bounds on the
	identification capacity region were subsequently derived
	in~\cite{BilikSteinberg2001}. The achievability construction
	exploits the degradedness structure: the stronger receiver can
	decode the messages intended for the weaker receiver, which allows
	these messages to serve as a common experiment for both receivers.
	This mechanism provides a means of exploiting shared randomness in
	the identification process and connects the degradedness structure
	with the achievable identification rates.
	
	For the general DM-BC, Ahlswede~\cite{Ahlswede2008} studied
	identification with private messages and related the problem to
	transmission over broadcast channels with degraded message sets,
	whose capacity region was determined by K\"orner and
	Marton~\cite{KornerMarton1977}. In particular, he derived an
	achievable identification-rate region by exploiting the
	transmission rate regions associated with one common message and
	one private message, and stated a characterization of the
	identification capacity region. To describe this region, let
	$U-X-(Y_1,Y_2)$ form a Markov chain, with
	$|\mathbbmss{U}|\leq |\mathbbmss{X}|+2$. Define
	\begin{equation}
		\mathcal{T}_1=\bigcup_{P_{U,X}}
		\left\{
		\begin{gathered}
			(R_1,R_0):\\[-6pt]
			0\leq R_0\leq I(U;Y_2),\\[-4pt]
			R_0+R_1\leq I(X;Y_1),\\[-4pt]
			R_0+R_1\leq I(X;Y_1|U)+I(U;Y_2)
		\end{gathered}
		\right\}
		\label{eq:Ahlswede_T1}
	\end{equation}
	and, similarly,
	\begin{equation}
		\mathcal{T}_2=\bigcup_{P_{U,X}}
		\left\{
		\begin{gathered}
			(R_0,R_2):\\[-6pt]
			0\leq R_0\leq I(U;Y_1),\\[-4pt]
			R_0+R_2\leq I(X;Y_2),\\[-4pt]
			R_0+R_2\leq I(X;Y_2|U)+I(U;Y_1)
		\end{gathered}
		\right\}.
		\label{eq:Ahlswede_T2}
	\end{equation}
	Here, $R_0$ denotes the common-message rate, whereas $R_1$ and
	$R_2$ denote the private-message rates intended for receivers~1
	and~2, respectively. The corresponding identification-rate regions
	are obtained through the transformations
	\begin{equation}
		\mathcal{T}'_1
		= \Bigl\{(R'_1,R'_2): \exists\,(R_1,R_0)\in\mathcal{T}_1,\;
		R'_1=R_1+R_0,\; R'_2=R_0
		\Bigr\}
		\label{eq:Ahlswede_T1_prime}
	\end{equation}
	and
	\begin{equation}
		\mathcal{T}'_2
		= \Bigl\{(R'_1,R'_2): \exists\,(R_0,R_2)\in\mathcal{T}_2,\;
		R'_1=R_0,\; R'_2=R_0+R_2
		\Bigr\}.
		\label{eq:Ahlswede_T2_prime}
	\end{equation}
	The resulting achievable identification region is therefore
	\begin{equation}
		\mathcal{B}
		= \mathcal{T}'_1 \cup \mathcal{T}'_2.
		\label{eq:Ahlswede_B}
	\end{equation}
	The construction illustrates how common-message transmission
	resources can contribute simultaneously to the identification
	rates of both receivers, whereas private-message resources
	contribute to the identification rate of the corresponding
	receiver. Consequently, the achievable identification region can
	be strictly larger than the corresponding transmission capacity
	region.
	
	It is important, however, to distinguish this achievability result
	from an exact characterization of the maximal-error identification
	capacity region. In particular, a gap in the converse argument for
	the proposed characterization was subsequently
	identified~\cite{BracherLapidoth2017}; see
	also~\cite{RosenbergerEtAl2023}. Accordingly, $\mathcal{B}$ should
	be interpreted as an achievable inner bound rather than an
	established maximal-error capacity region. Although Bracher and
	Lapidoth~\cite{BracherLapidoth2017} established a characterization
	under the semi-average error criterion, this does not resolve the
	maximal-error problem, for which the exact identification capacity
	region of the general DM-BC remains unknown.
	
	\textcolor{blau_2b}{Semi-average error.}
	The identification capacity region of the general two-receiver
	DM-BC under the semi-average error criterion was characterized
	in~\cite{BracherLapidoth2014,BracherLapidoth2017}:
	\begin{equation}
		\mathcal{C}_{\mathrm{BC}}
		=
		\bigcup_{P_X}
		\left\{
		(R_1,R_2):
		\begin{aligned}
			0 &\le R_1 \le I(X;Y_1),\\
			0 &\le R_2 \le I(X;Y_2)
		\end{aligned}
		\right\}.
		\label{eq:BL}
	\end{equation}
	This characterization requires neither an auxiliary random
	variable nor an ordering of the receivers; the two rate
	constraints are coupled only through the common input
	distribution. This contrasts with the transmission problem, where
	the capacity region of the general DM-BC has long been open; a
	recent preprint claims a single-letter characterization, although
	with auxiliary alphabets that are not bounded in terms of the
	channel~\cite{SalekSmith2026}. Interestingly, the form
	of~\eqref{eq:BL} also appears in transmission when each receiver
	knows \emph{a priori} the message it need not decode. In this case,
	Kramer and Shamai~\cite{KramerShamai2007} showed that the capacity
	region is
	\begin{equation}
		\mathcal{C}_{\mathrm{SI}}
		=
		\bigcup_{P_X}
		\left\{
		(R_1,R_2):
		\begin{aligned}
			0 &\le R_1 \le I(X;Y_1),\\
			0 &\le R_2 \le I(X;Y_2)
		\end{aligned}
		\right\}.
		\label{eq:KS}
	\end{equation}
	The two problems are operationally different, but in both, each
	receiver is evaluated through its own marginal channel under a
	common input distribution.
	
	A particularly noteworthy aspect of~\eqref{eq:BL} is that every
	rate pair in the interior of the identification capacity region is
	achievable using deterministic encoders. This distinguishes the
	semi-average error criterion from the classical randomized
	identification framework. In particular, the stochasticity
	exploited in the identification construction arises through
	averaging over the other receiver's identification message rather
	than through an explicitly randomized encoder. Consequently,
	deterministic encoding can suffice under the semi-average error
	criterion, although this does not imply that randomized encoding is
	unnecessary under other error criteria or in more general
	identification settings.
	
	For deterministic broadcast channels, \eqref{eq:BL} reduces
	to~\eqref{eq:VvdM}, so both error criteria yield the same
	identification capacity region in this case. The underlying
	pool-selection construction also yields inner bounds for three
	receivers and for one-sided feedback~\cite{Bracher2016}.
	
	\textcolor{blau_2b}{Compound channels.}
	The characterization in~\eqref{eq:BL} was extended to the compound
	DM-BC in~\cite{RosenbergerEtAl2023}. In this model, the channel
	state $s$ belongs to a set $\mathcal{S}$, remains fixed throughout
	transmission, and is unknown to the sender. Under an average
	input-cost constraint $\Gamma$ with cost function $\gamma$, the
	identification capacity region is
	\begin{equation}
		\mathcal{C}_{\mathrm{comp}}
		= \bigcup_{P_X :\, \mathbb{E}[\gamma(X)] \le \Gamma}
		\Bigl\{(R_1,R_2) :
		0 \le R_k \le \min_{s \in \mathcal{S}} I(X;Y_{k,s}),\; k=1,2\Bigr\}.
		\label{eq:RPD}
	\end{equation}
	
	The compound Gaussian MIMO broadcast channel was also considered,
	with channel matrices $G_{k,s}$, unit noise covariance, and average
	transmit-power constraint $P$. Under the corresponding
	simultaneous diagonalization assumption, its identification
	capacity region can be expressed as
	\begin{equation}
		\mathcal{C}_{\mathrm{MIMO}}
		=
		\bigcup_{\substack{
				P_1,\ldots,P_\tau\geq 0\\
				\sum_{j=1}^{\tau}P_j\leq P
		}}
		\left\{
		\begin{gathered}
			(R_1,R_2):\\[-6pt]
			0\leq R_k\leq
			\min_{s\in\mathcal{S}}
			\sum_{j=1}^{\tau}
			\frac{1}{2}
			\log_2\bigl(1+\lambda_{k,s}^{(j)}P_j\bigr),
			\\[-4pt]
			k=1,2
		\end{gathered}
		\right\},
		\label{eq:MIMO}
	\end{equation}
	where $\tau$ is the number of transmit dimensions and
	$\lambda_{k,s}^{(1)},\ldots,\lambda_{k,s}^{(\tau)}$ are the
	eigenvalues of the corresponding channel Gram matrices. The results
	demonstrate that the identification capacity region can be
	strictly larger than the corresponding transmission capacity region
	and need not be rectangular.
	
	\textcolor{blau_2b}{Further extensions.}
	Identification over quantum broadcast channels has also been
	investigated. In particular, an achievable identification region
	was derived for general quantum broadcast channels, while the
	identification capacity region was characterized for
	classical-quantum broadcast channels~\cite{PeregEtAl2023}. A
	related line of work applies broadcast-channel ideas to
	watermarking identification with private and public
	users~\cite{Steinberg2002}.
	
	\textcolor{blau_2b}{Motivation and contribution.}
	The above results establish a rich theory of identification over
	broadcast channels under different error criteria, channel
	structures, and encoding constraints. Nevertheless, the
	identification problem under additional structural conditions on
	the induced channel remains of interest. In particular, when the
	induced channel has distinct rows, it is important to investigate
	how this property can be exploited to construct randomized
	identification codes and to establish the corresponding achievable
	identification rates. This motivates the present work, which
	studies the identification problem under this additional channel
	structure.

	\section{System Model}
	\label{Sec.Sys_Mdl}
	
	\subsection{Message Sets}
	
	Consider a two-receiver broadcast channel with blocklength \(n\).
	The transmitter wishes to communicate two independent messages,
	one intended for each receiver. Accordingly, let
	\begin{align}
		\M_n^{(1)} \triangleq [\![M_n^{(1)}]\!], \qquad [\![M_n^{(2)}]\!] \triangleq \M_n^{(2)},
	\end{align}
	denote the message sets intended for receivers 1 and 2,
	respectively, where \(M_n^{(1)},M_n^{(2)}\in\mathbb N\)
	are the corresponding message-set cardinalities. These
	cardinalities may depend on the blocklength \(n\), while
	their growth behavior is left unspecified at this stage
	and will be characterized later in the performance analysis. A message pair
	\begin{equation}
		(i_1,i_2)
		\in
		\M_n^{(1)} \times \M_n^{(2)}
	\end{equation}
	specifies the communication task: \(i_1\) is the message
	intended for receiver 1, whereas \(i_2\) is the message
	intended for receiver 2. The message indices are abstract
	labels and carry no intrinsic structure. In particular,
	the message sets serve to index the hypotheses that the
	respective receivers are required to identify. When a probabilistic description is needed, the transmitted
	messages are modeled as independent and uniformly distributed
	random variables, i.e.,
	\begin{equation}
		i_1\sim\mathrm{Unif}(\M_n^{(1)}),
		\qquad
		i_2\sim\mathrm{Unif}(\M_n^{(2)}),
		\qquad
		i_1\perp i_2.
	\end{equation}
	Define the joint message set as
	\[
	\M_n
	\triangleq
	\M_n^{(1)}\times\M_n^{(2)}.
	\]
	The corresponding message pair is therefore uniformly
	distributed over
	\(\M_n^{(1)}\times\M_n^{(2)}\).
	This probabilistic model is useful for describing the
	transmitted messages; however, the deterministic
	identification error criteria introduced later will be
	required to hold uniformly over all message pairs.

	\subsection{Encoding}
	
	The transmitter maps each message pair to a single
	channel input sequence of length \(n\). Accordingly, a
	deterministic encoder is defined as a mapping
	\begin{equation}
		f_n:
		\M_n^{(1)}\times\M_n^{(2)}
		\longrightarrow \mathbbmss X^n,
	\end{equation}
	which assigns to every message pair
	\((i_1,i_2)\in
	\M_n^{(1)}\times\M_n^{(2)}\)
	a codeword
	\begin{equation}
		\fx_{i_1,i_2}
		\triangleq f_n(i_1,i_2)
		=
		(x_{i_1,i_2,1},\ldots,x_{i_1,i_2,n})
		\in\mathbbmss X^n.
	\end{equation}
	Thus, for a transmitted message pair \((i_1,i_2)\),
	the corresponding channel input sequence is $\fx_{i_1,i_2}$
	
	The same channel input sequence is transmitted to the
	broadcast channel and observed by both receivers, each
	through its respective channel output. In particular,
	the encoder jointly maps the two messages to a common
	input sequence; it does not generate separate channel
	inputs for the individual receivers. Since the encoder
	is deterministic, the channel input sequence is completely
	determined by the transmitted message pair. Consequently,
	any randomness in \(\fX\) arises solely from the random
	selection of \((I_1,I_2)\), whenever the messages are
	modeled as random variables. The encoder itself introduces
	no additional randomness.

	\subsection{Communication Model}

	We consider a discrete memoryless broadcast channel (DM-BC)
	consisting of one transmitter and two receivers. The transmitter
	communicates simultaneously with both receivers over a common
	channel, which is specified by the quadruple $\mathsf W_{\mathrm{BC}}=$ $\bigl( \mathbbmss X, \mathbbmss Y_1, \mathbbmss Y_2, W_{Y_1,Y_2|X} \bigr)$ where \(\mathbbmss X\) denotes the finite input alphabet of the
	transmitter, and \(\mathbbmss Y_1\) and \(\mathbbmss Y_2\) denote
	the finite output alphabets of receivers 1 and 2, respectively.
	The channel transition law is given by
	\begin{equation}
		W_{Y_1,Y_2|X}(y_1,y_2|x)
		=
		\Pr(Y_1=y_1,Y_2=y_2\mid X=x),
	\end{equation}
	for \(x\in\mathbbmss X\), \(y_1\in\mathbbmss Y_1\), and
	\(y_2\in\mathbbmss Y_2\). For every \(x\in\mathbbmss X\),
	it satisfies
	\begin{equation}
		W_{Y_1,Y_2|X}(y_1,y_2|x)\geq 0,
	\end{equation}
	and
	\begin{equation}
		\sum_{y_1\in\mathbbmss Y_1}
		\sum_{y_2\in\mathbbmss Y_2}
		W_{Y_1,Y_2|X}(y_1,y_2|x)
		=
		\sum_{(y_1,y_2)\in\mathbbmss Y_1\times\mathbbmss Y_2}
		W_{Y_1,Y_2|X}(y_1,y_2|x)
		=1,
		\qquad \forall x\in\mathbbmss X.
	\end{equation}
	
	The corresponding marginal channels to receivers 1 and 2 are
	denoted by \(W_{Y_1|X}\) and \(W_{Y_2|X}\), respectively, and
	are obtained from the joint transition law as
	\begin{equation}
		W_{Y_1|X}(y_1|x)
		=
		\sum_{y_2\in\mathbbmss Y_2}
		W_{Y_1,Y_2|X}(y_1,y_2|x),
	\end{equation}
	and
	\begin{equation}
		W_{Y_2|X}(y_2|x)
		=
		\sum_{y_1\in\mathbbmss Y_1}
		W_{Y_1,Y_2|X}(y_1,y_2|x).
	\end{equation}
	
	The channel is assumed to be memoryless and to operate without
	feedback. Hence, over \(n\) channel uses, the joint transition
	law is given by
	\begin{equation}
		W_{Y_1,Y_2|X}^{\otimes n}
		(\mathbf y_1,\mathbf y_2\mid\mathbf x)
		\triangleq
		\prod_{t=1}^{n}
		W_{Y_1,Y_2|X}
		(y_{1,t},y_{2,t}\mid x_t),
	\end{equation}
	for every \(\mathbf x\in\mathbbmss X^n\),
	\(\mathbf y_1\in\mathbbmss Y_1^n\), and
	\(\mathbf y_2\in\mathbbmss Y_2^n\).
	
	Both marginal channels inherit the memoryless property from the memoryless joint broadcast channel. In particular, by marginalizing the joint transition law over the output
	sequence of the other receiver, the corresponding
	\(n\)-letter marginal transition laws are given by
	\begin{align}
		W_{Y_1|X}^{\otimes n}(\mathbf y_1\mid\mathbf x)
		& =
		\sum_{\mathbf y_2\in\mathbbmss Y_2^n}
		W_{Y_1,Y_2|X}^{\otimes n}
		(\mathbf y_1,\mathbf y_2\mid\mathbf x)
		\notag\\
		&\quad=
		\prod_{t=1}^{n}
		\sum_{y_{2,t}\in\mathbbmss Y_2}
		W_{Y_1,Y_2|X}
		(y_{1,t},y_{2,t}\mid x_t)
		\notag\\
		&\quad=
		\prod_{t=1}^{n}
		W_{Y_1|X}(y_{1,t}\mid x_t),
		\label{Eq:MarginalChannelReceiver1}
	\end{align}
	and
	\begin{align}
		W_{Y_2|X}^{\otimes n}(\mathbf y_2\mid\mathbf x)
		& =
		\sum_{\mathbf y_1\in\mathbbmss Y_1^n}
		W_{Y_1,Y_2|X}^{\otimes n}
		(\mathbf y_1,\mathbf y_2\mid\mathbf x)
		\notag\\
		&\quad=
		\prod_{t=1}^{n}
		\sum_{y_{1,t}\in\mathbbmss Y_1}
		W_{Y_1,Y_2|X}
		(y_{1,t},y_{2,t}\mid x_t)
		\notag\\
		&\quad=
		\prod_{t=1}^{n}
		W_{Y_2|X}(y_{2,t}\mid x_t).
		\label{Eq:MarginalChannelReceiver2}
	\end{align}
	In both expressions, the second equality follows from the distributive law
	for finite sums and products, since the summations are over the Cartesian
	products $\mathbbmss{Y}_2^n$ and $\mathbbmss{Y}_1^n$, respectively, and
	each factor depends only on the corresponding symbol $y_{2,t}$ and
	$y_{1,t}$, respectively.

	\subsection{Physical and Stochastic Degradation}
	
	Consider a two-receiver discrete memoryless broadcast channel
	with input alphabet $\mathbbmss{X}$ and output alphabets
	$\mathbbmss{Y}_1$ and $\mathbbmss{Y}_2$, where
	$W_{Y_1|X}$ and $W_{Y_2|X}$ denote the marginal transition
	probability distributions corresponding to receivers 1 and 2,
	respectively.
	
	\subsection{Stochastically Degraded Broadcast Channel}
	
	A broadcast channel is said to be \emph{stochastically
		degraded}, with receiver 1 being the stronger receiver,
	if there exists a stochastic transition law
	$V_{Y_2|Y_1}$ from $\mathbbmss{Y}_1$ to $\mathbbmss{Y}_2$
	such that the marginal transition probability distribution
	of receiver 2 satisfies
	\begin{equation}
		W_{Y_2|X}(y_2|x)
		=
		\sum_{y_1\in\mathbbmss{Y}_1}
		W_{Y_1|X}(y_1|x)
		V_{Y_2|Y_1}(y_2|y_1),
		\label{eq:stochastic_degradation}
	\end{equation}
	for all $(x,y_2)\in
	\mathbbmss{X}\times\mathbbmss{Y}_2$,
	where $V_{Y_2|Y_1}$ satisfies
	\begin{equation}
		V_{Y_2|Y_1}(y_2|y_1)\geq 0,
		\qquad
		\sum_{y_2\in\mathbbmss{Y}_2}
		V_{Y_2|Y_1}(y_2|y_1)=1,
		\quad
		\forall y_1\in\mathbbmss{Y}_1.
	\end{equation}
	Thus, the marginal channel to receiver 2 can be represented
	as the cascade of the channel to receiver 1 and the
	additional stochastic transition law $V_{Y_2|Y_1}$.
	Equivalently, there exists a joint realization of the
	channel outputs for which the Markov chain
	\begin{equation}
		X \longrightarrow Y_1 \longrightarrow Y_2
	\end{equation}
	holds. This condition, however, concerns only the marginal
	channels and does not necessarily impose the same Markov-chain
	structure on the actual joint channel transition law
	$W_{Y_1,Y_2|X}$.

	\subsection{Physically Degraded Broadcast Channel}
	
	In the sequel, we specialize to physically degraded broadcast
	channels \cite{Kramer08}, with receiver 1 being the stronger receiver. In
	particular, the joint channel transition law admits the
	factorization
	\begin{equation}
		W_{Y_1,Y_2|X}(y_1,y_2|x)
		=
		W_{Y_1|X}(y_1|x)
		V_{Y_2|Y_1}(y_2|y_1),
		\label{eq:physical_degradation}
	\end{equation}
	where $V_{Y_2|Y_1}$ is a stochastic transition law from
	$\mathbbmss{Y}_1$ to $\mathbbmss{Y}_2$, satisfying
	\begin{equation}
		V_{Y_2|Y_1}(y_2|y_1)\geq 0,
		\qquad
		\sum_{y_2\in\mathbbmss{Y}_2}
		V_{Y_2|Y_1}(y_2|y_1)=1,
		\quad
		\forall y_1\in\mathbbmss{Y}_1.
	\end{equation}
	Equivalently, the channel outputs satisfy the Markov chain
	\begin{equation}
		X \longrightarrow Y_1 \longrightarrow Y_2,
	\end{equation}
	which means that, conditioned on $Y_1$, the output $Y_2$
	is conditionally independent of the channel input $X$.
	In particular,
	\begin{equation}
		P_{Y_2|X,Y_1}(y_2|x,y_1)
		=
		P_{Y_2|Y_1}(y_2|y_1),
	\end{equation}
	for all $x\in\mathbbmss{X}$, $y_1\in\mathbbmss{Y}_1$,
	and $y_2\in\mathbbmss{Y}_2$ for which the conditioning
	event has positive probability.
	
	\begin{remark}
		Physical degradation is a stronger condition than stochastic
		degradation. In particular, every physically degraded
		broadcast channel is also stochastically degraded. To see
		this, recall that physical degradation implies the
		factorization
		\begin{equation}
			W_{Y_1,Y_2|X}(y_1,y_2|x)
			=
			W_{Y_1|X}(y_1|x)V_{Y_2|Y_1}(y_2|y_1).
		\end{equation}
		By marginalizing over $Y_1$, we obtain
		\begin{align}
			W_{Y_2|X}(y_2|x) &= \sum_{y_1\in\mathbbmss{Y}_1}
			W_{Y_1,Y_2|X}(y_1,y_2|x)
			\nonumber\\&
			= \sum_{y_1\in\mathbbmss{Y}_1}
			W_{Y_1|X}(y_1|x)
			V_{Y_2|Y_1}(y_2|y_1),
		\end{align}
		which is precisely the condition for stochastic
		degradation. The converse, however, need not hold:
		stochastic degradation requires only this relationship
		between the marginal channels and does not impose the
		same factorization on the actual joint channel
		$W_{Y_1,Y_2|X}$.
		\qed
	\end{remark}

	\subsection{Cost Constraint}
	
	To account for restrictions on the channel input, we impose a block-average input-cost constraint. Specifically, let
	\begin{equation}
		\mathrm{\Phi}:\mathbbmss X\longrightarrow[0,\infty)
	\end{equation}
	be a bounded single-letter cost function. The corresponding block-average cost of an input sequence \(\fx\in\mathbbmss X^n\) is defined as
	\begin{equation}
		\boldsymbol{\mathrm{\Phi}}(\fx)
		\triangleq
		\frac{1}{n}\sum_{t=1}^{n}\mathrm{\Phi}(x_t).
	\end{equation}
	For a given cost budget \(\Gamma\geq 0\), we require that every input \(\fx\in\mathbbmss X^n\) used by the encoder must satisfy
	\begin{equation}
		\boldsymbol{\mathrm{\Phi}}(\fx)\leq\Gamma .
	\end{equation}
	Moreover, define the maximum single-letter cost as
	\begin{equation}
		\mathrm{\Phi}_{\max}
		\triangleq
		\max_{x\in\mathbbmss X}\mathrm{\Phi}(x).
	\end{equation}
	We restrict attention to cost budgets satisfying $0\leq\Gamma\leq\mathrm{\Phi}_{\max},$
	since any larger budget renders the cost constraint inactive.
	Finally, we assume that there exists at least one zero-cost input
	symbol \(x_0\in\mathbbmss X\), satisfying $\mathrm{\Phi}(x_0)=0.$

	\subsection{Decoding}
	\label{subsec:Decoding}
	
	In deterministic identification over a two-receiver broadcast channel,
	decoding differs fundamentally from conventional message transmission.
	Rather than reconstructing the transmitted message, each receiver
	performs binary hypothesis tests on candidate messages, one test for
	each candidate in the set it is interested in. Receiver~1 is interested
	in the message pair, whereas receiver~2 is interested only in the second
	component of the pair.
	
	Let $(i_1,i_2)\in\M_n$ denote the transmitted message pair. For every candidate pair $(j_1,j_2)\in\M_n$, receiver~1 observes $\fy_1\in\mathbbmss Y_1^n$ and tests
	\(\fy_1\in\mathbbmss Y_1^n\) and tests
	\begin{equation}
		\mathcal H_{0}^{(1)}: (i_1,i_2)\neq(j_1,j_2),
		\qquad
		\mathcal H_{1}^{(1)}: (i_1,i_2)=(j_1,j_2).
	\end{equation}
	Similarly, for every candidate \(j_2\in\M_n^{(2)}\), receiver~2
	observes \(\fy_2\in\mathbbmss Y_2^n\) and tests
	\begin{equation}
		\mathcal H_{0}^{(2)}: i_2\neq j_2,
		\qquad
		\mathcal H_{1}^{(2)}: i_2=j_2.
	\end{equation}
	Note that the test at receiver~2 does not involve the first index
	\(i_1\); its outcome is therefore the same for all pairs sharing the
	same second component.
	
	The decoders are specified by two deterministic decision functions
	\begin{equation}
		\varphi_n^{(1)}:\ \M_n^{(1)} \times \M_n^{(2)} \times\mathbbmss Y_1^n\to\{0,1\},
		\qquad
		\varphi_n^{(2)}:\ \M_n^{(2)}\times\mathbbmss Y_2^n\to\{0,1\}.
	\end{equation}
	For \(k\in\{1,2\}\), a candidate \(j\) (a pair \((j_1,j_2)\) for
	\(k=1\), and an index \(j_2\) for \(k=2\)), and an observed output
	\(\fy_k\), the decision rule reads
	\begin{equation}
		\varphi_n^{(k)}(j,\fy_k)
		=
		\begin{cases}
			1, & \text{receiver } k \text{ accepts } \mathcal H_{1,k},\\
			0, & \text{receiver } k \text{ accepts } \mathcal H_{0,k}.
		\end{cases}
	\end{equation}
	In words:
	\begin{itemize}
		\setlength\itemsep{2pt}
		\item \(\varphi_n^{(k)}(j,\fy_k)=1\): the output \(\fy_k\) is
		consistent with the candidate \(j\), so receiver~\(k\)
		\emph{accepts} it (\(\mathcal H_{1,k}\)).
		\item \(\varphi_n^{(k)}(j,\fy_k)=0\): the output \(\fy_k\) is not
		consistent with \(j\), so receiver~\(k\) \emph{rejects} it
		(\(\mathcal H_{0,k}\)).
	\end{itemize}
	
	Equivalently, each decision function is described by its acceptance
	regions
	\begin{align}
		\mathbbmss D_{j_1,j_2}^{(1)}
		&\triangleq
		\left\{
		\fy_1\in\mathbbmss Y_1^n:\
		\varphi_n^{(1)}\bigl((j_1,j_2),\fy_1\bigr)=1
		\right\},
		&& (j_1,j_2)\in \M_n^{(1)} \times \M_n^{(2)} ,\\
		\mathbbmss D_{j_2}^{(2)}
		&\triangleq
		\left\{
		\fy_2\in\mathbbmss Y_2^n:\
		\varphi_n^{(2)}(j_2,\fy_2)=1
		\right\},
		&& j_2\in \M_n^{(2)} ,
	\end{align}
	which collect all output sequences for which the respective receiver
	accepts the candidate. The decoder at receiver~\(k\) is then given by
	the collection \(\mathcal D_n^{(k)}\) of these regions, as in the code
	definition. In terms of these regions, the type-I and type-II error
	probabilities of Section~\ref{deterministicIDCode} are the probabilities
	that the channel output falls outside the region of the transmitted
	message and inside the region of a different message, respectively.
	
	The two receivers perform separate tests, and neither is required to
	recover the full message pair. Moreover, unlike decoding regions in
	transmission, the acceptance regions need not be disjoint or form a
	partition of the output space, because each candidate is tested
	independently. A single output sequence may therefore be accepted for
	several candidates at once. Such overlaps are precisely what give rise
	to type-II errors.

	\begin{definition}[Identification Code]
		\label{deterministicIDCode}
		An \((n,M_n^{(1)},M_n^{(2)},\lambda_{\mathrm I},\lambda_{\mathrm{II}})\)-identification
		code for the broadcast channel \(\mathsf W\) under the
		input-cost constraint \(\Gamma\) is a triple
		\begin{equation}
			\bigl(
			\mathbbmss C_n,
			\mathcal D_n^{(1)},
			\mathcal D_n^{(2)}
			\bigr),
		\end{equation}
		where \(n,M_n^{(1)},M_n^{(2)}\in\mathbb N\) denote,
		respectively, the blocklength and the numbers of messages
		intended for receivers 1 and 2. The three components of
		the code consist of a codebook and two collections of
		decoding regions, as specified below. The codebook is given by the indexed family
		\[
		\mathbbmss C_n
		\triangleq
		\bigl(\mathbf c_{i_1,i_2}\bigr)_{(i_1,i_2)\in\M_n},
		\]
		where $\M_n	\triangleq \M_n^{(1)}\times\M_n^{(2)}$ is the set of message pairs, and $\mathbf c_{i_1,i_2} = (c_{i_1,i_2,t})_{t=1}^n \in \mathbbmss X^n$
		denotes the codeword associated with the message pair
		\((i_1,i_2)\in\M_n\). The decoding regions are specified by
		\begin{equation}
			\mathcal D_n^{(1)}
			=
			\left\{
			\mathbbmss D_{i_1,i_2}^{(1)}:
			(i_1,i_2)\in
			\M_n
			\right\},
		\end{equation}
		and
		\begin{equation}
			\mathcal D_n^{(2)}
			=
			\left\{
			\mathbbmss D_{i_2}^{(2)}:
			i_2\in\M_n^{(2)}
			\right\},
		\end{equation}
		where $\mathbbmss D_{i_1,i_2}^{(1)}
		\subseteq\mathbbmss Y_1^n, \mathbbmss D_{i_2}^{(2)}
		\subseteq\mathbbmss Y_2^n$ are the acceptance regions associated with the message pair
		\((i_1,i_2)\) at receiver 1 and the message \(i_2\) at
		receiver 2, respectively. Every codeword \(\fc_{i_1,i_2}\), for all
		\((i_1,i_2)\in \M_n\), is required
		to satisfy the input-cost constraint
		\begin{equation}
			\label{Ineq.InputCostConstraint}
			\boldsymbol{\mathrm{\Phi}}(\fc_{i_1,i_2}) \leq \Gamma.
		\end{equation}

		For each transmitted codeword \(\fc_{i_1,i_2}\), receiver 1
		tests whether a given candidate message pair
		\((j_1,j_2)\) was transmitted, whereas receiver 2 tests
		whether a given candidate message \(j_2\) was transmitted.
		This gives rise to two types of identification errors at
		each receiver.
		
		The type-I error, corresponding to a missed identification,
		occurs when the candidate message pair at receiver 1 or
		the candidate message at receiver 2 coincides with the
		corresponding transmitted message, but the receiver
		rejects it. The respective type-I error probabilities for \((i_1,i_2)\in\M_n\),	are defined asshould i use expectation or 
		\begin{subequations}
			\label{Eq.TypeIError}
			\begin{align}
				P_{\mathrm I,1}(i_1,i_2)
				&\triangleq
				\Pr\left(
				\fy_1\notin
				\mathbbmss D_{i_1,i_2}^{(1)}
				\,\middle|\,
				\fx=\fc_{i_1,i_2}
				\right),
				\label{Eq.TypeIError1}\\
				P_{\mathrm I,2}(i_2)
				&\triangleq
				\Pr\left(
				\fy_2\notin
				\mathbbmss D_{i_2}^{(2)}
				\,\middle|\,
				\fx=\fc_{i_1,i_2}
				\right).
				\label{Eq.TypeIError2}
			\end{align}
		\end{subequations}
		The type-II error (false identification) occurs when the
		candidate differs from the transmitted message and the receiver
		accepts it. For receiver 1, an incorrect candidate is any
		message pair \((j_1,j_2)\neq(i_1,i_2)\), whereas for
		receiver 2, it is any message \(j_2\neq i_2\).
		Define the index sets
		\begin{align}
			\mathbbmss J_1
			&\triangleq
			\left\{
			(i_1,i_2,j_1,j_2) \in \M_n \times \M_n :\
			(i_1,i_2)\neq(j_1,j_2)
			\right\},\\
			\mathbbmss J_2
			&\triangleq
			\left\{
			(i_1,i_2,j_2)\in \M_n \times \M_n^{(2)} :\
			j_2\neq i_2
			\right\}.
		\end{align}
		Then, the corresponding type-II error probabilities are defined as
		\begin{subequations}
			\label{Eq.TypeIIError}
			\begin{align}
				P_{\mathrm{II},1}(i_1,i_2,j_1,j_2)
				&\triangleq
				\Pr\left(
				\fy_1\in\mathbbmss D_{j_1,j_2}^{(1)}
				\,\middle|\,\fx=\fc_{i_1,i_2}
				\right),
				&& (i_1,i_2,j_1,j_2)\in\mathbbmss J_1,
				\label{Eq.TypeIIError1}\\
				P_{\mathrm{II},2}(i_1,i_2,j_2)
				&\triangleq
				\Pr\left(
				\fy_2\in\mathbbmss D_{j_2}^{(2)}
				\,\middle|\,\fx=\fc_{i_1,i_2}
				\right),
				&& (i_1,i_2,j_2)\in\mathbbmss J_2.
				\label{Eq.TypeIIError2}
			\end{align}
		\end{subequations}
		The maximum type-I and type-II error probabilities are
		\begin{align}
			P_{\mathrm I,\max}
			&\triangleq
			\max_{(i_1,i_2)\in\M_n }\
			\max_{k\in\{1,2\}}
			P_{\mathrm I,k}^{(n)}(i_1,i_2),
			\label{Eq.MaximumTypeIError}\\
			P_{\mathrm{II},\max}
			&\triangleq
			\max\left\{
			\max_{\mathbbmss J_1}
			P_{\mathrm{II},1}^{(n)}(i_1,i_2,j_1,j_2),\
			\max_{\mathbbmss J_2}
			P_{\mathrm{II},2}(i_1,i_2,j_2)
			\right\}.
			\label{Eq.MaximumTypeIIError}
		\end{align}
		For prescribed error tolerances \(\lambda_{\mathrm I},\lambda_{\mathrm{II}}>0\)
		with \(\lambda_{\mathrm I}+\lambda_{\mathrm{II}}<1\), the code satisfies
		the maximum-error constraints if
		\begin{equation}
			\label{Eq.MaximumErrorConstraints}
			P_{\mathrm I,\max} \leq \lambda_{\mathrm I},
			\qquad
			P_{\mathrm{II},\max} \leq \lambda_{\mathrm{II}}.
			\tag*{\qed}
		\end{equation}
	\end{definition}

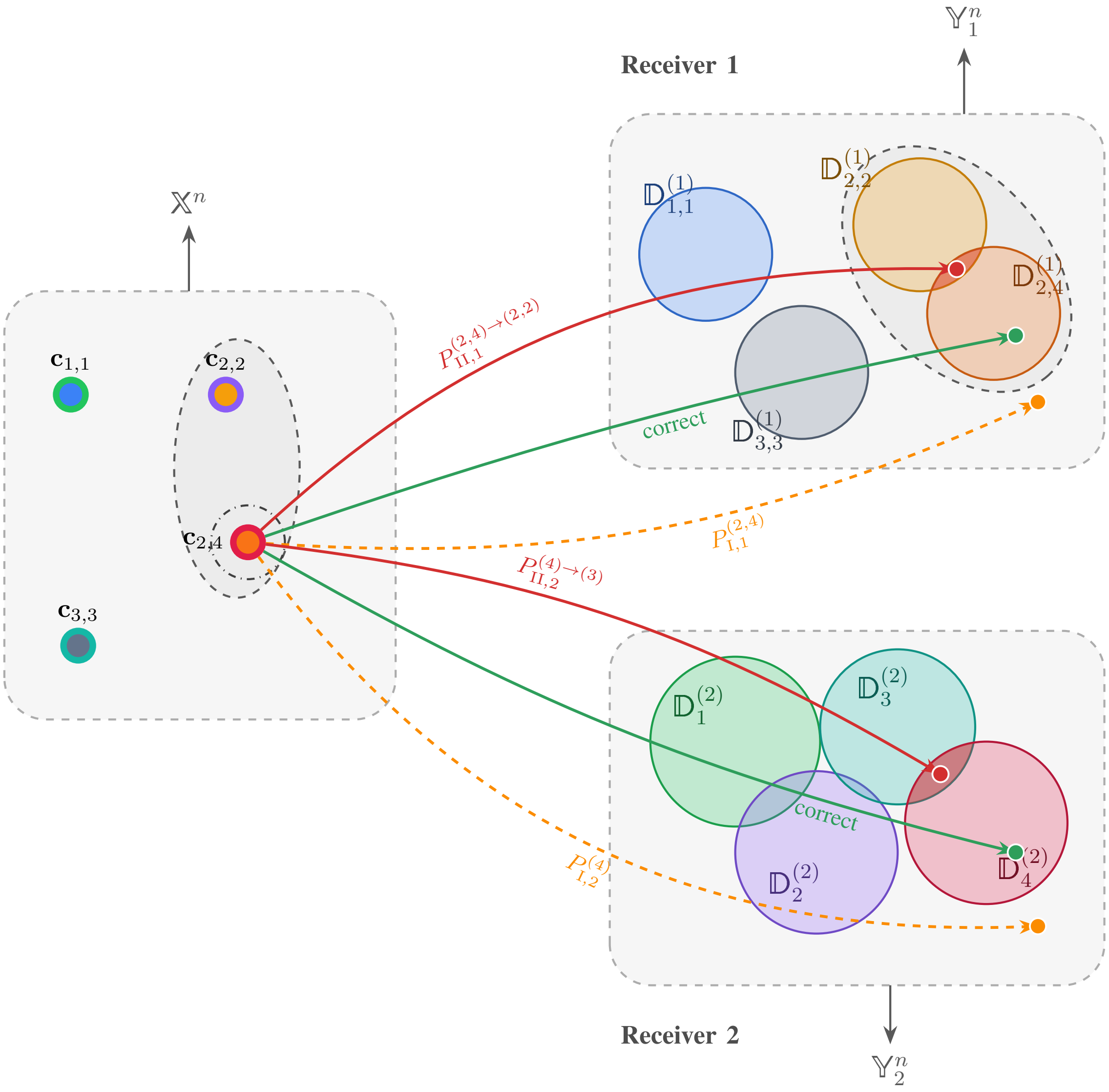
\begin{figure}[H]
		\centering
		\input{Code}
		\caption{Identification over a degraded broadcast channel. A reduced
			codebook illustrates four representative codewords $\fc_{i,j}$. Receiver~1
			(stronger) is interested in the message pair $(i,j)$, whereas receiver~2
			(weaker) is interested only in the second index $j$. Accordingly, the fill
			color of each codeword marks its pair at receiver~1, and its outline color
			marks its second index at receiver~2. The shaded ellipse groups codewords
			that share the first index. Each receiver $r$ has overlapping decoding
			regions $\Dd{i_r}{r}\subseteq\Ys_r^n$. For the transmitted codeword
			$\fc_{2,4}$ (dash-dot circle), a type-I error (dashed orange arrows) occurs
			when the channel output falls outside the intended decoding region, whereas
			a type-II error (solid red arrows) occurs when it falls in the intersection
			of the intended region and the region of an incorrect message, shown as the
			red-shaded overlap. Green arrows indicate correct identification. The
			superscripts denote the true index and, for type-II errors, the competing
			one.}
		\label{Fig.GeometricID}
	\end{figure}

	A geometric illustration of the identification regions is provided in Figure~\ref{Fig.GeometricID}.

	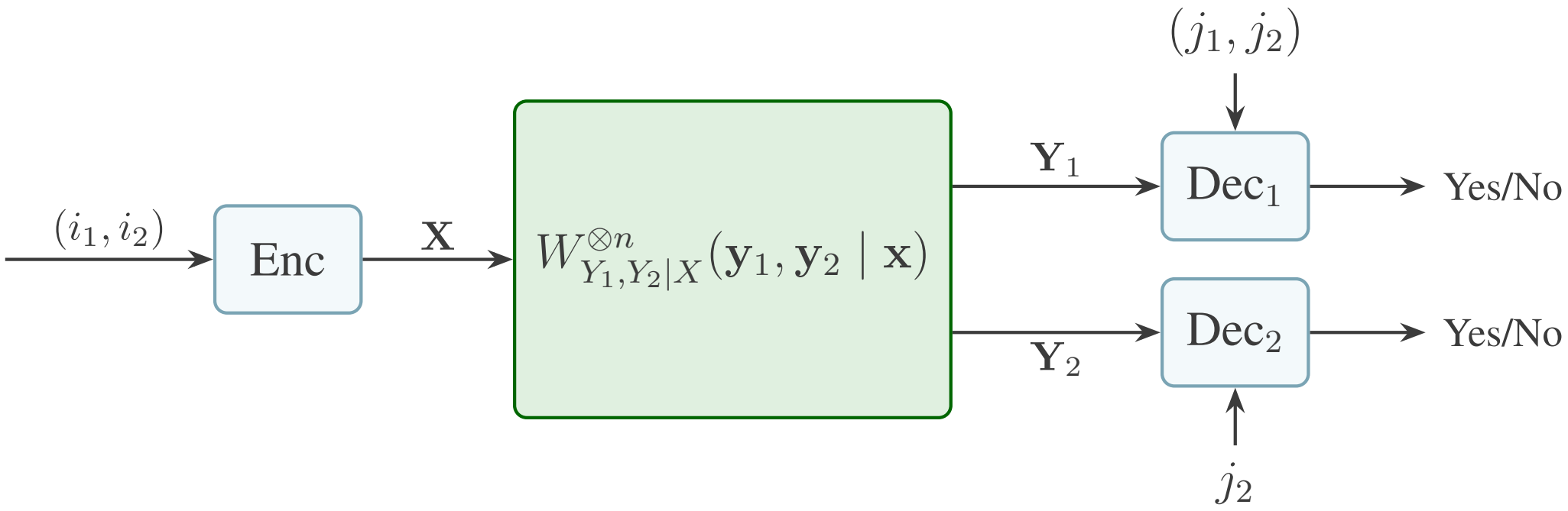
\begin{figure}[htb]
		\centering
		\input{BCC.tex}
		\caption{Identification over a degraded broadcast channel. The encoder
			maps the transmitted message pair $(i_1,i_2)$ to the channel input
			sequence $\fX$. Receiver 1 observes $\fY_1$ and tests the candidate
			pair $(j_1,j_2)$, whereas receiver 2 observes $\fY_2$ and tests only
			the candidate message $j_2$. Each receiver performs a binary
			acceptance test and outputs Yes or No. The possible identification
			outcomes are summarized below.}
		\label{Fig.BCC}
	\end{figure}

	\subsection{Illustration of Identification Error Events}
	\label{Subsec:IdentificationErrorEvents}
	
	To illustrate the identification error events in the considered degraded broadcast channel, suppose that the message pair $(i_1,i_2)\in\M_n$ is transmitted. Receiver 1 tests a candidate message pair $(j_1,j_2)$, whereas receiver 2 tests a candidate message $j_2$. Recall that receiver 1 identifies the entire message pair, while receiver 2 identifies only the second message.
	
	For either receiver, a type-I error (missed identification) occurs when the true candidate is rejected, whereas a type-II error (false identification) occurs when an incorrect candidate is accepted. Table~\ref{Tab:IdentificationOutcomes} summarizes the possible outcomes. In particular, an incorrect first-message component affects only receiver 1, whereas an incorrect second-message component gives rise to a type-II error at both receivers if their respective incorrect candidates are accepted.
	
	\begin{table}[ht]
		\centering
		\caption{Identification outcomes for a transmitted message pair
			$(i_1,i_2)$.}
		\label{Tab:IdentificationOutcomes}
		\renewcommand{\arraystretch}{1.3}
		\begin{tabular}{c c c c}
			\hline
			\multicolumn{2}{c}{Candidate tested}
			& \multicolumn{2}{c}{Receiver's decision}\\
			\cline{1-2}\cline{3-4}
			Receiver 1
			& Receiver 2
			& Receiver 1
			& Receiver 2\\
			\hline
			$(i_1,i_2)$ & $i_2$
			& Correct / Type-I
			& Correct / Type-I\\
			
			$(j_1,i_2),\ j_1\neq i_1$ & $i_2$
			& Type-II / Correct rejection
			& Correct / Type-I\\
			
			$(i_1,j_2),\ j_2\neq i_2$ & $j_2$
			& Type-II / Correct rejection
			& Type-II / Correct rejection\\
			
			$(j_1,j_2),\ j_1\neq i_1,\ j_2\neq i_2$ & $j_2$
			& Type-II / Correct rejection
			& Type-II / Correct rejection\\
			\hline
		\end{tabular}
	\end{table}
	
	Here, the first outcome listed for each receiver corresponds to acceptance of the tested candidate, while the second corresponds to its rejection. Thus, acceptance of the true candidate constitutes correct identification, whereas rejection constitutes a type-I error. Conversely, acceptance of an incorrect candidate constitutes a type-II error, while its rejection is a correct rejection.

	\section{Preliminaries and Preliminary Bounds}
	\label{sec:preliminaries}
	
	In this section, we introduce the channel model, its matrix and quotient-alphabet representations, and the minimum row separation associated with an input support. We also present the single-user deterministic-identification (DI) capacity of a discrete memoryless channel (DMC) and establish preliminary inner and outer bounds on the DI capacity region of a physically degraded broadcast channel.

	\subsection{Channel Model and Channel Matrix}
	
	Consider a two-receiver discrete memoryless broadcast channel
	characterized by the transition probability
	\[
	W_{Y_1,Y_2|X}
	=
	W_{Y_1|X}V_{Y_2|Y_1},
	\]
	where $V_{Y_2|Y_1}$ is a stochastic matrix. Thus, the channel is
	physically degraded, and the outputs satisfy the Markov chain
	\[
	X-Y_1-Y_2.
	\]
	
	We use $\mathbbmss X$, $\mathbbmss Y_1$, and $\mathbbmss Y_2$
	to denote the finite input and output alphabets. More generally,
	for a DMC $W_{Y|X}:\mathbbmss X\to\mathbbmss Y$, let
	\[
	A\triangleq|\mathbbmss X|,
	\qquad
	B\triangleq|\mathbbmss Y|,
	\]
	and enumerate the alphabets as
	\[
	\mathbbmss X=\{x_1,\ldots,x_A\},
	\qquad
	\mathbbmss Y=\{y_1,\ldots,y_B\}.
	\]
	All logarithms are to base two.
	
	\paragraph{Channel transition matrix.}
	The transition probabilities of $W_{Y|X}$ are represented by
	the row-stochastic matrix
	\begin{equation}
		\mathbf W
		\triangleq
		\big[W(y_j|x_i)\big]_
		{\substack{1\leq i\leq A\\1\leq j\leq B}}
		\in\mathbb R^{A\times B}.
		\label{eq:channel_transition_matrix}
	\end{equation}
	Its $i$th row is the conditional output distribution
	\begin{equation}
		\mathbf w_i
		\triangleq
		W_{Y|X}(\cdot|x_i)
		=
		\big(W(y_1|x_i),\ldots,W(y_B|x_i)\big)
		\in\mathbb R^B.
		\label{eq:channel_row_vector}
	\end{equation}
	In particular,
	\[
	W(y_j|x_i)\geq0,
	\qquad
	\sum_{j=1}^{B}W(y_j|x_i)=1,
	\qquad i=1,\ldots,A.
	\]
	Thus, every row of $\mathbf W$ belongs to the probability
	simplex
	\[
	\mathcal P(\mathbbmss Y)
	\triangleq
	\left\{\mathbf p\in\mathbb R^B:
	p_j\geq0,\ \sum_{j=1}^{B}p_j=1\right\}.
	\]
	
	\paragraph{Support-restricted channel matrix.}
	Given an input distribution $P_X$, define its support by
	\[
	\mathbbmss X_+
	\triangleq
	\operatorname{supp}(P_X)
	=
	\{x\in\mathbbmss X:P_X(x)>0\}.
	\]
	Write $s\triangleq|\mathbbmss X_+|$ and, without loss of
	generality, enumerate the support as
	$\mathbbmss X_+=\{x_{i_1},\ldots,x_{i_s}\}$, where
	$i_1<\cdots<i_s$. The channel matrix restricted to this support is
	\begin{equation}
		\mathbf W_+
		\triangleq
		\begin{pmatrix}
			W_{Y|X}(\cdot|x_{i_1})\\
			\vdots\\
			W_{Y|X}(\cdot|x_{i_s})
		\end{pmatrix}
		\in\mathbb R^{s\times B}.
		\label{eq:support_restricted_matrix}
	\end{equation}
	Every row of $\mathbf W_+$ is an element of
	$\mathcal P(\mathbbmss Y)$.
	
	\begin{figure}[t]
		\centering
		\input{DMC.tex}
		\caption{Matrix representation of the channel transition
			probabilities. Rows correspond to input symbols
			$x_i\in\mathbbmss X$, and columns correspond to output symbols
			$y_j\in\mathbbmss Y$. The highlighted rows correspond to
			$\mathbbmss X_+$ and form the support-restricted matrix
			$\mathbf W_+\in\mathbb R^{s\times B}$.}
		\label{fig:channel_matrix_support}
	\end{figure}

	\subsection{Quotient Alphabet and Row Separation}
	
	\begin{definition}[Distinct rows and quotient alphabet]
		\label{def:quotient}
		For a DMC $W:\mathbbmss X\to\mathbbmss Y$, define an
		equivalence relation on the input alphabet by
		\[
		x\sim_W x'
		\quad\Longleftrightarrow\quad
		W(\cdot|x)=W(\cdot|x').
		\]
		The corresponding quotient alphabet is
		\[
		\mathcal Q_W\triangleq\mathbbmss X/\sim_W.
		\]
		We denote the number of its elements, equivalently the number
		of distinct rows of the channel transition matrix, by
		\[
		r(W)\triangleq|\mathcal Q_W|
		=
		\left|\{W(\cdot|x):x\in\mathbbmss X\}\right|.
		\]
		The quotient map is denoted by
		\[
		g_W:\mathbbmss X\to\mathcal Q_W.
		\]
	\end{definition}
	
	Two input letters belonging to the same equivalence class induce
	identical output distributions. Consequently, they cannot be
	distinguished by a deterministic identification receiver.
	
	For the broadcast channel, we write
	\[
	r_k\triangleq r(W_{Y_k|X}),\qquad k\in\{1,2\},
	\]
	and
	\[
	r_{12}\triangleq r(W_{Y_1,Y_2|X}).
	\]
	
	\paragraph{Minimum row separation.}
	For $s\geq 2$, define the minimum $\ell_1$-separation
	between distinct rows of the support-restricted channel
	matrix as
	\begin{equation}
		\upDelta_X
		\triangleq
		\min_{\substack{x,x'\in\mathbbmss{X}_+\\x\neq x'}}
		\left\|
		W_{Y|X}(\cdot|x)
		-
		W_{Y|X}(\cdot|x')
		\right\|_1.
		\label{eq:minimum_separation}
	\end{equation}
	Equivalently, using the matrix representation,
	\begin{equation}
		\upDelta_X
		=
		\min_{1\leq k<\ell\leq s}
		\left\|
		\mathbf W_+(k,:)-\mathbf W_+(\ell,:)
		\right\|_1,
		\label{eq:minimum_separation_matrix}
	\end{equation}
	where $\mathbf W_+(k,:)$ denotes the $k$-th row of
	$\mathbf W_+$. Since the support is finite, the minimum is attained.
	
	\begin{proposition}[Pairwise distinctness of channel rows]
		\label{prop:distinct_channel_rows}
		Suppose that $|\mathbbmss{X}_+|\geq 2$. Then the following
		statements are equivalent:
		\begin{enumerate}
			\item The channel rows indexed by $\mathbbmss{X}_+$
			are pairwise distinct, i.e.,
			\[
			W_{Y|X}(\cdot|x)
			\neq
			W_{Y|X}(\cdot|x'),
			\qquad
			\forall\,x,x'\in\mathbbmss{X}_+,\quad x\neq x'.
			\]
			
			\item The minimum row separation is strictly positive:
			\[
			\upDelta_X>0.
			\]
		\end{enumerate}
		Moreover, the complementary case is characterized by
		\begin{equation}
			\upDelta_X=0
			\quad\Longleftrightarrow\quad
			\exists\,x,x'\in\mathbbmss{X}_+,\ x\neq x',
			\quad
			W_{Y|X}(\cdot|x)
			=
			W_{Y|X}(\cdot|x').
			\label{eq:zero_minimum_separation}
		\end{equation}
	\end{proposition}
	
	\begin{proof}
		We first establish the equivalence between the first two
		statements.
		
		$(1)\Rightarrow(2)$:
		Suppose that the channel rows indexed by
		$\mathbbmss{X}_+$ are pairwise distinct. By the
		definiteness of the $\ell_1$ norm, for every distinct
		$x,x'\in\mathbbmss{X}_+$,
		\[
		\left\|
		W_{Y|X}(\cdot|x)
		-
		W_{Y|X}(\cdot|x')
		\right\|_1>0.
		\]
		Since $\mathbbmss{X}_+$ is finite and contains at least
		two elements, the set of pairwise distances is finite
		and nonempty. Consequently, its minimum is attained
		and strictly positive, yielding $\upDelta_X>0$.
		
		$(2)\Rightarrow(1)$:
		Conversely, suppose that $\upDelta_X>0$. By definition,
		for every distinct $x,x'\in\mathbbmss{X}_+$,
		\[
		\begin{aligned}
			\left\|
			W_{Y|X}(\cdot|x)
			-
			W_{Y|X}(\cdot|x')
			\right\|_1
			& =
			\sum_{y\in\mathbbmss{Y}}
			\left|
			W_{Y|X}(y|x)
			-
			W_{Y|X}(y|x')
			\right|\\
			& \geq \upDelta_X>0.
		\end{aligned}
		\]
		Hence, for every such pair, there exists at least one
		output symbol $y_0=y_0(x,x')\in\mathbbmss{Y}$ such that
		\[
		W_{Y|X}(y_0|x)
		\neq
		W_{Y|X}(y_0|x').
		\]
		It follows that
		\[
		W_{Y|X}(\cdot|x)
		\neq
		W_{Y|X}(\cdot|x')
		\]
		for every distinct pair $x,x'\in\mathbbmss{X}_+$.
		Thus, the channel rows are pairwise distinct.
		
		It remains to establish the characterization of the
		zero-separation case. Since $\upDelta_X$ is the minimum
		of a finite, nonempty set of nonnegative pairwise
		distances, we have
		\[
		\upDelta_X=0
		\quad\Longleftrightarrow\quad
		\min_{\substack{x,x'\in\mathbbmss{X}_+\\x\neq x'}}
		\left\|
		W_{Y|X}(\cdot|x)
		-
		W_{Y|X}(\cdot|x')
		\right\|_1=0.
		\]
		The minimum is attained because the set of pairs is
		finite. Therefore, $\upDelta_X=0$ if and only if there
		exists a distinct pair $x,x'\in\mathbbmss{X}_+$ for
		which
		\[
		\left\|
		W_{Y|X}(\cdot|x)
		-
		W_{Y|X}(\cdot|x')
		\right\|_1=0.
		\]
		By the definiteness of the $\ell_1$ norm, this is
		equivalent to
		\[
		W_{Y|X}(\cdot|x)
		=
		W_{Y|X}(\cdot|x').
		\]
		This establishes \eqref{eq:zero_minimum_separation}
		and completes the proof.
	\end{proof}
	
	The quantity $\upDelta_X$ is support-dependent, whereas $r(W)$
	counts distinct rows over the entire input alphabet.
	In particular, $\upDelta_X>0$ if and only if the inputs in
	$\mathbbmss X_+$ belong to distinct equivalence classes of
	the quotient alphabet $\mathcal Q_W$.

	\subsection{Single-User DI Capacity}
	
	\begin{definition}[Input cost and induced quotient cost]
		\label{def:cost}
		Let $\Phi:\mathbbmss X\to\mathbb R_+$ be a single-letter
		cost function, and let $\Gamma$ denote the allowed average cost.
		For each equivalence class $q\in\mathcal Q_W$, define its
		minimum cost as
		\[
		\overline{\Phi}_W(q)
		\triangleq
		\min_{x:\,g_W(x)=q}\Phi(x).
		\]
		The induced cost constraint on the quotient alphabet is
		\[
		\sum_{q\in\mathcal Q_W}
		P_Q(q)\overline{\Phi}_W(q)
		\leq\Gamma.
		\]
	\end{definition}
	
	For an average-power constraint, one may take
	$\Phi(x)=|x|^2$ and $\Gamma=P$.
	
	The following single-user result provides the benchmark for
	the broadcast-channel bounds.
	
	\begin{theorem}[Single-user DI capacity \cite{Salariseddigh_IT}]
		\label{th:single-user}
		For a DMC $W:\mathbbmss X\to\mathbbmss Y$ under the average-cost
		constraint $\Gamma$, its deterministic-identification capacity is
		\[
		\begin{aligned}
			C_{\mathrm{DI}}(W,\Gamma)
			&=
			\max_{\substack{P_Q:\\
					\mathbb E[\overline{\Phi}_W(Q)]\leq\Gamma}}
			H(Q).
		\end{aligned}
		\]
		In particular, without an input-cost constraint,
		\[
		C_{\mathrm{DI}}(W)
		=\log|\mathcal Q_W|
		=\log r(W).
		\]
		Moreover, every deterministic identification code of size $M$
		satisfying
		$\lambda_{\mathrm I}+\lambda_{\mathrm{II}}<1$
		obeys the strong converse bound
		\begin{equation}
			\log M
			\leq
			nC_{\mathrm{DI}}(W,\Gamma)
			+
			|\mathbbmss X|\log(n+1).
			\label{eq:single-user-strong-converse}
		\end{equation}
	\end{theorem}
	
	\begin{proof}[Proof of the strong converse]
		Two codewords having the same image under the letterwise quotient
		map $g_W$ induce identical output distributions. Their type-I
		and type-II error probabilities would therefore sum to at least
		one. Hence, all codewords must have distinct quotient sequences.
		
		For any fixed input type, the quotient sequences of codewords
		belong to a single quotient type class. Its cardinality is at most
		\[
		2^{nH(Q)}
		\leq 2^{nC_{\mathrm{DI}}(W,\Gamma)}.
		\]
		Since there are at most $(n+1)^{|\mathbbmss X|}$ input types,
		the claimed bound follows.
	\end{proof}
	
	For convenience, define
	\[
	C_k\triangleq C_{\mathrm{DI}}(W_{Y_k|X},\Gamma),
	\qquad k\in\{1,2\}.
	\]
	In the absence of an input-cost constraint, these quantities
	reduce to
	\[
	C_1=\log r_1,\qquad C_2=\log r_2.
	\]
	
	\begin{lemma}[Effect of physical degradation]
		\label{lem:degradation}
		For the physically degraded broadcast channel,
		\[
		r_2\leq r_1,\qquad r_{12}=r_1.
		\]
		Moreover, under the same input-cost constraint,
		\[
		C_2\leq C_1,\qquad
		C_{\mathrm{DI}}(W_{Y_1,Y_2|X},\Gamma)=C_1.
		\]
	\end{lemma}
	
	\begin{proof}
		Since $W_{Y_2|X}$ is obtained by passing the output of
		$W_{Y_1|X}$ through $V_{Y_2|Y_1}$, equality of two rows of
		$W_{Y_1|X}$ implies equality of the corresponding rows of
		$W_{Y_2|X}$. Thus, the quotient map associated with $Y_2$
		is a function of the quotient map associated with $Y_1$,
		which gives $r_2\leq r_1$ and $C_2\leq C_1$.
		
		Similarly, the joint output distribution is obtained from
		the $Y_1$-output distribution through the stochastic mapping
		\[
		W_{Y_1,Y_2|X}(y_1,y_2|x)
		=
		W_{Y_1|X}(y_1|x)V_{Y_2|Y_1}(y_2|y_1).
		\]
		Hence, equal rows of $W_{Y_1|X}$ give equal joint rows.
		Conversely, summing a joint row over $y_2$ recovers the
		corresponding row of $W_{Y_1|X}$. Therefore, the two
		channels induce exactly the same input equivalence classes.
		The capacity equality follows.
	\end{proof}

	\subsection{Outer Bounds}
	
	We first establish individual receiver bounds and a
	full-cooperation bound. Their intersection yields the
	outer bound on the DI capacity region.
	
	\begin{lemma}[Individual receiver bounds]
		\label{lem:individual-outer}
		Every deterministic identification code satisfying
		$\lambda_{\mathrm I}+\lambda_{\mathrm{II}}<1$ obeys
		\[
		\log M_n^{(k)}
		\leq
		nC_k+|\mathbbmss X|\log(n+1),
		\qquad k\in\{1,2\}.
		\]
	\end{lemma}
	
	\begin{proof}
		Fix the message index intended for the other receiver.
		The resulting codewords and decision regions form a
		single-user DI code for the corresponding marginal channel.
		The result follows from Theorem~\ref{th:single-user}.
	\end{proof}
	
	Consequently, the individual-receiver outer bound is
	\begin{equation}
		\mathsf R_{\mathrm{out}}^{\mathrm{P}}
		\triangleq
		\left\{
		(R_1,R_2)\in\mathbb R_+^2:
		R_1\leq C_1,\;
		R_2\leq C_2
		\right\}.
		\label{eq:individual-outer}
	\end{equation}
	
	Next, consider a receiver that observes both channel outputs.
	Such cooperation cannot decrease the identification capability,
	since the receiver can always ignore either output.
	
	\begin{lemma}[Full-cooperation bound]
		\label{lem:cooperation}
		Every code satisfying
		$\lambda_{\mathrm I}+\lambda_{\mathrm{II}}<1$ obeys
		\[
		\log\bigl(M_n^{(1)}M_n^{(2)}\bigr)
		\leq
		nC_{\mathrm{DI}}(W_{Y_1,Y_2|X},\Gamma)
		+
		|\mathbbmss X|\log(n+1).
		\]
	\end{lemma}
	
	\begin{proof}
		Consider the codewords indexed by $(i_1,i_2)$ and the
		acceptance regions
		\[
		\mathbbmss D_{i_1,i_2}^{(1)}
		\times\mathbbmss Y_2^n.
		\]
		These form a single-user DI code of size
		$M_n^{(1)}M_n^{(2)}$ for the joint-output channel
		$W_{Y_1,Y_2|X}$, with the same error probabilities.
		Applying Theorem~\ref{th:single-user} proves the result.
	\end{proof}
	
	The corresponding full-cooperation outer bound is
	\begin{equation}
		\mathsf R_{\mathrm{out}}^{\mathrm{FC}}
		\triangleq
		\left\{
		(R_1,R_2)\in\mathbb R_+^2:
		R_1+R_2
		\leq C_{\mathrm{DI}}(W_{Y_1,Y_2|X},\Gamma)
		\right\}.
		\label{eq:full-cooperation-outer}
	\end{equation}
	
	Combining the individual receiver and full-cooperation
	bounds gives
	\begin{equation}
		\begin{aligned}
			\mathsf R_{\mathrm{out}}
			\triangleq
			\mathsf R_{\mathrm{out}}^{\mathrm P}
			\cap
			\mathsf R_{\mathrm{out}}^{\mathrm{FC}}
			=
			\left\{
			(R_1,R_2)\in\mathbb R_+^2:
			\begin{array}{l}
				R_1\leq C_1,\\
				R_2\leq C_2,\\
				R_1+R_2
				\leq C_{\mathrm{DI}}(W_{Y_1,Y_2|X},\Gamma)
			\end{array}
			\right\}.
		\end{aligned}
		\label{eq:combined-outer}
	\end{equation}
	
	For the physically degraded broadcast channel,
	Lemma~\ref{lem:degradation} simplifies this expression as follows.
	
	\begin{proposition}[Outer bound for the degraded channel]
		\label{prop:outer}
		The DI capacity region satisfies
		\[
		\mathsf C_{\mathrm{DI}}
		\subseteq
		\mathsf R_{\mathrm{out}}
		=
		\left\{
		(R_1,R_2)\in\mathbb R_+^2:
		R_2\leq C_2,\;
		R_1+R_2\leq C_1
		\right\}.
		\]
	\end{proposition}
	
	\begin{proof}
		The individual receiver-2 bound gives $R_2\leq C_2$.
		The full-cooperation bound, together with Lemma
		\ref{lem:degradation}, gives $R_1+R_2\leq C_1$.
		The individual receiver-1 bound is redundant because
		$R_2\geq0$.
	\end{proof}

	\subsection{Inner Bound via Time Sharing}
	
	We next establish an achievable region using time sharing.
	The basic idea is to transmit the message intended for
	receiver~1 during the first part of the block and the message
	intended for receiver~2 during the remaining part.
	
	Since receiver~1 must identify both messages, it must also
	perform receiver~2's test using its own channel output.
	Physical degradation makes this possible.
	
	\begin{lemma}[Test transfer]
		\label{lem:transfer}
		For any decision region
		$\mathbbmss D\subseteq\mathbbmss Y_2^n$, define
		\[
		\widetilde{\mathbbmss D}
		\triangleq
		\left\{
		\mathbf y_1:
		V_{Y_2|Y_1}^{\otimes n}
		(\mathbbmss D|\mathbf y_1)>\frac12
		\right\}.
		\]
		Replacing the test $\mathbbmss D$ on $\mathbf Y_2$
		by $\widetilde{\mathbbmss D}$ on $\mathbf Y_1$
		increases each error probability by at most a factor of two,
		uniformly over all input sequences.
	\end{lemma}
	
	\begin{proof}
		Let
		\[
		Z=
		V_{Y_2|Y_1}^{\otimes n}
		(\mathbbmss D|\mathbf Y_1).
		\]
		For any fixed input sequence, the Markov relation gives
		\[
		\mathbb E[Z]
		=
		\Pr\{\mathbf Y_2\in\mathbbmss D\}.
		\]
		Consequently, Markov's inequality yields
		\[
		\Pr\{Z>1/2\}
		\leq 2\mathbb E[Z],
		\]
		and
		\[
		\Pr\{Z\leq1/2\}
		\leq 2\mathbb E[1-Z].
		\]
		These inequalities establish the claimed bounds for
		false rejection and false acceptance, respectively.
	\end{proof}
	
	\begin{proposition}[Time-sharing inner bound]
		\label{prop:time-sharing}
		The DI capacity region contains
		\[
		\mathsf R_{\mathrm{in}}^{\mathrm{TS}}
		\triangleq
		\bigcup_{0\leq\lambda\leq1}
		\left\{
		(R_1,R_2)\in\mathbb R_+^2:
		\begin{array}{l}
			R_1\leq\lambda C_1,\\
			R_2\leq(1-\lambda)C_2
		\end{array}
		\right\}
		\subseteq\mathsf C_{\mathrm{DI}}.
		\]
		If $C_1,C_2>0$, this region is the triangle
		\[
		\mathsf R_{\mathrm{in}}^{\mathrm{TS}}
		=
		\left\{
		(R_1,R_2)\in\mathbb R_+^2:
		\frac{R_1}{C_1}+\frac{R_2}{C_2}\leq1
		\right\}.
		\]
	\end{proposition}
	
	\begin{proof}[Proof sketch]
		Fix $\lambda\in(0,1)$ and divide the block into two
		sub-blocks of lengths
		\[
		n_A=\lfloor\lambda n\rfloor,
		\qquad
		n_B=n-n_A.
		\]
		By Theorem~\ref{th:single-user}, choose a single-user DI
		code for $W_{Y_1|X}$ of length $n_A$ and a single-user DI
		code for $W_{Y_2|X}$ of length $n_B$, with rates
		approaching $C_1$ and $C_2$, respectively.
		
		Denote their codewords and decision regions by
		\[
		\{(\mathbf a_{i_1},\mathbbmss D^A_{i_1})\},
		\qquad
		\{(\mathbf b_{i_2},\mathbbmss D^B_{i_2})\}.
		\]
		
		The broadcast-channel encoder transmits
		\[
		\mathbf x_{i_1,i_2}
		=
		(\mathbf a_{i_1},\mathbf b_{i_2}).
		\]
		The average-cost constraint is preserved because each
		sub-block satisfies the same constraint.
		
		Receiver~2 uses the decision regions
		\[
		\mathbbmss D_{j_2}^{(2)}
		=
		\mathbbmss Y_2^{n_A}
		\times
		\mathbbmss D^B_{j_2}.
		\]
		
		Receiver~1 uses
		\[
		\mathbbmss D_{j_1,j_2}^{(1)}
		=
		\mathbbmss D^A_{j_1}
		\times
		\widetilde{\mathbbmss D}^B_{j_2},
		\]
		where $\widetilde{\mathbbmss D}^B_{j_2}$ is the transferred
		test from Lemma~\ref{lem:transfer}.
		
		Receiver~2 inherits the error probabilities of the
		second sub-block code. For receiver~1, the union bound
		and Lemma~\ref{lem:transfer} show that the type-I error
		is at most
		\[
		\frac{\lambda_{\mathrm I}}{3}
		+
		2\frac{\lambda_{\mathrm I}}{3}
		=
		\lambda_{\mathrm I}.
		\]
		
		For a wrong message pair, at least one of the two indices
		is incorrect. Hence, the type-II error is bounded by
		\[
		\max\left\{
		\frac{\lambda_{\mathrm{II}}}{2},
		2\frac{\lambda_{\mathrm{II}}}{2}
		\right\}
		=
		\lambda_{\mathrm{II}}.
		\]
		
		The resulting rates approach
		\[
		(R_1,R_2)
		=
		(\lambda C_1,(1-\lambda)C_2).
		\]
		Taking closures also includes the endpoints
		$\lambda=0$ and $\lambda=1$.
		
		Finally, the union of the rectangles is precisely the
		triangle stated in the proposition.
	\end{proof}
	
	\begin{figure}[H]
		\centering
		\input{Time_Sharing.tex}
		\caption{Time-sharing inner bound
			$\mathsf R_{\mathrm{in}}^{\mathrm{TS}}(\mathsf W)$
			for the deterministic-identification capacity region
			of the physically degraded broadcast channel.
			Here, $r_k=r(W_{Y_k|X})$, with $r_2\leq r_1$.
			Each time-sharing parameter $\lambda\in[0,1]$,
			representing the fraction of the block allocated to
			receiver~1, contributes a rectangle with upper-right
			corner $(\lambda\log r_1,(1-\lambda)\log r_2)$.
			The rectangles corresponding to
			$\lambda\in\{0.2,0.4,0.8\}$ are shown in blue,
			while $\lambda=0.6$ is highlighted in purple.
			Their union is the triangle with vertices
			$(0,0)$, $(\log r_1,0)$, and $(0,\log r_2)$,
			bounded by the line
			$R_1/\log r_1+R_2/\log r_2=1$.}
		\label{fig:TSinner}
	\end{figure}
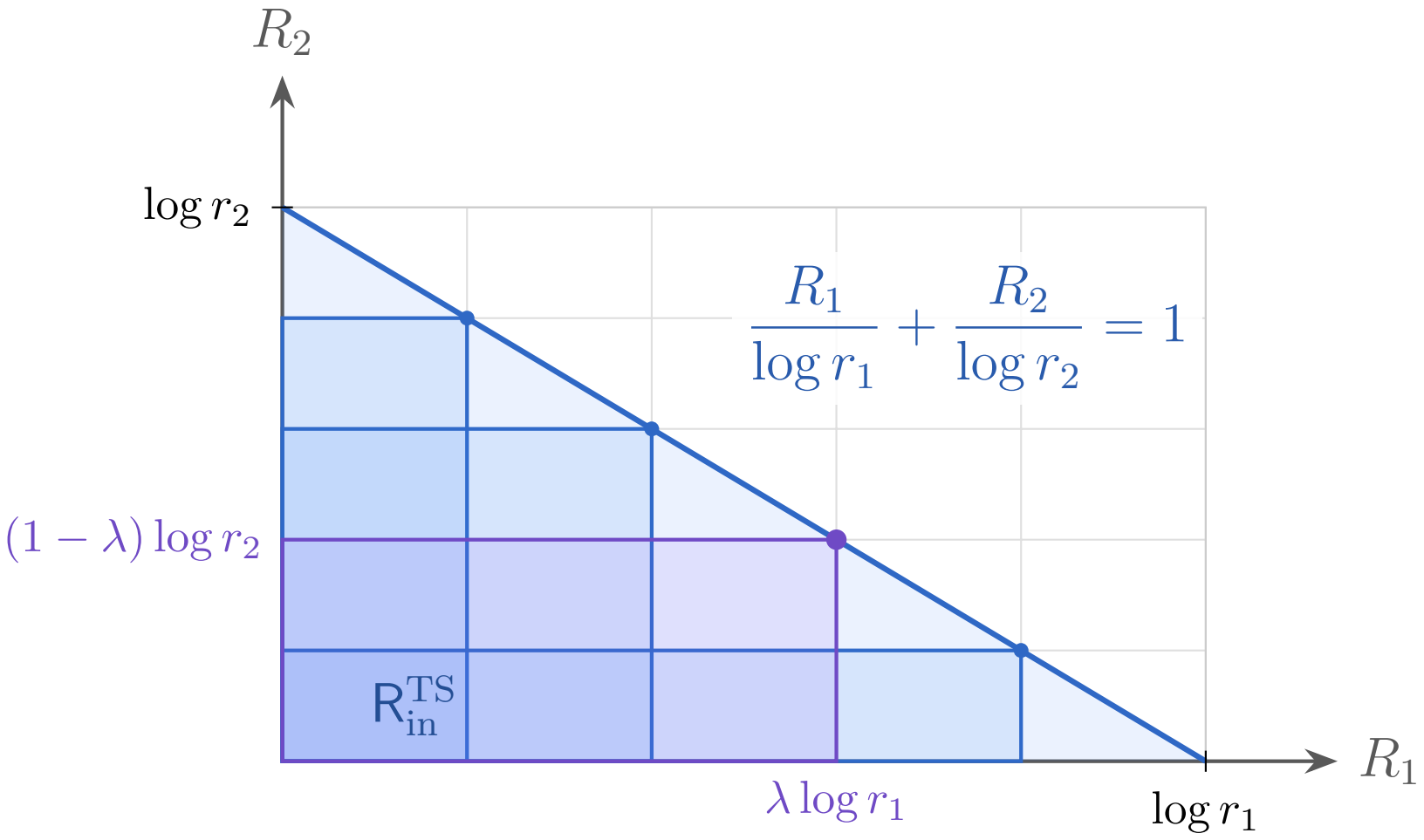

	\subsection{Comparison and Tightness of the Bounds}
	
	Combining Propositions~\ref{prop:outer} and
	\ref{prop:time-sharing}, we obtain
	\[
	\mathsf R_{\mathrm{in}}^{\mathrm{TS}}
	\subseteq
	\mathsf C_{\mathrm{DI}}
	\subseteq
	\mathsf R_{\mathrm{out}}.
	\]
	
	In the absence of an input-cost constraint, the two
	regions take the particularly simple form
	\[
	\mathsf R_{\mathrm{in}}^{\mathrm{TS}}
	=
	\left\{
	(R_1,R_2)\in\mathbb R_+^2:
	\frac{R_1}{\log r_1}
	+
	\frac{R_2}{\log r_2}
	\leq1
	\right\},
	\]
	and
	\[
	\mathsf R_{\mathrm{out}}
	=
	\left\{
	(R_1,R_2)\in\mathbb R_+^2:
	R_2\leq\log r_2,\;
	R_1+R_2\leq\log r_1
	\right\}.
	\]
	
	\begin{corollary}[Cases of tightness]
		\label{cor:tight}
		If $r_1=r_2$, then
		\[
		\mathsf C_{\mathrm{DI}}
		=
		\left\{
		(R_1,R_2)\in\mathbb R_+^2:
		R_1+R_2\leq C_1
		\right\}.
		\]
		More generally, the same conclusion holds whenever
		$C_1=C_2$.
		
		If $r_2=1$, then
		\[
		\mathsf C_{\mathrm{DI}}
		=
		[0,C_1]\times\{0\}.
		\]
	\end{corollary}
	
	\begin{proof}
		If $r_1=r_2$, physical degradation implies that the
		two marginal channels induce identical input equivalence
		classes. Therefore, $C_1=C_2$, and the inner and outer
		bounds coincide.
		
		If $r_2=1$, then $C_2=0$. Both bounds reduce to
		$[0,C_1]\times\{0\}$.
	\end{proof}
	
	Thus, the time-sharing and outer bounds coincide when
	the two receivers have identical DI capacities or when
	receiver~2 has zero DI capacity. In the general case
	$0<C_2<C_1$, a gap remains between the two bounds.
	This motivates the development of a stronger achievable
	region based on superposition coding.

		\section{Main Results}
		\label{Sec.Main_Result}
		
		In this section, we present our main results on the achievable
		deterministic identification (DI) rates over a two-receiver
		discrete memoryless broadcast channel (DM-BC).
		
		In deterministic identification, the encoder assigns a fixed
		codeword to each message pair, and each receiver is required to
		decide whether a particular message was transmitted. In contrast
		to randomized identification, where the number of messages can
		grow doubly exponentially with the blocklength, the number of
		messages in a deterministic identification code grows
		exponentially with the blocklength. More precisely, we consider
		message sets of cardinalities
		\begin{equation}
			M_n^{(1)}\triangleq\left\lfloor 2^{nR_1}\right\rfloor,\qquad
			M_n^{(2)}\triangleq\left\lfloor 2^{nR_2}\right\rfloor .
		\end{equation}
		where \(R_1\) and \(R_2\) denote the corresponding identification
		rates.
		
		Despite this restriction on the message-set sizes, deterministic
		identification can achieve rates that are substantially larger
		than the rates associated with ordinary transmission. This
		difference stems from the distinct nature of the two tasks:
		transmission requires reliable recovery of the transmitted
		message, whereas identification only requires each receiver to
		test whether a specified message was sent. Consequently, the
		achievable identification rates are characterized by entropy
		quantities associated with the channel inputs, rather than solely
		by the mutual-information quantities that govern ordinary
		transmission.
		
		We establish our results using a constant-composition
		superposition coding construction. The auxiliary sequence
		\( \mathbf{u}_{i_2} \) serves as the cloud center associated with
		the second message index, while the satellite sequence
		\( \mathbf{x}_{i_1,i_2} \) represents the codeword associated
		with the message pair. The construction is followed by an
		expurgation procedure that ensures suitable Hamming-distance
		separation among the retained cloud centers and satellite
		codewords.
		
		The achievability result is established under the assumptions
		specified below. These assumptions describe the channel model,
		the admissible superposition input distributions, the
		constant-composition approximations, and the separation and
		intersection properties required for the error analysis.
		In particular, the conditions on the effective channel
		\(W^*_{Y_2|U}\) ensure a uniform exponential bound on the
		intersection of the conditional typical-output sets used by
		Receiver~2.
		
			\begin{itemize}
			
			\item[(A)] \textbf{Finite-alphabet memoryless channel and
				induced effective channel.}
			
			The input alphabet $\mathbbmss X$ and the output alphabets
			$\mathbbmss Y_1$ and $\mathbbmss Y_2$ are finite, and the broadcast
			channel is discrete memoryless. In particular, the marginal
			channel to Receiver~2 is given by
			\[
			W_{Y_2|X}^{\otimes n}(\mathbf y_2|\mathbf x)
			=
			\prod_{t=1}^n W_{Y_2|X}(y_{2,t}|x_t).
			\]
			
			The auxiliary random variable $U$ and the channel input $X$
			are distributed according to the superposition distribution
			\[
			P_{UX}(u,x)=P_U(u)P_{X|U}(x|u).
			\]
			The effective channel from $U$ to $Y_2$ is defined by
			\[
			W^*_{Y_2|U}(y_2|u)
			\triangleq
			\sum_{x\in\mathbbmss X}
			P_{X|U}(x|u)W_{Y_2|X}(y_2|x).
			\]
			Consequently, the induced joint distribution is
			\[
			P_{UY_2}(u,y_2)
			=
			P_U(u)W^*_{Y_2|U}(y_2|u).
			\]
			
			In particular, the Markov chain
			\[
			U-X-Y_2
			\]
			holds under the induced single-letter distribution. Thus,
			\[
			H(Y_2|U)-H(Y_2|X)
			=
			I(X;Y_2|U).
			\]
			
			\item[(B)] \textbf{Support-preserving constant-composition
				code construction.}
			
			Let
			\[
			\mathbbmss U_+
			\triangleq
			\operatorname{supp}(P_U)
			=
			\{u\in\mathbbmss U:P_U(u)>0\}.
			\]
			The cloud-center sequences used by Decoder~2 are required to
			have a common $n$-type $Q_U^{(n)}$ satisfying
			\[
			Q_U^{(n)}(u)=0,
			\qquad u\notin\mathbbmss U_+,
			\]
			and
			\[
			Q_U^{(n)}\longrightarrow P_U
			\quad\text{as }n\longrightarrow\infty.
			\]
			In particular, for every $u\in\mathbbmss U_+$,
			\[
			Q_U^{(n)}(u)>0
			\]
			for all sufficiently large $n$. Define
			\[
			p_{\min}
			\triangleq
			\min_{u\in\mathbbmss U_+}P_U(u)>0.
			\]
			
			The satellite codewords and their associated cloud centers
			are constructed so that every retained pair
			$(\mathbf v_{i_2},\mathbf c_{i_1,i_2})$ has a common
			joint type $Q_{UX}^{(n)}$ satisfying
			\[
			Q_{UX}^{(n)}\longrightarrow P_{UX}.
			\]
			The marginal of $Q_{UX}^{(n)}$ on $\mathbbmss U$ is
			$Q_U^{(n)}$. The induced output distribution associated with
			this joint type is
			\[
			Q_{UY_2}^{(n)}(u,y_2)
			\triangleq
			\sum_{x\in\mathbbmss X}
			Q_{UX}^{(n)}(u,x)W_{Y_2|X}(y_2|x),
			\]
			and it satisfies
			\[
			Q_{UY_2}^{(n)}
			\longrightarrow P_{UY_2}.
			\]
			All type approximations are required to preserve the support
			of the corresponding limiting distributions.
			
			\item[(C)] \textbf{Separation of the effective-channel rows.}
			
			For the recommended sufficient condition, assume that the
			probability vectors
			\[
			\left\{
			W^*_{Y_2|U}(\cdot|u):
			u\in\mathbbmss U_+
			\right\}
			\]
			are affinely independent. Equivalently, if real coefficients
			$\{a_u:u\in\mathbbmss U_+\}$ satisfy
			\[
			\sum_{u\in\mathbbmss U_+}a_u=0
			\]
			and
			\[
			\sum_{u\in\mathbbmss U_+}
			a_uW^*_{Y_2|U}(\cdot|u)=\mathbf 0,
			\]
			then
			\[
			a_u=0,
			\qquad \forall u\in\mathbbmss U_+.
			\]
			
			In particular, the effective-channel rows are pairwise
			distinct. Since $\mathbbmss U_+$ is finite, the minimum row
			separation
			\[
			\upDelta
			\triangleq
			\min_{\substack{u,u'\in\mathbbmss U_+\\u\ne u'}}
			\left\|
			W^*_{Y_2|U}(\cdot|u)
			-
			W^*_{Y_2|U}(\cdot|u')
			\right\|_1
			\]
			is strictly positive:
			\[
			\upDelta>0.
			\]
			
			The affine-independence condition rules out nontrivial
			convex representations of one effective-channel row by
			the other rows. This property is used in establishing a
			strictly positive entropy loss for the intersection of the
			conditional typical-output sets.
			
			If affine independence is not imposed, it must be replaced
			by the following direct condition. For a fixed
			$\epsilon_U>0$, define
			\[
			\begin{aligned}
				\mathcal R_{\epsilon_U}(Q_U^{(n)})
				\triangleq
				\bigg\{R_{UU'Y_2}:\
				& R_U=R_{U'}=Q_U^{(n)},\\
				& R_{UY_2}(u,y_2)
				=Q_U^{(n)}(u)W^*_{Y_2|U}(y_2|u),\\
				& R_{U'Y_2}(u',y_2)
				=Q_U^{(n)}(u')W^*_{Y_2|U}(y_2|u'),\\
				& \sum_{u\ne u'}R_{UU'}(u,u')\ge\epsilon_U
				\bigg\}.
			\end{aligned}
			\]
			
			The direct uniform intersection condition is that there
			exist $n_0\in\mathbb N$ and $L_0>0$ such that
			\[
			\inf_{n\ge n_0}
			\inf_{R\in\mathcal R_{\epsilon_U}(Q_U^{(n)})}
			I_R(Y_2;U'|U)
			\ge L_0>0.
			\]
			If the admissible set is empty for a particular $n$, its
			intersection is empty and that case requires no positive
			intersection exponent. The direct condition is more general
			than affine independence and is the property actually needed
			by the intersection argument.
			
			\item[(D)] \textbf{Cloud-center separation and expurgation.}
			
			There exists a fixed constant $\epsilon_U>0$, independent
			of $n$, such that the retained cloud centers satisfy
			\[
			d_{\mathrm H}(\mathbf v_{i_2},\mathbf v_{j_2})
			\ge n\epsilon_U,
			\qquad i_2\ne j_2.
			\]
			Here, all retained cloud centers have the same type
			$Q_U^{(n)}$.
			
			The separation parameter must be feasible for this type.
			In particular, the maximum possible normalized Hamming
			distance between two sequences of type $Q_U^{(n)}$ is
			\[
			d_{\max}(Q_U^{(n)})
			=
			\min\left\{
			1,\,
			2\left(1-\max_{u\in\mathbbmss U}Q_U^{(n)}(u)\right)
			\right\}.
			\]
			Consequently, a necessary feasibility condition is
			\[
			0<\epsilon_U
			\le d_{\max}(Q_U^{(n)}).
			\]
			
			Moreover, the expurgation procedure must leave sufficiently
			many cloud centers to support the desired message-set
			cardinality. It is not sufficient merely to establish
			pairwise separation among the retained centers; the number
			of retained centers must also be shown to have the required
			asymptotic growth rate.
			
			For an independently generated constant-composition cloud
			codebook, one sufficient way to establish this property is
			to show that the probability $p_n$ that two independently
			generated cloud centers violate the prescribed separation
			satisfies
			\[
			p_n
			\le
			\exp[-n(E_U(\epsilon_U)-o(1))]
			\]
			for some $E_U(\epsilon_U)>0$, and that the cloud-center
			rate, measured in nats, satisfies
			\[
			R_2<E_U(\epsilon_U).
			\]
			The expurgation argument must then show that a realization
			exists for which the retained cloud-center set has the
			required cardinality and satisfies the pairwise separation
			condition. If the codebook is not independently generated,
			an appropriate alternative packing or expurgation argument
			must be supplied.
			
			\item[(E)] \textbf{Conditional typicality and the uniform
				intersection lemma.}
			
			For a cloud center $\mathbf v$, define
			\[
			G_2(\mathbf v)
			\triangleq
			\mathbbmss T_\delta
			\bigl(W^*_{Y_2|U}\mid\mathbf v\bigr),
			\]
			and, for a satellite codeword $\mathbf c$, define
			\[
			G_X(\mathbf c)
			\triangleq
			\mathbbmss T_{\delta_X}
			\bigl(W_{Y_2|X}\mid\mathbf c\bigr),
			\]
			where $\delta>0$ and $\delta_X>0$ are fixed conditional
			typicality tolerances.
			
			The tolerances must be chosen sufficiently small so that
			the joint typicality acceptance region used by Decoder~2
			is contained in the corresponding conditional typicality
			set $G_2(\mathbf v)$. This inclusion must be verified using
			the definition of the joint typicality region and the
			positive lower bound on the limiting probabilities
			$P_U(u)$ for $u\in\mathbbmss U_+$.
			
			Furthermore, the conditional type-class counting argument
			must establish that there exists a constant $L_0>0$ such
			that, uniformly over every pair of retained cloud centers
			of the same type satisfying
			\[
			d_{\mathrm H}(\mathbf v,\mathbf v')
			\ge n\epsilon_U,
			\]
			the intersection bound
			\[
			|G_2(\mathbf v')\cap G_2(\mathbf v)|
			\le
			(n+1)^c
			2^{-n[L_0-\eta(\delta)]}
			|G_2(\mathbf v)|
			\]
			holds for all sufficiently large $n$, where $c$ is a
			constant depending only on the alphabet cardinalities and
			\[
			\eta(\delta)\longrightarrow0
			\quad\text{as }\delta\downarrow0.
			\]
			The constant $L_0$ must be uniform over all retained pairs
			and all sufficiently large blocklengths. The proof must
			account for the approximation errors caused by the
			conditional typicality tolerances and the convergence
			$Q_U^{(n)}\to P_U$.
			
			In addition, the standard conditional type-class bounds
			must be applied consistently with base-two logarithms.
			In particular, the conditional probability of a sequence
			in $G_X(\mathbf c)$ under the actual memoryless channel
			must be bounded uniformly as
			\[
			W_{Y_2|X}^{\otimes n}(\mathbf y_2|\mathbf c)
			\le
			2^{-n[H(Y_2|X)-\rho_X(\delta_X)-o_n(1)]},
			\qquad
			\mathbf y_2\in G_X(\mathbf c),
			\]
			where $\rho_X(\delta_X)\to0$ as $\delta_X\downarrow0$.
			The $o_n(1)$ term accounts for the convergence of the
			satellite-codeword type to the prescribed limiting input
			distribution.
			
			\item[(F)] \textbf{Strict exponent condition and Type-II
				reliability.}
			
			The intersection exponent obtained in (E) must strictly
			exceed the conditional mutual information appearing in
			the Decoder~2 Type-II bound. More precisely, with all
			information quantities measured in bits, the tolerances
			must be chosen so that
			\[
			L_0-\eta(\delta)-\rho_U(\delta)-\rho_X(\delta_X)
			>
			I(X;Y_2|U).
			\]
			Here, $\rho_U(\delta)\to0$ and
			$\rho_X(\delta_X)\to0$ as their respective tolerances
			approach zero. The polynomial factor $(n+1)^c$ is absorbed
			into an $o_n(1)$ term in the normalized exponent.
			
			Consequently, there exists $\alpha_1>0$ such that
			\[
			S_1\le 2^{-n\alpha_1}
			\]
			for all sufficiently large $n$.
			
			The remaining atypicality term $S_2$ must also be shown
			to decay exponentially under the actual memoryless channel.
			In particular, the type-I error probability and the
			conditional atypicality probability associated with
			$G_X(\mathbf c)$ must both converge to zero exponentially
			and uniformly over all retained message pairs.
			
			Combining the two terms, there exists $\alpha>0$ such that
			\[
			P_{\mathrm{II},2}(i_1,i_2,j_2)
			\le 3\,2^{-n\alpha},
			\qquad j_2\ne i_2,
			\]
			for all sufficiently large $n$, uniformly over all
			retained message indices, provided that the preceding
			assumptions and the decoder acceptance-region inclusions
			are satisfied.
			
		\end{itemize}

		\subsection*{Inner bound: superposition packing by expurgation}
		
		\begin{definition}[Packing region]\label{Def.PackingRegion}
			For a joint pmf $P_{UX}$ on $\mathbbmss U\times\mathbbmss X$ and $\epsilon_U,\epsilon_X>0$, let
			\begin{equation}
				\theta_U\triangleq h_2(\epsilon_U)+\epsilon_U\log|\mathbbmss U|,
				\qquad
				\theta_X\triangleq h_2(\epsilon_X)+\epsilon_X\log|\mathbbmss X| .
			\end{equation}
			The \emph{packing region} $\mathcal R_{\mathrm{pack}}(P_{UX};\epsilon_U,\epsilon_X)$ is the set of
			$(R_1,R_2)\in\mathbb R_+^2$ satisfying
			\begin{align}
				R_2 &< H(U)-3\theta_U, \label{Eq.in1}\\
				R_1 &< H(X|U)-3\theta_X, \label{Eq.in2}\\
				R_1+R_2 &< H(X)-4\theta_X, \label{Eq.in3}
			\end{align}
			where the entropies are evaluated under $P_{UX}$.
		\end{definition}

		\begin{theorem}[Two-level superposition packing by expurgation]\label{Th.Packing}
			Let $P_{UX}$ be a joint distribution on finite alphabets $\mathbbmss U\times\mathbbmss X$, let $\epsilon_U,\epsilon_X>0$ be
			sufficiently small, and let $R_1,R_2>0$ with $(R_1,R_2)\in\mathcal R_{\mathrm{pack}}(P_{UX};\epsilon_U,\epsilon_X)$
			(Definition~\ref{Def.PackingRegion}). Set
			\begin{equation}
				M_n^{(1)}\triangleq\left\lfloor 2^{nR_1}\right\rfloor,\qquad
				M_n^{(2)}\triangleq\left\lfloor 2^{nR_2}\right\rfloor .
			\end{equation}
			Generate the code randomly by the constant-composition superposition construction (cloud centers uniform on
			$\mathbbmss T(Q_U^{(n)})$, satellites uniform on $\mathbbmss T(Q_{X|U}^{(n)}\mid\fu_{i_2})$, with joint $n$-types
			$Q_{UX}^{(n)}\to P_{UX}$), followed by cloud and satellite expurgation. Then, for all sufficiently large admissible
			blocklengths $n$, there exists a two-level superposition code
			\begin{equation}
				\mathcal C_n=\Bigl\{(\fu_{i_2},\fx_{i_1,i_2}):\
				i_2\in\bar{\M}_n^{(2)},\ i_1\in\bar{\M}_n^{(1)}(i_2)\Bigr\}
			\end{equation}
			with the following properties.
			\begin{itemize}
				\item[(i)] \emph{Message-set sizes:}
				\begin{align}
					\bigl|\bar{\M}_n^{(2)}\bigr| &\ge \tfrac12 M_n^{(2)}, \label{Eq.CloudSize}\\
					\bigl|\bar{\M}_n^{(1)}(i_2)\bigr| &\ge \tfrac12 M_n^{(1)},\qquad \forall\, i_2\in\bar{\M}_n^{(2)}. \label{Eq.SatSize}
				\end{align}
				\item[(ii)] \emph{Cloud-center separation:}
				\begin{equation}
					d_H(\fu_{i_2},\fu_{i_2'})\ge n\epsilon_U,\qquad \forall\, i_2\neq i_2'\in\bar{\M}_n^{(2)}. \label{Eq.CloudSep}
				\end{equation}
				\item[(iii)] \emph{Satellite-codeword separation:}
				\begin{equation}
					d_H(\fx_{i_1,i_2},\fx_{i_1',i_2'})\ge n\epsilon_X \label{Eq.SatSep}
				\end{equation}
				for every pair of distinct retained message pairs $(i_1,i_2)\neq(i_1',i_2')\in\bar{\M}_n$, where
				\begin{equation}
					\bar{\M}_n\triangleq\bigcup_{i_2\in\bar{\M}_n^{(2)}}\Bigl(\bar{\M}_n^{(1)}(i_2)\times\{i_2\}\Bigr).
				\end{equation}
				\item[(iv)] \emph{Failure probability:} under the random construction and the subsequent expurgation, the probability
				that the resulting code fails to satisfy \eqref{Eq.CloudSize}--\eqref{Eq.SatSep} satisfies
				\begin{equation}
					\Pr\{\text{expurgation failure}\}\le 4\cdot2^{-M_n^{(2)}/32}+2M_n^{(2)}\,2^{-M_n^{(1)}/32}. \label{Eq.FailProb}
				\end{equation}
				In particular, the failure probability is doubly exponentially small in $n$.
			\end{itemize}
		\end{theorem}

	\begin{proof}
		The code is constructed as described in Section~\ref{Sec.Cons_Comp},
		including the cloud and satellite expurgations of
		Sections~\ref{Subsec.CloudCodewordExpurgation}
		and~\ref{Subsec.SatelliteCodewordExpurgation}. Properties~(i)--(iv)
		follow from the analysis in
		Section~\ref{Subsec:SimultaneousExpurgation}. The resulting code is then
		used in the error analyses of Decoders~2 and~1 in
		Sections~\ref{Sec.Error_Analysis_Dec2}
		and~\ref{Sec.Error_Analysis_Dec1}, respectively, while the outer bound is
		established separately in Section~\ref{Sec.Converse}.
	\end{proof}

		\begin{remark}[Meaning of the three constraints]
			Each constraint in Definition~\ref{Def.PackingRegion} is a counting limit on one of the sets from which codewords are drawn and expurgated.
			\begin{itemize}
				\item \eqref{Eq.in1}: cloud centers are drawn from $\mathbbmss T(Q_U^{(n)})$, of size about $2^{nH(U)}$, and must be $n\epsilon_U$-separated.
				\item \eqref{Eq.in2}: the satellites of one cloud are drawn from $\mathbbmss T(Q_{X|U}^{(n)}\mid\fu_{i_2})$, of size about $2^{nH(X|U)}$.
				\item \eqref{Eq.in3}: \emph{all} $M_n^{(1)}M_n^{(2)}$ satellites, across clouds, are $n\epsilon_X$-separated inside $\mathbbmss T(Q_X^{(n)})$, of size about $2^{nH(X)}$.
			\end{itemize}
			Since $H(X)=H(U)+H(X|U)-H(U|X)$, the sum constraint is active exactly when $H(U|X)>0$. When $U$ is a function of $X$,
			the sum constraint is implied by the other two and the region is a rectangle.
		\end{remark}

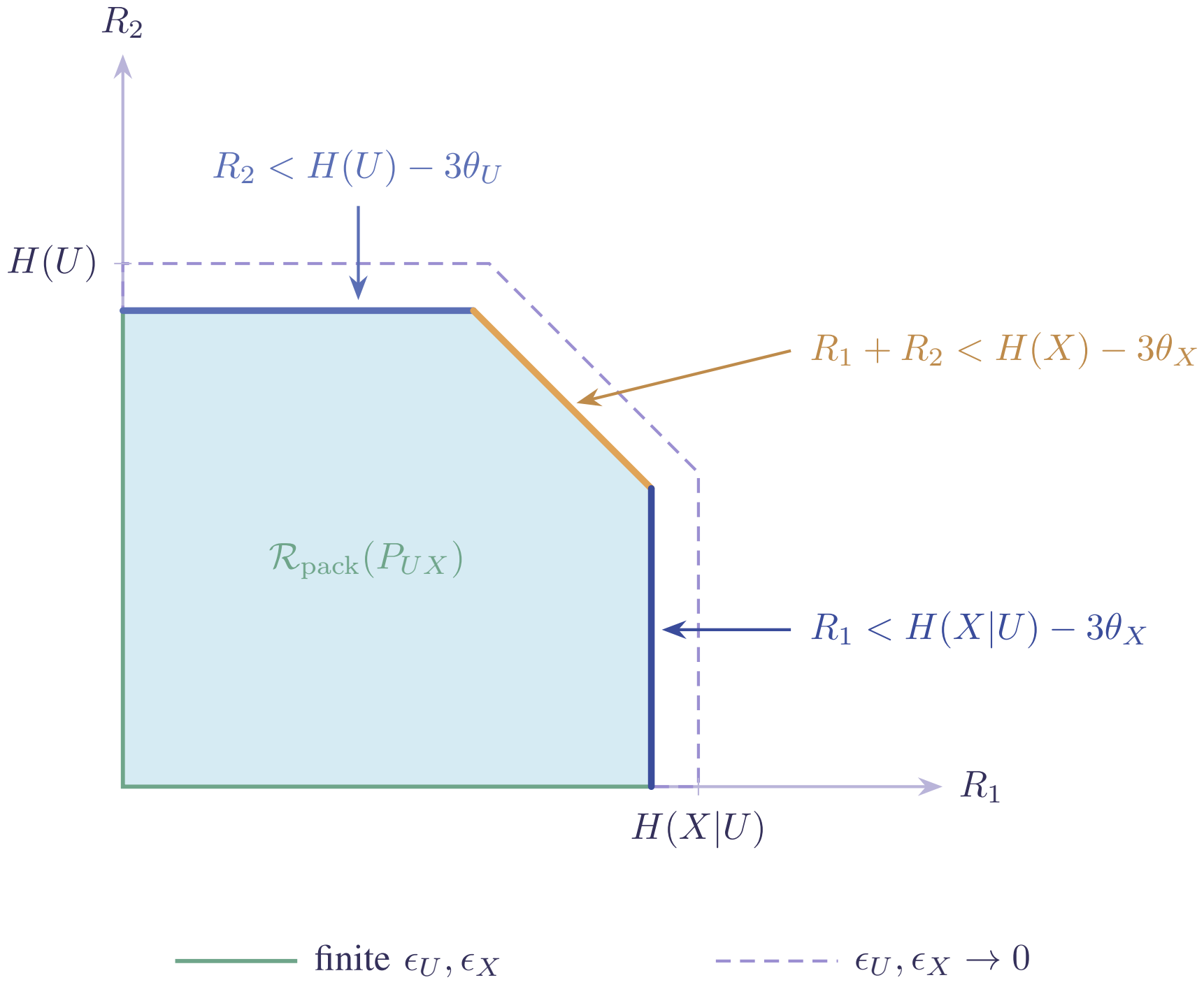
\begin{figure}[t]
			\centering
			\input{Pentagon.tex}
			\caption{\textbf{Pentagon.} Packing region $\mathcal R_{\mathrm{pack}}(P_{UX};\epsilon_U,\epsilon_X)$
				of Theorem~\ref{Th.Packing} for a fixed $P_{UX}$. All three constraints
				\eqref{Eq.in1}--\eqref{Eq.in3} are active. In the limit $\epsilon_U,\epsilon_X\to0$, this shape
				arises when $I(U;X)>0$, $H(U|X)>0$, and $H(U)<H(X)$. Illustrative values:
				$H(U)=3$, $H(X|U)=3.3$, $H(X)=5.1$, $\theta_U=\theta_X=0.09$ (shifts exaggerated). The slanted edge is active because $H(X)<H(U)+H(X|U)$.}
			\label{Fig.InnerRegion}
		\end{figure}

\begin{figure}[t]
			\centering
			\input{Rectangle}
			\caption{\textbf{Rectangle.} The sum-rate constraint is redundant. Finite $\epsilon$: $H(U|X)\le 3\theta_U-\theta_X$. Limit: $H(U|X)=0$, i.e., $U=g(X)$. The sum-rate constraint is redundant. Illustrative values: $H(U)=2.8$, $H(X|U)=3.4$, $H(X)=6.2$, $\theta_U=\theta_X=0.09$ (shifts exaggerated).}
			\label{Fig.Rect}
		\end{figure}
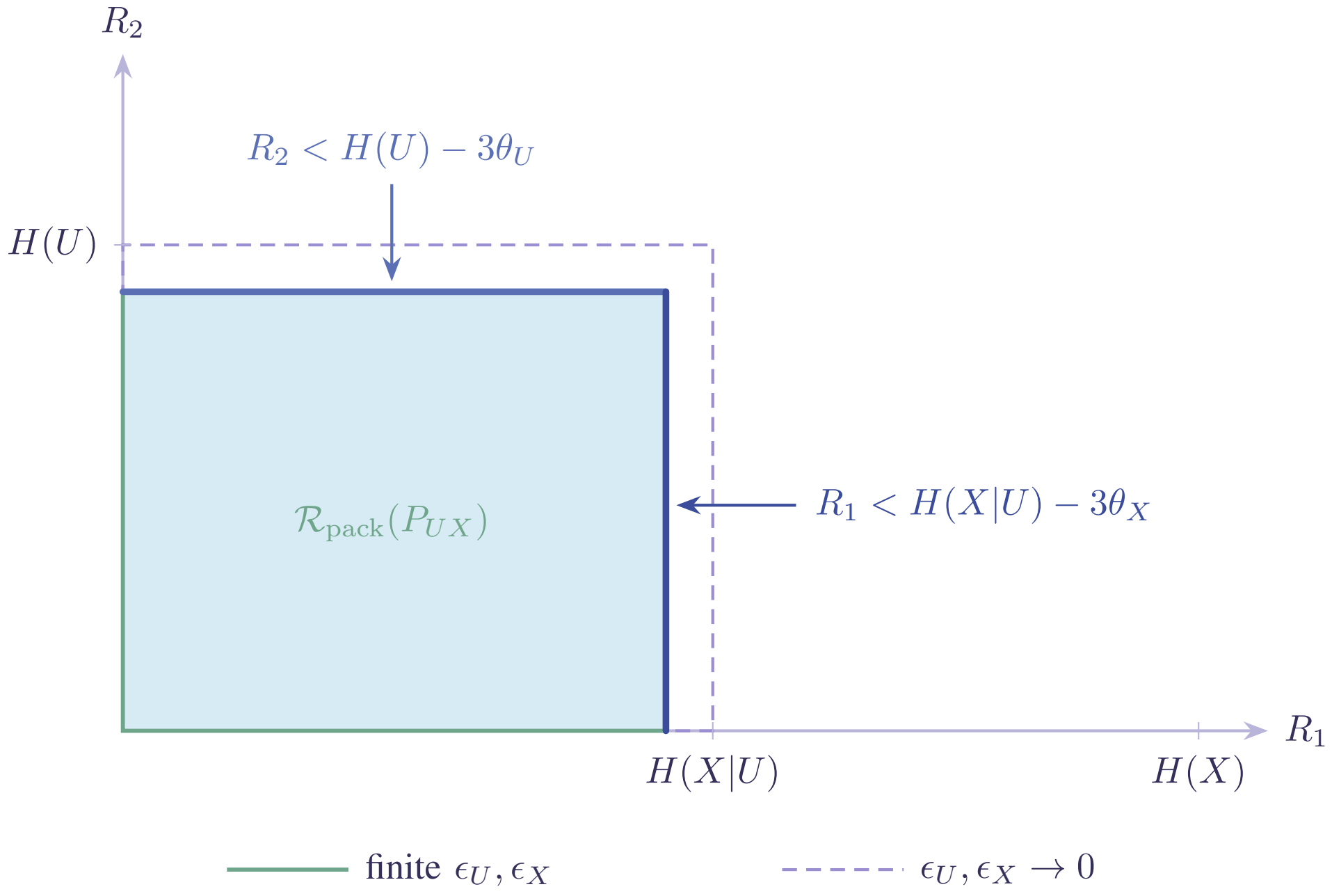

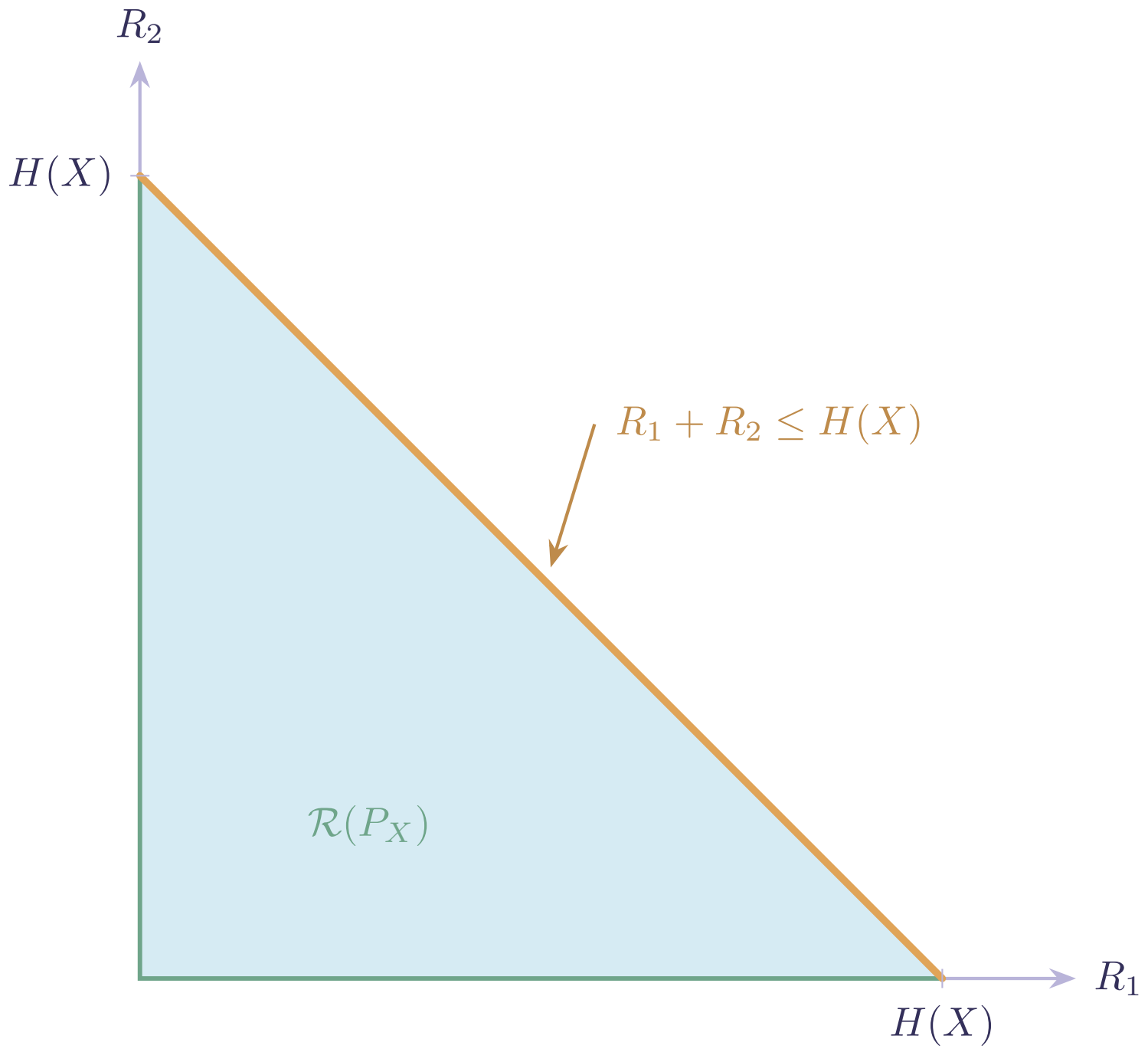
\begin{figure}[t]
		\centering
		\input{Outer_Triangle}
		\caption{\textbf{Outer bound, triangular case.} Region $\mathcal R'_{\mathrm{out}}(P_X)$ of
			Theorem~\ref{Th.OuterRefined} for a fixed $P_X$ when the rows of $W_{Y_2|X}$ are pairwise
			distinct, and hence, by degradedness, so are those of $W_{Y_1|X}$. The constraint
			$R_2\le H(X)$ is implied by $R_1+R_2\le H(X)$.}
		\label{Fig.CapTriangle}
	\end{figure}

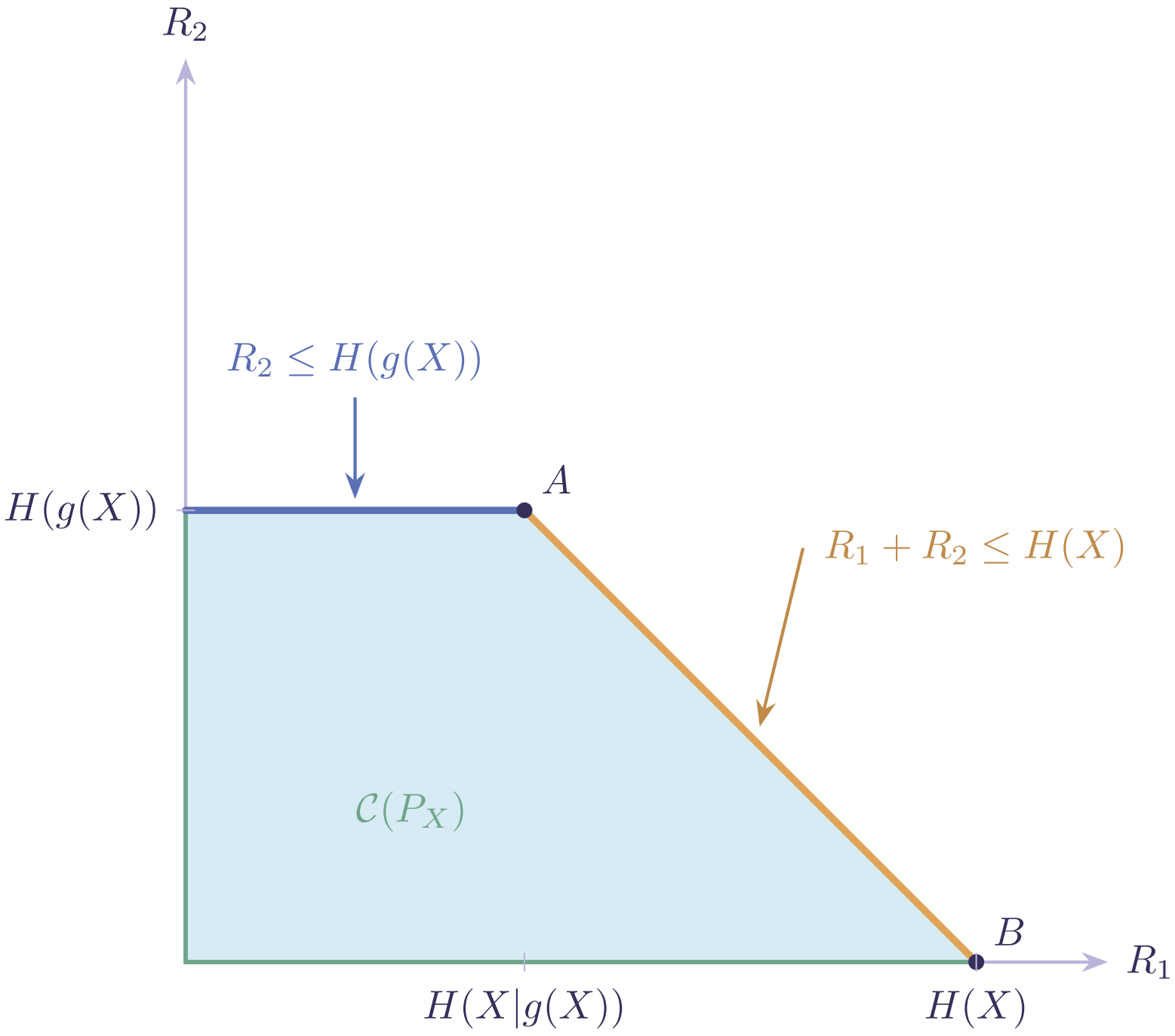
\begin{figure}[t]
		\centering
		\input{Outer_Trapezoid2}
		\caption{\textbf{Outer bound, trapezoidal case.} Region $\mathcal R'_{\mathrm{out}}(P_X)$ of Theorem~\ref{Th.OuterRefined} for a fixed $P_X$ when the rows of $W_{Y_1|X}$ are pairwise distinct, some rows of $W_{Y_2|X}$ coincide, and $0<H(g(X))<H(X)$. The corner points are $A=(H(X|g(X)),H(g(X)))$ and $B=(H(X),0)$.}
		\label{Fig.CapTrap}
	\end{figure}

		\begin{remark}[Shape of the packing region]
			In the limit $\epsilon_U,\epsilon_X\to0$, the packing region is generically
			a pentagon. Depending on $I(U;X)$, $H(U|X)$, and $H(X|U)$, it may reduce
			to a trapezoid, triangle, rectangle, line segment, or point; see
			Fig.~\Cref{Fig.InnerRegion,Fig.TrapNoTop,Fig.TrapNoSide,Fig.Triangle,Fig.Rect,Fig.CapTriangle,Fig.CapTrap}. In particular, for $U=g(X)$ the sum-rate
			bound is redundant and the region is a rectangle (possibly degenerate).
			These are properties of the codebook; achievability additionally requires
			reliable identification at both receivers.
		\end{remark}

		\begin{remark}[Limit region and scope]
			Letting $\epsilon_U,\epsilon_X\to0$ (so $\theta_U,\theta_X\to0$) and taking the union over $P_{UX}$ gives
			\begin{equation}
				\mathcal R_{\mathrm{in}}^{\mathrm{pack}}\triangleq\operatorname{cl}\bigcup_{P_{UX}}
				\bigl\{R_2\le H(U),\ R_1\le H(X|U),\ R_1+R_2\le H(X)\bigr\}.
			\end{equation}
			Theorem~\ref{Th.Packing} guarantees only the existence of a well-separated codebook. It is not by itself an achievable region:
			the decoding conditions (for Decoder~2, $L(\epsilon_U)>I(X;Y_2|U)$ in the current analysis, and the analogous condition for
			Decoder~1) must still be imposed on $P_{UX}$, and, if the cost constraint is to hold, $\mathbb E[\Phi(X)]\le\Gamma-\eta$
			(the satellites then have type $Q_X^{(n)}$ and cost at most $\Gamma-\eta/2$). Figures~\ref{Fig.InnerRegion} and~\ref{Fig.InnerVsOuter}
			depict the packing region, and the second assumes the decoding conditions hold. Neither union is convexified.
		\end{remark}

		\begin{figure}[t]
			\centering
			\input{Trap_NoFlat}
			\caption{\textbf{Trapezoid without a flat top.} The constraint on $R_2$ is redundant. Finite $\epsilon$: $H(U)-3\theta_U\ge H(X)-4\theta_X$ and $I(U;X)>\theta_X$. Limit: $H(U)\ge H(X)$ and $I(U;X)>0$. The constraint on $R_2$ is redundant. Illustrative values: $H(U)=5$, $H(X|U)=2.5$, $H(X)=4.2$, $\theta_U=\theta_X=0.09$ (shifts exaggerated).}
			\label{Fig.TrapNoTop}
		\end{figure}

		\begin{figure}[t]
			\centering
			\input{Trap_NoVert}
			\caption{\textbf{Trapezoid without a vertical right side.}  The individual constraint on $R_1$ is redundant. Finite $\epsilon$: $H(U)-3\theta_U<H(X)-4\theta_X$ and $I(U;X)\le\theta_X$. Limit: $H(U)<H(X)$ and $I(U;X)=0$. The constraint on $R_1$ is redundant. Illustrative values: $H(U)=2.4$, $H(X|U)=4.2$, $H(X)=4.2$, $\theta_U=\theta_X=0.09$ (shifts exaggerated).}
			\label{Fig.TrapNoSide}
		\end{figure}

		\begin{figure}[t]
			\centering
			\input{Triangle}
			\caption{\textbf{Triangle.} Only the sum-rate constraint is active. Finite $\epsilon$: $H(U)-3\theta_U\ge H(X)-4\theta_X$ and $I(U;X)\le\theta_X$. Limit: $H(U)\ge H(X)$ and $I(U;X)=0$. Only the sum-rate constraint is active. Illustrative values: $H(U)=5$, $H(X|U)=4.2$, $H(X)=4.2$, $\theta_U=\theta_X=0.09$ (shifts exaggerated).}
			\label{Fig.Triangle}
		\end{figure}
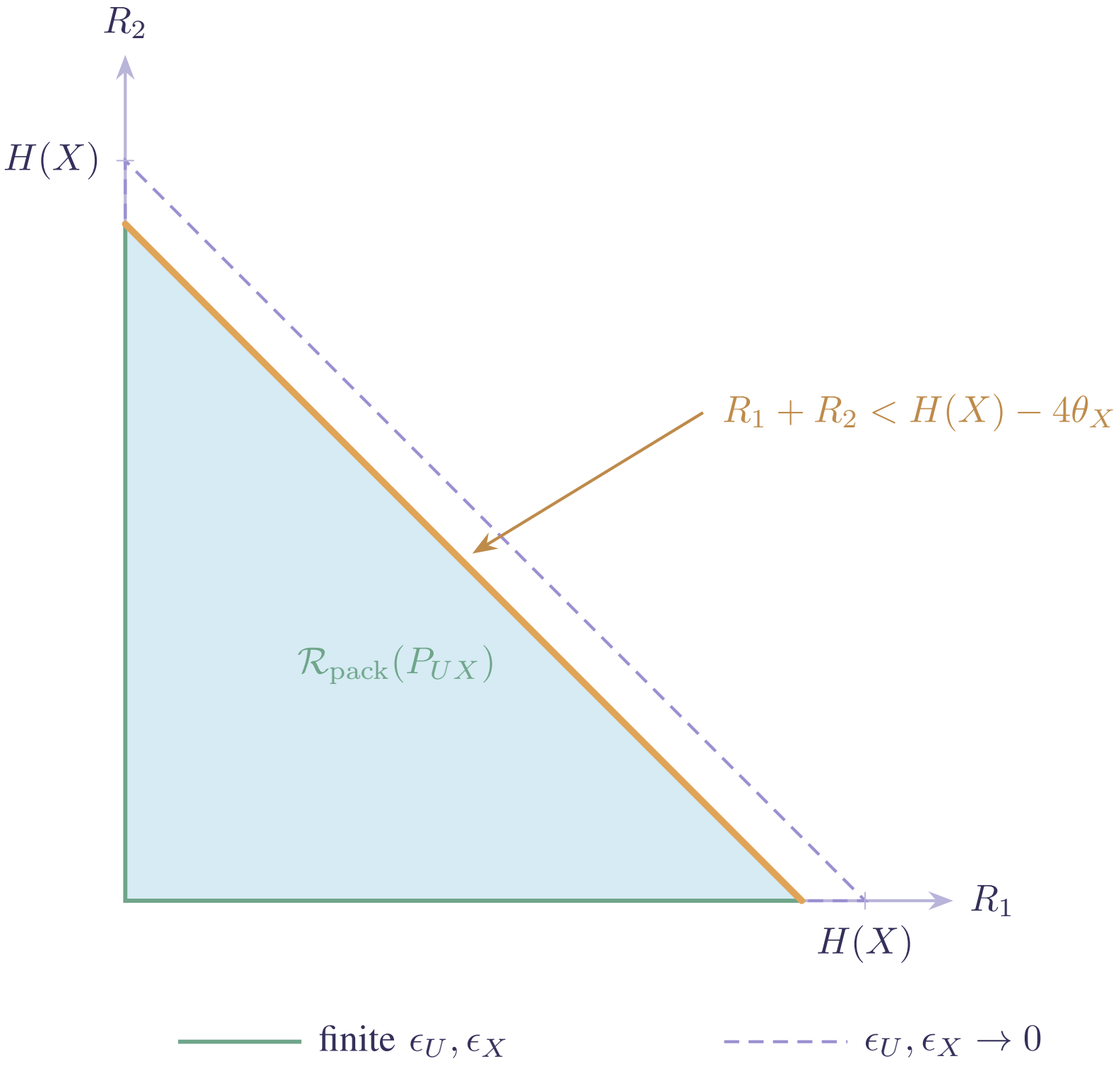

		\begin{corollary}[Single-user DI capacity {\cite{Salariseddigh_IT}}]
			\label{Cor.SingleUser}
			Let $W_{Y|X}$ be a DMC with pairwise distinct rows, let $\mathrm\Phi$ be a
			bounded cost function with a zero-cost symbol, and let $0<\Gamma\le\mathrm\Phi_{\max}$.
			In the exponential scale $M_n=2^{nR}$, the DI capacity under maximal type-I and
			type-II errors and the per-codeword cost constraint
			$\boldsymbol{\mathrm\Phi}(\fc_i)\le\Gamma$ is
			\begin{equation}
				C_{\mathrm{DI}}(W,\Gamma)\;=\;\max_{P_X:\ \mathbb E[\mathrm\Phi(X)]\le\Gamma} H(X).
			\end{equation}
			In particular, without a cost constraint, $C_{\mathrm{DI}}(W)=\log|\mathbbmss X|$.
		\end{corollary}
		
		\begin{proof}
			\emph{Embedding.} Regard $W_{Y|X}$ as a physically degraded DM-BC with
			$Y_1=Y$ and a degenerate second output $|\mathbbmss Y_2|=1$, so that
			$V_{Y_2|Y_1}$ is trivial and $X-Y_1-Y_2$ holds. Take $M_n^{(2)}=1$ (i.e.\ $R_2=0$).
			A single-user DI code with $M_n$ messages is then exactly a two-receiver code with
			$M_n^{(1)}=M_n$, $M_n^{(2)}=1$ and identical type-I/II errors. Receiver~2 has no
			type-II event (there is no $j_2\neq i_2$) and no type-I event (it always accepts).
			
			\emph{Converse.} Since $Y_2$ is constant, $g(X)$ is constant, so $H(g(X))=0$.
			Since $W$ has distinct rows, $g_1=\mathrm{id}$, so $H(g_1(X))=H(X)$.
			Theorem~\ref{Th.OuterRefined} then gives, for some cost-feasible $P_X$,
			\begin{equation}
				R_2\le0,\qquad R_1=R_1+R_2\le H(X),
			\end{equation}
			hence $R_1\le\max_{P_X:\,\mathbb E\mathrm\Phi\le\Gamma}H(X)$. (Equivalently,
			$\mathsf C_D=\max H(X)$ and the relaxation $\mathcal R_{\mathrm{out}}$ is tight here.)
			
			\emph{Achievability.} Choose $|\mathbbmss U|=1$ (constant $U$). Then
			$H(U)=0$, $H(X|U)=H(X)$, and the cloud level is a single center, so cloud
			expurgation is vacuous. The packing constraints of Theorem~\ref{Th.Packing}
			reduce to the single constraint
			\begin{equation}
				R_1<H(X)-4\theta_X ,
			\end{equation}
			because $R_1<H(X|U)-3\theta_X$ is implied by it. (Theorem~\ref{Th.Packing}
			is stated for $R_2>0$; for $M_n^{(2)}=1$ the same proof applies with one
			cloud, and (iv) becomes $\Pr\le 2\cdot2^{-M_n^{(1)}/32}$.)
			The satellites are uniform on $\mathbbmss T(Q_X^{(n)})$ and Hamming-separated
			by $n\epsilon_X$. Receiver~1 uses the conditional-typicality test
			$\mathbbmss D_{j}=\{\fy:(\fc_j,\fy)\in\mathbbmss T_\epsilon^{(n)}(P_XW)\}$.
			Type-I errors vanish exponentially by Hoeffding's inequality. For type-II errors,
			Lemma~\ref{Lem.Inter_Con_Typical} applied to $W_{Y|X}$ gives
			$|G(\fc_j)\cap G(\fc_i)|\le e^{-nL(\epsilon_X)}|G(\fc_i)|$ with
			$|G(\fc_i)|\le e^{n[H(Y|X)+\rho]}$, while every $\fy\in G(\fc_i)$ has
			$W^n(\fy|\fc_i)\le e^{-n[H(Y|X)-\rho]}$. The $H(Y|X)$ terms cancel, leaving
			$P_{\mathrm{II}}\le e^{-n[L(\epsilon_X)-2\rho]}$, which is exponentially
			small once $\delta$ is chosen with $2\rho<L(\epsilon_X)$. In this case, the
			rate-dependent term $I(X;Y_2|U)$ that appears in the weak-receiver analysis does not arise.
			Letting $\epsilon_X\to0$ (so $\theta_X\to0$) and then $\eta\to0$, every
			$R_1<H(X)$ is achievable for each $P_X$ with $\mathbb E\mathrm\Phi\le\Gamma-\eta$.
			
			\emph{Removing the slack.} Because a zero-cost symbol $x_0$ exists, for any $P_X$ with
			$\mathbb E\mathrm\Phi\le\Gamma$ the mixture $(1-\lambda)P_X+\lambda\delta_{x_0}$
			has cost at most $\Gamma-\eta$ for some $\eta>0$ (as $\Gamma>0$) and converges to $P_X$ as $\lambda\to0$.
			Since $H$ is continuous, the supremum over the strict-slack set equals
			$\max_{P_X:\,\mathbb E\mathrm\Phi\le\Gamma}H(X)$, which matches the converse.
			Without cost, the maximum is $\log|\mathbbmss X|$, attained by uniform $P_X$.
		\end{proof}
		
		\begin{remark}
			If $W$ has repeated rows, inputs with identical rows cannot be distinguished by the
			receiver. The same argument then gives $\max H(g_1(X))$, where $g_1$ merges
			identical rows, since the converse uses $H(g_1(X))$ and the packing is done
			on the merged alphabet. Please check this against how the paper treats
			repeated rows.
		\end{remark}

		\section{Constant-Composition Superposition Codebook Generation}
		\label{Sec.Cons_Comp}
		
		\label{Subsec.CodebookGeneration}
		Fix a joint distribution
		\begin{equation}
			P_{UX}(u,x)
			=P_U(u)P_{X|U}(x|u),
			\qquad
			(u,x)\in\mathbbmss U\times\mathbbmss X,
		\end{equation}
		where \(U\) is an auxiliary RV and \(X\) denotes the channel input. Assume that this distribution satisfies the strict single-letter expected average input-cost constraint.
		\begin{equation}
			\mathbb E_{P_X}[\mathrm{\Phi}(X)] \leq \Gamma-\eta,
			\label{Eq:StrictExpectedCost}
		\end{equation}
		for some $\eta>0$, where $\mathrm{\Phi}:\mathbbmss X\to[0,\infty)$
		is the single-letter cost function and the expected input cost is given by
		\begin{align}
			\mathbb{E}[\mathrm{\Phi}(X)] & = \sum_{x\in\mathbbmss{X}}P_X(x)\,\mathrm{\Phi}(x)
			\nonumber\\&
			= \sum_{x\in\mathbbmss{X}}\sum_{u\in\mathbbmss{U}}
			P_{UX}(u,x)\,\mathrm{\Phi}(x)
			\nonumber\\&
			=\sum_{u\in\mathbbmss{U}}\sum_{x\in\mathbbmss{X}}
			P_U(u)P_{X|U}(x|u)\,\mathrm{\Phi}(x).
		\end{align}
		Here, \(P_X(x)=\sum_{u\in\mathbbmss U}P_{UX}(u,x)\) is the marginal distribution of \(X\), and \(\eta>0\) represents a strictly positive cost margin (or cost slack) below the prescribed input-cost limit \(\Gamma\).

		\begin{proposition}[Existence of Cost-Feasible Joint Types]
			\label{Prop:CostFeasibleJointTypes}
			Let $\mathbbmss U$ and $\mathbbmss X$ be finite alphabets, and
			let $P_{UX}$ be a joint probability distribution satisfying
			\begin{equation}
				\mathbb E_{P_{UX}}[\mathrm{\Phi}(X)]
				\leq \Gamma-\eta
			\end{equation}
			for some $\eta>0.$ Then, for all sufficiently large blocklengths $n$, there exists a joint $n$-type $Q_{UX}^{(n)}$ such that
			\begin{equation}
				Q_{UX}^{(n)}\longrightarrow P_{UX}
			\end{equation}
			and
			\begin{equation}
				\mathbb E_{Q_{UX}^{(n)}}[\mathrm{\Phi}(X)]
				\leq \Gamma-\frac{\eta}{2}.
				\label{Eq.JointTypeCostConstraint}
			\end{equation}
		\end{proposition}
		
		\begin{proof}
			The proof relies on two facts: the density of rational
			probability distributions (types) in the probability
			simplex, and the continuity of the expected-cost functional.
			
			To make the use of density explicit, let
			$\mathcal P(\mathbbmss U \times \mathbbmss X)$ denote the
			probability simplex over $\mathbbmss U \times \mathbbmss X$,
			and define the set of joint $n$-types as
			\begin{equation}
				\mathcal P_n(\mathbbmss U\times\mathbbmss X)
				\triangleq
				\left\{
				Q_{UX}\in\mathcal P(\mathbbmss U\times\mathbbmss X):
				nQ_{UX}(u,x)\in\mathbb Z_{\geq 0},
				\ \forall (u,x)
				\right\}.
			\end{equation}
			Since \(\mathbbmss U \times \mathbbmss X\) is finite, we can approximate the probability distribution \(P_{UX}\) by a joint type of sufficiently large blocklength \(n\). In particular, for every sufficiently large \(n\), there exist nonnegative integers \(N(u,x)\), indexed by \((u,x)\in\mathbbmss U \times \mathbbmss X\), satisfying
			\[
			\sum_{(u,x)\in\mathbbmss U \times \mathbbmss X}N(u,x)=n
			\]
			and
			\[
			\left|\frac{N(u,x)}{n}-P_{UX}(u,x)\right|
			\leq \frac{1}{n},
			\qquad \forall (u,x)\in\mathbbmss U\times\mathbbmss X.
			\]
			Defining
			\[
			Q_{UX}^{(n)}(u,x)\triangleq \frac{N(u,x)}{n},
			\]
			we obtain a joint type \(Q_{UX}^{(n)}\in\mathcal P_n(\mathbbmss U\times\mathbbmss X)\). Moreover, its \(\ell_1\)-distance from \(P_{UX}\) satisfies
			\begin{align}
				\left\|Q_{UX}^{(n)}-P_{UX}\right\|_1
				=\sum_{(u,x)\in\mathbbmss U\times\mathbbmss X}
				\left|Q_{UX}^{(n)}(u,x)-P_{UX}(u,x)\right|
				\leq \frac{|\mathbbmss U||\mathbbmss X|}{n}.
			\end{align}
			Since \(\mathbbmss U\times\mathbbmss X\) is finite, the right-hand side converges to zero as \(n\to\infty\). Hence,
			\begin{equation}
				\lim_{n\to\infty}
				\left\|Q_{UX}^{(n)}-P_{UX}\right\|_1=0.
				\label{Eq:TypeApproximation}
			\end{equation}
			This is precisely where the density of rational
			probability distributions (types) in the probability
			simplex is used: it allows the target distribution
			$P_{UX}$ to be approximated arbitrarily closely by
			joint $n$-types.
			
			We now show that this approximation preserves the
			strict expected-cost constraint. Define
			\[
			\mathrm{\Phi}_{\max}
			\triangleq
			\max_{x\in\mathbbmss X}\mathrm{\Phi}(x)<\infty.
			\]
			For every $n$, we have
			\begin{align}
				\left|
				\mathbb E_{Q_{UX}^{(n)}}[\mathrm{\Phi}(X)]
				-
				\mathbb E_{P_{UX}}[\mathrm{\Phi}(X)]
				\right|
				& =
				\Big|
				\sum_{u,x}
				\bigl(Q_{UX}^{(n)}(u,x)-P_{UX}(u,x)\bigr)
				\mathrm{\Phi}(x)
				\Big|
				\nonumber\\
				& \leq
				\mathrm{\Phi}_{\max}
				\Big\|Q_{UX}^{(n)}-P_{UX}\Big\|_1.
				\label{Eq:CostContinuity}
			\end{align}
			By \eqref{Eq:TypeApproximation}, the right-hand side
			converges to zero. Hence, by the continuity of the
			expected-cost functional, for all sufficiently large
			$n$,
			\begin{equation}
				\Big|
				\mathbb E_{Q_{UX}^{(n)}}[\mathrm{\Phi}(X)]
				-
				\mathbb E_{P_{UX}}[\mathrm{\Phi}(X)]
				\Big|
				\leq \frac{\eta}{2}.
			\end{equation}
			Combining this inequality with the assumed cost slack
			gives
			\begin{align}
				\mathbb E_{Q_{UX}^{(n)}}[\mathrm{\Phi}(X)]
				\leq
				\mathbb E_{P_{UX}}[\mathrm{\Phi}(X)]
				+\frac{\eta}{2}
				\leq
				\Gamma-\eta+\frac{\eta}{2}
				=\Gamma-\frac{\eta}{2}.
			\end{align}
			Therefore, the joint $n$-types $Q_{UX}^{(n)}$ converge
			to $P_{UX}$ and satisfy the desired strict cost
			constraint for all sufficiently large blocklengths.
		\end{proof}

		Next, invoking Proposition \ref{Prop:CostFeasibleJointTypes}, for every sufficiently large blocklength $n$, choose a joint $n$-type $Q_{UX}^{(n)}$ satisfying
		\begin{equation}
			Q_{UX}^{(n)}\longrightarrow P_{UX},
			\label{Eq:JointTypeConvergence}
		\end{equation}
		and
		\begin{equation}
			\sum_{u\in\mathbbmss U}\sum_{x\in\mathbbmss X}
			Q_{UX}^{(n)}(u,x)\mathrm{\Phi}(x)
			\leq \Gamma-\frac{\eta}{2}.
			\label{Eq:JointTypeCost}
		\end{equation}
		Such a sequence of joint types exists because the alphabets
		are finite, the cost function is bounded, and the target
		distribution satisfies the strict inequality in
		\eqref{Eq:StrictExpectedCost}.
		
		Let $Q_U^{(n)}$ and $Q_X^{(n)}$ denote the corresponding
		marginal types of $Q_{UX}^{(n)}$, and let
		$Q_{X|U}^{(n)}$ denote its conditional type. In particular,
		\begin{equation}
			Q_U^{(n)}(u)
			=\sum_{x\in\mathbbmss X}Q_{UX}^{(n)}(u,x),
		\end{equation}
		and
		\begin{equation}
			Q_{X|U}^{(n)}(x|u)
			=\frac{Q_{UX}^{(n)}(u,x)}{Q_U^{(n)}(u)}
		\end{equation}
		whenever $Q_U^{(n)}(u)>0$.

		\subsection{Cloud Codebook Generation}
		
		Randomly and independently generate $M_n^{(2)}=\lfloor 2^{nR_2}\rfloor$
		cloud codewords $\{\fU_{i_2}\}_{i_2\in\M_n^{(2)}}$, where each cloud codeword $\fU_{i_2}=(U_{i_2,t})_{t=1}^n$ is drawn uniformly from the type class
		$\mathbbmss T(Q_U^{(n)})$. In particular, for every
		$\mathbf u\in\mathbbmss U^n$,
		\begin{equation}
			\Pr\{\mathbf U_{i_2}=\mathbf u\}
			=
			\begin{cases}
				\displaystyle
				\frac{1}{\left|\mathbbmss T(Q_U^{(n)})\right|},
				&\mathbf u\in\mathbbmss T(Q_U^{(n)}),\\[2ex]
				0,&\text{otherwise}.
			\end{cases}
			\label{Eq:CloudCodewordDistribution}
		\end{equation}
		Thus, the cloud codewords are independent and identically
		distributed random vectors, each having empirical distribution
		$Q_U^{(n)}$.

		\subsection{Cloud Codeword Expurgation}
		\label{Subsec.CloudCodewordExpurgation}
		
		We next expurgate cloud codebook $\{\fV_{i_2}\}_{i_2\in\M_n^{(2)}}$ by retaining only those
		cloud codewords whose Hamming distance from every other generated
		cloud codeword is at least $n\epsilon_U$, for some fixed
		$\epsilon_U>0$. Specifically, for every
		$i_2\in \M_n^{(2)} $, define
		\begin{equation}
			\fV_{i_2}=
			\begin{cases}
				\fU_{i_2}, &
				\text{if }
				d_H\big(\fU_{i_2},\fU_{i_2'}\big)
				\geq n\epsilon_U,
				\quad \forall i_2'\neq i_2,\\
				\emptyset, & \text{otherwise}.
			\end{cases}
			\label{Eq.CloudCodebookExpurgation}
		\end{equation}
		Here, the assignment \(\mathbf V_{i_2}=\emptyset\) indicates that the corresponding cloud codeword \(\mathbf U_{i_2}\) is discarded during the expurgation procedure and is therefore not included in the retained cloud codebook. Otherwise, the original codeword is retained without modification. 
		
		Accordingly, define the retained cloud-center index set as
		\begin{equation}
			\bar{\M}_n^{(2)} \triangleq
			\left\{
			i_2\in\M_n^{(2)}:
			\mathbf V_{i_2}\neq\emptyset
			\right\}.
		\end{equation}
		The retained cloud codebook is thus indexed by \(\M_n^{(2)}\). Since expurgation only removes cloud codewords without
		modifying their symbols, every retained cloud center continues to have empirical distribution $Q_U^{(n)}$.
		Consequently,
		\begin{equation}
			\hat P_{\mathbf V_{i_2}}=Q_U^{(n)}
		\end{equation}
		for every retained cloud center.

		\subsection{Satellite Codebook Generation}
		
		For each retained cloud center \(\fV_{i_2}\), independently generate \(\M_n^{(1)}\) satellite codewords
		\[
		\left\{\fX_{i_1,i_2}:
		i_1\in\M_n^{(1)}\right\}.
		\]
		Each satellite codeword \(\fX_{i_1,i_2}\) is drawn uniformly at random from the conditional type class
		\[
		\mathbbmss T\bigl(Q_{X|U}^{(n)}\mid\fv_{i_2}\bigr),
		\]
		where \(Q_{X|U}^{(n)}\) is the conditional \(n\)-type selected in the preceding construction. Equivalently, for every \(\mathbf x\in\mathbbmss X^n\),
		\[
		\Pr\!\left\{
		\fX_{i_1,i_2}=\mathbf x
		\mid \fv_{i_2}
		\right\}
		=
		\begin{cases}
			\displaystyle
			\frac{1}{
				\left|\mathbbmss T\bigl(Q_{X|U}^{(n)}\mid\fv_{i_2}\bigr)\right|},
			&
			\mathbf x\in
			\mathbbmss T\bigl(Q_{X|U}^{(n)}\mid\fv_{i_2}\bigr),\\[2ex]
			0, & \text{otherwise}.
		\end{cases}
		\]
		

		The satellite codewords are generated conditionally independently given their respective cloud centers. In particular, for each fixed \(i_2\), the collection
		\(\{\fX_{i_1,i_2}\}_{i_1\in \M_n^{(1)}}\)
		consists of independent random sequences, each uniformly distributed over the same conditional type class determined by \(\fv_{i_2}\). Moreover, the satellite codebooks associated with distinct cloud centers are generated independently. By construction, every satellite codeword is conditionally \(Q_{X|U}^{(n)}\)-typical with its corresponding cloud center, namely,
		\[
		\bigl(\fv_{i_2},\fx_{i_1,i_2}\bigr)
		\in
		\mathbbmss T\bigl(P_U^{(n)}Q_{X|U}^{(n)}\bigr),
		\]
		for all \(i_1\in\M_n^{(1)}\) and
		\(i_2\in\M_n^{(2)}\).

		\subsection{Type Preservation under Expurgation}
		
		Since the retained cloud centers $\fv_{i_2}$ are obtained by expurgating
		the original $U$-codebook without changing the underlying sequences,
		the expurgation only removes cloud centers and does not alter their
		empirical distributions. Consequently,
		\begin{equation}
			P_V^{(n)}=P_U^{(n)},
			\qquad
			Q_{X|V}^{(n)}=Q_{X|U}^{(n)},
		\end{equation}
		up to relabeling of the retained cloud centers. Thus, by construction,
		every satellite codeword is jointly typical with its corresponding
		retained cloud center, namely,
		\begin{equation}
			\bigl(\fv_{i_2},\fx_{i_1,i_2}\bigr)
			\in
			\mathbbmss T\bigl(P_V^{(n)}Q_{X|V}^{(n)}\bigr),
		\end{equation}
		for all $i_1\in\M_n^{(1)}$ and
		$i_2\in\M_n^{(2)}$.
		
		Moreover, by construction, every satellite codeword has joint empirical
		distribution $Q_{UX}^{(n)}$ with its corresponding cloud
		center. That is,
		\begin{equation}
			\hat P_{\mathbf V(i_2),\mathbf X_{i_1,i_2}}
			=Q_{UX}^{(n)}
			\label{Eq.JointTypeSatellite}
		\end{equation}
		for every pair of message indices $(i_1,i_2)$ associated
		with a retained cloud center.
		
		In particular, the empirical distribution of every satellite
		codeword is given by the $X$-marginal $Q_X^{(n)}$ of
		$Q_{UX}^{(n)}$, namely,
		\begin{equation}
			\hat P_{\mathbf X_{i_1,i_2}}
			=Q_X^{(n)}.
			\label{Eq.SatelliteMarginalType}
		\end{equation}

		\subsection{Preservation of the Input-Cost Constraint}
		We next verify that the generated codebook satisfies the
		prescribed per-codeword input-cost constraint.
		From \eqref{Eq.SatelliteMarginalType}, every satellite
		codeword satisfies
		\begin{align}
			\frac{1}{n}\sum_{t=1}^{n}
			\mathrm{\Phi}(X_{i_1,i_2,t})
			&=
			\sum_{x\in\mathbbmss X}
			Q_X^{(n)}(x)\mathrm{\Phi}(x)
			\nonumber\\
			&=
			\sum_{u\in\mathbbmss U}\sum_{x\in\mathbbmss X}
			Q_{UX}^{(n)}(u,x)\mathrm{\Phi}(x)
			\nonumber\\
			& \leq \Gamma-\frac{\eta}{2}
			\nonumber\\
			& \leq \Gamma.
			\label{Eq:MaximalCodewordCost}
		\end{align}
		where we used \eqref{Eq.JointTypeCostConstraint}. Therefore, the per-codeword input-cost constraint
		is satisfied deterministically for every generated satellite
		codeword, irrespective of the realization of the random
		codebook. In particular, this constraint remains satisfied
		after any subsequent expurgation of satellite codewords.

		\subsection{Satellite Codeword Expurgation}
		\label{Subsec.SatelliteCodewordExpurgation}
		
		We next expurgate the generated satellite codewords to obtain
		a pairwise Hamming-distance property. Specifically, for
		some fixed $\epsilon_X>0$, define the retained satellite
		codeword
		\begin{equation}
			\mathbf C_{i_1,i_2}
			=
			\begin{cases}
				\mathbf X_{i_1,i_2},
				&\text{if }
				d_H\bigl(
				\mathbf X_{i_1,i_2},
				\mathbf X_{i_1',i_2'}
				\bigr)>n\epsilon_X,\\
				&\quad\forall
				(i_1',i_2')\in
				\bigl(
				\M_n^{(1)} \times
				\bar{\mathcal M}_n^{(2)}
				\bigr)
				\setminus\{(i_1,i_2)\},\\[1ex]
				\emptyset,&\text{otherwise}.
			\end{cases}
			\label{Eq.SatelliteCodewordExpurgation}
		\end{equation}
		
		Accordingly, define the retained satellite index set for each
		retained cloud center $i_2\in\bar{\mathcal M}_n^{(2)}$ as
		\begin{equation}
			\bar{\M}_n^{(1)}(i_2)
			\triangleq
			\left\{
			i_1 \in \M_n^{(1)}:
			\mathbf C_{i_1,i_2}\neq\emptyset
			\right\}.
			\label{Eq.RetainedSatelliteIndexSet}
		\end{equation}
		The resulting retained joint index-pair set is
		\begin{equation}
			\begin{aligned}
				\bar{\M}_n
				&\triangleq
				\bigcup_{i_2\in\bar{\mathcal M}_n^{(2)}}
				\left(
				\bar{\mathcal M}_n^{(1)}(i_2)
				\times\{i_2\}
				\right) = \left\{
				(i_1,i_2) \in \M_n^{(1)} \times \bar{\M}_n^{(2)} :
				\mathbf C(i_1,i_2)\neq\emptyset
				\right\}.
			\end{aligned}
			\label{Eq.RetainedIndexPairSet}
		\end{equation}

		By construction, any two distinct retained satellite
		codewords satisfy
		\begin{equation}
			d_H\bigl(
			\mathbf C(i_1,i_2),
			\mathbf C(i_1',i_2')
			\bigr)>n\epsilon_X
		\end{equation}
		for all distinct
		$(i_1,i_2),(i_1',i_2') \in\bar{\M}_n$.
		
		Thus, every retained satellite codeword is separated in
		Hamming distance from all other retained satellite codewords,
		irrespective of whether the corresponding message pairs
		share one or neither of their message indices.
		
		Since satellite-codeword expurgation only removes codewords
		without modifying their symbols, every retained satellite
		codeword continues to have empirical distribution
		$Q_X^{(n)}$ and therefore satisfies the per-codeword input-cost constraint in
		\eqref{Eq:MaximalCodewordCost}.

		\begin{lemma}[Volume of a Hamming Sphere]
			\label{Lem.Hamming_Sphere_Volume}
			Let $\mathbbmss A$ be a finite alphabet with $|\mathbbmss A|\ge 2$, and let
			$0<\epsilon\le 1/2$. For every $n\in\mathbb N$ and every $\mathbf a\in\mathbbmss A^n$,
			the Hamming sphere $\mathbb S_\epsilon(\mathbf a)$ of radius $n\epsilon$ satisfies
			\begin{equation}
				\bigl|\mathbb S_\epsilon(\mathbf a)\bigr|
				\;\le\;
				\sum_{k=0}^{\lfloor n\epsilon\rfloor}\binom{n}{k}\bigl(|\mathbbmss A|-1\bigr)^{k}
				\;\le\;
				2^{\,n\,\theta_{\mathbbmss A}(\epsilon)},
				\label{eq:hamming-sphere-volume}
			\end{equation}
			where
			\begin{equation}
				\theta_{\mathbbmss A}(\epsilon)\triangleq h_2(\epsilon)+\epsilon\log|\mathbbmss A|,
				\qquad
				h_2(\epsilon)\triangleq-\epsilon\log\epsilon-(1-\epsilon)\log(1-\epsilon).
			\end{equation}
			In particular, $\theta_{\mathbbmss A}(\epsilon)\to0$ as $\epsilon\downarrow0$, and the bound
			does not depend on the center $\mathbf a$.
		\end{lemma}
		
		\begin{proof}
			A sequence $\mathbf x\in\mathbbmss A^n$ with $d_H(\mathbf x,\mathbf a)=k$ is determined by the set
			of $k$ positions in which it differs from $\mathbf a$, and by one of the $|\mathbbmss A|-1$
			symbols different from the corresponding entry of $\mathbf a$ in each of those positions.
			Hence there are exactly $\binom{n}{k}(|\mathbbmss A|-1)^k$ such sequences. Every
			$\mathbf x\in\mathbb S_\epsilon(\mathbf a)$ has $d_H(\mathbf x,\mathbf a)<n\epsilon$, so
			$k\le\lfloor n\epsilon\rfloor$, which gives the first inequality in
			\eqref{eq:hamming-sphere-volume}.
			
			For the second inequality, since $k\le n\epsilon$ and $|\mathbbmss A|-1\le|\mathbbmss A|$,
			\begin{equation}
				\bigl(|\mathbbmss A|-1\bigr)^k\le|\mathbbmss A|^{n\epsilon}=2^{n\epsilon\log|\mathbbmss A|}.
			\end{equation}
			Moreover, for $\epsilon\le1/2$,
			\begin{align}
				1=\bigl(\epsilon+(1-\epsilon)\bigr)^n
				&\ge\sum_{k=0}^{\lfloor n\epsilon\rfloor}\binom nk\epsilon^k(1-\epsilon)^{n-k}\nonumber\\
				&=(1-\epsilon)^n\sum_{k=0}^{\lfloor n\epsilon\rfloor}\binom nk\Bigl(\frac{\epsilon}{1-\epsilon}\Bigr)^k\nonumber\\
				&\ge(1-\epsilon)^n\Bigl(\frac{\epsilon}{1-\epsilon}\Bigr)^{n\epsilon}\sum_{k=0}^{\lfloor n\epsilon\rfloor}\binom nk\nonumber\\
				&=2^{-nh_2(\epsilon)}\sum_{k=0}^{\lfloor n\epsilon\rfloor}\binom nk,
			\end{align}
			where the second inequality uses $\epsilon/(1-\epsilon)\le1$ and $k\le n\epsilon$. Therefore
			$\sum_{k=0}^{\lfloor n\epsilon\rfloor}\binom nk\le2^{nh_2(\epsilon)}$. Combining the two
			bounds yields
			\begin{equation}
				\sum_{k=0}^{\lfloor n\epsilon\rfloor}\binom{n}{k}(|\mathbbmss A|-1)^k
				\le2^{n\epsilon\log|\mathbbmss A|}\,2^{nh_2(\epsilon)}
				=2^{n\theta_{\mathbbmss A}(\epsilon)}.
			\end{equation}
			Finally, $h_2(\epsilon)\to0$ as $\epsilon\downarrow0$, which gives
			$\theta_{\mathbbmss A}(\epsilon)\to0$.
		\end{proof}

		\subsection{Preliminaries: Hamming-Sphere and Type-Class Bounds}
		\label{Subsec:PreliminariesExpurgation}
		
		For a finite alphabet $\mathcal A$, define
		\begin{equation}
			\theta_{\mathcal A}(\epsilon)
			\triangleq
			H_2(\epsilon)+\epsilon\log|\mathcal A|,
			\label{Eq:ThetaDefinition}
		\end{equation}
		where $H_2(\cdot)$ denotes the binary entropy function.
		
		For sufficiently small $\epsilon>0$, the cardinality of a
		Hamming sphere satisfies
		\begin{equation}
			|\mathcal S_\epsilon(\mathbf a)|
			\leq
			2^{n\theta_{\mathcal A}(\epsilon)},
			\qquad
			\mathbf a\in\mathcal A^n.
			\label{Eq:HammingSphereBound}
		\end{equation}
		
		In the following, we use the standard type-class bounds
		\begin{align}
			|\mathbbmss T(Q_U^{(n)})|
			&\geq
			(n+1)^{-|\mathbbmss U|}
			2^{nH(Q_U^{(n)})},
			\label{Eq:TypeClassCloudBound}
			\\
			|\mathbbmss T(Q_X^{(n)})|
			&\geq
			(n+1)^{-|\mathbbmss X|}
			2^{nH(Q_X^{(n)})},
			\label{Eq:TypeClassMarginalBound}
			\\
			|\mathbbmss T(Q_{X|U}^{(n)}|\mathbf u)|
			&\geq
			(n+1)^{-|\mathbbmss U||\mathbbmss X|}
			2^{nH_{Q^{(n)}}(X|U)},
			\label{Eq:ConditionalTypeClassBound}
		\end{align}
		for every
		$\mathbf u\in\mathbbmss T(Q_U^{(n)})$.
		
		Since
		\begin{equation}
			Q_{UX}^{(n)}\longrightarrow P_{UX},
		\end{equation}
		the continuity of entropy yields
		\begin{align}
			H(Q_U^{(n)})&\longrightarrow H(U),
			\label{Eq:EntropyConvergenceU}\\
			H(Q_X^{(n)})&\longrightarrow H(X),
			\label{Eq:EntropyConvergenceX}\\
			H_{Q^{(n)}}(X|U)&\longrightarrow H(X|U).
			\label{Eq:EntropyConvergenceXgivenU}
		\end{align}

		\begin{lemma}[Dependent Chernoff Bound]
			\label{Lem.Dep_Cher_Bound}
			Let $A_1,\ldots,A_K$ be discrete random variables defined on a
			common probability space, and write $A^{i-1}\triangleq(A_1,\ldots,A_{i-1}),$ with $A^0$ interpreted as a constant RV. For $\alpha>0$, define
			\[
			M_i(\alpha)\triangleq
			\max_{a^{i-1}:\,\Pr(A^{i-1}=a^{i-1})>0}
			\mathbb{E}\!\left[
			e^{\alpha A_i}\mid A^{i-1}=a^{i-1}
			\right].
			\]
			If $M_i(\alpha)<\infty$ for every $i=1,\ldots,K$, then, for
			any $c\in\mathbb{R}$,
			\begin{equation}
				\label{eq:ahlswede_exponential}
				\Pr\left(
				\frac{1}{K}\sum_{i=1}^{K}A_i\geq c
				\right)
				\leq
				e^{-\alpha cK}
				\prod_{i=1}^{K}M_i(\alpha).
			\end{equation}
			In particular, choosing $\alpha=\ln 2$ yields
			\begin{equation}
				\label{eq:ahlswede_base2}
				\Pr\left(
				\frac{1}{K}\sum_{i=1}^{K}A_i\geq c
				\right)
				\leq
				2^{-cK}
				\prod_{i=1}^{K}
				\max_{a^{i-1}}
				\mathbb{E}\!\left[
				2^{A_i}\mid A^{i-1}=a^{i-1}
				\right],
			\end{equation}
			where the maximum is taken over histories of positive probability.
		\end{lemma}

		\begin{proof}
			The proof is provided in Appendix \ref{App.Dep_Cher_Bound}.
		\end{proof}


		\subsection{Analysis of Cloud Expurgation}
		\label{Subsec:CloudExpurgationProof}
		
		Define the indicator of a discarded cloud center as
		\begin{equation}
			\widehat V_{i_2}
			\triangleq
			\mathbbm 1\{\mathbf V_{i_2}=\emptyset\},
			\qquad i_2\in\mathcal M_n^{(2)}.
			\label{Eq:CloudDiscardIndicator}
		\end{equation}
		Thus, the total number of discarded cloud centers is
		$\sum_{i_2=1}^{M_n^{(2)}}\widehat V_{i_2}$.
		
		Following the argument of \eqref{Eq:CloudIndicatorA}--\eqref{Eq:CloudIndicatorB}, define
		\begin{align}
			A_{i_2}
			&\triangleq
			\mathbbm 1\left\{
			\mathbf U_{i_2}
			\in
			\bigcup_{j_2<i_2}
			\mathcal S_{\epsilon_U}(\mathbf U_{j_2})
			\right\},
			\label{Eq:CloudIndicatorA}\\
			B_{i_2}
			&\triangleq
			\mathbbm 1\left\{
			\mathbf U_{i_2}
			\in
			\bigcup_{j_2>i_2}
			\mathcal S_{\epsilon_U}(\mathbf U_{j_2})
			\right\}.
			\label{Eq:CloudIndicatorB}
		\end{align}
		Since a cloud center is discarded only if it is within distance
		$n\epsilon_U$ of at least one other generated cloud center,
		\begin{equation}
			\widehat V_{i_2}\leq A_{i_2}+B_{i_2}.
		\end{equation}
		Consequently,
		\begin{align}
			\Pr\left\{
			\sum_{i_2=1}^{M_n^{(2)}}\widehat V_{i_2}
			>
			\frac{M_n^{(2)}}{2}
			\right\}
			\leq
			\Pr\left\{
			\sum_{i_2=1}^{M_n^{(2)}}A_{i_2}
			\geq\frac{M_n^{(2)}}{4}
			\right\}
			+
			\Pr\left\{
			\sum_{i_2=1}^{M_n^{(2)}}B_{i_2}
			\geq\frac{M_n^{(2)}}{4}
			\right\}.
			\label{Eq:CloudDiscardProbability}
		\end{align}
		By symmetry of the independently generated cloud centers, the two
		probabilities on the right-hand side are equal.
		
		We first bound the probability involving $A_{i_2}$. Condition on an
		arbitrary realization of the preceding cloud centers,
		\begin{equation}
			\mathbf U^{i_2-1}
			=
			\mathbf u^{i_2-1}.
		\end{equation}
		Since $\mathbf U_{i_2}$ is independent of these preceding cloud
		centers and is uniformly distributed over
		$\mathbbmss T(Q_U^{(n)})$, the union bound gives
		\begin{align}
			\Pr\left(
			A_{i_2}=1
			\mid
			\mathbf U^{i_2-1}=\mathbf u^{i_2-1}
			\right)
			\leq
			\frac{
				M_n^{(2)}\,2^{n\theta_{\mathbbmss U}(\epsilon_U)}
			}{
				|\mathbbmss T(Q_U^{(n)})|
			}.
			\label{Eq:CloudConditionalProbability}
		\end{align}
		Using the type-class lower bound in \eqref{Eq:TypeClassCloudBound}
		and $M_n^{(2)}\leq 2^{nR_2}$, we obtain
		\begin{align}
			\Pr\left(
			A_{i_2}=1
			\mid
			\mathbf U^{i_2-1}=\mathbf u^{i_2-1}
			\right)
			\leq
			(n+1)^{|\mathbbmss U|}
			2^{-n\left[
				H(Q_U^{(n)})-R_2-\theta_{\mathbbmss U}(\epsilon_U)
				\right]}.
			\label{Eq:CloudConditionalProbabilityBound}
		\end{align}
		
		Choose $\epsilon_U>0$ sufficiently small so that
		\begin{equation}
			R_2
			<
			H(U)-3\theta_{\mathbbmss U}(\epsilon_U).
			\label{Eq:CloudRateCondition}
		\end{equation}
		Since $Q_U^{(n)}\to P_U$, we have
		$H(Q_U^{(n)})\to H(U)$. Hence, for all sufficiently large $n$,
		\begin{equation}
			\Pr\left(
			A_{i_2}=1
			\mid
			\mathbf U^{i_2-1}=\mathbf u^{i_2-1}
			\right)
			\leq
			2^{-n\theta_{\mathbbmss U}(\epsilon_U)},
			\label{Eq:CloudConditionalProbabilityFinal}
		\end{equation}
		uniformly over all realizations
		$\mathbf u^{i_2-1}$.
		
		We now apply Lemma~\ref{Lem.Dep_Cher_Bound} with
		\begin{equation}
			K=M_n^{(2)},\qquad
			\alpha=\ln 2,\qquad
			c=\frac14.
		\end{equation}
		For every $i_2$, the corresponding conditional moment is bounded
		as follows:
		\begin{align}
			\max_{\mathbf u^{i_2-1}}
			\mathbb E\left[
			2^{A_{i_2}}
			\mid
			\mathbf U^{i_2-1}=\mathbf u^{i_2-1}
			\right]
			=
			1+
			\max_{\mathbf u^{i_2-1}}
			\Pr\left(
			A_{i_2}=1
			\mid
			\mathbf U^{i_2-1}=\mathbf u^{i_2-1}
			\right)
			\leq
			1+2^{-n\theta_{\mathbbmss U}(\epsilon_U)}.
			\label{Eq:CloudConditionalMoment}
		\end{align}
		It follows from the dependent Chernoff bound that
		\begin{align}
			\Pr\left\{
			\sum_{i_2=1}^{M_n^{(2)}}A_{i_2}
			\geq\frac{M_n^{(2)}}4
			\right\}
			\leq
			2^{-\frac14 M_n^{(2)}}
			\left(
			1+2^{-n\theta_{\mathbbmss U}(\epsilon_U)}
			\right)^{M_n^{(2)}}
			=
			\left[
			2^{-\frac14}
			\left(
			1+2^{-n\theta_{\mathbbmss U}(\epsilon_U)}
			\right)
			\right]^{M_n^{(2)}}.
			\label{Eq:CloudChernoffResult}
		\end{align}
		For sufficiently large $n$, there exists a constant
		$\alpha_U>0$ such that
		\begin{equation}
			2^{-\frac14}
			\left(
			1+2^{-n\theta_{\mathbbmss U}(\epsilon_U)}
			\right)
			\leq 2^{-\alpha_U}.
		\end{equation}
		Combining this bound with \eqref{Eq:CloudDiscardProbability}
		and the symmetry of the two collision terms yields
		\begin{equation}
			\Pr\left\{
			|\bar{\mathcal M}_n^{(2)}|
			<
			\frac{M_n^{(2)}}{2}
			\right\}
			\leq
			2^{1-\alpha_U M_n^{(2)}}.
			\label{Eq:CloudExpurgationFinal}
		\end{equation}
		
		Therefore, whenever $R_2>0$, the probability that fewer than half
		of the generated cloud centers are retained converges to zero
		double exponentially in $n$. In particular, the cloud-center
		expurgation succeeds with high probability provided that
		\begin{equation}
			R_2<H(U).
			\label{Eq:CloudRateFinal}
		\end{equation}

		\subsection{Analysis of Satellite Expurgation}
		\label{Subsec:ConditionalSatelliteExpurgationProof}

		Fix a retained cloud index $i_2\in\bar{\mathcal M}_n^{(2)}$.
		Define the indicator of a discarded satellite codeword as
		\begin{equation}
			\widehat X_{i_1,i_2}
			\triangleq
			\mathbbm 1\{\mathbf X_{i_1,i_2}
			\text{ is discarded}\}.
			\label{Eq:SatelliteDiscardIndicator}
		\end{equation}
		The number of discarded satellite codewords in cloud $i_2$ is
		$\sum_{i_1=1}^{M_n^{(1)}}\widehat X_{i_1,i_2}$.
		
		As in the cloud-center expurgation analysis, introduce the
		indicators
		\begin{align}
			A_{i_1,i_2}^{\mathrm{in}}
			&\triangleq
			\mathbbm 1\left\{
			\mathbf X_{i_1,i_2}
			\in
			\bigcup_{j_1<i_1}
			\mathcal S_{\epsilon_X}(\mathbf X_{j_1,i_2})
			\right\},
			\label{Eq:SatelliteWithinIndicatorA}\\
			B_{i_1,i_2}^{\mathrm{in}}
			&\triangleq
			\mathbbm 1\left\{
			\mathbf X_{i_1,i_2}
			\in
			\bigcup_{j_1>i_1}
			\mathcal S_{\epsilon_X}(\mathbf X_{j_1,i_2})
			\right\}.
			\label{Eq:SatelliteWithinIndicatorB}
		\end{align}
		Then
		\begin{equation}
			\widehat X_{i_1,i_2}
			\leq
			A_{i_1,i_2}^{\mathrm{in}}
			+
			B_{i_1,i_2}^{\mathrm{in}}.
		\end{equation}
		It follows that
		\begin{align}
			\Pr\left\{
			\sum_{i_1=1}^{M_n^{(1)}}\widehat X_{i_1,i_2}
			>
			\frac{M_n^{(1)}}2
			\;\middle|\;
			\mathbf V_{i_2}
			\right\}
			\leq
			\Pr\left\{
			\sum_{i_1=1}^{M_n^{(1)}}A_{i_1,i_2}^{\mathrm{in}}
			\geq\frac{M_n^{(1)}}4
			\;\middle|\;
			\mathbf V_{i_2}
			\right\}
			+
			\Pr\left\{
			\sum_{i_1=1}^{M_n^{(1)}}B_{i_1,i_2}^{\mathrm{in}}
			\geq\frac{M_n^{(1)}}4
			\;\middle|\;
			\mathbf V_{i_2}
			\right\}.
			\label{Eq:SatelliteWithinDiscardProbability}
		\end{align}
		By symmetry of the independently generated satellite codewords
		within a fixed cloud, the two probabilities on the right-hand
		side are equal.
		
		We first bound the probability involving
		$A_{i_1,i_2}^{\mathrm{in}}$. Condition on the cloud center
		$\mathbf V_{i_2}=\mathbf v_{i_2}$ and an arbitrary realization
		of the preceding satellite codewords,
		\begin{equation}
			\mathbf X_{i_2}^{i_1-1}
			=
			\mathbf x_{i_2}^{i_1-1}.
		\end{equation}
		Since the satellite codewords are conditionally independent and
		uniformly distributed over
		$\mathbbmss T(Q_{X|U}^{(n)}\mid\mathbf v_{i_2})$, the union bound
		gives
		\begin{align}
			\Pr\left(
			A_{i_1,i_2}^{\mathrm{in}}=1
			\mid
			\mathbf V_{i_2}=\mathbf v_{i_2},
			\mathbf X_{i_2}^{i_1-1}
			=\mathbf x_{i_2}^{i_1-1}
			\right)
			\leq
			\frac{
				M_n^{(1)}\,2^{n\theta_{\mathbbmss X}(\epsilon_X)}}{
				\left|
				\mathbbmss T(Q_{X|U}^{(n)}\mid\mathbf v_{i_2})
				\right|
			}.
			\label{Eq:SatelliteWithinConditionalProbability}
		\end{align}
		Applying the conditional type-class lower bound in
		\eqref{Eq:ConditionalTypeClassBound}, we obtain
		\begin{align}
			\Pr\left(
			A_{i_1,i_2}^{\mathrm{in}}=1
			\mid
			\mathbf V_{i_2}=\mathbf v_{i_2},
			\mathbf X_{i_2}^{i_1-1}
			=\mathbf x_{i_2}^{i_1-1}
			\right)
			\leq
			(n+1)^{|\mathbbmss U||\mathbbmss X|}
			2^{-n\left[
				H_{Q^{(n)}}(X|U)
				-R_1-\theta_{\mathbbmss X}(\epsilon_X)
				\right]}.
			\label{Eq:SatelliteWithinConditionalProbabilityBound}
		\end{align}
		
		Choose $\epsilon_X>0$ sufficiently small such that
		\begin{equation}
			R_1
			<
			H(X|U)-3\theta_{\mathbbmss X}(\epsilon_X).
			\label{Eq:SatelliteConditionalRateCondition}
		\end{equation}
		Since $Q_{UX}^{(n)}\to P_{UX}$, we have
		$H_{Q^{(n)}}(X|U)\to H(X|U)$. Thus, for all sufficiently large
		$n$,
		\begin{equation}
			\Pr\left(
			A_{i_1,i_2}^{\mathrm{in}}=1
			\mid
			\mathbf V_{i_2},
			\mathbf X_{i_2}^{i_1-1}
			\right)
			\leq
			2^{-n\theta_{\mathbbmss X}(\epsilon_X)},
			\label{Eq:SatelliteWithinFinalConditionalBound}
		\end{equation}
		uniformly over the conditioned sequences and the retained cloud
		indices.
		
		We now apply Lemma~\ref{Lem.Dep_Cher_Bound} with
		\begin{equation}
			K=M_n^{(1)},\qquad
			\alpha=\ln 2,\qquad
			c=\frac14.
		\end{equation}
		As a consequence of \eqref{Eq:SatelliteWithinFinalConditionalBound},
		\begin{align}
			\max_{\mathbf v_{i_2},\,\mathbf x_{i_2}^{i_1-1}}
			\mathbb E\left[
			2^{A_{i_1,i_2}^{\mathrm{in}}}
			\mid
			\mathbf V_{i_2}=\mathbf v_{i_2},
			\mathbf X_{i_2}^{i_1-1}
			=\mathbf x_{i_2}^{i_1-1}
			\right]
			\leq
			1+2^{-n\theta_{\mathbbmss X}(\epsilon_X)}.
		\end{align}
		Therefore,
		\begin{align}
			\Pr\left\{
			\sum_{i_1=1}^{M_n^{(1)}}
			A_{i_1,i_2}^{\mathrm{in}}
			\geq\frac{M_n^{(1)}}4
			\;\middle|\;
			\mathbf V_{i_2}
			\right\}
			\leq
			2^{-\frac14 M_n^{(1)}}
			\left(
			1+2^{-n\theta_{\mathbbmss X}(\epsilon_X)}
			\right)^{M_n^{(1)}}
			=
			\left[
			2^{-\frac14}
			\left(
			1+2^{-n\theta_{\mathbbmss X}(\epsilon_X)}
			\right)
			\right]^{M_n^{(1)}}.
			\label{Eq:SatelliteWithinChernoff}
		\end{align}
		
		By symmetry, the same bound holds for the sum of the
		$B_{i_1,i_2}^{\mathrm{in}}$ indicators. Hence, for sufficiently
		large $n$, there exists a constant $\alpha_X>0$ such that
		\begin{equation}
			\Pr\left\{
			\sum_{i_1=1}^{M_n^{(1)}}\widehat X_{i_1,i_2}
			>
			\frac{M_n^{(1)}}2
			\;\middle|\;
			\mathbf V_{i_2}
			\right\}
			\leq
			2^{1-\alpha_X M_n^{(1)}}.
			\label{Eq:SatelliteWithinFailure}
		\end{equation}
		
		Taking the union bound over all retained cloud centers gives
		\begin{align}
			\Pr\left\{
			\exists i_2\in\bar{\mathcal M}_n^{(2)}:
			\sum_{i_1=1}^{M_n^{(1)}}\widehat X_{i_1,i_2}
			>
			\frac{M_n^{(1)}}2
			\right\}
			\leq
			2M_n^{(2)}\,2^{-\alpha_X M_n^{(1)}}.
			\label{Eq:SatelliteWithinAllClouds}
		\end{align}
		For $R_1>0$, the right-hand side converges to zero. Therefore,
		with probability tending to one, every retained cloud center
		has at least $M_n^{(1)}/2$ satellite codewords remaining after
		within-cloud expurgation.
		
		Consequently, the within-cloud satellite packing condition is
		\begin{equation}
			R_1<H(X|U).
			\label{Eq:SatelliteConditionalRateFinal}
		\end{equation}

		\subsection{Global Satellite-Codeword Expurgation}
		\label{Subsec:GlobalSatelliteExpurgationProof}
		
		We now consider collisions between satellite codewords
		belonging to different clouds.
		
		For each satellite codeword, define
		\begin{equation}
			\begin{aligned}
				A_{i_1,i_2}^{\mathrm{out}}
				=
				\mathbbm 1
				\bigg\{
				\mathbf X_{i_1,i_2}
				\in
				\bigcup_{\substack{j_2=1\\j_2\neq i_2}}^{M_n^{(2)}}
				\bigcup_{j_1=1}^{M_n^{(1)}}
				\mathcal S_{\epsilon_X}(\mathbf X_{j_1,j_2})
				\bigg\}.
			\end{aligned}
			\label{Eq:SatelliteAcrossCloudIndicator}
		\end{equation}
		
		Define the fraction of satellite codewords in cloud $i_2$
		that have a collision with another cloud:
		\begin{equation}
			D_{i_2}
			=
			\frac{1}{M_n^{(1)}}
			\sum_{i_1=1}^{M_n^{(1)}}
			A_{i_1,i_2}^{\mathrm{out}}.
			\label{Eq:SatelliteAcrossCloudFraction}
		\end{equation}
		
		Consider two distinct cloud indices $i_2\neq j_2$.
		The corresponding satellite codewords are independent,
		and each has the uniform marginal distribution. Therefore,
		\begin{align}
			\Pr\left\{
			d_H(\mathbf X_{i_1,i_2},
			\mathbf X_{j_1,j_2})
			\leq n\epsilon_X
			\right\}
			\leq
			\frac{
				2^{n\theta_{\mathbbmss X}(\epsilon_X)}
			}{
				|\mathbbmss T(Q_X^{(n)})|
			}
			\leq
			(n+1)^{|\mathbbmss X|}
			2^{-n[
				H(Q_X^{(n)})
				-\theta_{\mathbbmss X}(\epsilon_X)
				]}.
			\label{Eq:SatelliteAcrossCloudPairProbability}
		\end{align}
		
		Applying the union bound in
		\eqref{Eq:SatelliteAcrossCloudIndicator}, we obtain
		\begin{align}
			\mathbb E[
			A_{i_1,i_2}^{\mathrm{out}}
			]
			\leq
			M_n^{(1)}M_n^{(2)}
			(n+1)^{|\mathbbmss X|}
			2^{-n[
				H(Q_X^{(n)})
				-\theta_{\mathbbmss X}(\epsilon_X)
				]}.
			\label{Eq:SatelliteAcrossCloudExpectedIndicator}
		\end{align}
		
		Choose $\epsilon_X>0$ sufficiently small such that
		\begin{equation}
			R_1+R_2
			<
			H(X)-3\theta_{\mathbbmss X}(\epsilon_X).
			\label{Eq:GlobalSatelliteRateCondition}
		\end{equation}
		
		By entropy convergence, the right-hand side
		of \eqref{Eq:SatelliteAcrossCloudExpectedIndicator}
		converges to zero exponentially.
		
		In particular, there exists a sequence $p_n\to0$
		such that, uniformly over all $i_2$,
		\begin{equation}
			\mathbb E[D_{i_2}]
			\leq p_n.
			\label{Eq:SatelliteAcrossCloudExpectedFraction}
		\end{equation}
		
		Using Markov's inequality,
		\begin{equation}
			\begin{aligned}
				\Pr\left\{
				D_{i_2}>\frac14
				\right\}
				\leq
				4\mathbb E[D_{i_2}]
				\leq 4p_n.
			\end{aligned}
			\label{Eq:SatelliteAcrossCloudMarkov}
		\end{equation}
		
		Define the number of clouds with an excessive fraction
		of inter-cloud collisions as
		\begin{equation}
			B_n
			=
			\sum_{i_2=1}^{M_n^{(2)}}
			\mathbbm 1
			\left\{
			D_{i_2}>\frac14
			\right\}.
		\end{equation}
		
		By linearity of expectation,
		\begin{equation}
			\mathbb E[B_n]
			\leq 4M_n^{(2)}p_n.
		\end{equation}
		
		Another application of Markov's inequality gives
		\begin{align}
			\Pr\left\{
			B_n>\frac{M_n^{(2)}}4
			\right\}
			\leq
			\frac{4\mathbb E[B_n]}{M_n^{(2)}}
			\leq16p_n
			\longrightarrow0.
			\label{Eq:GlobalBadCloudProbability}
		\end{align}
		Hence, with probability tending to one, at least $3M_n^{(2)}/4$
		clouds satisfy
		\begin{equation}
			D_{i_2}\leq\frac14.
			\label{Eq:GlobalGoodCloudCondition}
		\end{equation}
		For every such cloud, at least $3M_n^{(1)}/4$
		satellite codewords have no collision with satellites
		belonging to other clouds.

		\subsection{Analysis of Within-Cloud and Inter-Cloud Collisions}
		
		The global satellite expurgation requires every pair of distinct retained satellite codewords to have Hamming distance greater than \(n\epsilon_X\), regardless of whether they belong to the same or different clouds. Thus, we must control two types of collisions: \emph{within-cloud collisions}, where \(i_2=i_2'\) and \(i_1\neq i_1'\), and \emph{inter-cloud collisions}, where \(i_2\neq i_2'\).
		
		These two cases require separate analysis because satellite codewords are generated conditionally on their respective cloud centers. While satellites within the same cloud are independently generated according to a common conditional type class, satellites from different clouds are generated according to conditional type classes associated with different centers. Consequently, separation between cloud centers alone does not guarantee separation between their satellites.
		
		We therefore analyze the expurgation in two steps. First, we bound within-cloud collisions to show that each cloud retains a sufficiently large fraction of its satellites with high probability. Second, we bound inter-cloud collisions to ensure that they do not cause a significant loss across the entire codebook. Together, these bounds establish that the global expurgation retains sufficiently many satellite codewords while guaranteeing the required pairwise Hamming-distance separation.


		\subsection{Simultaneous Cloud and Satellite Expurgation}
		\label{Subsec:SimultaneousExpurgation}
		
		We now combine the preceding results. Consider the following three events.
		\begin{itemize}
			\item At least $M_n^{(2)}/2$ cloud centers survive the cloud-center
			expurgation, cf.~\eqref{Eq:CloudExpurgationFinal}.
			\item Every cloud retains at least $M_n^{(1)}/2$ satellite codewords
			after the within-cloud expurgation,
			cf.~\eqref{Eq:SatelliteWithinAllClouds}.
			\item At least $3M_n^{(2)}/4$ clouds satisfy the global inter-cloud
			collision condition, cf.~\eqref{Eq:GlobalBadCloudProbability}.
		\end{itemize}
		Each event occurs with probability tending to one. Hence, by the union
		bound, all three occur simultaneously with probability tending to one.
		In particular, for all sufficiently large $n$, there exists a codebook
		realization satisfying all three properties.
		
		Fix such a realization and let $\bar{\M}_n^{(2)}$ be the set of cloud
		indices that both survive the cloud-center expurgation and satisfy the
		global inter-cloud collision condition. Then
		\begin{equation}
			\bigl|\bar{\M}_n^{(2)}\bigr|
			\geq
			\frac{M_n^{(2)}}{2}+\frac{3M_n^{(2)}}{4}-M_n^{(2)}
			=
			\frac{M_n^{(2)}}{4}.
			\label{Eq:FinalCloudCardinality}
		\end{equation}
		For each $i_2\in\bar{\M}_n^{(2)}$, let $\bar{\M}_n^{(1)}(i_2)$ be the set
		of satellite indices that survive the within-cloud expurgation and have no
		inter-cloud collision. At least $M_n^{(1)}/2$ satellite codewords survive
		the former, and at most $M_n^{(1)}/4$ are removed due to inter-cloud
		collisions. Therefore,
		\begin{equation}
			\bigl|\bar{\M}_n^{(1)}(i_2)\bigr|
			\geq
			\frac{M_n^{(1)}}{4},
			\qquad \forall\, i_2\in\bar{\M}_n^{(2)}.
			\label{Eq:FinalSatelliteCardinality}
		\end{equation}
		The retained set of message pairs is
		\begin{equation}
			\bar{\M}_n
			\triangleq
			\bigcup_{i_2\in\bar{\M}_n^{(2)}}
			\Bigl(\bar{\M}_n^{(1)}(i_2)\times\{i_2\}\Bigr),
		\end{equation}
		and its cardinality satisfies
		\begin{equation}
			\bigl|\bar{\M}_n\bigr|
			=
			\sum_{i_2\in\bar{\M}_n^{(2)}}
			\bigl|\bar{\M}_n^{(1)}(i_2)\bigr|
			\geq
			\frac{M_n^{(1)}M_n^{(2)}}{16}.
			\label{Eq:FinalTotalCardinality}
		\end{equation}
		
		Since $M_n^{(k)}=\lfloor 2^{nR_k}\rfloor$ for $k\in\{1,2\}$, the constant
		factors do not affect the exponential rates, and we obtain
		\begin{align}
			\liminf_{n\to\infty}\frac1n
			\log\bigl|\bar{\M}_n^{(2)}\bigr|
			&\geq R_2,\\
			\liminf_{n\to\infty}\frac1n
			\log\min_{i_2\in\bar{\M}_n^{(2)}}
			\bigl|\bar{\M}_n^{(1)}(i_2)\bigr|
			&\geq R_1,\\
			\liminf_{n\to\infty}\frac1n
			\log\bigl|\bar{\M}_n\bigr|
			&\geq R_1+R_2.
		\end{align}
		
		Furthermore, by construction,
		\begin{equation}
			d_H(\mathbf V_{i_2},\mathbf V_{i_2'})\geq n\epsilon_U,
			\qquad
			\forall\, i_2\neq i_2'\in\bar{\M}_n^{(2)},
			\label{Eq:FinalCloudDistance}
		\end{equation}
		and
		\begin{equation}
			d_H(\mathbf C_{i_1,i_2},\mathbf C_{i_1',i_2'})\geq n\epsilon_X,
			\qquad
			\forall\,(i_1,i_2)\neq(i_1',i_2')\in\bar{\M}_n.
			\label{Eq:FinalSatelliteDistance}
		\end{equation}
		
		Thus, the hierarchical expurgation achieves the required separation
		without reducing the exponential rates of the cloud and satellite
		codebooks.

		
		\subsection{Derivation of the Achievable Rate Region}
		\label{Subsec:FinalRateRegion}
		
		The cloud-center expurgation requires
		\begin{equation}
			R_2
			<
			H(U)-3\theta_{\mathbbmss U}(\epsilon_U).
			\label{Eq:FiniteCloudRate}
		\end{equation}
		
		The conditional satellite expurgation requires
		\begin{equation}
			R_1
			<
			H(X|U)-3\theta_{\mathbbmss X}(\epsilon_X).
			\label{Eq:FiniteConditionalSatelliteRate}
		\end{equation}
		
		Finally, the global satellite expurgation requires
		\begin{equation}
			R_1+R_2
			<
			H(X)-3\theta_{\mathbbmss X}(\epsilon_X).
			\label{Eq:FiniteGlobalSatelliteRate}
		\end{equation}
		
		Since
		\begin{equation}
			\lim_{\epsilon\to0}
			\theta_{\mathcal A}(\epsilon)=0
		\end{equation}
		for every finite alphabet $\mathcal A$, we may choose
		$\epsilon_U$ and $\epsilon_X$ sufficiently small.
		
		Therefore, the resulting achievable rate region is
		\begin{equation}
				\mathcal R(P_{UX})
				=
				\left\{
				(R_1,R_2):
				\begin{array}{l}
					R_1<H(X|U),\\
					R_2<H(U),\\
					R_1+R_2<H(X)
				\end{array}
				\right\}.
			\label{Eq:FinalAchievableRateRegion}
		\end{equation}
		
		The corresponding union over all joint distributions
		satisfying the strict expected-cost constraint is
		\begin{equation}
				\mathcal R
				=
				\bigcup_{\substack{
						P_{UX}:\\
						\mathbb E[\Phi(X)]<\Gamma
				}}
				\mathcal R(P_{UX}).
			\label{Eq:UnionAchievableRateRegion}
		\end{equation}
		
		This completes the hierarchical codebook
		cardinality and expurgation analysis.

		\subsection{Encoding}
		
		After expurgation, retain for every $i_2\in\bar{\M}_n^{(2)}$ exactly
		$\bar M_n^{(1)}$ indices from $\bar{\M}_n^{(1)}(i_2)$, where
		\[
		\bar M_n^{(1)}\leq
		\min_{i_2\in\bar{\M}_n^{(2)}}\bigl|\bar{\M}_n^{(1)}(i_2)\bigr|,
		\]
		and let $\bar M_n^{(2)}\triangleq|\bar{\M}_n^{(2)}|$. Relabel the
		retained indices and define the encoder
		\[
		f_n:[\![\bar M_n^{(1)}]\!]\times[\![\bar M_n^{(2)}]\!]
		\longrightarrow\mathbbmss X^n,
		\qquad
		f_n(i_1,i_2)\triangleq\mathbf c_{i_1,i_2}.
		\]
		To send $(i_1,i_2)$, the transmitter inputs $\mathbf c_{i_1,i_2}$ to the
		broadcast channel. By construction,
		$\boldsymbol{\mathrm{\Phi}}(\mathbf c_{i_1,i_2})\leq\Gamma$.

		\subsection{Decoding}
		\label{Subsec.CodeDecoding}
		
		Since identification replaces message recovery by binary hypothesis tests
		(Section~\ref{subsec:Decoding} of the system model), the decoders are
		\emph{per-candidate joint-typicality tests}. Their acceptance regions are
		allowed to overlap, and no uniqueness requirement is imposed. This differs
		from decoding in transmission over broadcast channels, where a receiver
		may, for instance, decode successively (cloud first, then satellite) or
		employ \emph{simultaneous nonunique decoding}~\cite[Ch.~6]{GK12}. In the
		latter, the receiver searches for a unique message $m_1$ such that
		$(u^n(m_2),x^n(m_1,m_2),y^n)$ is typical for \emph{some} $m_2$, without
		requiring $m_2$ to be recovered. Our decoders need no such search. At
		receiver~1, the candidate pair $(j_1,j_2)$ specifies both the cloud center
		and the satellite codeword. At receiver~2, the candidate $j_2$ is tested
		through its cloud center alone, and the satellite codewords are not
		examined.

		Fix a typicality tolerance $\epsilon>0$, independent of $n$ and
		sufficiently small.
		
		\paragraph{Receiver~2 (weak).}
		For each candidate $j_2\in\bar{\M}_n^{(2)}$, receiver~2 tests only the
		cloud center:
		\begin{equation}
			\mathbbmss D_{j_2}^{(2)}
			\triangleq
			\bigl\{\fy_2\in\mathbbmss Y_2^n:
			(\fv_{j_2},\fy_2)\in\mathbbmss T_\epsilon(P_{UY_2})\bigr\}.
			\label{Eq.DecoderRegion2}
		\end{equation}
		The satellite codewords are not tested. Their effect is captured in the
		decoding rule by the effective channel
		\begin{equation}
			W^*_{Y_2|U}(y_2|u)
			\triangleq
			\sum_{x\in\mathbbmss X}P_{X|U}(x|u)W_{Y_2|X}(y_2|x),
		\end{equation}
		whereas all error probabilities are evaluated under the actual channel
		$W_{Y_2|X}$.
		
		\paragraph{Receiver~1 (strong).}
		For each candidate pair $(j_1,j_2)\in\bar{\M}_n$, receiver~1 tests the
		cloud center, the satellite codeword, and the channel output jointly:
		\begin{equation}
			\mathbbmss D_{j_1,j_2}^{(1)}
			\triangleq
			\bigl\{\fy_1\in\mathbbmss Y_1^n:
			(\fv_{j_2},\mathbf c_{j_1,j_2},\fy_1)
			\in\mathbbmss T_\epsilon(P_{UXY_1})\bigr\}.
			\label{Eq.DecoderRegion1}
		\end{equation}
		Unlike successive decoding, receiver~1 does not first decide on a cloud
		index and then search within that cloud. The cloud index enters only as
		part of the candidate pair. Moreover, since $U-X-Y_1$ forms a Markov
		chain, the output depends on the cloud center only through the
		transmitted satellite codeword.
		
		\paragraph{Reduction to conditional typicality.}
		Assume that $Q_{UX}^{(n)}(u,x)=0$ whenever $P_{UX}(u,x)=0$. Since the
		codewords have constant composition and $Q_{UX}^{(n)}\to P_{UX}$, for
		every $\delta>0$ we can choose $\epsilon>0$ small enough such that, for
		all sufficiently large $n$,
		\begin{align}
			\mathbbmss D_{j_2}^{(2)}
			&\subseteq
			\mathbbmss T_\delta(W^*_{Y_2|U}\mid\fv_{j_2}),
			\label{Eq.Inclusion2}\\
			\mathbbmss D_{j_1,j_2}^{(1)}
			&\subseteq
			\mathbbmss T_\delta(W_{Y_1|X}\mid\mathbf c_{j_1,j_2}).
			\label{Eq.Inclusion1}
		\end{align}
		The second inclusion follows by summing the joint type over $u$. Hence,
		the overlap of two acceptance regions can be controlled through the
		overlap of the corresponding conditional typical sets.
		
		\paragraph{Type-II events at receiver~1.}
		For a transmitted pair $(i_1,i_2)$ and a candidate
		$(j_1,j_2)\neq(i_1,i_2)$, two cases arise:
		\begin{itemize}
			\item \emph{Same cloud} ($j_2=i_2$, $j_1\neq i_1$): the two
			satellite codewords share a cloud center.
			\item \emph{Different cloud} ($j_2\neq i_2$): the two satellite
			codewords belong to distinct cloud centers.
		\end{itemize}
		In both cases, the satellite expurgation
		\eqref{Eq.SatelliteCodewordExpurgation} guarantees that
		\begin{equation}
			d_H(\mathbf c_{i_1,i_2},\mathbf c_{j_1,j_2})>n\epsilon_X.
		\end{equation}
		Furthermore, by \eqref{Eq.Inclusion1}, acceptance of $(j_1,j_2)$ implies
		that $\fy_1$ is conditionally typical given $\mathbf c_{j_1,j_2}$. Both
		cases can therefore be handled by
		Lemma~\ref{Lem.Inter_Con_Typical}.

		\subsection{Intersection of Conditional Typical Sets}
		
		To analyze the type-II error probability, we need to control the overlap between the acceptance regions associated with distinct messages. Since these regions are defined in terms of conditional typicality, this amounts to bounding the size of the intersection of the corresponding conditional typical sets. In particular, we show that, whenever the two underlying input sequences are sufficiently far apart in Hamming distance, the cardinality of this intersection is at most an exponentially small fraction of the cardinality of either conditional typical set. The following lemma establishes this exponential upper bound and will be used in our type-II error analysis.

		Throughout, we adopt the following notation and assumptions:
		\begin{itemize}
			\item \(\mathbbmss X\) and \(\mathbbmss Y\) are finite input and output alphabets, respectively, and \(W_{Y|X}\) denotes a DMC transition matrix.
			
			\item The sequence of pairs \((X_t,Y_t)_{t=1}^{\infty}\) is i.i.d. according to $P_{XY}(x,y)=P_X(x)W_{Y|X}(y|x),$
			where \(P_X\) is a probability distribution on \(\mathbbmss X\).
			
			\item For a fixed \(\fx\in\mathbbmss X^n\),
			\(\mathbbmss T_\delta(W_{Y|X}\mid\fx)\) denotes the set of
			sequences in \(\mathbbmss Y^n\) that are conditionally
			\(\delta\)-typical with respect to \(W_{Y|X}\), given \(\fx\).
			
			\item \(d_{\mathrm H}(\fx,\fx')\) denotes the Hamming distance between two input sequences.
		\end{itemize}

		\begin{lemma}[Exponential Intersection Bound for Conditional Typical Sets]
			\label{Lem.Inter_Con_Typical}
			Let \(W^*_{Y|X}\) be a DMC with pairwise distinct rows, and let
			\(p_X\) be a probability distribution on \(\mathbbmss X\).
			For every \(\epsilon>0\), there exist constants
			\(\delta>0\) and \(L(\epsilon)>0\), independent of \(n\), such that,
			for all sufficiently large \(n\) and all
			\(\fx,\fx'\in\mathbbmss T_\delta(p_X)\) satisfying
			\(d_{\mathrm H}(\fx,\fx')\geq n\epsilon\),
			\begin{equation}
				\frac{
					\left|
					\mathbbmss T_\delta(W^*_{Y|X}\mid\fx)
					\cap
					\mathbbmss T_\delta(W^*_{Y|X}\mid\fx')
					\right|
				}{
					\left|
					\mathbbmss T_\delta(W^*_{Y|X}\mid\fx)
					\right|
				}
				\leq e^{-nL(\epsilon)}.
			\end{equation}
		\end{lemma}

		\begin{proof}
			The proof is provided in Appendix \ref{App.Inter_Con_Typical}.
		\end{proof}

		We apply the lemma twice. For receiver~2, we use it with input $U$,
		channel $W^*_{Y_2|U}$, and cloud separation $\epsilon_U$. For receiver~1,
		we use it with input $X$, channel $W_{Y_1|X}$, and satellite separation
		$\epsilon_X$. The latter covers both $j_2=i_2$ and $j_2\neq i_2$, since
		expurgation separates \emph{all} retained satellite codewords. Both
		channels are assumed to have pairwise distinct rows. All error
		probabilities are still evaluated under the actual channel laws.

		\subsection{Decoder 2.}
		Fix a constant $\epsilon>0$, independent of the blocklength $n$, to be specified sufficiently small in the subsequent error analysis, and let \(\mathbbmss T_{\epsilon}^{(n)}(P_{UY_2})\) denote the corresponding joint strong typical set with respect to \(P_{UY_2}\). For each message index \(j_2\), define its decoding region as
		\[
		\mathbbmss D_{j_2}^{(1)}
		\triangleq
		\left\{
		\mathbf y_2\in\mathbbmss Y_2^n:
		(\fv_{j_2},\mathbf y_2)
		\in
		\mathbbmss T_{\epsilon}^{(n)}(P_{UY_2})
		\right\}.
		\]
		Upon receiving the channel output \(\mathbf y_2\), Decoder 2 declares that message \(j_2\) was sent if
		\[
		\mathbf y_2\in\mathbbmss D_{j_2},
		\]
		and declares that message \(j_2\) was not sent otherwise. In other words, \(\mathbbmss D_{j_2}\) consists of all channel outputs that are jointly typical with the codeword \(\fv_{j_2}\) with respect to \(P_{UY_2}\).

		\subsection{Decoder 1.}
		Upon receiving $\fy_1$, Decoder 1 declares that message pair
		$(j_1,j_2)$ was transmitted if
		\begin{equation}
			\mathbbmss D_{j_1,j_2}^{(1)}
			\triangleq
			\left\{
			\fy_2\in \mathbbmss Y_2^n:
			\bigl(\fv_{j_2},\fx_{j_1,j_2},\fy_1\bigr)
			\in\mathbbmss T_\epsilon^{(n)}(P_{UXY_1}) \right\}.
		\end{equation}
		Otherwise, it declares an error.
		
		This decoding rule is referred to as simultaneous nonunique
		decoding, since Decoder 1 does not require the recovery of
		the cloud-center index $i_2$.

		\section{Error Analysis for Decoder 2}
		\label{Sec.Error_Analysis_Dec2}

		\subsection{Type-I Error Analysis for Decoder 2}
		
		A type-I error occurs when the transmitter sends a message pair
		\((i_1,i_2)\), but receiver 2 rejects the corresponding cloud-center
		message \(i_2\). Accordingly, for every transmitted message pair
		\((i_1,i_2)\in\mathcal M_n\), the type-I error probability is
		defined as
		\begin{align}
			P_{\mathrm I,2}(i_1,i_2)
			&\triangleq
			\Pr\left(
			\mathbf Y_2\notin\mathbbmss D_{i_2}^{(2)}
			\,\middle|\,
			\mathbf X=\mathbf c_{i_1,i_2}
			\right)
			\notag\\
			&=
			\Pr\left(
			(\mathbf v_{i_2},\mathbf Y_2)
			\notin
			\mathbbmss T_{\epsilon}^{(n)}(P_{UY_2})
			\,\middle|\,
			\mathbf X=\mathbf c_{i_1,i_2}
			\right).
			\label{Eq.TypeIErrorDecoder2}
		\end{align}
		
		We next show that this probability vanishes exponentially fast
		with the blocklength, uniformly over all transmitted message
		pairs and all codebook realizations satisfying the prescribed
		constant-composition construction.
		
		By Proposition~\ref{Prop:CostFeasibleJointTypes}, for all
		sufficiently large blocklengths \(n\), there exists a joint
		\(n\)-type \(Q_{UX}^{(n)}\) satisfying
		\begin{equation}
			Q_{UX}^{(n)}\longrightarrow P_{UX}.
			\label{Eq.ConvergenceQ_UX}
		\end{equation}
		The cloud centers and their corresponding satellite codewords
		are constructed such that every retained pair
		\((\mathbf v_{i_2},\mathbf c_{i_1,i_2})\) has joint type
		\begin{equation}
			\hat P_{\mathbf v_{i_2}\mathbf c_{i_1,i_2}}
			=Q_{UX}^{(n)}.
			\label{Eq.ConstantCompositionPair}
		\end{equation}
		
		Since the broadcast channel is physically degraded, its
		marginal transition law from \(X\) to \(Y_2\) is given by
		\begin{equation}
			W_{Y_2|X}(y_2|x)
			\triangleq
			\sum_{y_1\in\mathbbmss Y_1}
			W_{Y_1|X}(y_1|x)
			V_{Y_2|Y_1}(y_2|y_1).
			\label{Eq.MarginalChannelY2}
		\end{equation}
		Define the joint distribution induced by \(Q_{UX}^{(n)}\)
		and this marginal channel as
		\begin{equation}
			Q_{UY_2}^{(n)}(u,y_2)
			\triangleq
			\sum_{x\in\mathbbmss X}
			Q_{UX}^{(n)}(u,x)W_{Y_2|X}(y_2|x).
			\label{Eq.InducedQ_UY2}
		\end{equation}
		
		By \eqref{Eq.ConvergenceQ_UX} and the finiteness of the
		alphabets, the induced distribution \(Q_{UY_2}^{(n)}\)
		converges to \(P_{UY_2}\), where
		\begin{equation}
			P_{UY_2}(u,y_2)
			=
			\sum_{x\in\mathbbmss X}
			P_{UX}(u,x)W_{Y_2|X}(y_2|x).
		\end{equation}
		More explicitly, for every \((u,y_2)\in
		\mathbbmss U\times\mathbbmss Y_2\),
		\begin{align}
			\left|
			Q_{UY_2}^{(n)}(u,y_2)-P_{UY_2}(u,y_2)
			\right|
			& =
			\left|
			\sum_{x\in\mathbbmss X}
			\left(
			Q_{UX}^{(n)}(u,x)-P_{UX}(u,x)
			\right)
			W_{Y_2|X}(y_2|x)
			\right|
			\notag\\
			&\leq
			\sum_{x\in\mathbbmss X}
			\left|
			Q_{UX}^{(n)}(u,x)-P_{UX}(u,x)
			\right|.
		\end{align}
		Accordingly, define
		\begin{equation}
			\delta_n
			\triangleq
			\max_{(u,y_2)\in
				\mathbbmss U\times\mathbbmss Y_2}
			\left|
			Q_{UY_2}^{(n)}(u,y_2)-P_{UY_2}(u,y_2)
			\right|.
			\label{Eq.DeltaNDecoder2}
		\end{equation}
		It follows that
		\begin{equation}
			\delta_n
			\leq
			\left\|Q_{UX}^{(n)}-P_{UX}\right\|_1
			\leq
			\frac{|\mathbbmss U||\mathbbmss X|}{n},
		\end{equation}
		where the last inequality follows from the construction
		of \(Q_{UX}^{(n)}\) in Proposition~\ref{Prop:CostFeasibleJointTypes}.
		In particular, \(\delta_n\to0\) as \(n\to\infty\).
		
		We now fix an arbitrary transmitted message pair
		\((i_1,i_2)\in\mathcal M_n\) and consider a codebook realization
		satisfying \eqref{Eq.ConstantCompositionPair}. Since the channel
		is memoryless, conditioned on the transmitted codeword
		\(\mathbf X=\mathbf c_{i_1,i_2}\), the channel outputs
		\(Y_{2,1},\ldots,Y_{2,n}\) are mutually independent and satisfy
		\begin{equation}
			Y_{2,t}\sim
			W_{Y_2|X}(\cdot|c_{i_1,i_2,t}),
			\qquad t\in[\![n]\!].
		\end{equation}
		For this fixed codebook realization, the cloud-center sequence
		\(\mathbf v_{i_2}\) is also fixed. Thus, for each
		\((u,y_2)\in\mathbbmss U\times\mathbbmss Y_2\), define the indicator RVs
		\begin{equation}
			Z_t(u,y_2)
			\triangleq
			\mathbbm 1\{
			v_{i_2,t}=u,\,
			Y_{2,t}=y_2
			\},
			\qquad t\in[\![n]\!].
			\label{Eq.DefinitionZDecoder2}
		\end{equation}
		For fixed \((u,y_2)\), each \(Z_t(u,y_2)\) takes values in \(\{0,1\}\) and is therefore a Bernoulli RV. Moreover, conditioned on \(\mathbf X=\mathbf c_{i_1,i_2}\), the cloud-center sequence \(\mathbf v_{i_2}\) is fixed. Hence, each \(Z_t(u,y_2)\) is a deterministic function of the corresponding channel output \(Y_{2,t}\) only. Since the channel outputs are mutually independent across time, the RVs \(Z_1(u,y_2),\ldots,Z_n(u,y_2)\) are also mutually independent. In general, however, they are not identically distributed. Their conditional expectations are given by
		\begin{equation}
			\mathbb E\left[
			Z_t(u,y_2)
			\,\middle|\,
			\mathbf X=\mathbf c_{i_1,i_2}
			\right]
			=
			\mathbbm 1\{v_{i_2,t}=u\}
			W_{Y_2|X}(y_2|c_{i_1,i_2,t}).
			\label{Eq.MeanZDecoder2}
		\end{equation}
		
		Using the constant-composition property
		\eqref{Eq.ConstantCompositionPair}, we obtain
		\begin{align}
			\frac{1}{n}\sum_{t=1}^{n}
			\mathbb E\left[
			Z_t(u,y_2)
			\,\middle|\,
			\mathbf X=\mathbf c_{i_1,i_2}
			\right]
			&=
			\frac{1}{n}\sum_{t=1}^{n}
			\mathbbm 1\{v_{i_2,t}=u\}
			W_{Y_2|X}(y_2|c_{i_1,i_2,t})
			\notag\\
			&=
			\sum_{x\in\mathbbmss X}
			Q_{UX}^{(n)}(u,x)W_{Y_2|X}(y_2|x)
			\notag\\
			&=
			Q_{UY_2}^{(n)}(u,y_2).
			\label{Eq.ExpectedEmpiricalUY2}
		\end{align}
		
		The corresponding empirical joint frequency is
		\begin{equation}
			\hat P_{\mathbf v_{i_2}\mathbf Y_2}(u,y_2)
			=
			\frac{1}{n}\sum_{t=1}^{n}Z_t(u,y_2).
			\label{Eq.EmpiricalUY2Decoder2}
		\end{equation}

		For sufficiently large \(n\), we have \(\delta_n<\epsilon\).
		We now apply Hoeffding's inequality for independent, not
		necessarily identically distributed, random variables.
		
		\begin{lemma}[Hoeffding's Inequality]
			\label{Lem.Hoeffding_Ineq}
			Let $\{Z_t\}_{t=1}^n$ be independent RVs taking values in \([0,1]\). Then, for every \(\alpha>0\),
			\[
			\Pr\left(
			\left|
			\frac{1}{n}\sum_{t=1}^{n}
			(Z_t-\mathbb E[Z_t])
			\right|\geq\alpha
			\right)
			\leq 2\exp(-2n\alpha^2).
			\]
		\end{lemma}
		
		\begin{proof}
			The proof is provided in Appendix~\ref{App.Hoeffding_Ineq}.
		\end{proof}
		
		Applying this inequality to the independent Bernoulli RVs $\{Z_t(u,y_2\}_{t=1}^n$, with
		\(\alpha=\epsilon-\delta_n\), and using
		\eqref{Eq.ExpectedEmpiricalUY2} and
		\eqref{Eq.EmpiricalUY2Decoder2}, we obtain
		\begin{align}
			\Pr\left(
			\left|
			\hat P_{\mathbf v_{i_2}\mathbf Y_2}(u,y_2)
			-Q_{UY_2}^{(n)}(u,y_2)
			\right|>\epsilon-\delta_n
			\,\middle|\,
			\mathbf X=\mathbf c_{i_1,i_2}
			\right)
			\leq
			2\exp\left(
			-2n(\epsilon-\delta_n)^2
			\right).
			\label{Eq.HoeffdingDecoder2}
		\end{align}
		
		By the definition of \(\delta_n\) and the triangle inequality,
		\begin{align}
			\left|
			\hat P_{\mathbf v_{i_2}\mathbf Y_2}(u,y_2)
			-P_{UY_2}(u,y_2)
			\right|
			\leq
			\left|
			\hat P_{\mathbf v_{i_2}\mathbf Y_2}(u,y_2)
			-Q_{UY_2}^{(n)}(u,y_2)
			\right|+\delta_n.
		\end{align}
		Therefore, if
		\[
		\left|
		\hat P_{\mathbf v_{i_2}\mathbf Y_2}(u,y_2)
		-P_{UY_2}(u,y_2)
		\right|>\epsilon,
		\]
		then necessarily
		\[
		\left|
		\hat P_{\mathbf v_{i_2}\mathbf Y_2}(u,y_2)
		-Q_{UY_2}^{(n)}(u,y_2)
		\right|>\epsilon-\delta_n.
		\]
		Consequently, applying the union bound over all
		\((u,y_2)\in\mathbbmss U\times\mathbbmss Y_2\), we obtain
		\begin{align}
			P_{\mathrm I,2}(i_1,i_2)
			&\leq
			\sum_{(u,y_2)\in\mathbbmss U\times\mathbbmss Y_2}
			\Pr\left(
			\left|
			\hat P_{\mathbf v_{i_2}\mathbf Y_2}(u,y_2)
			-Q_{UY_2}^{(n)}(u,y_2)
			\right|>\epsilon-\delta_n
			\,\middle|\,
			\mathbf X=\mathbf c_{i_1,i_2}
			\right)
			\notag\\
			&\leq
			2|\mathbbmss U||\mathbbmss Y_2|
			\exp\left(
			-2n(\epsilon-\delta_n)^2
			\right).
			\label{Eq.TypeIUnionBoundDecoder2}
		\end{align}
		
		Since \(\delta_n\to0\), for all sufficiently large \(n\)
		we have \(\delta_n\leq\epsilon/2\). Hence,
		\begin{equation}
			P_{\mathrm I,2}(i_1,i_2)
			\leq
			2|\mathbbmss U||\mathbbmss Y_2|
			\exp\left(-\frac{n\epsilon^2}{2}\right).
			\label{Eq.TypeIExponentialDecoder2}
		\end{equation}
		The resulting upper bound depends only on the
		selected joint type \(Q_{UX}^{(n)}\) and the channel transition
		probabilities and is independent of the particular
		transmitted message pair and of the codebook realization,
		provided that the codebook satisfies the prescribed
		constant-composition construction. Thus, the type-I error
		probability of decoder 2 vanishes exponentially fast,
		uniformly over all transmitted message pairs and all such
		codebook realizations.

		\subsection{Type-II Error Analysis for Decoder 2}
		\label{Subsec.TypeII_Dec2}
		
		A type-II error occurs when the transmitter sends $(i_1,i_2)$, whereas Receiver~2 accepts an incorrect cloud-center index $j_2\neq i_2$. For every $(i_1,i_2)\in\mathcal M_n$ and every $j_2\neq i_2$,
		\begin{align}
			P_{\mathrm{II},2}(i_1,i_2,j_2)
			&\triangleq
			\Pr\left(
			\mathbf Y_2\in\mathbbmss D_{j_2}^{(2)}
			\,\middle|\,
			\mathbf X=\mathbf c_{i_1,i_2}
			\right)
			\notag\\
			&=
			\Pr\left(
			(\mathbf v_{j_2},\mathbf Y_2)
			\in
			\mathbbmss T_{\epsilon}^{(n)}(P_{UY_2})
			\,\middle|\,
			\mathbf X=\mathbf c_{i_1,i_2}
			\right).
			\label{Eq.TypeII_Dec2}
		\end{align}
		The conditioning fixes the transmitted satellite codeword, so $\mathbf Y_2$ is governed by the channel law induced by $\mathbf c_{i_1,i_2}$. We bound this probability uniformly over all retained pairs and all $j_2\neq i_2$. Outputs that are typical for both the transmitted and the incorrect cloud center are controlled by the cloud-center separation, whereas atypical outputs are controlled by concentration under the actual channel.
		
		\emph{Effective channel and typical sets.}
		Define the effective channel from $U$ to $Y_2$ as
		\begin{equation}
			W^*_{Y_2|U}(y_2|u)
			\triangleq
			\sum_{x\in\mathbbmss X}
			P_{X|U}(x|u)W_{Y_2|X}(y_2|x),
			\label{Eq.EffChannel_Dec2}
		\end{equation}
		so that $P_{UY_2}(u,y_2)=P_U(u)W^*_{Y_2|U}(y_2|u)$. This is the conditional law of $Y_2$ given $U$ under the superposition distribution, and it is the target distribution of the decoding test. For $\mathbf v\in\mathbbmss U^n$, let
		\begin{equation}
			G_2(\mathbf v)
			\triangleq
			\mathbbmss T_{\delta}
			(W^*_{Y_2|U}\mid\mathbf v),
			\label{Eq.G2_Dec2}
		\end{equation}
		where $\delta>0$ is a conditional typicality tolerance. Since all retained cloud centers have empirical distribution $Q_U^{(n)}\to P_U$, the tolerances can be chosen so that, for all sufficiently large $n$,
		\begin{equation}
			\mathbbmss D_{j_2}^{(2)}
			\subseteq
			G_2(\mathbf v_{j_2}).
			\label{Eq.Inclusion_Dec2}
		\end{equation}
		This follows from the standard relation between joint and conditional strong typicality, with the usual support conventions.
		
		The effective channel must be distinguished from the actual channel. Given the transmitted codeword,
		\begin{equation}
			P_{\mathbf Y_2|\mathbf X}
			(\mathbf y_2\mid\mathbf c_{i_1,i_2})
			=
			\prod_{t=1}^{n}
			W_{Y_2|X}(y_{2,t}\mid c_{i_1,i_2,t}),
			\label{Eq.ActualChannel_Dec2}
		\end{equation}
		which in general differs from the law induced by $W^*_{Y_2|U}$ given $\mathbf v_{i_2}$. All probabilities below are evaluated under \eqref{Eq.ActualChannel_Dec2}; the effective channel is used only to describe typical sets and bound their intersection cardinality.
		
		Abbreviate $\mathbf v=\mathbf v_{i_2}$, $\mathbf v'=\mathbf v_{j_2}$, $\mathbf c=\mathbf c_{i_1,i_2}$, and define the actual-channel typical-output set
		\begin{equation}
			G_X(\mathbf c)
			\triangleq
			\mathbbmss T_{\delta_X}
			(W_{Y_2|X}\mid\mathbf c),
			\label{Eq.GX_Dec2}
		\end{equation}
		with tolerance $\delta_X>0$.
		
		\emph{Decomposition.}
		By \eqref{Eq.TypeII_Dec2} and \eqref{Eq.Inclusion_Dec2},
		$P_{\mathrm{II},2}\le\sum_{\mathbf y_2\in G_2(\mathbf v')}W_{Y_2|X}^{n}(\mathbf y_2|\mathbf c)$.
		Splitting $G_2(\mathbf v')$ into its intersection with $G_2(\mathbf v)\cap G_X(\mathbf c)$ and the complementary part gives
		\begin{equation}
			P_{\mathrm{II},2}(i_1,i_2,j_2)\leq S_1+S_2,
			\label{Eq.Decomp_Dec2}
		\end{equation}
		where
		\begin{align}
			S_1
			&\triangleq
			\sum_{\mathbf y_2\in
				G_2(\mathbf v')\cap G_2(\mathbf v)\cap G_X(\mathbf c)}
			W_{Y_2|X}^{n}(\mathbf y_2\mid\mathbf c),
			\label{Eq.S1Def_Dec2}
			\\
			S_2
			&\triangleq
			\sum_{\mathbf y_2\in
				G_2(\mathbf v')\cap
				[G_2(\mathbf v)\cap G_X(\mathbf c)]^c}
			W_{Y_2|X}^{n}(\mathbf y_2\mid\mathbf c).
			\label{Eq.S2Def_Dec2}
		\end{align}
		Here $S_1$ collects outputs that are typical for both cloud centers and for the actual codeword, and $S_2$ collects outputs that fail at least one typicality condition of the transmitted sequences.
		
		\emph{Bound on $S_1$.}
		Since all summands are nonnegative,
		\begin{equation}
			S_1
			\leq
			|G_2(\mathbf v')\cap G_2(\mathbf v)|
			\max_{\mathbf y_2\in G_X(\mathbf c)}
			W_{Y_2|X}^{n}(\mathbf y_2\mid\mathbf c).
			\label{Eq.S1Split_Dec2}
		\end{equation}
		By cloud-center expurgation, $d_{\mathrm H}(\mathbf v,\mathbf v')\geq n\epsilon_U$, and both sequences have empirical distribution $Q_U^{(n)}\to P_U$. Assuming the rows of $W^*_{Y_2|U}$ are pairwise distinct, Lemma~\ref{Lem.Inter_Con_Typical} applied to $W^*_{Y_2|U}$ yields
		\begin{equation}
			|G_2(\mathbf v')\cap G_2(\mathbf v)|
			\leq
			e^{-nL(\epsilon_U)}
			|G_2(\mathbf v)|.
			\label{Eq.Intersection_Dec2}
		\end{equation}
		This is a purely combinatorial statement about typical-output sets and requires no assumption on the actual law of $\mathbf Y_2$ given $\mathbf c$. The conditional type-class bound gives
		\begin{equation}
			|G_2(\mathbf v)|
			\leq
			(n+1)^{|\mathbbmss U||\mathbbmss Y_2|}
			e^{n[H(Y_2|U)+\rho_U(\delta)]},
			\label{Eq.Cardinality_Dec2}
		\end{equation}
		where $\rho_U(\delta)\to0$ as $\delta\to0$: $G_2(\mathbf v)$ is a union of at most polynomially many conditional type classes, each of size exponentially bounded by its conditional entropy. For every $\mathbf y_2\in G_X(\mathbf c)$, the conditional empirical distribution of $\mathbf y_2$ given $\mathbf c$ is close to $W_{Y_2|X}$, so
		\begin{equation}
			W_{Y_2|X}^{n}(\mathbf y_2\mid\mathbf c)
			=
			\prod_{t=1}^{n}
			W_{Y_2|X}(y_{2,t}\mid c_t)
			\leq
			e^{-n[H(Y_2|X)-\rho_X(\delta_X)]},
			\label{Eq.ProbBound_Dec2}
		\end{equation}
		with $\rho_X(\delta_X)\to0$ as $\delta_X\to0$, uniformly over $G_X(\mathbf c)$. Combining \eqref{Eq.S1Split_Dec2}, \eqref{Eq.Intersection_Dec2}, \eqref{Eq.Cardinality_Dec2}, and \eqref{Eq.ProbBound_Dec2},
		\begin{equation}
			S_1
			\leq
			(n+1)^{|\mathbbmss U||\mathbbmss Y_2|}
			e^{-n[
				L(\epsilon_U)
				-H(Y_2|U)+H(Y_2|X)
				-\rho_U(\delta)-\rho_X(\delta_X)]}.
			\label{Eq.S1Combined_Dec2}
		\end{equation}
		By physical degradation \eqref{eq:physical_degradation}, $X-Y_1-Y_2$ is a Markov chain, and since $P_{UXY_1Y_2}=P_UP_{X|U}W_{Y_1|X}V_{Y_2|Y_1}$, also $U-X-Y_2$. Hence $H(Y_2|X,U)=H(Y_2|X)$ and $H(Y_2|U)-H(Y_2|X)=I(X;Y_2|U)$. Since $|\mathbbmss U||\mathbbmss Y_2|\log(n+1)/n\to0$, the polynomial factor is absorbed into the exponent, and
		\begin{equation}
			S_1
			\leq
			e^{-n[
				L(\epsilon_U)-I(X;Y_2|U)
				-\rho_U(\delta)-\rho_X(\delta_X)-o_n(1)]},
			\label{Eq.S1Final_Dec2}
		\end{equation}
		where $o_n(1)\to0$ as $n\to\infty$.
		
		\emph{Bound on $S_2$.}
		Since $[G_2(\mathbf v)\cap G_X(\mathbf c)]^c=G_2(\mathbf v)^c\cup G_X(\mathbf c)^c$, and dropping the restriction to $G_2(\mathbf v')$ can only increase the probability, the union bound (which needs no independence) gives
		\begin{equation}
			S_2
			\leq
			\Pr\left(
			\mathbf Y_2\notin G_2(\mathbf v)
			\,\middle|\,
			\mathbf X=\mathbf c
			\right)
			+
			\Pr\left(
			\mathbf Y_2\notin G_X(\mathbf c)
			\,\middle|\,
			\mathbf X=\mathbf c
			\right).
			\label{Eq.S2Union_Dec2}
		\end{equation}
		For the first term, \eqref{Eq.Inclusion_Dec2} with $j_2=i_2$ gives $\mathbbmss D_{i_2}^{(2)}\subseteq G_2(\mathbf v)$, hence
		\begin{equation}
			\Pr\left(
			\mathbf Y_2\notin G_2(\mathbf v)
			\,\middle|\,
			\mathbf X=\mathbf c
			\right)
			\leq
			\Pr\left(
			\mathbf Y_2\notin\mathbbmss D_{i_2}^{(2)}
			\,\middle|\,
			\mathbf X=\mathbf c
			\right)
			=
			P_{\mathrm I,2}(i_1,i_2)
			\leq e^{-n\alpha_U}.
			\label{Eq.S2First_Dec2}
		\end{equation}
		The last inequality follows from \eqref{Eq.TypeIExponentialDecoder2}: for every fixed $\alpha_U<\epsilon^2/2$ and all sufficiently large $n$, $2|\mathbbmss U||\mathbbmss Y_2|e^{-n\epsilon^2/2}\le e^{-n\alpha_U}$, uniformly over retained pairs. For the second term, the conditional typicality theorem for the memoryless channel $W_{Y_2|X}$ gives
		\begin{equation}
			\Pr\left(
			\mathbf Y_2\notin G_X(\mathbf c)
			\,\middle|\,
			\mathbf X=\mathbf c
			\right)
			\leq e^{-n\alpha_X}
			\label{Eq.S2Second_Dec2}
		\end{equation}
		for some $\alpha_X>0$ and fixed $\delta_X>0$, which depends only on the physical channel law. Hence
		\begin{equation}
			S_2
			\leq
			e^{-n\alpha_U}+e^{-n\alpha_X}.
			\label{Eq.S2Final_Dec2}
		\end{equation}
		
		\emph{Conclusion.}
		Substituting \eqref{Eq.S1Final_Dec2} and \eqref{Eq.S2Final_Dec2} into \eqref{Eq.Decomp_Dec2},
		\begin{equation}
			P_{\mathrm{II},2}(i_1,i_2,j_2)
			\leq
			e^{-n[
				L(\epsilon_U)-I(X;Y_2|U)
				-\rho_U(\delta)-\rho_X(\delta_X)-o_n(1)]}
			+
			e^{-n\alpha_U}
			+e^{-n\alpha_X},
			\label{Eq.Total_Dec2}
		\end{equation}
		for every retained pair $(i_1,i_2)$ and every $j_2\neq i_2$. The first term decays exponentially provided that
		\begin{equation}
			L(\epsilon_U)>I(X;Y_2|U).
			\label{Eq.Condition_Dec2}
		\end{equation}
		Under \eqref{Eq.Condition_Dec2}, $\delta$ and $\delta_X$ can be chosen small enough that $L(\epsilon_U)-I(X;Y_2|U)-\rho_U(\delta)-\rho_X(\delta_X)>0$, and $o_n(1)$ vanishes for these fixed tolerances. Thus there exists $\alpha_{\mathrm{II},2}>0$, independent of $n$, such that
		\begin{equation}
			P_{\mathrm{II},2}(i_1,i_2,j_2)
			\leq
			3e^{-n\alpha_{\mathrm{II},2}}
			\label{Eq.Uniform_Dec2}
		\end{equation}
		for all sufficiently large $n$, uniformly over all retained pairs and all $j_2\neq i_2$.
		
		The effective channel $W^*_{Y_2|U}$ determines the geometry and cardinality of the decoding sets, whereas the actual channel $W_{Y_2|X}$ determines the probability of each received sequence. Hence no compatibility condition between the two is needed; the conclusion relies only on \eqref{Eq.Condition_Dec2}.

		\section{Error Analysis for Decoder 1}
				\label{Sec.Error_Analysis_Dec1}

		\subsection{Type-I Error Analysis for Decoder 1}
		
		For receiver 1, define the conditional typical set
		\[
		\mathcal G_\delta(\mathbf v,\mathbf x)
		\triangleq
		\big\{
		\mathbf y_1:\,
		(\mathbf v,\mathbf x,\mathbf y_1)
		\in
		\mathbbmss T_\delta^{(n)}(P_{UXY_1})
		\big\}.
		\]
		
		The acceptance region associated with the candidate message pair
		$(j_1,j_2)$ is
		\[
		\mathbbmss D_{j_1,j_2}
		\triangleq
		\mathcal G_\delta
		\big(
		\fv_{j_2},
		\mathbf x(j_1,j_2)
		\big).
		\]
		
		Suppose that the message pair $(i_1,i_2)$ was transmitted.
		The Type-I error probability of Decoder~1 is the probability
		that the channel output does not belong to the acceptance region
		corresponding to the transmitted message pair. Hence,
		\begin{align}
			P_{\mathrm I,1}(i_1,i_2)
			&\triangleq
			W_{Y_1|X}^{n}
			\left(
			\mathbbmss D_{i_1,i_2}^{\,c}
			\middle|
			\mathbf x(i_1,i_2)
			\right)
			\notag\\
			&=
			W_{Y_1|X}^{n}
			\left(
			\mathcal G_\delta^{\,c}
			\big(
			\fv_{i_2},
			\mathbf x(i_1,i_2)
			\big)
			\middle|
			\mathbf x(i_1,i_2)
			\right).
			\label{Eq:TypeIErrorDecoder1}
		\end{align}
		
		We establish an exponential upper bound on this probability
		using the same Hoeffding concentration argument as in the
		Type-I error analysis of Decoder~2.
		
		By the constant-composition construction, every retained
		cloud-center and satellite-codeword pair satisfies
		\[
		\hat P_{\fv_{i_2}\mathbf x(i_1,i_2)}
		=
		Q_{UX}^{(n)},
		\]
		where
		\[
		Q_{UX}^{(n)}\longrightarrow P_{UX}.
		\]
		The joint distribution induced by $Q_{UX}^{(n)}$ and the
		channel $W_{Y_1|X}$ is
		\begin{equation}
			Q_{UXY_1}^{(n)}(u,x,y_1)
			\triangleq
			Q_{UX}^{(n)}(u,x)W_{Y_1|X}(y_1|x).
			\label{Eq:InducedQUXY1Decoder1}
		\end{equation}
		In view of the convergence of $Q_{UX}^{(n)}$ to $P_{UX}$,
		we have
		\[
		Q_{UXY_1}^{(n)}(u,x,y_1)
		\longrightarrow
		P_{UXY_1}(u,x,y_1),
		\]
		where
		\[
		P_{UXY_1}(u,x,y_1)
		=
		P_{UX}(u,x)W_{Y_1|X}(y_1|x).
		\]
		
		More explicitly, define
		\begin{equation}
			\delta_n^{(1)}
			\triangleq
			\max_{(u,x,y_1)\in
				\mathbbmss U\times\mathbbmss X\times\mathbbmss Y_1}
			\left|
			Q_{UXY_1}^{(n)}(u,x,y_1)
			-
			P_{UXY_1}(u,x,y_1)
			\right|.
			\label{Eq:DeltaNDecoder1}
		\end{equation}
		Since the channel transition probabilities are bounded by
		one, it follows that
		\begin{align}
			\delta_n^{(1)}
			=
			\max_{u,x,y_1}
			\left|
			Q_{UX}^{(n)}(u,x)-P_{UX}(u,x)
			\right|
			W_{Y_1|X}(y_1|x)
			\leq
			\left\|Q_{UX}^{(n)}-P_{UX}\right\|_1
			\leq
			\frac{|\mathbbmss U||\mathbbmss X|}{n},
			\label{Eq:DeltaNBoundDecoder1}
		\end{align}
		where the last inequality follows from the construction
		of $Q_{UX}^{(n)}$. In particular,
		$\delta_n^{(1)}\to0$ as $n\to\infty$.
		
		We now fix an arbitrary transmitted message pair
		$(i_1,i_2)$ and a codebook realization satisfying the
		prescribed constant-composition construction. Conditioned
		on the transmitted codeword
		$\mathbf X=\mathbf x(i_1,i_2)$, the channel outputs
		$Y_{1,1},\ldots,Y_{1,n}$ are independent and satisfy
		\[
		Y_{1,t}\sim
		W_{Y_1|X}(\cdot|x_t(i_1,i_2)),
		\qquad t\in[\![n]\!].
		\]
		The sequences $\fv_{i_2}$ and $\mathbf x(i_1,i_2)$ are
		fixed under this conditioning. For each
		$(u,x,y_1)\in
		\mathbbmss U\times\mathbbmss X\times\mathbbmss Y_1$,
		define the indicator random variables
		\[
		Z_t(u,x,y_1)
		\triangleq
		\mathbbm 1\{
		v_{i_2,t}=u,\,
		x_t(i_1,i_2)=x,\,
		Y_{1,t}=y_1
		\},
		\qquad t\in[\![n]\!].
		\]
		For every fixed $(u,x,y_1)$, these random variables are
		independent, take values in $[0,1]$, and satisfy
		\[
		\begin{aligned}
			\frac{1}{n}\sum_{t=1}^n
			\mathbb E\left[
			Z_t(u,x,y_1)
			\,\middle|\,
			\mathbf X=\mathbf x(i_1,i_2)
			\right]
			&=
			\frac{1}{n}\sum_{t=1}^n
			\mathbbm 1\{
			v_{i_2,t}=u,\,
			x_t(i_1,i_2)=x
			\}
			W_{Y_1|X}(y_1|x)\\
			&\quad=
			Q_{UX}^{(n)}(u,x)W_{Y_1|X}(y_1|x)\\
			&\quad=
			Q_{UXY_1}^{(n)}(u,x,y_1).
		\end{aligned}
		\]
		Here, the second equality follows from the
		constant-composition property of the transmitted pair.
		
		The corresponding empirical joint frequency is
		\[
		\hat P_{\fv_{i_2}\mathbf x(i_1,i_2)\mathbf Y_1}
		(u,x,y_1)
		=
		\frac{1}{n}\sum_{t=1}^n Z_t(u,x,y_1).
		\]
		Applying Hoeffding's inequality, as in the Decoder~2
		analysis, gives, for every $\alpha>0$,
		\begin{align}
			&\Pr\left\{
			\left|
			\hat P_{\fv_{i_2}\mathbf x(i_1,i_2)\mathbf Y_1}
			(u,x,y_1)
			-
			Q_{UXY_1}^{(n)}(u,x,y_1)
			\right|>\alpha
			\,\middle|\,
			\mathbf X=\mathbf x(i_1,i_2)
			\right\}
			\leq 2\exp(-2n\alpha^2).
			\label{Eq:HoeffdingDecoder1}
		\end{align}
		
		By the triangle inequality and the definition of
		$\delta_n^{(1)}$, if
		\[
		\left|
		\hat P_{\fv_{i_2}\mathbf x(i_1,i_2)\mathbf Y_1}
		(u,x,y_1)
		-
		P_{UXY_1}(u,x,y_1)
		\right|>\delta,
		\]
		then
		\[
		\left|
		\hat P_{\fv_{i_2}\mathbf x(i_1,i_2)\mathbf Y_1}
		(u,x,y_1)
		-
		Q_{UXY_1}^{(n)}(u,x,y_1)
		\right|
		>
		\delta-\delta_n^{(1)}.
		\]
		Consequently, taking
		$\alpha=\delta-\delta_n^{(1)}$ in
		\eqref{Eq:HoeffdingDecoder1} and applying the union bound
		over all triples $(u,x,y_1)$ yields
		\begin{align}
			&\Pr\left\{
			\left\|
			\hat P_{\fv_{i_2}\mathbf x(i_1,i_2)\mathbf Y_1}
			-
			P_{UXY_1}
			\right\|_\infty>\delta
			\,\middle|\,
			\mathbf X=\mathbf x(i_1,i_2)
			\right\}
			\leq
			2|\mathbbmss U||\mathbbmss X||\mathbbmss Y_1|
			\exp\left(
			-2n(\delta-\delta_n^{(1)})^2
			\right).
			\label{Eq:ConditionalTypicalityBoundDecoder1}
		\end{align}
		
		For all sufficiently large $n$, we have
		$\delta_n^{(1)}\leq\delta/2$. Therefore,
		\begin{align}
			&\Pr\left\{
			\left\|
			\hat P_{\fv_{i_2}\mathbf x(i_1,i_2)\mathbf Y_1}
			-
			P_{UXY_1}
			\right\|_\infty>\delta
			\,\middle|\,
			\mathbf X=\mathbf x(i_1,i_2)
			\right\}
			\leq
			2|\mathbbmss U||\mathbbmss X||\mathbbmss Y_1|
			\exp\left(-\frac{n\delta^2}{2}\right).
			\label{Eq:FinalConditionalTypicalityBoundDecoder1}
		\end{align}
		
		By the definition of $\mathcal G_\delta$, the event
		$\mathbf Y_1\notin
		\mathcal G_\delta(\fv_{i_2},\mathbf x(i_1,i_2))$
		is precisely the event that the empirical joint distribution
		of $(\fv_{i_2},\mathbf x(i_1,i_2),\mathbf Y_1)$
		does not belong to the prescribed joint typical set.
		Thus, combining
		\eqref{Eq:TypeIErrorDecoder1} and
		\eqref{Eq:FinalConditionalTypicalityBoundDecoder1}, we obtain
		\begin{align}
			P_{\mathrm I,1}(i_1,i_2)
			\leq
			2|\mathbbmss U||\mathbbmss X||\mathbbmss Y_1|
			\exp\left(-\frac{n\delta^2}{2}\right).
			\label{Eq:FinalTypeIErrorDecoder1}
		\end{align}
		
		The resulting upper bound is independent of the particular
		transmitted message pair and of the codebook realization,
		provided that the prescribed constant-composition property
		holds. Hence, the type-I error probability of Decoder~1
		vanishes exponentially fast, uniformly over all transmitted
		message pairs and all such codebook realizations.

		\subsection{Type-II Error Analysis for Decoder 1}
		\label{Subsec.TypeII_Dec1}
		
		A type-II error occurs when the transmitter sends $(i_1,i_2)$, whereas Receiver~1 accepts an incorrect
		candidate pair $(j_1,j_2)\neq(i_1,i_2)$. The acceptance region of a candidate is
		\begin{equation}
			\mathbbmss D_{j_1,j_2}^{(1)}
			=
			\left\{
			\mathbf y_1\in\mathbbmss Y_1^n:
			(\mathbf v_{j_2},\mathbf c_{j_1,j_2},\mathbf y_1)
			\in\mathbbmss T_{\epsilon}^{(n)}(P_{UXY_1})
			\right\},
			\label{Eq.Region_Dec1}
		\end{equation}
		and, for every $(i_1,i_2,j_1,j_2)\in\mathbbmss J_1$,
		\begin{align}
			P_{\mathrm{II},1}(i_1,i_2,j_1,j_2)
			\triangleq
			\Pr\left(
			\mathbf Y_1\in\mathbbmss D_{j_1,j_2}^{(1)}
			\,\middle|\,
			\mathbf X=\mathbf c_{i_1,i_2}
			\right)
			=
			\sum_{\mathbf y_1\in\mathbbmss D_{j_1,j_2}^{(1)}}
			W_{Y_1|X}^{n}(\mathbf y_1\mid\mathbf c_{i_1,i_2}).
			\label{Eq.TypeII_Dec1}
		\end{align}
		The conditioning fixes the transmitted satellite codeword, so $\mathbf Y_1$ is governed by the actual
		channel $W_{Y_1|X}^{n}(\cdot\mid\mathbf c_{i_1,i_2})$. We bound this probability uniformly over all
		retained pairs and all competitors.
		
		\emph{Case distinction.}
		Every $(j_1,j_2)\neq(i_1,i_2)$ falls into exactly one case:
		\begin{itemize}
			\item[(a)] \emph{same cloud, different satellite:} $j_2=i_2$, $j_1\neq i_1$;
			\item[(b)] \emph{different cloud, same satellite index:} $j_2\neq i_2$, $j_1=i_1$;
			\item[(c)] \emph{different cloud, different satellite index:} $j_2\neq i_2$, $j_1\neq i_1$.
		\end{itemize}
		Receiver~1 observes the codeword only through $W_{Y_1|X}$, so the cloud centers $\mathbf v_{i_2},\mathbf v_{j_2}$
		create no separation at the output of Receiver~1 beyond what is carried by the satellites. Consequently, in each of
		the three cases the only relevant geometric quantity is $d_{\mathrm H}(\mathbf c,\mathbf c')$, where
		$\mathbf c\triangleq\mathbf c_{i_1,i_2}$ and $\mathbf c'\triangleq\mathbf c_{j_1,j_2}$, and this distance is
		guaranteed by \eqref{Eq.SatelliteCodewordExpurgation} in each case. The cases are therefore treated by one distance-dependent
		estimate, and Step~3 records how each case enters.
		
		\emph{Step 1: reduction to conditional typical sets of the actual channel.}
		For $\mathbf x\in\mathbbmss X^n$, let
		\begin{equation}
			G_X(\mathbf x)\triangleq\mathbbmss T_{\delta}(W_{Y_1|X}\mid\mathbf x),
			\label{Eq.GX_Dec1}
		\end{equation}
		with a conditional typicality tolerance $\delta>0$. Since $P_{UXY_1}=P_{UX}W_{Y_1|X}$, joint
		$\epsilon$-typicality of $(\mathbf v_{j_2},\mathbf c',\mathbf y_1)$ implies, by marginalizing over $u$ and
		passing to conditional frequencies, that $\mathbf y_1$ is conditionally typical given $\mathbf c'$ with respect
		to $W_{Y_1|X}$ with tolerance $\delta(\epsilon)=O(\epsilon)$. Since $\hat P_{\mathbf c'}=Q_X^{(n)}\to P_X$, for all
		sufficiently large $n$, $\mathbbmss D_{j_1,j_2}^{(1)}\subseteq G_X(\mathbf c').$ This inclusion discards the component $\mathbf v_{j_2}$ of the test, which only enlarges the set being
		bounded. Splitting $G_X(\mathbf c')$ along $G_X(\mathbf c)$ gives
		\begin{equation}
			P_{\mathrm{II},1}(i_1,i_2,j_1,j_2)\leq S_1+S_2,
			\label{Eq.Decomp_Dec1}
		\end{equation}
		where
		\begin{align}
			S_1
			&\triangleq
			\sum_{\mathbf y_1\in G_X(\mathbf c')\cap G_X(\mathbf c)}
			W_{Y_1|X}^{n}(\mathbf y_1\mid\mathbf c),
			\label{Eq.S1Def_Dec1}
			\\
			S_2
			&\triangleq
			\sum_{\mathbf y_1\in G_X(\mathbf c')\cap G_X(\mathbf c)^c}
			W_{Y_1|X}^{n}(\mathbf y_1\mid\mathbf c).
			\label{Eq.S2Def_Dec1}
		\end{align}
		Here $S_1$ collects outputs that are typical for both the transmitted and the competing codeword, and
		$S_2$ collects outputs that are atypical for the transmitted codeword.
		
		\begin{lemma}[Distance-dependent bound for Decoder 1]
			\label{Lem.DistBound_Dec1}
			Let $\mathbf c,\mathbf c'\in\mathbbmss T(Q_X^{(n)})$ satisfy $d_{\mathrm H}(\mathbf c,\mathbf c')>n\varepsilon$
			for some $\varepsilon>0$, and assume that the rows $W_{Y_1|X}(\cdot|x)$, $x\in\operatorname{supp}(P_X)$, are
			pairwise distinct. Then, for all sufficiently small $\delta$ and all sufficiently large $n$,
			\begin{equation}
				S_1+S_2
				\leq
				e^{-n[L(\varepsilon)-\rho_1(\delta)-\rho_2(\delta)-o_n(1)]}
				+e^{-n\alpha_1},
				\label{Eq.DistBound_Dec1}
			\end{equation}
			where $L(\varepsilon)>0$ is the exponent of Lemma~\ref{Lem.Inter_Con_Typical}, $\rho_1(\delta),\rho_2(\delta)\to0$
			as $\delta\to0$, $o_n(1)\to0$, and $\alpha_1>0$ does not depend on $n$.
		\end{lemma}
		\begin{proof}
			\emph{Bound on $S_1$.} Since all summands are nonnegative,
			\begin{equation}
				S_1
				\leq
				|G_X(\mathbf c')\cap G_X(\mathbf c)|
				\max_{\mathbf y_1\in G_X(\mathbf c)}
				W_{Y_1|X}^{n}(\mathbf y_1\mid\mathbf c).
				\label{Eq.S1Split_Dec1}
			\end{equation}
			By Lemma~\ref{Lem.Inter_Con_Typical} applied to $W_{Y_1|X}$,
			\begin{equation}
				|G_X(\mathbf c')\cap G_X(\mathbf c)|
				\leq
				e^{-nL(\varepsilon)}|G_X(\mathbf c)|.
				\label{Eq.Intersection_Dec1}
			\end{equation}
			The conditional type-class bound gives
			\begin{equation}
				|G_X(\mathbf c)|
				\leq
				(n+1)^{|\mathbbmss X||\mathbbmss Y_1|}
				e^{n[H(Y_1|X)+\rho_1(\delta)]},
				\label{Eq.Cardinality_Dec1}
			\end{equation}
			where $H(Y_1|X)$ is computed under $P_XW_{Y_1|X}$, and the deviation of $Q_X^{(n)}$ from $P_X$ is absorbed
			into $\rho_1(\delta)$ for large $n$. For every $\mathbf y_1\in G_X(\mathbf c)$ the conditional empirical
			distribution of $\mathbf y_1$ given $\mathbf c$ is close to $W_{Y_1|X}$, hence
			\begin{equation}
				W_{Y_1|X}^{n}(\mathbf y_1\mid\mathbf c)
				=
				\prod_{t=1}^{n}W_{Y_1|X}(y_{1,t}\mid c_t)
				\leq
				e^{-n[H(Y_1|X)-\rho_2(\delta)]},
				\label{Eq.ProbBound_Dec1}
			\end{equation}
			uniformly over $G_X(\mathbf c)$. Combining \eqref{Eq.S1Split_Dec1}--\eqref{Eq.ProbBound_Dec1}, the terms
			$H(Y_1|X)$ cancel exactly, because the same sequence $\mathbf c$ determines both the size of the set and the
			probability of each of its elements:
			\begin{equation}
				S_1
				\leq
				(n+1)^{|\mathbbmss X||\mathbbmss Y_1|}
				e^{-n[L(\varepsilon)-\rho_1(\delta)-\rho_2(\delta)]}.
				\label{Eq.S1Combined_Dec1}
			\end{equation}
			Since $|\mathbbmss X||\mathbbmss Y_1|\log(n+1)/n\to0$, the polynomial factor is absorbed into the exponent,
			which gives the first term of \eqref{Eq.DistBound_Dec1}.
			
			\emph{Bound on $S_2$.} Dropping the restriction to $G_X(\mathbf c')$ can only increase the probability, so
			\begin{equation}
				S_2
				\leq
				\Pr\left(\mathbf Y_1\notin G_X(\mathbf c)\,\middle|\,\mathbf X=\mathbf c\right)
				\leq e^{-n\alpha_1}.
				\label{Eq.S2Final_Dec1}
			\end{equation}
			The last inequality is the conditional typicality theorem for the memoryless channel $W_{Y_1|X}$. Equivalently,
			it follows from Hoeffding's inequality applied to the independent indicators of $(c_t,Y_{1,t})$, as in
			the type-I analysis, uniformly over codewords of type $Q_X^{(n)}$.
		\end{proof}
		
		\emph{Step 2: the three cases.}
		By \eqref{Eq.SatelliteCodewordExpurgation}, every retained competitor satisfies $d_{\mathrm H}(\mathbf c,\mathbf c')>n\epsilon_X$
		in each of the cases (a), (b), (c). Hence Lemma~\ref{Lem.DistBound_Dec1} applies with $\varepsilon=\epsilon_X$
		in each case:
		\begin{itemize}
			\item \emph{Case (a).} The codewords share the cloud center, so $\mathbf v_{j_2}=\mathbf v_{i_2}$ and the
			test cannot distinguish the two candidates through the $U$-component. The separation comes only from
			the satellites, which is exactly what \eqref{Eq.SatelliteCodewordExpurgation} provides. This case requires $H(X|U)>0$. If $X$ were a function of $U$, then $\mathbf c=\mathbf c'$ and no
			separation would exist.
			\item \emph{Case (b).} The cloud centers differ, but the satellite index is the same. The cloud separation
			$d_{\mathrm H}(\mathbf v_{i_2},\mathbf v_{j_2})\ge n\epsilon_U$ is not used here, since $Y_1$ depends on
			the codeword only through $X$. What matters is again \eqref{Eq.SatelliteCodewordExpurgation}.
			\item \emph{Case (c).} Both indices differ. The distance guarantee is the same as in (b). The case
			has the most competitors, which is why it determines the binding rate condition.
		\end{itemize}
		The decoder-side exponent is therefore the same in all three cases, and the cases differ only in the
		size of the competitor set handled by the union bound over competitors in the satellite expurgation.
		
		\emph{Step 3: conclusion.}
		Combining \eqref{Eq.Decomp_Dec1} with Lemma~\ref{Lem.DistBound_Dec1} for $\varepsilon=\epsilon_X$,
		\begin{equation}
			P_{\mathrm{II},1}(i_1,i_2,j_1,j_2)
			\leq
			e^{-n[L(\epsilon_X)-\rho_1(\delta)-\rho_2(\delta)-o_n(1)]}
			+
			e^{-n\alpha_1}.
			\label{Eq.Total_Dec1}
		\end{equation}
		Since $L(\epsilon_X)>0$ for every fixed $\epsilon_X>0$, no mutual-information condition is required. Choose
		$\delta$ small enough that $\rho_1(\delta)+\rho_2(\delta)\le L(\epsilon_X)/2$ and that the lemma applies;
		then $o_n(1)\le L(\epsilon_X)/4$ for large $n$. Setting $\alpha_{\mathrm{II},1}\triangleq\min \{ L(\epsilon_X) / 4,\alpha_1 \},$ we obtain
		\begin{equation}
			P_{\mathrm{II},1}(i_1,i_2,j_1,j_2)
			\leq
			2e^{-n\alpha_{\mathrm{II},1}}
			\label{Eq.Uniform_Dec1}
		\end{equation}
		for all sufficiently large $n$, uniformly over all retained pairs and all competitors
		$(j_1,j_2)\neq(i_1,i_2)$ in cases (a), (b), (c).
		
		Decoder~1 thus separates candidates through the satellite distance alone, and the
		actual channel $W_{Y_1|X}$ determines both the typical sets and the probabilities. No effective channel, no
		compatibility condition and no mutual-information condition is needed. The assumptions are that the rows of
		$W_{Y_1|X}$ be pairwise distinct on $\operatorname{supp}(P_X)$ and that $H(X|U)>0$.

		\begin{figure}[H]
			\centering
			\input{Exp_Superposition}
			\caption{Two-stage expurgation in the superposition construction
				(schematic: each point is a sequence in $\mathbbmss U^n$ or $\mathbbmss X^n$, and a dashed ball of
				radius $n\epsilon/2$ depicts a Hamming-distance separation of $n\epsilon$, so that two points are
				at distance at least $n\epsilon$ exactly when their balls do not overlap).
				\textbf{(a)}~$M_n^{(2)}$ cloud centers are drawn independently and uniformly from the type class
				$\mathbbmss T(Q_U^{(n)})$.
				\textbf{(b)}~Cloud expurgation discards every center lying within distance $n\epsilon_U$ of
				\emph{any} other generated center, so both members of a close pair are removed; the retained centers
				$\bar{\M}_n^{(2)}$ are pairwise separated by at least $n\epsilon_U$.
				\textbf{(c)}~Around each retained cloud center $\fu_{i_2}$ (diamonds), $M_n^{(1)}$ satellites are drawn
				uniformly from the conditional type class $\mathbbmss T(Q_{X|U}^{(n)}\mid\fu_{i_2})$; green and amber
				mark the satellites of two different clouds. \textbf{(d)}~Satellite expurgation discards every
				satellite lying within distance $n\epsilon_X$ of any other satellite, \emph{including satellites of
					other clouds} (the discarded pair near the boundary of the two clouds in (c)). The
				surviving pairs form the code $\mathcal C_n=\{(\fu_{i_2},\fx_{i_1,i_2})\}$, which keeps at least half of
				the cloud indices and, for each retained cloud, at least half of its satellite indices, except with
				doubly exponentially small probability (Theorem~\ref{Th.Packing}). All retained codewords keep the
				empirical distribution $Q_U^{(n)}$ or $Q_X^{(n)}$, so the cost constraint is unaffected by expurgation.}
			\label{Fig.Expurgation}
		\end{figure}
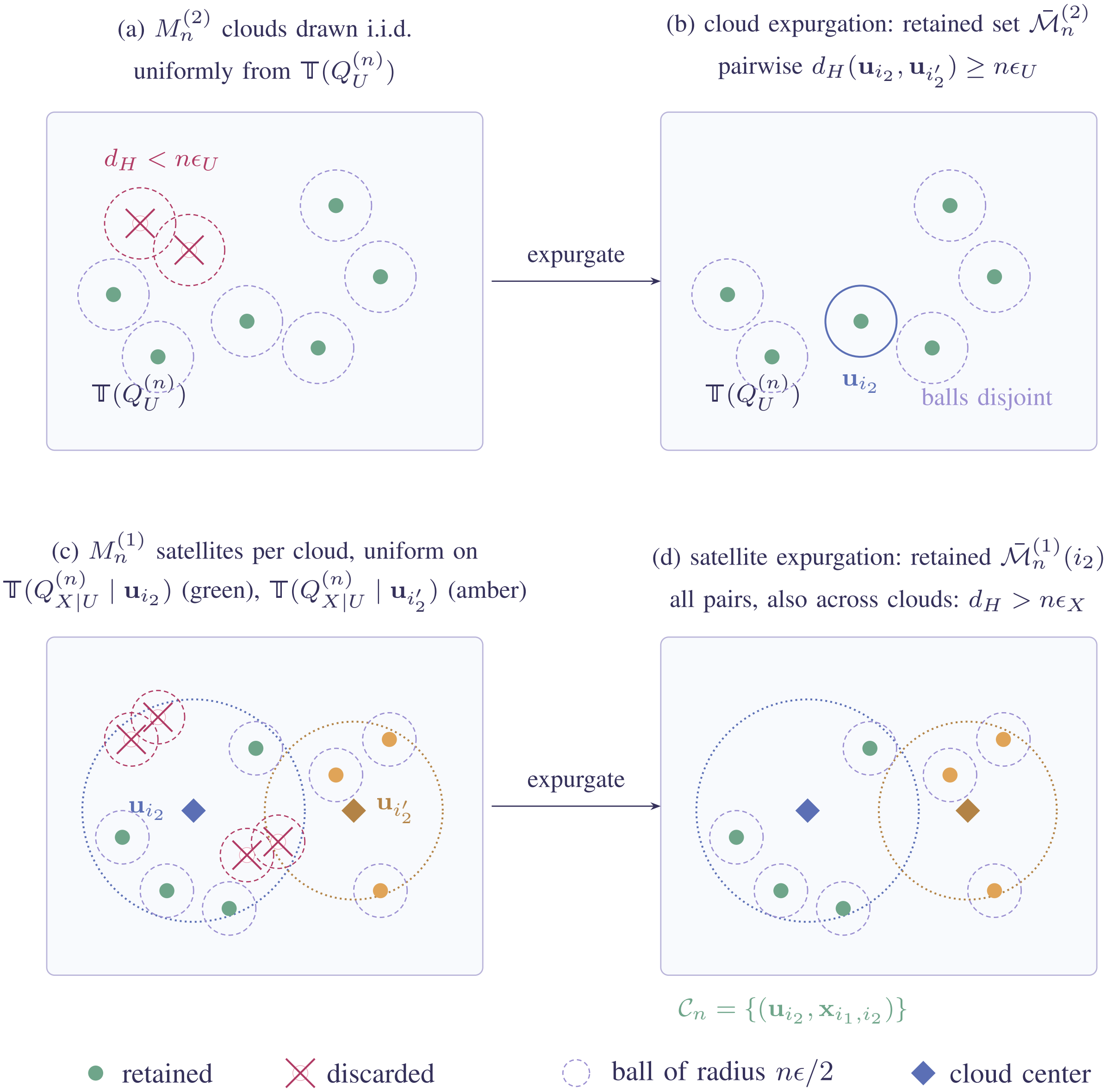

		\section{Outer Bound (Converse)}
		\label{Sec.Converse}
		
		\paragraph{Setting.}
		Throughout, $W_k^{\otimes n}\triangleq W_{Y_k|X}^{\otimes n}$ is the $n$-letter marginal
		channel to receiver $k\in\{1,2\}$, the channel is physically degraded, $W_{Y_2|X}=W_{Y_1|X}V_{Y_2|Y_1}$, and
		\begin{equation}
			\mathbbmss S_n(\Gamma)\triangleq\bigl\{\fx\in\mathbbmss X^n:\
			\boldsymbol{\Phi}(\fx)\le\Gamma\bigr\}
		\end{equation}
		is the set of cost-feasible input sequences. Let $(\mathbbmss C_n,\mathcal D_n^{(1)},\mathcal D_n^{(2)})$ be an
		$(n,M_n^{(1)},M_n^{(2)},\lambda_{\mathrm I},\lambda_{\mathrm{II}})$-identification code with
		$\lambda_{\mathrm I}+\lambda_{\mathrm{II}}<1$ satisfying the input-cost constraint. In particular,
		\begin{align}
			P_{\mathrm I,k}(i_1,i_2)&\le\lambda_{\mathrm I}, \quad k=1,2, &&(i_1,i_2)\in\M_n, \label{Eq.UseTypeI}\\
			P_{\mathrm{II},1}(i_1,i_2,j_1,j_2)&\le\lambda_{\mathrm{II}}, &&(i_1,i_2,j_1,j_2)\in\mathbbmss J_1,\label{Eq.UseTypeII1}\\
			P_{\mathrm{II},2}(i_1,i_2,j_2)&\le\lambda_{\mathrm{II}}, &&(i_1,i_2,j_2)\in\mathbbmss J_2.\label{Eq.UseTypeII2}
		\end{align}
		Define
		\begin{equation}
			\mathsf C_D(\mathsf W)\triangleq\max_{P_X:\ \mathbb E[\Phi(X)]\le\Gamma}H(g_1(X)),
		\end{equation}
		where $g_1$ is defined below ($g_1=\mathrm{id}$ if the rows of $W_{Y_1|X}$ are pairwise distinct, in which case $\mathsf C_D=\max H(X)$).
		
		\paragraph{Equivalence classes of the two receivers.}
		For $k=1,2$ define $x\sim_kx'$ iff $W_{Y_k|X}(\cdot|x)=W_{Y_k|X}(\cdot|x')$. Let
		$g_k:\mathbbmss X\to\mathbbmss G_k$ be the quotient map, extended letterwise to $g_k^n:\mathbbmss X^n\to\mathbbmss G_k^n$,
		and write $g\triangleq g_2$. Set
		$\mathsf C_D^{(2)}\triangleq\max_{P_X:\,\mathbb E[\Phi(X)]\le\Gamma}H(g(X))$.
		No assumption on the rows of $W_{Y_1|X}$ or $W_{Y_2|X}$ is made: ``distinct rows'' for receiver $k$ means exactly $g_k=\mathrm{id}$.
		
		\begin{lemma}[Degradation and Distinct Rows]
			\label{Lem.DegDistinct}
			If $x\sim_1x'$ then $x\sim_2x'$. Hence $g=h\circ g_1$ for some map $h$, and
			$H(g(X))\le H(g_1(X))\le H(X)$ for every $P_X$. In particular, if the rows of $W_{Y_2|X}$ are pairwise
			distinct, then so are the rows of $W_{Y_1|X}$, i.e., $g=g_1=\mathrm{id}$.
		\end{lemma}
		\begin{proof}
			$W_{Y_2|X}(y_2|x)=\sum_{y_1}W_{Y_1|X}(y_1|x)V_{Y_2|Y_1}(y_2|y_1)$ depends on $x$ only through the row
			$W_{Y_1|X}(\cdot|x)$. The remaining claims are the contrapositive and the fact that $H$ cannot increase under a deterministic map.
		\end{proof}
		
		\subsection{Distinct Codewords}
		
		\begin{lemma}[Distinct Codewords for Receiver 1]
			\label{Lem.Converse1}
			If $(i_1,i_2)\neq(j_1,j_2)$, then $g_1^n(\fc_{i_1,i_2})\neq g_1^n(\fc_{j_1,j_2})$; in particular $\fc_{i_1,i_2}\neq\fc_{j_1,j_2}$.
		\end{lemma}
		\begin{proof}
			Suppose $g_1^n(\fc_{i_1,i_2})=g_1^n(\fc_{j_1,j_2})$. Since the channel is memoryless and $x\sim_1x'$ means equal output laws,
			$W_1^{\otimes n}(\cdot|\fc_{i_1,i_2})=W_1^{\otimes n}(\cdot|\fc_{j_1,j_2})\eqqcolon Q$.
			Then $(i_1,i_2,j_1,j_2)\in\mathbbmss J_1$ and
			$P_{\mathrm I,1}(j_1,j_2)+P_{\mathrm{II},1}(i_1,i_2,j_1,j_2)=Q\bigl((\mathbbmss D^{(1)}_{j_1,j_2})^c\bigr)+Q\bigl(\mathbbmss D^{(1)}_{j_1,j_2}\bigr)=1$,
			while \eqref{Eq.UseTypeI}, \eqref{Eq.UseTypeII1} give $\le\lambda_{\mathrm I}+\lambda_{\mathrm{II}}<1$, a contradiction.
		\end{proof}
		
		\begin{lemma}[Distinct Codewords for Receiver 2]
			\label{Lem.Converse2}
			If $i_2\neq j_2$, then $g^n(\fc_{i_1,i_2})\neq g^n(\fc_{j_1,j_2})$ for all $i_1,j_1$; in particular $\fc_{i_1,i_2}\neq\fc_{j_1,j_2}$.
		\end{lemma}
		\begin{proof}
			If $g^n(\fc)=g^n(\fc')$, then $W_2^{\otimes n}(\cdot|\fc)=W_2^{\otimes n}(\cdot|\fc')=:Q$. With $\fc=\fc_{j_1,j_2}$ and
			$\fc'=\fc_{i_1,i_2}$, $(i_1,i_2,j_2)\in\mathbbmss J_2$ and
			$P_{\mathrm I,2}(j_1,j_2)+P_{\mathrm{II},2}(i_1,i_2,j_2)=Q\bigl((\mathbbmss D^{(2)}_{j_2})^c\bigr)+Q\bigl(\mathbbmss D^{(2)}_{j_2}\bigr)=1$,
			contradicting \eqref{Eq.UseTypeI}, \eqref{Eq.UseTypeII2}.
		\end{proof}
		
		\begin{corollary}[Injectivity]
			\label{Cor.Injective}
			The map $(i_1,i_2)\mapsto g_1^n(\fc_{i_1,i_2})$ is injective on $\M_n$; hence $\mathbbmss C_n$ contains $M_n^{(1)}M_n^{(2)}$
			distinct codewords, each in $\mathbbmss S_n(\Gamma)$, with pairwise distinct $g_1^n$-images.
		\end{corollary}
		
		\begin{corollary}[Disjoint Clouds]
			\label{Lem.CloudDisjoint}
			The sets $\mathbbmss G_{i_2}\triangleq\{g^n(\fc_{i_1,i_2})\}_{i_1\in\M_n^{(1)}}\subseteq\mathbbmss G_2^n$ are nonempty and pairwise disjoint (Lemma~\ref{Lem.Converse2}).
		\end{corollary}
		
		\subsection{Counting via Types}
		
		\begin{lemma}[Dominant Type]
			\label{Lem.DominantType}
			Let $p_n\triangleq(n+1)^{|\mathbbmss X|}$. There exists a cost-feasible $n$-type $P_n$ ($\mathbb E_{P_n}[\Phi]\le\Gamma$) such that,
			with $X\sim P_n$,
			\begin{align}
				\text{(i)}\quad & M_n^{(1)}M_n^{(2)}\le p_n\,2^{nH(g_1(X))},\\
				\text{(ii)}\quad & M_n^{(2)}\le p_n\,2^{nH(g(X))}.
			\end{align}
		\end{lemma}
		\begin{proof}
			By Corollary~\ref{Cor.Injective} the codewords are $M_n^{(1)}M_n^{(2)}$ distinct elements of $\mathbbmss S_n(\Gamma)$, which is a
			union over at most $p_n$ cost-feasible types. Let $P_n$ be a type containing the largest number $N\ge M_n^{(1)}M_n^{(2)}/p_n$ of codewords.
			These $N$ codewords have pairwise distinct $g_1^n$-images (Corollary~\ref{Cor.Injective}), all of the same type, namely the law of $g_1(X)$.
			Hence $N\le|\mathbbmss T(P_{g_1(X)})|\le2^{nH(g_1(X))}$, proving (i).
			
			For (ii), let $N(i_2)=|\{i_1:\fc_{i_1,i_2}\in\mathbbmss T(P_n)\}|\le M_n^{(1)}$ and $K=|\{i_2:N(i_2)\ge1\}|$.
			Then $N\le KM_n^{(1)}$, so $K\ge M_n^{(2)}/p_n$. Each of these $K$ clouds contains a codeword of type $P_n$, whose $g^n$-image has the type of $g(X)$.
			By Corollary~\ref{Lem.CloudDisjoint} these images are distinct, so $K\le2^{nH(g(X))}$.
		\end{proof}
		
		\subsection{Outer Bound for the Degraded BC}
		
		\begin{theorem}[Outer bound]\label{Th.OuterRefined}
			Every achievable pair $(R_1,R_2)$ satisfies, for some $P_X$ with $\mathbb E[\Phi(X)]\le\Gamma$,
			\begin{align}
				R_2&\le H(g(X)),\label{Eq.R2}\\
				R_1+R_2&\le H(g_1(X)).\label{Eq.Rsum}
			\end{align}
			Consequently the achievable region lies in
			$\mathcal R_{\mathrm{out}}'\triangleq\bigcup_{P_X:\,\mathbb E\Phi\le\Gamma}\{R_2\le H(g(X)),\,R_1+R_2\le H(g_1(X))\}
			\subseteq\mathcal R_{\mathrm{out}}\triangleq\{R_1+R_2\le\mathsf C_D(\mathsf W),\ R_2\le\mathsf C_D^{(2)}\}$.
		\end{theorem}
		\begin{proof}
			Take $P_n$ from Lemma~\ref{Lem.DominantType}. Since $M_n^{(1)}M_n^{(2)}\le|\mathbbmss X|^n$ (Corollary~\ref{Cor.Injective}),
			$\frac1n\log M_n^{(k)}\le\log|\mathbbmss X|$. Pass to a subsequence with $P_n\to P^\star$ and $\frac1n\log M_n^{(k)}\to m_k$.
			The cost-feasible set is closed, $H(g_1(\cdot))$ and $H(g(\cdot))$ are continuous, and $\frac1n\log p_n\to0$, so
			$m_1+m_2\le H(g_1(X^\star))$ and $m_2\le H(g(X^\star))$. Finally $R_k\le\liminf\frac1n\log M_n^{(k)}\le m_k$.
		\end{proof}
		
		\begin{remark}[Which rows are distinct: all cases]
			Lemma~\ref{Lem.DegDistinct} gives $g=h\circ g_1$, so $H(g(X))\le H(g_1(X))\le H(X)$.
			\begin{itemize}
				\item[(a)] \emph{$W_{Y_2|X}$ has distinct rows.} Then $g=g_1=\mathrm{id}$ (so $W_{Y_1|X}$ has distinct rows automatically), \eqref{Eq.R2} is implied by
				\eqref{Eq.Rsum}, and the region is the triangle $R_1+R_2\le\max H(X)$.
				\item[(b)] \emph{$W_{Y_1|X}$ distinct, $W_{Y_2|X}$ not.} $g_1=\mathrm{id}$, $g$ is a nontrivial coarsening, and both constraints are active.
				\item[(c)] \emph{$W_{Y_1|X}$ not distinct (hence neither is $W_{Y_2|X}$).} Inputs in the same $\sim_1$-class are interchangeable for both receivers, so the
				effective input alphabet is $\mathbbmss G_1$ with cost $\Phi_1(a)=\min_{x\in a}\Phi(x)$, and $\max_{P_X}H(g_1(X))$ equals the maximum of $H(G)$ over $\mathbb E\Phi_1(G)\le\Gamma$.
				Using $H(X)$ here would overcount and give a valid but loose bound.
				\item[(d)] \emph{Degenerate cases.} If all rows of $W_{Y_2|X}$ coincide, $g$ is constant, $R_2=0$ ($M_n^{(2)}=1$ in effect). If all rows of $W_{Y_1|X}$ coincide, $R_1=R_2=0$.
			\end{itemize}
			With $U\triangleq g(X)$, $U\!-\!X\!-\!Y_2$ holds trivially and $I(X;Y_2|U)=0$; moreover the rows of the effective channel $W^*_{Y_2|U}$ are pairwise distinct by the definition of $g$,
			which is the condition used in the achievability. A matching achievability is not proved here.
		\end{remark}
		
		\subsection{Illustration of the Outer Region}

	\begin{figure}[t]
		\centering
		\input{Outer_Trapezoid1}
		\caption{\textbf{Outer bound, trapezoid.} (illustrative numbers $H(X)=3.4$, $H(g(X))=1.8$, $\mathsf C_D=4$, $\mathsf C_D^{(2)}=2.5$; assuming $g_1=\mathrm{id}$, so $H(g_1(X))=H(X)$).
			Light blue: the converse region $\{R_2\le H(g(X)),\,R_1+R_2\le H(X)\}$ for one fixed $P_X$. The true outer bound $\mathcal R_{\mathrm{out}}'$ is the union of such regions over all
			cost-feasible $P_X$. Violet: its relaxation $\mathcal R_{\mathrm{out}}$ obtained by maximizing the two bounds separately, which is generally looser than the union.}
		\label{Fig.OuterRegion}
	\end{figure}
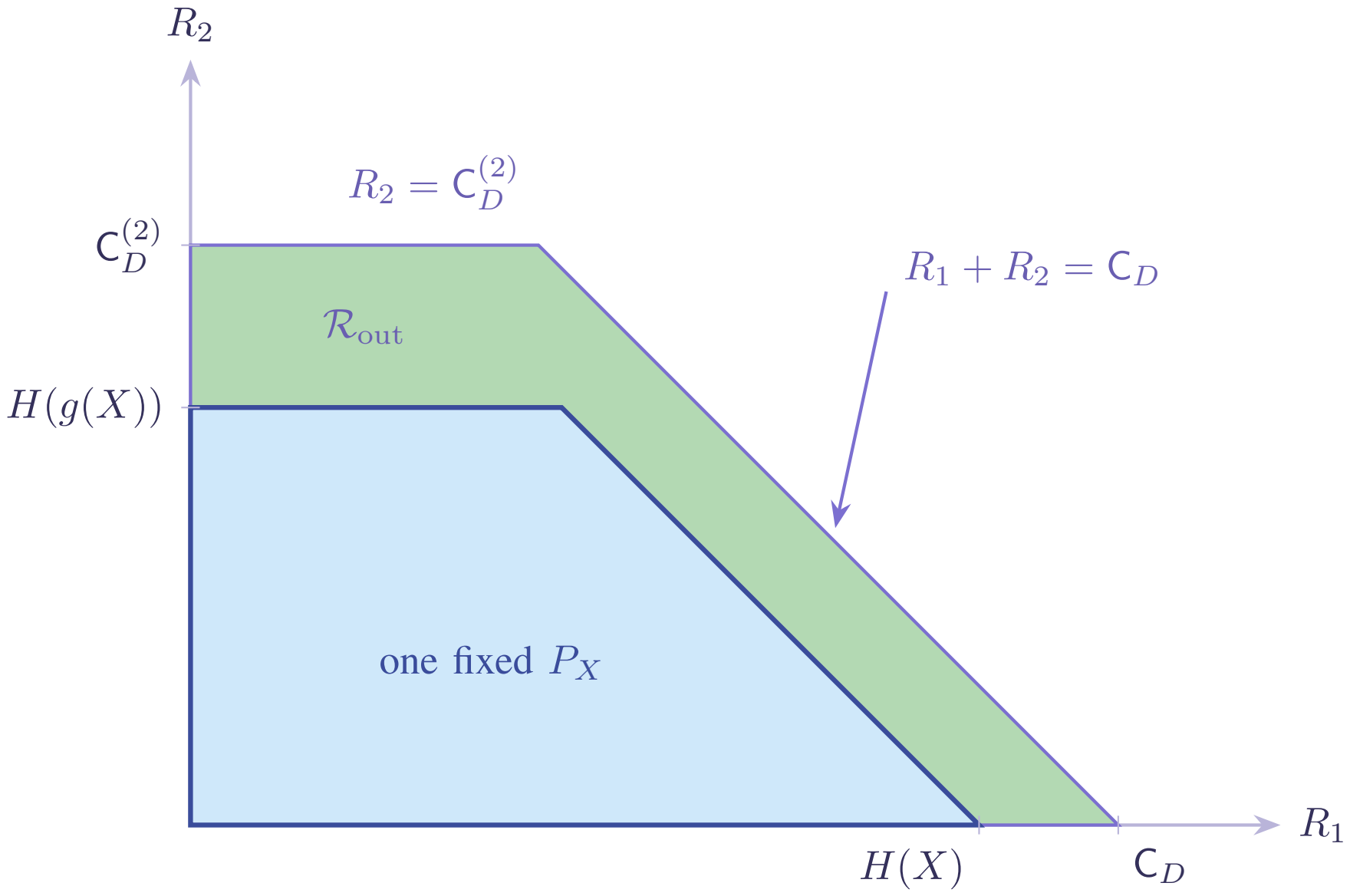

	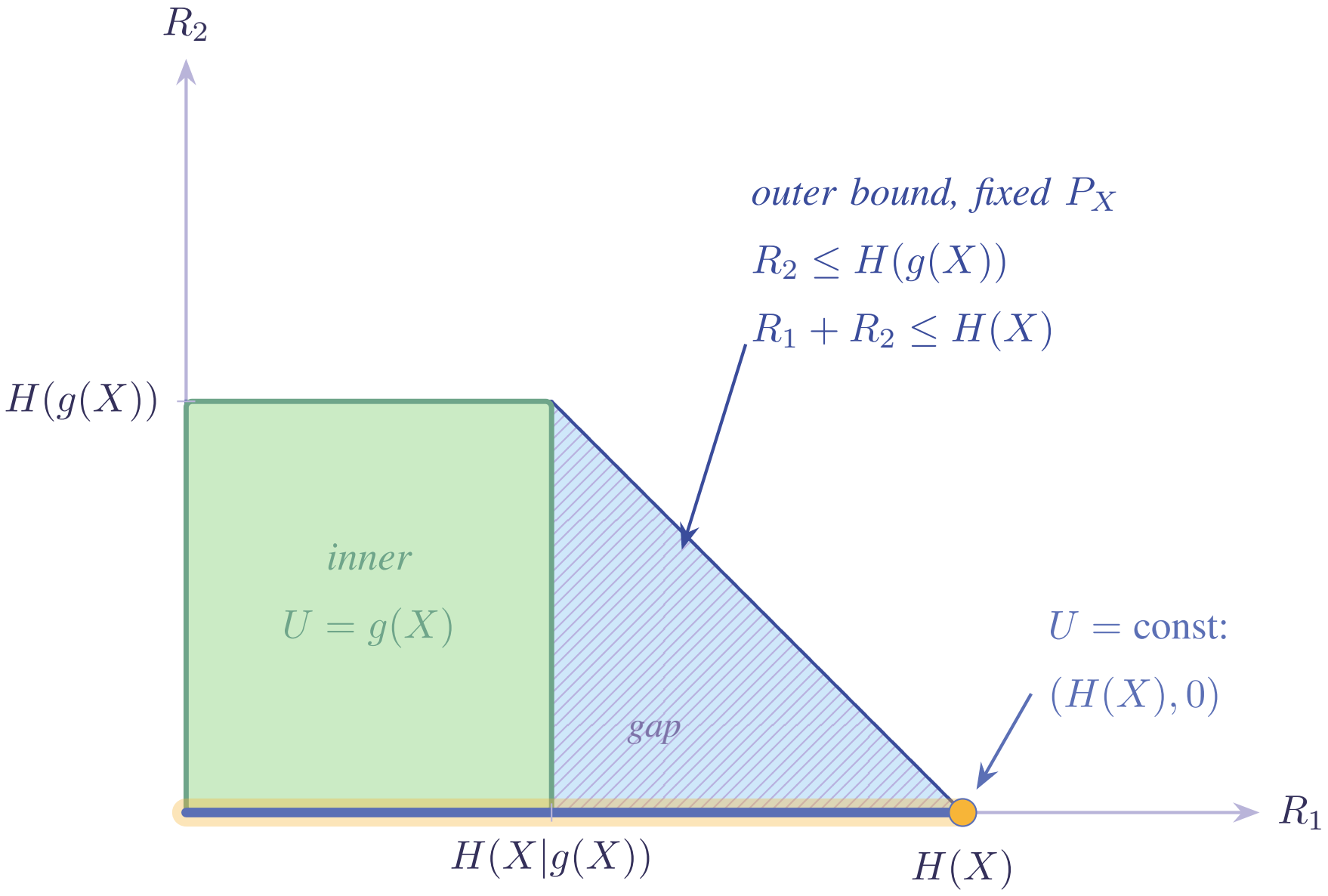
\begin{figure}[t]
		\centering
		\input{Inner_vs_Outer}
		\caption{\textbf{Inner versus outer region for a fixed $P_X$.} The
			illustrative numbers and scale are the same as in
			Fig.~\ref{Fig.OuterRegion}. For $U=g(X)$, where $g$ merges inputs that
			receiver~2 cannot distinguish, $H(U|X)=0$ and the packing region is the
			green rectangle $[0,H(X|g(X))]\times[0,H(g(X))]$. Taking $U$ constant adds
			the segment $R_2=0$, $R_1\le H(X)$. The hatched triangle is the gap to the
			converse region $\{R_2\le H(g(X)),\,R_1+R_2\le H(X)\}$ (dashed outline).
			The full inner region is the union over $P_{UX}$, and the full outer region
			is the union over $P_X$. Neither is convexified, and the inner region
			assumes that the decoding conditions hold.}
		\label{Fig.InnerVsOuter}
	\end{figure}

	\paragraph{Reading Figs.~\ref{Fig.OuterRegion} and~\ref{Fig.InnerVsOuter} together.}
	Both figures use the same axes, the same scale and the same illustrative numbers, and the light-blue region with the ink-blue border is the \emph{same object} in both:
	the converse region $\{R_2\le H(g(X)),\,R_1+R_2\le H(X)\}$ for one fixed $P_X$, a trapezoid with corners $(0,0)$, $(H(X),0)$, $(H(X|g(X)),H(g(X)))$ and $(0,H(g(X)))$.
	They answer different questions, which is why they look different.
	Figure~\ref{Fig.OuterRegion} is about the \emph{converse as a whole}: it shows that this trapezoid is contained in the violet region $\mathcal R_{\mathrm{out}}$, obtained by maximizing the two bounds
	separately over $P_X$, so two nested filled trapezoids appear and no achievability.
	Figure~\ref{Fig.InnerVsOuter} is about the \emph{gap between achievability and converse for one $P_X$}: it keeps the trapezoid as an ink-blue outline, fills the part reached by the packing construction
	(green, $U=g(X)$) and hatches what is left (light blue), and adds the point $(H(X),0)$ reached by constant $U$ (teal).
	Consequently, Fig.~\ref{Fig.OuterRegion} has a corner at $(\mathsf C_D,0)$ beyond the trapezoid's $(H(X),0)$, whereas in Fig.~\ref{Fig.InnerVsOuter} the point $(H(X),0)$ is where the inner and outer bounds meet.
	The numbers are consistent: $H(X|g(X))=H(X)-H(g(X))=1.6$, so the rectangle's upper-right corner lies on the slanted edge of the trapezoid.
	Both figures assume $g_1=\mathrm{id}$ (distinct rows of $W_{Y_1|X}$, automatic if $W_{Y_2|X}$ has distinct rows); in general read $H(g_1(X))$ for $H(X)$.

		\section{Summary and Discussions}
		\label{Sec.SummaryDiscussions}

		\section*{Acknowledgments}

		\section{Proof of Lemma \ref{Lem.Hoeffding_Ineq};}
		\label{App.Hoeffding_Ineq}

		Let \(S_n=\sum_{t=1}^n(Z_t-\mathbb E[Z_t])\). By independence and Hoeffding's lemma, for every \(\lambda>0\),
		\[
		\mathbb E[e^{\lambda S_n}]
		=\prod_{t=1}^n
		\mathbb E[e^{\lambda(Z_t-\mathbb E[Z_t])}]
		\leq \exp\left(\frac{n\lambda^2}{8}\right).
		\]
		By Markov's inequality,
		\[
		\begin{aligned}
			\Pr(S_n\geq n\alpha)
			&\leq e^{-\lambda n\alpha}
			\mathbb E[e^{\lambda S_n}]\\
			&\leq \exp\left(-\lambda n\alpha+
			\frac{n\lambda^2}{8}\right).
		\end{aligned}
		\]
		Choosing \(\lambda=4\alpha\) gives
		\[
		\Pr(S_n\geq n\alpha)\leq e^{-2n\alpha^2}.
		\]
		Applying the same argument to \(-S_n\) yields
		\[
		\Pr(S_n\leq-n\alpha)\leq e^{-2n\alpha^2}.
		\]
		The result follows from the union bound. \(\square\)

		\section{Conclusions and Future Directions}
		\label{sec:conclusions}
		
		The results developed in this paper provide a framework for studying the role of cloud-center separation and the distinguishability of the induced output distributions in the analysis of broadcast-channel coding schemes. A central element of our approach is the connection between the geometric separation of auxiliary sequences and the statistical distinguishability of the corresponding conditional output distributions. In particular, the analysis exploits the fact that sufficiently separated cloud centers induce conditional typical-output sets whose intersection has exponentially smaller cardinality than the individual sets. This property provides an important mechanism for controlling the overlap between competing codeword clouds and, consequently, for establishing the desired coding-theoretic bounds.
		
		An important aspect of the analysis is the role played by the effective channel $W^*_{Y_2|U}$. Under the assumption that its rows are pairwise distinct over $\operatorname{supp}(P_U)$, Hamming separation between cloud centers can be translated into an exponential reduction in the cardinality of the intersection of their conditional typical-output sets. Although this assumption facilitates the analysis and provides a convenient sufficient condition, it also raises several questions concerning the extent to which the underlying argument can be generalized. In particular, it is natural to ask whether strict pairwise distinguishability is necessary, or whether the same conclusions can be obtained under weaker conditions that account for the statistical distinguishability of the channel rows and the actual positions at which competing cloud centers differ. 
		
		We discuss several directions that may lead to further developments.

		\subsection{Generalized distinguishability and effective separation}
		
		An interesting direction for future research concerns the distinguishability condition imposed on the effective channel $W^*_{Y_2|U}$. In the present analysis, pairwise distinctness of its rows over $\operatorname{supp}(P_U)$ provides a convenient sufficient condition for translating Hamming separation between cloud centers into an exponential reduction in the cardinality of the intersection of their conditional typical-output sets. However, this condition may be stronger than fundamentally necessary. Indeed, the essential requirement is not necessarily that every pair of distinct auxiliary symbols induce different output distributions, but rather that the cloud centers differ sufficiently often in positions where the corresponding rows of the effective channel are statistically distinguishable.
		
		To formalize this observation, define an equivalence relation on $\mathbbmss U$ by
		\begin{equation}
			u\sim u'
			\quad\Longleftrightarrow\quad
			W^*_{Y_2|U}(\cdot|u)
			=
			W^*_{Y_2|U}(\cdot|u').
		\end{equation}
		The corresponding quotient alphabet is denoted by
		\begin{equation}
			\overline{\mathbbmss U}
			\triangleq \mathbbmss U/{\sim}.
		\end{equation}
		Symbols belonging to the same equivalence class are statistically indistinguishable through the effective channel. Consequently, ordinary Hamming separation between cloud centers may fail to guarantee the required exponential reduction in the intersection cardinality when some distinct auxiliary symbols belong to the same equivalence class.
		
		A potentially more general approach would be to replace the ordinary Hamming distance with an effective distance that counts only positions at which the corresponding channel rows differ. Specifically, for two sequences $\mathbf u,\mathbf u'\in\mathbbmss U^n$, define
		\begin{equation}
			d_{\mathrm{eff}}(\mathbf u,\mathbf u')
			\triangleq
			\left|
			\left\{
			t\in\{1,\ldots,n\}:
			W^*_{Y_2|U}(\cdot|u_t)
			\neq
			W^*_{Y_2|U}(\cdot|u'_t)
			\right\}
			\right|.
		\end{equation}
		One could then investigate expurgation procedures that guarantee
		\begin{equation}
			d_{\mathrm{eff}}(\mathbf u,\mathbf u')
			\geq n\epsilon_{\mathrm{eff}}
		\end{equation}
		for every pair of distinct retained cloud centers, and establish a corresponding intersection bound in terms of this effective distance. Such a refinement could relax the pairwise distinctness assumption on the rows of $W^*_{Y_2|U}$, potentially enlarging the class of admissible auxiliary distributions and effective channels.
		
		An alternative, and potentially more powerful, refinement is to quantify distinguishability rather than merely classify channel rows as identical or different. For two probability distributions $P$ and $Q$, their Chernoff information is defined as
		\begin{equation}
			C(P,Q)
			\triangleq
			-\min_{0\leq s\leq 1}
			\log\left(
			\sum_y P(y)^sQ(y)^{1-s}
			\right).
		\end{equation}
		For the effective channel, this gives the pairwise distinguishability measure
		\begin{equation}
			\kappa(u,u')
			\triangleq
			C\left(
			W^*_{Y_2|U}(\cdot|u),
			W^*_{Y_2|U}(\cdot|u')
			\right).
		\end{equation}
		In particular,
		\begin{equation}
			\kappa(u,u')=0
			\quad\Longleftrightarrow\quad
			u\sim u'.
		\end{equation}
		This suggests defining a weighted effective distance between two cloud centers as
		\begin{equation}
			d_{\mathrm{Ch}}(\mathbf u,\mathbf u')
			\triangleq
			\sum_{t=1}^{n}\kappa(u_t,u'_t).
		\end{equation}
		Unlike the ordinary effective Hamming distance, this quantity also accounts for the degree of statistical distinguishability at each position. Two pairs of auxiliary symbols may induce different output distributions, but the corresponding distributions need not be equally distinguishable. The weighted distance captures this distinction.

		A natural research objective would therefore be to establish
		intersection bounds whose exponential decay depends on a
		quantitative measure of statistical distinguishability
		between the corresponding channel rows, rather than solely
		on the Hamming distance between the input sequences.
		More specifically, one may seek to replace the minimum
		Hamming-distance condition in Lemma~\ref{Lem.Inter_Con_Typical}
		with a channel-dependent separation criterion. For instance,
		defining
		\begin{equation}
			\kappa(x,x')
			\triangleq
			C\left(
			W^*_{Y|X}(\cdot|x),
			W^*_{Y|X}(\cdot|x')
			\right),
		\end{equation}
		where $C(\cdot,\cdot)$ denotes the Chernoff information,
		one may introduce the weighted distance
		\begin{equation}
			d_{\mathrm{Ch}}(\fx,\fx')
			\triangleq
			\sum_{t=1}^{n}\kappa(x_t,x'_t).
		\end{equation}
		The objective would then be to establish conditions under
		which
		\begin{equation}
			d_{\mathrm{Ch}}(\fx,\fx')
			\geq n\kappa_0
		\end{equation}
		for some $\kappa_0>0$ implies an exponential intersection
		bound of the form
		\begin{equation}
			\frac{
				\left|
				\mathbbmss T_\delta(W^*_{Y|X}\mid\fx)
				\cap
				\mathbbmss T_\delta(W^*_{Y|X}\mid\fx')
				\right|
			}{
				\left|
				\mathbbmss T_\delta(W^*_{Y|X}\mid\fx)
				\right|
			}
			\leq
			e^{-nL_{\mathrm{Ch}}(\kappa_0)},
		\end{equation}
		where $L_{\mathrm{Ch}}(\kappa_0)>0$ is independent of $n$.
		Such a result would provide a quantitative generalization
		of Lemma~\ref{Lem.Inter_Con_Typical}, potentially allowing
		the pairwise distinctness assumption on the rows of
		$W^*_{Y|X}$ to be relaxed while retaining the exponential
		reduction in the intersection cardinality.
		
		This expression should be understood as a prospective bound whose validity and constants depend on the precise definition of conditional typicality and the assumptions imposed on the channel. Establishing such a result would provide a more quantitative understanding of the mechanism underlying the intersection bound. It would also clarify whether the relevant separation criterion is fundamentally combinatorial, as in Hamming distance, or statistical, as captured by the distinguishability of the induced output distributions.
		
		The quotient-alphabet formulation offers another way to pursue this question. Since symbols within the same equivalence class induce identical rows of the effective channel, one may investigate whether the relevant expurgation argument can be carried out directly over $\overline{\mathbbmss U}$. This would effectively eliminate distinctions between auxiliary symbols that cannot be observed through the effective channel. The resulting analysis could reveal whether the original alphabet is essential to the coding argument or whether the fundamental geometric and statistical properties are determined by its quotient representation.
		
		\subsection{Extension to more general broadcast channels}
		
		A second important direction concerns the extension of the proposed framework to more general broadcast channels. The present analysis relies on a particular effective-channel representation and on structural properties that permit the use of conditional typical-output sets and cloud-center separation. It is natural to investigate whether these ideas can be extended to arbitrary discrete memoryless broadcast channels, without requiring the same structural assumptions on the channel or its auxiliary random variables.
		
		Consider a general discrete memoryless broadcast channel characterized by
		\begin{equation}
			W_{Y_1,Y_2|X}(y_1,y_2|x),
		\end{equation}
		where the transmitter wishes to communicate independent messages to two receivers. A central difficulty in extending the present approach is that the statistical dependence between the receivers' outputs, together with the structure of the encoding distribution, may lead to more complicated effective channels and conditional typicality relations.
		
		One possible approach is to identify, for a given auxiliary-variable representation, the corresponding effective channel governing the output distribution relevant to the cloud-center analysis. More generally, suppose that an auxiliary random variable $U$ induces a channel of the form
		\begin{equation}
			W^*_{Y_2|U}(y_2|u)
			=
			\sum_x P_{X|U}(x|u)
			W_{Y_2|X}(y_2|x),
		\end{equation}
		whenever this representation is appropriate for the coding construction under consideration. The question then becomes whether the separation and intersection arguments developed here can be applied to this induced channel, and under what additional conditions the resulting estimates remain sufficiently strong to establish the desired coding bounds.
		
		An especially interesting case is that of non-degraded broadcast channels. In such channels, neither receiver's observation can necessarily be regarded as a stochastic degradation of the other's. Consequently, arguments that rely on a particular ordering of the receivers' observations may no longer be directly applicable. Nevertheless, the statistical distinguishability of the induced output distributions remains meaningful, suggesting that an approach based on effective separation could potentially provide a useful alternative.
		
		It would also be worthwhile to investigate the applicability of the method to less-noisy, more-capable, and other structured classes of broadcast channels. These classes impose different statistical or information-theoretic relationships between the receivers' observations. Determining which of these properties are sufficient to preserve the intersection estimates, and which are unnecessary for the argument, could help identify the precise channel assumptions underlying the proposed framework.
		
		Ultimately, a broader extension would seek to characterize the conditions under which the geometric separation of auxiliary sequences translates into sufficient statistical separation at the relevant receivers. Such a characterization could provide a unified approach to a wider class of broadcast-channel coding problems and clarify the relationship between auxiliary-variable design, effective-channel distinguishability, and the achievable communication rates.
		
		\subsection{Sharper intersection estimates and quantitative channel parameters}
		
		Another direction concerns the possibility of obtaining sharper bounds on the intersection cardinality of conditional typical-output sets. The current distinguishability condition is qualitative: two channel rows are either identical or distinct. However, distinct probability distributions can be arbitrarily close, and therefore the mere fact that two rows differ does not necessarily quantify the strength of the resulting separation.
		
		A more refined analysis could exploit quantitative measures of statistical distance, such as total variation distance,
		\begin{equation}
			\|P-Q\|_{\mathrm{TV}}
			=
			\frac{1}{2}\sum_y |P(y)-Q(y)|,
		\end{equation}
		or the Hellinger distance,
		\begin{equation}
			H^2(P,Q)
			=
			1-\sum_y\sqrt{P(y)Q(y)}.
		\end{equation}
		These quantities measure the degree of statistical distinguishability between two distributions and may provide alternative tools for deriving intersection bounds.
		
		For example, one may define
		\begin{equation}
			\delta(u,u')
			\triangleq
			\left\|
			W^*_{Y_2|U}(\cdot|u)
			-
			W^*_{Y_2|U}(\cdot|u')
			\right\|_{\mathrm{TV}},
		\end{equation}
		and consider the accumulated separation
		\begin{equation}
			d_{\mathrm{TV}}(\mathbf u,\mathbf u')
			=
			\sum_{t=1}^{n}\delta(u_t,u'_t).
		\end{equation}
		A natural question is whether a lower bound of the form
		\begin{equation}
			d_{\mathrm{TV}}(\mathbf u,\mathbf u')
			\geq n\delta_0
		\end{equation}
		for some $\delta_0>0$ is sufficient to obtain a uniform exponential reduction in the intersection cardinality.
		
		Such an investigation would have two advantages. First, it would distinguish between pairs of channel rows that are only marginally different and those that are substantially different. Second, it could lead to explicit bounds in terms of intrinsic channel parameters, making the dependence of the final estimates on the underlying channel more transparent.
		
		A particularly interesting possibility is to identify a single statistical quantity that simultaneously governs the expurgation procedure and the resulting intersection exponent. This would connect the combinatorial properties of the cloud-center codebook to the statistical properties of the effective channel in a more direct manner.
		
		\subsection{Auxiliary-variable optimization and code construction}
		
		The choice of auxiliary random variables plays a fundamental role in broadcast-channel coding. In the present framework, the distribution $P_U$ determines the set of admissible auxiliary sequences, while the induced effective channel determines how distinguishable these sequences are at the relevant receiver.
		
		This raises a natural optimization problem: rather than treating the auxiliary distribution as fixed, one could jointly optimize the information-theoretic quantities appearing in the achievable bound and the statistical separation induced by the corresponding effective channel.
		
		In particular, one may consider an optimization of the general form
		\begin{equation}
			\max_{P_U,P_{X|U}}
			\quad
			\mathcal R(P_U,P_{X|U})
		\end{equation}
		subject to
		\begin{equation}
			 D(P_U,P_{X|U})
		\geq \delta_0,
		\end{equation}
		where $\mathcal R$ denotes the relevant achievable rate expression and $D$ represents an appropriate measure of effective distinguishability. The precise form of these quantities depends on the coding theorem and the channel model under consideration.
		
		This formulation highlights a potentially important tradeoff. An auxiliary distribution that is optimal from the perspective of the mutual-information terms may not necessarily induce a sufficiently distinguishable effective channel. Conversely, imposing stronger distinguishability requirements may reduce the set of admissible auxiliary distributions and, consequently, the achievable rates.
		
		Understanding this tradeoff could lead to improved auxiliary-variable selection procedures and potentially to sharper achievable regions. It may also reveal whether the strict row-distinctness condition can be incorporated directly into the optimization or whether it is more advantageous to optimize over equivalence classes of auxiliary symbols.
		
		From a constructive perspective, another relevant question is how to design cloud-center codebooks satisfying the required effective separation. Standard minimum-distance code constructions provide a natural starting point, but the appropriate distance may be channel-dependent and weighted rather than ordinary Hamming distance. Developing explicit constructions or efficient expurgation algorithms for such codebooks could make the theoretical framework more constructive and potentially improve its applicability.

		\subsection{Finite-blocklength analysis and second-order refinements}
		
		The results also motivate a finite-blocklength investigation. In particular, although Lemma~\ref{Lem.Inter_Con_Typical} establishes an exponential reduction in the cardinality of the intersection of two conditional typical sets, it is primarily an asymptotic statement: the constants $\delta$ and $L(\epsilon)$ are independent of $n$, and the bound holds for all sufficiently large blocklengths. A more refined analysis could investigate the precise dependence of the intersection bound on the blocklength, the typicality parameter, and the minimum Hamming distance between the cloud centers. More specifically, one could seek nonasymptotic refinements of the form
		\begin{equation}
			\frac{
				\left|
				\mathbbmss T_\delta(W^*_{Y|X}\mid\fx)
				\cap
				\mathbbmss T_\delta(W^*_{Y|X}\mid\fx')
				\right|
			}{
				\left|
				\mathbbmss T_\delta(W^*_{Y|X}\mid\fx)
				\right|
			}
			\leq
			\exp\left\{
			-nL(\epsilon)+r_n(\epsilon,\delta)
			\right\},
		\end{equation}
		for all $\fx,\fx'\in\mathbbmss T_\delta(p_X)$ satisfying
		$d_{\mathrm H}(\fx,\fx')\geq n\epsilon$, where
		$r_n(\epsilon,\delta)$ denotes a finite-blocklength correction term satisfying
		\[
		\lim_{n\to\infty}\frac{r_n(\epsilon,\delta)}{n}=0.
		\]
		Such a refinement would make explicit the gap between the finite-blocklength intersection bound and its asymptotic exponential decay, thereby providing a more precise characterization of the rate at which the asymptotic behavior established in Lemma~\ref{Lem.Inter_Con_Typical} is approached.
		
		Beyond the intersection estimate itself, it would be interesting to investigate the implications of such nonasymptotic refinements for the overall coding argument. In particular, sharper control of the intersection cardinalities could lead to improved finite-blocklength bounds on the relevant error probabilities and, potentially, to second-order characterizations of the achievable rates. In this context, one may seek expansions of the form
		\begin{equation}
			R(n,\varepsilon_{\mathrm{err}})
			=
			R^*
			-
			\frac{A}{\sqrt{n}}
			+
			o\left(\frac{1}{\sqrt{n}}\right),
		\end{equation}
		where $R^*$ denotes the corresponding first-order asymptotic rate, $\varepsilon_{\mathrm{err}}$ is a prescribed error probability, and $A$ is a second-order coefficient determined by the channel and the coding construction.
		
		The main challenge is to determine whether the expurgation and intersection arguments can be refined sufficiently to preserve second-order terms. This would require a more precise analysis of the empirical distributions of the cloud centers, the concentration properties of the induced conditional output distributions, and the number of admissible cloud centers after expurgation. Such an investigation could establish whether the exponential intersection bound developed in this paper can serve not only as an asymptotic tool but also as a foundation for sharper finite-blocklength characterizations.

		\subsection{Extensions beyond finite-alphabet memoryless channels}
		
		Finally, it would be interesting to investigate whether the underlying ideas extend beyond finite-alphabet discrete memoryless broadcast channels. In channels with continuous input or output alphabets, conditional typical-output sets may need to be replaced by suitable neighborhoods in probability measures or by information-spectrum formulations.
		
		In this setting, the distinction between identical and different channel rows would naturally be replaced by a suitable notion of statistical distinguishability between conditional output laws. For example, one could consider divergence-based quantities or suitable probability metrics between
		\begin{equation}
			W^*_{Y_2|U=u}
			\quad\text{and}\quad
			W^*_{Y_2|U=u'}.
		\end{equation}
		The challenge would be to establish analogues of the intersection estimates while accounting for the geometric and measure-theoretic properties of the output space.
		
		A further extension could consider channels with memory, where the effective output distribution no longer necessarily factors into a product of single-letter conditional distributions. In such cases, the relevant separation criterion may need to account for dependencies across channel uses. Determining whether an appropriate blockwise effective distance can replace the single-letter construction would be an interesting problem.
		
		More broadly, these extensions could help determine whether the connection between codeword-cloud separation and statistical distinguishability is specific to the discrete memoryless setting or reflects a more general principle in multiuser information theory.
		
		In summary, the results suggest that the relationship between auxiliary-sequence separation and the statistical distinguishability of the induced output distributions is a potentially useful organizing principle for the analysis of broadcast-channel coding schemes. A particularly promising direction is to replace strict pairwise row distinguishability with a quantitative, channel-dependent separation criterion. Beyond relaxing the assumptions of the present analysis, this perspective may lead to sharper intersection estimates, improved code constructions, and extensions to broader classes of broadcast channels. These questions remain open and provide several natural directions for further investigation.

		\section{Acknowledgement}
		
		I gratefully acknowledge Salman the Persian's audaciousness in seeking truth, which inspired me to take my first steps into the dark and daunting world of multi-user information theory. I would also like to thank Gerhard Kramer for the valuable and insightful discussion on superposition coding during my PhD studies at Technical University of Munich. I also would like to thank Uzi Pereg for helpful discussions regarding the technical proofs.

		\appendices

		\section{Proof of Lemma \ref{Lem.Dep_Cher_Bound}; Dependent Chernoff Bound}
		\label{App.Dep_Cher_Bound}

		The proof proceeds in the following steps:
		\begin{enumerate}
			\item \textbf{Define the conditional exponential-moment bounds.}
			For each \(i=1,\ldots,K\), use \(M_i(\alpha)\) to uniformly bound the conditional exponential moment of \(A_i\), given the preceding variables.
			
			\item \textbf{Apply Markov's inequality.}
			Express the desired tail probability in terms of the exponential moment
			\(\mathbb{E}[\exp(\alpha\sum_{i=1}^K A_i)]\), for \(\alpha>0\).
			
			\item \textbf{Bound the exponential moment recursively.}
			Separate the last variable \(A_K\), apply the tower property of conditional expectation, and use the measurability of the preceding sum to take it outside the conditional expectation. Then apply the definition of \(M_K(\alpha)\) to obtain a recursive bound.
			
			\item \textbf{Iterate the recursive bound.}
			Repeat the same argument for \(A_{K-1},\ldots,A_2\), obtaining an upper bound given by the product \(\prod_{i=1}^K M_i(\alpha)\).
			
			\item \textbf{Combine the bounds.}
			Substitute the resulting exponential-moment bound into Markov's inequality to obtain the claimed tail bound.
		\end{enumerate}
		
		\medskip
		We now establish each step.

		For $i=1,\ldots,K$, define
		\[
		M_i(\alpha)\triangleq
		\sup_{a^{i-1}\in\operatorname{supp}(A^{i-1})}
		\mathbb{E}\left[
		e^{\alpha A_i}\mid A^{i-1}=a^{i-1}
		\right],
		\]
		where $\operatorname{supp}(A^{i-1})$ denotes the set of
		histories having positive probability. Since $A^0$ is
		constant, we have
		\[
		M_1(\alpha)=\mathbb{E}[e^{\alpha A_1}].
		\]
		
		By Markov's inequality, for any $\alpha>0$,
		\begin{align}
			\Pr\left(\sum_{i=1}^{K}A_i\geq cK\right)
			&\leq
			e^{-\alpha cK}
			\mathbb{E}\left[
			e^{\alpha\sum_{i=1}^{K}A_i}
			\right].
			\label{eq:ahlswede_markov}
		\end{align}
		
		We now bound the exponential moment on the right-hand
		side. To this end, observe that
		\[
		e^{\alpha\sum_{i=1}^{K-1}A_i}
		\]
		is measurable with respect to the history
		$A^{K-1}=(A_1,\ldots,A_{K-1})$.

		We begin by decomposing the sum into the contribution
		of the first $K-1$ random variables and the last random
		variable $A_K$. Specifically,
		\[
		\sum_{i=1}^{K}A_i
		=
		\sum_{i=1}^{K-1}A_i+A_K.
		\]
		Using the exponential identity $e^{x+y}=e^xe^y$,
		we can rewrite the moment-generating function as
		\[
		\begin{aligned}
			\mathbb{E}\left[
			e^{\alpha\sum_{i=1}^{K}A_i}
			\right]
			&=
			\mathbb{E}\left[
			e^{\alpha\sum_{i=1}^{K-1}A_i}
			e^{\alpha A_K}
			\right].
		\end{aligned}
		\]

		We now apply the tower property of conditional
		expectation, which states that, for any integrable
		random variable $X$ and any sigma-algebra $\mathcal F$,
		\[
		\mathbb{E}[X]
		=
		\mathbb{E}\left[
		\mathbb{E}[X\mid\mathcal F]
		\right].
		\]
		In particular, we condition on the history of the
		first $K-1$ random variables, represented by
		\[
		A^{K-1}=(A_1,\ldots,A_{K-1}).
		\]
		Applying the tower property with respect to
		$\sigma(A^{K-1})$ gives
		\[
		\begin{aligned}
			\mathbb{E}\left[
			e^{\alpha\sum_{i=1}^{K-1}A_i}
			e^{\alpha A_K}
			\right] =
			\mathbb{E}\left[
			\mathbb{E}\left[
			e^{\alpha\sum_{i=1}^{K-1}A_i}
			e^{\alpha A_K}
			\mid A^{K-1}
			\right]
			\right].
		\end{aligned}
		\]

		Notice that the partial sum $\sum_{i=1}^{K-1}A_i$
		depends exclusively on the first $K-1$ random
		variables. Therefore, it is measurable with respect
		to $\sigma(A^{K-1})$. Consequently, its exponential
		can be treated as a known quantity when conditioning
		on $A^{K-1}$.
		
		More precisely, using the pull-out property of
		conditional expectation, which states that
		\[
		\mathbb{E}[XY\mid\mathcal F]
		=
		X\mathbb{E}[Y\mid\mathcal F]
		\]
		whenever $X$ is $\mathcal F$-measurable, we obtain
		\[
		\begin{aligned}
			\mathbb{E}\left[
			\mathbb{E}\left[
			e^{\alpha\sum_{i=1}^{K-1}A_i}
			e^{\alpha A_K}
			\mid A^{K-1}
			\right]
			\right]=
			\mathbb{E}\left[
			e^{\alpha\sum_{i=1}^{K-1}A_i}
			\mathbb{E}\left[
			e^{\alpha A_K}\mid A^{K-1}
			\right]
			\right].
		\end{aligned}
		\]

		Recall that $M_K(\alpha)$ is defined as the supremum
		of the conditional exponential moment of $A_K$ over
		all possible histories of the preceding random
		variables:
		\[
		M_K(\alpha)
		=
		\sup_{a^{K-1}\in\operatorname{supp}(A^{K-1})}
		\mathbb{E}\left[
		e^{\alpha A_K}
		\mid A^{K-1}=a^{K-1}
		\right].
		\]
		By the definition of the supremum, for every history
		$a^{K-1}$ in the support of $A^{K-1}$, we have
		\[
		\mathbb{E}\left[
		e^{\alpha A_K}
		\mid A^{K-1}=a^{K-1}
		\right]
		\leq M_K(\alpha).
		\]
		
		Hence, the conditional expectation is bounded above
		by $M_K(\alpha)$. Since the exponential factor
		involving the first $K-1$ random variables is
		nonnegative, multiplying both sides by this factor
		and taking expectations preserves the inequality.
		Thus,
		\[
		\begin{aligned}
			\mathbb{E}\left[
			e^{\alpha\sum_{i=1}^{K-1}A_i}
			\mathbb{E}\left[
			e^{\alpha A_K}\mid A^{K-1}
			\right]
			\right]
			&\leq
			\mathbb{E}\left[
			e^{\alpha\sum_{i=1}^{K-1}A_i}
			M_K(\alpha)
			\right]\\
			&=
			M_K(\alpha)
			\mathbb{E}\left[
			e^{\alpha\sum_{i=1}^{K-1}A_i}
			\right],
		\end{aligned}
		\]
		where the last equality follows from the fact that
		$M_K(\alpha)$ is a deterministic constant and can
		therefore be taken outside the expectation.
		
		Combining the four steps above, we obtain the desired
		recursive inequality:
		\begin{align}
			\mathbb{E}\left[
			e^{\alpha\sum_{i=1}^{K}A_i}
			\right]
			&=
			\mathbb{E}\left[
			e^{\alpha\sum_{i=1}^{K-1}A_i}
			e^{\alpha A_K}
			\right]
			\nonumber\\
			&=
			\mathbb{E}\left[
			\mathbb{E}\left[
			e^{\alpha\sum_{i=1}^{K-1}A_i}
			e^{\alpha A_K}
			\mid A^{K-1}
			\right]
			\right]
			\nonumber\\
			&=
			\mathbb{E}\left[
			e^{\alpha\sum_{i=1}^{K-1}A_i}
			\mathbb{E}\left[
			e^{\alpha A_K}\mid A^{K-1}
			\right]
			\right]
			\nonumber\\
			&\leq
			M_K(\alpha)
			\mathbb{E}\left[
			e^{\alpha\sum_{i=1}^{K-1}A_i}
			\right].
			\label{eq:ahlswede_recursion}
		\end{align}

		Applying the same argument successively to the
		remaining terms, we obtain
		\begin{align}
			\mathbb{E}\left[
			e^{\alpha\sum_{i=1}^{K}A_i}
			\right]
			&\leq
			\left(\prod_{i=2}^{K}M_i(\alpha)\right)
			\mathbb{E}[e^{\alpha A_1}] \nonumber\\
			&=
			\prod_{i=1}^{K}M_i(\alpha),
			\label{eq:ahlswede_product}
		\end{align}
		where the last equality follows from
		$M_1(\alpha)=\mathbb{E}[e^{\alpha A_1}]$.
		
		Combining \eqref{eq:ahlswede_markov} and
		\eqref{eq:ahlswede_product} yields
		\[
		\Pr\left(\frac{1}{K}\sum_{i=1}^{K}A_i\geq c\right)
		\leq
		e^{-\alpha cK}\prod_{i=1}^{K}M_i(\alpha),
		\]
		which establishes the desired inequality. Setting
		$\alpha=\ln 2$ gives the base-two specialization.

		\section{Proof of Lemma \ref{Lem.Inter_Con_Typical}; Exponential Intersection Bound for Conditional Typical Sets}
		\label{App.Inter_Con_Typical}
		
		The proof of Lemma~\ref{Lem.Inter_Con_Typical} relies on two complementary results from Ahlswede~\cite{A80}. The first, Lemma~\ref{Lem.G1}, provides the basic properties of conditional typical sets, including estimates on their cardinalities, the probabilities of individual sequences, and the corresponding conditional entropies. These estimates will be used to translate probabilistic bounds into cardinality bounds. The second, Lemma~\ref{Lem.Ahlswede8}, is a hypothesis-testing result that establishes exponential distinguishability between product distributions whose component distributions belong to two disjoint convex compact sets. We will apply it to distinct rows of the channel \(W^*_{Y|X}\) to construct a decision region that separates the output distributions induced by sufficiently different input sequences. Combining these two results allows us to establish the desired exponential bound on the relative cardinality of the intersection of the corresponding conditional typical sets.

		Throughout, for $\fx\in\mathbbmss X^n$ we write
		\[
		W^{*\otimes n}(\fy\mid\fx) \triangleq \prod_{t=1}^{n}W^*_{Y|X}(y_i\mid x_i),
		\qquad \fy\in\mathbbmss Y^n ,
		\]
		and $\mathbbmss T_\delta(W^*_{Y|X}\mid\fx)$ denotes the set of
		$(\fx,\delta)$-generated sequences
		$\mathcal G_\delta(Y^n\mid\fx)$ of \cite{A80}.

		\begin{lemma}[Conditional Typical-Set Estimates {\cite[Lem. $G_1$]{A80}}]
			\label{Lem.G1}
			Let $(X_t,Y_t)_{t=1}^\infty$ be a discrete memoryless correlated source with
			$\Pr(Y_t=y\mid X_t=x)=W^*_{Y|X}(y|x)$, and let $Y(\fx)$ be a random variable
			with distribution $W^{*\otimes n}(\cdot\mid\fx)$. Then, for every $n$:
			\begin{enumerate}
				\item[(b)] $W^{*\otimes n}(\fy\mid\fx)=\Pr\{Y(\fx)=\fy\}
				=\exp\{-H(Y(\fx))+O(\sqrt n)\}$ \; for $\fy\in\mathbbmss T_\delta(W^*_{Y|X}\mid\fx)$;
				\item[(c)] $\bigl|\mathbbmss T_\delta(W^*_{Y|X}\mid\fx)\bigr|
				=\exp\{H(Y(\fx))+O(\sqrt n)\}$;
				\item[(d)] $H(Y(\fx))=\sum_{t=1}^{n}H(Y\mid X=x_t)=nH(Y|X)+O(\sqrt n)$ \;
				if $\fx\in\mathbbmss T_\delta(P_X)$.
			\end{enumerate}
			Here all $O(\sqrt n)$ terms are bounded by $(C_1+C_2\delta)\sqrt n$, where
			$C_1,C_2$ are universal constants for fixed alphabets; in particular they are
			uniform in $\fx\in\mathbbmss T_\delta(P_X)$.
		\end{lemma}

		\begin{proof}
			The proof follow directly from \cite[Lem. $G_1$]{A80}. Indeed, identifying \(Z\) with \(X\), \(p(y|z)\) with \(W^*_{Y|X}(y|x)\), and \(\mathcal{G}_\delta(Y^n|z^n)\) with \(\mathbbmss T_\delta(W^*_{Y|X}\mid\mathbf x)\), we obtain (b)–(d). The uniform bounds on the \(O(\sqrt n)\) terms follow from the corresponding statement preceding Lemma \(G_1\).
		\end{proof}

		\begin{lemma}[Exponential Separation of Product Distributions {\cite[Lem. 8]{A80}}]
			\label{Lem.Ahlswede8}
			Let $\mathbbmss P$ and $\mathbbmss Q$ be two disjoint, convex,
			compact subsets of the probability simplex
			$\mathcal P(\mathbbmss Z)$, where $\mathbbmss Z$ is a finite
			alphabet. Define
			\begin{equation}
				\theta_0
				=
				\frac{1}{2|\mathbbmss Z|}
				\min_{\substack{p\in\mathbbmss P\\q\in\mathbbmss Q}}
				\sum_{z\in\mathbbmss Z}|p(z)-q(z)|.
			\end{equation}
			For $\theta>0$, let
			\begin{equation}
				f(\theta)
				=
				\min_{0\leq\beta\leq1}
				\max_{\alpha>0}
				\left[
				(\beta+\theta)\alpha
				-\log\bigl(\beta e^\alpha+1-\beta\bigr)
				\right].
			\end{equation}
			Then $f(\theta)>0$ for every $\theta>0$, and there exists
			a sequence $(S_n)_{n\geq1}$, with
			$S_n\subseteq\mathbbmss Z^n$, such that
			\begin{align}
				p^n(S_n)
				&\geq 1-2|\mathbbmss Z|e^{-nf(\theta_0)},\\
				q^n(S_n^c)
				&\geq 1-2|\mathbbmss Z|e^{-nf(\theta_0)}
			\end{align}
			for all
			\[
			p^n=p_1\times\cdots\times p_n,
			\qquad p_t\in\mathbbmss P,\quad t=1,\ldots,n,
			\]
			and all
			\[
			q^n=q_1\times\cdots\times q_n,
			\qquad q_t\in\mathbbmss Q,\quad t=1,\ldots,n.
			\]
		\end{lemma}

		\begin{proof}
			The proof is provided in Appendix \ref{App.Lem.C.2}.
		\end{proof}

		\begin{proof}
			The proof combines the separation estimate of Ahlswede's
			hypothesis-testing Lemma~8 with the cardinality and point-probability
			estimates for conditional typical sets established in Lemma~G$_1$.
			
			Let
			\[
			G_{\fx}:=\mathbbmss T_\delta(W^*_{Y|X}\mid\fx),
			\qquad
			G_{\fx'}:=\mathbbmss T_\delta(W^*_{Y|X}\mid\fx'),
			\]
			and write
			\[
			Q_{\fx}:=W^{*\otimes n}(\cdot\mid\fx),
			\qquad
			Q_{\fx'}:=W^{*\otimes n}(\cdot\mid\fx').
			\]
			We show that
			\[
			\frac{|G_{\fx}\cap G_{\fx'}|}{|G_{\fx}|}
			\]
			is exponentially small whenever
			$\fx,\fx'\in\mathbbmss T_\delta(p_X)$ satisfy
			$d_{\mathrm H}(\fx,\fx')\geq n\epsilon$.
			
			\medskip
			\noindent
			\textbf{Step 1: A test separating $Q_{\fx}$ and $Q_{\fx'}$.}
			
			Since the rows of $W^*_{Y|X}$ are pairwise distinct and the
			alphabets are finite, we have
			\[
			\theta_0:=
			\frac{1}{2|\mathbbmss Y|}
			\min_{a\neq b}
			\sum_{y\in\mathbbmss Y}
			\left|W^*_{Y|X}(y|a)-W^*_{Y|X}(y|b)\right|
			>0.
			\]
			
			By assumption, $d_{\mathrm H}(\fx,\fx')\geq n\epsilon$, so the two
			input sequences differ in at least $n\epsilon$ positions. Each such
			position carries an ordered pair $(a,b)\in\mathbbmss X^2$ with
			$a\neq b$, and there are at most $|\mathbbmss X|^2$ such pairs.
			By the pigeonhole principle, there exists a pair $(a,b)$, $a\neq b$,
			such that
			\[
			T:=\{t:(x_t,x'_t)=(a,b)\},
			\qquad
			m:=|T|\geq |\mathbbmss X|^{-2}n\epsilon.
			\]
			
			We now apply Ahlswede's Lemma~8
			(Lemma~\ref{Lem.Ahlswede8}) to the two rows indexed by $a$ and $b$.
			Take
			\[
			\mathcal Z=\mathbbmss Y,\qquad
			\mathcal P=\{W^*_{Y|X}(\cdot|a)\},\qquad
			\mathcal Q=\{W^*_{Y|X}(\cdot|b)\}.
			\]
			These are singleton sets, hence convex and compact, and they are
			disjoint because the rows of $W^*_{Y|X}$ are pairwise distinct.
			The separation parameter of this pair in Lemma~8 is at least
			$\theta_0$. Since $f$ is nondecreasing, we may use the exponent
			$f(\theta_0)>0$.
			
			Consequently, there exists a set $S_m\subseteq\mathbbmss Y^m$
			such that
			\[
			\begin{aligned}
				\bigl(W^*_{Y|X}(\cdot|a)\bigr)^{\otimes m}(S_m)
				&\geq 1-|\mathbbmss Y|e^{-mf(\theta_0)},\\
				\bigl(W^*_{Y|X}(\cdot|b)\bigr)^{\otimes m}(S_m^c)
				&\geq 1-|\mathbbmss Y|e^{-mf(\theta_0)}.
			\end{aligned}
			\]
			Here $m=|T|$ is the number of coordinates the test looks at;
			it is the blocklength seen by Lemma~8 (not the code size).
			See Figure~\ref{fig:test-rows}.
			

			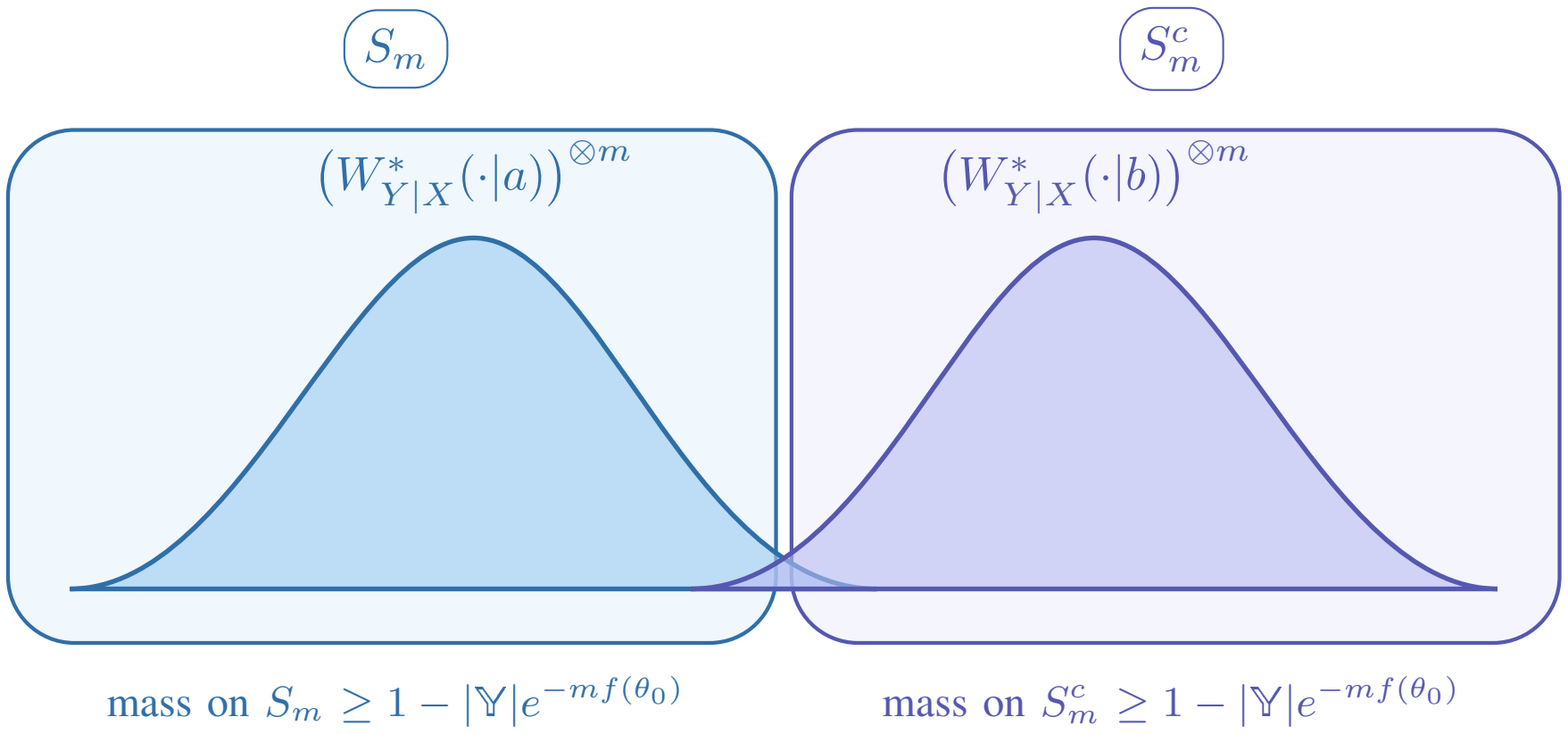
\begin{figure}[!htbp]
				\centering
				\input{Int_Lem_Test1}
				\caption{The test of Step~1 on the $m$ coordinates in $T$. The output
					space $\mathbbmss Y^m$ is split into $S_m$ and $S_m^c$. The product
					distribution of row $a$ lives almost entirely in $S_m$, and that of
					row $b$ almost entirely in $S_m^c$.}
				\label{fig:test-rows}
			\end{figure}

			We use $S_m$ to construct a decision region for distinguishing
			$Q_{\fx}$ from $Q_{\fx'}$. Define
			\[
			A_n:=\{\fy\in\mathbbmss Y^n:\fy_T\in S_m\},
			\]
			where $\fy_T$ denotes the restriction to the coordinates in $T$.
			
			Since $x_t=a$ and $x'_t=b$ for every $t\in T$, the marginal
			distributions of $Q_{\fx}$ and $Q_{\fx'}$ on these coordinates are,
			respectively,
			\[
			\bigl(W^*_{Y|X}(\cdot|a)\bigr)^{\otimes m}
			\quad\text{and}\quad
			\bigl(W^*_{Y|X}(\cdot|b)\bigr)^{\otimes m}.
			\]
			It follows that
			\[
			\begin{aligned}
				Q_{\fx}(A_n^c)
				&\leq |\mathbbmss Y|e^{-mf(\theta_0)},\\
				Q_{\fx'}(A_n)
				&\leq |\mathbbmss Y|e^{-mf(\theta_0)}.
			\end{aligned}
			\]
			
			Putting
			\[
			c_0:=f(\theta_0)|\mathbbmss X|^{-2}>0
			\]
			and using $m\geq |\mathbbmss X|^{-2}n\epsilon$, we obtain
			\begin{equation}
				\begin{aligned}
					Q_{\fx}(A_n^c)
					&\leq |\mathbbmss Y|e^{-c_0n\epsilon},\\
					Q_{\fx'}(A_n)
					&\leq |\mathbbmss Y|e^{-c_0n\epsilon}.
				\end{aligned}
				\tag{1}
			\end{equation}
			
			Thus, $A_n$ is a decision region with high probability under
			$Q_{\fx}$ and exponentially small probability under $Q_{\fx'}$.
			The exponential decay follows from the fact that the two input
			sequences differ in a positive fraction of their coordinates, and
			a positive fraction of those coordinates correspond to the same
			ordered pair of distinct symbols. Hence, Lemma~8 applies to repeated
			observations of two distinct channel rows.
			
			For brevity, put
			\[
			\eta_n:=|\mathbbmss Y|e^{-c_0n\epsilon}.
			\]
			
			\medskip
			\noindent
			\textbf{Step 2: Point-probability and cardinality estimates.}
			
			We next use Lemma~G$_1$ to translate the probability estimates
			in~(1) into cardinality estimates. Every sequence in a conditional
			typical set has probability bounded below by the reciprocal of the
			cardinality of that set, up to a subexponential factor.
			
			More precisely, by Lemma~G$_1$, for sufficiently large $n$ there
			exists a sequence $r_n=o(n)$, independent of $\fx,\fx'$, such that
			\begin{equation}
				\begin{aligned}
					Q_{\fx}(\fy)
					&\geq \frac{e^{-r_n}}{|G_{\fx}|},
					&& \fy\in G_{\fx},\\
					Q_{\fx'}(\fy)
					&\geq \frac{e^{-r_n}}{|G_{\fx'}|},
					&& \fy\in G_{\fx'}.
				\end{aligned}
				\tag{2}
			\end{equation}
			
			Moreover, since both input sequences belong to
			$\mathbbmss T_\delta(p_X)$, the cardinality estimates in
			Lemma~G$_1$ imply, after possibly enlarging $r_n$, that
			\begin{equation}
				\frac{|G_{\fx'}|}{|G_{\fx}|}\leq e^{r_n}.
				\tag{3}
			\end{equation}
			
			\medskip
			\noindent
			\textbf{Step 3: Bounding the intersection.}
			
			Figure~\ref{fig:decision-regions} illustrates the situation in the
			output space $\mathbbmss Y^n$: $G_{\fx}$ lies essentially inside
			$A_n$, $G_{\fx'}$ lies essentially inside $A_n^c$, and their
			intersection is concentrated near the boundary.

			
			\begin{figure}[!htbp]
				\centering
				\input{Int_Lem_Test2}
				\caption{Decision regions in the output space (schematic: the true
					intersection is exponentially small relative to $|G_{\fx}|$). The part
					of the intersection in $A_n^c$ is controlled through $Q_{\fx}$
					(inequality~(4)), the part in $A_n$ through $Q_{\fx'}$
					(inequality~(5)).}
				\label{fig:decision-regions}
			\end{figure}
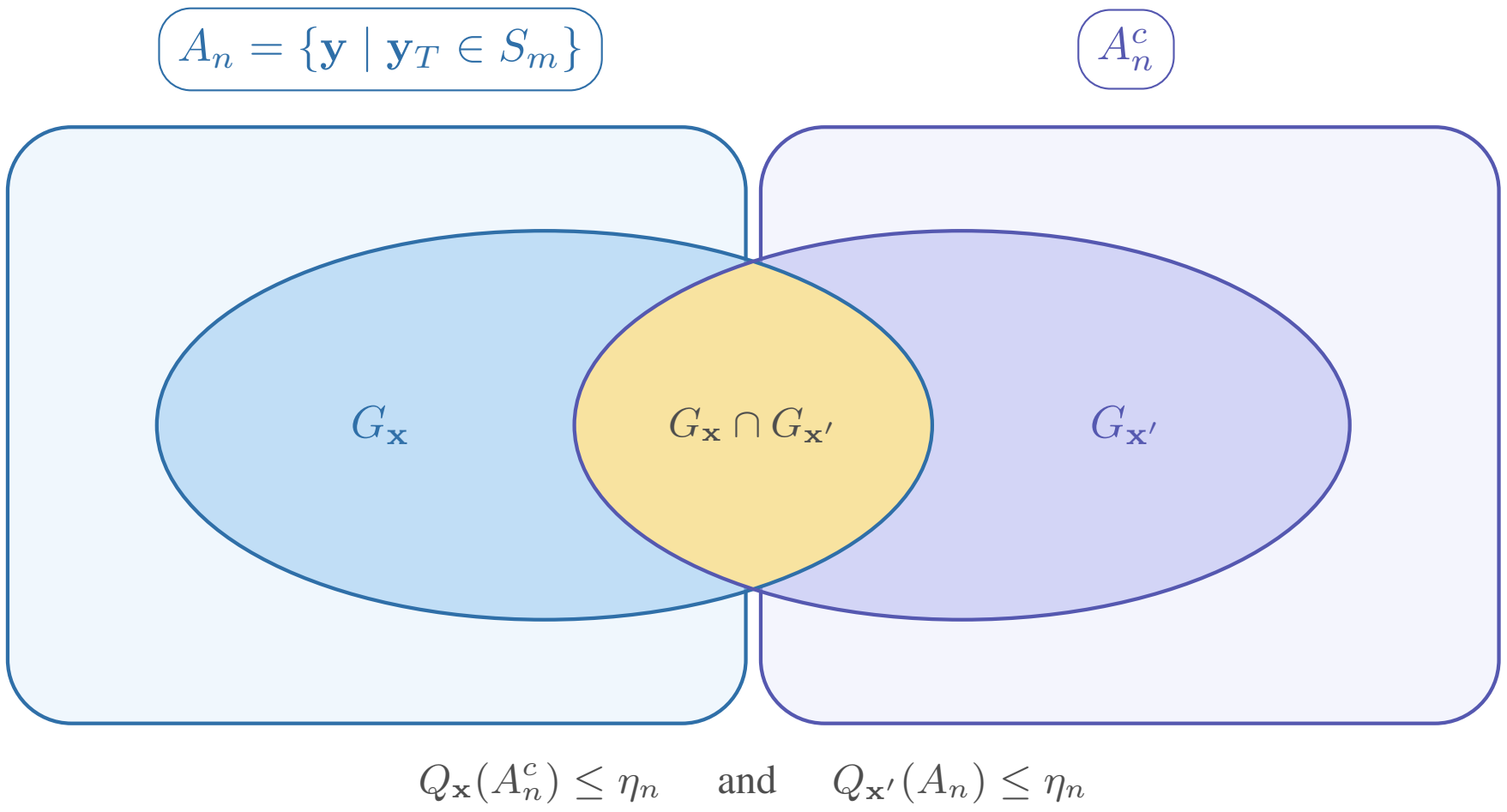

			We split the intersection according to whether its elements belong
			to $A_n$ or $A_n^c$:
			\[
			\begin{aligned}
				G_{\fx}\cap G_{\fx'}
				={}&(G_{\fx}\cap G_{\fx'}\cap A_n^c)\\
				&\cup(G_{\fx}\cap G_{\fx'}\cap A_n).
			\end{aligned}
			\]
			
			For the first part, every sequence in
			$G_{\fx}\cap G_{\fx'}\cap A_n^c$ belongs to $G_{\fx}$.
			Hence, by the first inequality in~(2),
			\[
			\begin{aligned}
				Q_{\fx}(G_{\fx}\cap G_{\fx'}\cap A_n^c)
				&\geq
				\frac{e^{-r_n}}{|G_{\fx}|}
				|G_{\fx}\cap G_{\fx'}\cap A_n^c|.
			\end{aligned}
			\]
			Together with~(1), this gives
			\begin{equation}
				\begin{aligned}
					\frac{|G_{\fx}\cap G_{\fx'}\cap A_n^c|}{|G_{\fx}|}
					&\leq e^{r_n}Q_{\fx}(A_n^c)\\
					&\leq e^{r_n}\eta_n.
				\end{aligned}
				\tag{4}
			\end{equation}
			
			Similarly, every sequence in
			$G_{\fx}\cap G_{\fx'}\cap A_n$ belongs to $G_{\fx'}$.
			Using the second inequality in~(2),
			\[
			\begin{aligned}
				Q_{\fx'}(G_{\fx}\cap G_{\fx'}\cap A_n)
				&\geq
				\frac{e^{-r_n}}{|G_{\fx'}|}
				|G_{\fx}\cap G_{\fx'}\cap A_n|.
			\end{aligned}
			\]
			Consequently, using~(1) and~(3),
			\begin{equation}
				\begin{aligned}
					\frac{|G_{\fx}\cap G_{\fx'}\cap A_n|}{|G_{\fx}|}
					&\leq
					e^{r_n}\frac{|G_{\fx'}|}{|G_{\fx}|}
					Q_{\fx'}(A_n)\\
					&\leq e^{2r_n}\eta_n.
				\end{aligned}
				\tag{5}
			\end{equation}
			
			Combining~(4) and~(5), we conclude that
			\[
			\frac{|G_{\fx}\cap G_{\fx'}|}{|G_{\fx}|}
			\leq
			2|\mathbbmss Y|
			\exp\{-c_0n\epsilon+2r_n\}.
			\]
			
			Since $r_n=o(n)$ and $c_0>0$, for all sufficiently large $n$,
			\[
			2|\mathbbmss Y|e^{2r_n}
			\leq
			\exp\left\{\frac12c_0n\epsilon\right\}.
			\]
			Consequently,
			\[
			\frac{|G_{\fx}\cap G_{\fx'}|}{|G_{\fx}|}
			\leq e^{-nL(\epsilon)},
			\]
			where we may choose
			\[
			L(\epsilon):=\frac12c_0\epsilon
			=\frac{f(\theta_0)}{2|\mathbbmss X|^2}\epsilon>0.
			\]
			
			The constants are independent of $n$, and the proof is complete.
		\end{proof}

		\section{Proof of Lemma \ref{Lem.Ahlswede8}; Exponential Separation of Product Distributions}
		\label{App.Lem.C.2}
		
		\begin{proof}
			We divide the proof into the following steps:
			\begin{itemize}
				\item \textbf{Construction of typical sets:}
				We define, for each probability distribution \(p\), a set
				\(T(p,\theta,n)\) consisting of sequences whose empirical symbol
				frequencies are close to the probabilities prescribed by \(p\).
				
				\item \textbf{Separation of the two distribution classes:}
				We show that, for \(\theta=\theta_0\), the sets
				\(T(p,\theta_0,n)\) and \(T(q,\theta_0,n)\) are disjoint whenever
				\(p\in\mathbbmss P\) and \(q\in\mathbbmss Q\). This allows us to
				construct a set \(S_n\) that separates sequences typical for
				distributions in \(\mathbbmss P\) from those typical for
				distributions in \(\mathbbmss Q\).
				
				\item \textbf{Concentration under product distributions in
					\(\mathbbmss P\):}
				We consider an arbitrary product distribution
				\(p^n=p_1\times\cdots\times p_n\). By convexity, its average
				single-coordinate distribution \(\bar p\) belongs to
				\(\mathbbmss P\). We then use exponential concentration bounds
				to show that a sequence drawn according to \(p^n\) belongs to
				\(T(\bar p,\theta_0,n)\), and hence to \(S_n\), with high probability.
				
				\item \textbf{Concentration under product distributions in
					\(\mathbbmss Q\):}
				We establish the corresponding probability bound for an arbitrary
				product distribution \(q^n=q_1\times\cdots\times q_n\), using
				the convexity of \(\mathbbmss Q\) and the fact that
				\(T(\bar q,\theta_0,n)\subseteq S_n^c\).
				
				\item \textbf{Positivity and monotonicity of the exponent:}
				Finally, we show that \(f(\theta)>0\) for every \(\theta>0\)
				and establish that \(f\) is nondecreasing.
			\end{itemize}
			
			\medskip
			\noindent
			\textbf{Step 1: Construction of typical sets.}
			For a probability distribution \(p\in\mathcal P(\mathbbmss Z)\),
			\(\theta>0\), and \(n\geq1\), define
			\begin{equation}
				T(p,\theta,n)
				=
				\left\{
				z^n\in\mathbbmss Z^n:
				\left|N(z\mid z^n)-np(z)\right|<\theta n,
				\ \forall z\in\mathbbmss Z
				\right\},
			\end{equation}
			where \(N(z\mid z^n)\) denotes the number of occurrences of the
			symbol \(z\) in the sequence \(z^n\).
			
			Thus, \(T(p,\theta,n)\) is the set of sequences whose empirical
			symbol frequencies are close to the probabilities specified by
			\(p\). More precisely, for every symbol \(z\in\mathbbmss Z\),
			the number of its occurrences differs from the expected number
			\(np(z)\) by less than \(\theta n\).
			
			\medskip
			\noindent
			\textbf{Step 2: Separation of the two distribution classes.}
			By the definition of \(\theta_0\), for every
			\(p\in\mathbbmss P\) and \(q\in\mathbbmss Q\),
			\begin{equation}
				\sum_{z\in\mathbbmss Z}|p(z)-q(z)|
				\geq 2|\mathbbmss Z|\theta_0.
			\end{equation}
			We claim that
			\begin{equation}
				T(p,\theta_0,n)\cap T(q,\theta_0,n)=\emptyset.
			\end{equation}
			Indeed, if a sequence \(z^n\) belonged to both sets, then
			\begin{equation}
				\begin{aligned}
					n\sum_{z\in\mathbbmss Z}|p(z)-q(z)|
					&\leq
					\sum_{z\in\mathbbmss Z}
					\left(
					|np(z)-N(z\mid z^n)|
					+
					|N(z\mid z^n)-nq(z)|
					\right)\\
					&<2|\mathbbmss Z|\theta_0 n,
				\end{aligned}
			\end{equation}
			which contradicts the preceding lower bound. Hence, the two sets
			are disjoint.
			
			We can therefore define
			\begin{equation}
				S_n
				=
				\bigcup_{p\in\mathbbmss P}T(p,\theta_0,n).
			\end{equation}
			In other words, \(S_n\) consists of all sequences whose empirical
			frequencies are within \(\theta_0\) of those of at least one
			distribution in \(\mathbbmss P\). By the disjointness just proved,
			\begin{equation}
				T(q,\theta_0,n)\subseteq S_n^c,
				\qquad \forall q\in\mathbbmss Q.
			\end{equation}
			
			\medskip
			\noindent
			\textbf{Step 3: Concentration under product distributions in
				\(\mathbbmss P\).}
			Consider an arbitrary product distribution
			\begin{equation}
				p^n=p_1\times\cdots\times p_n,
				\qquad p_t\in\mathbbmss P,\quad t=1,\ldots,n,
			\end{equation}
			and define its average single-coordinate distribution by
			\begin{equation}
				\bar p=\frac1n\sum_{t=1}^n p_t.
			\end{equation}
			Since \(\mathbbmss P\) is convex and each \(p_t\) belongs to
			\(\mathbbmss P\), we have \(\bar p\in\mathbbmss P\). Consequently,
			\begin{equation}
				T(\bar p,\theta_0,n)\subseteq S_n.
			\end{equation}
			
			Let \(Z^n=(Z_1,\ldots,Z_n)\) have distribution \(p^n\), and write
			\begin{equation}
				B_n=T(\bar p,\theta_0,n).
			\end{equation}
			By definition,
			\begin{equation}
				B_n
				=
				\left\{
				z^n:
				|N(z\mid z^n)-n\bar p(z)|<\theta_0n,
				\ \forall z\in\mathbbmss Z
				\right\}.
			\end{equation}
			Thus, to bound \(p^n(B_n^c)\), we estimate the probability that
			the empirical number of occurrences of at least one symbol deviates
			from its mean by at least \(\theta_0n\).
			
			Fix \(z\in\mathbbmss Z\). Since the random variables
			\(\mathbf 1_{\{Z_t=z\}}\), \(t=1,\ldots,n\), are independent,
			the exponential Markov inequality gives, for every \(\alpha>0\),
			\begin{equation}
				\begin{aligned}
					\Pr\left\{
					N(z\mid Z^n)-n\bar p(z)\geq\theta_0n
					\right\}
					&\leq
					e^{-n(\bar p(z)+\theta_0)\alpha}
					\prod_{t=1}^n
					\mathbb E e^{\alpha\mathbf 1_{\{Z_t=z\}}}\\
					&=
					e^{-n(\bar p(z)+\theta_0)\alpha}
					\prod_{t=1}^n
					\bigl(p_t(z)e^\alpha+1-p_t(z)\bigr).
				\end{aligned}
			\end{equation}
			Applying the concavity of the logarithm, we obtain
			\begin{equation}
				\begin{aligned}
					\frac1n\sum_{t=1}^n
					\log\bigl(p_t(z)e^\alpha+1-p_t(z)\bigr)
					&\leq
					\log\left(
					\frac1n\sum_{t=1}^n
					\bigl(p_t(z)e^\alpha+1-p_t(z)\bigr)
					\right)\\
					&=
					\log\bigl(\bar p(z)e^\alpha+1-\bar p(z)\bigr).
				\end{aligned}
			\end{equation}
			It follows that
			\begin{equation}
				\begin{aligned}
					\Pr\left\{
					N(z\mid Z^n)-n\bar p(z)\geq\theta_0n
					\right\}
					&\leq
					\exp\left\{
					-n\left[
					(\bar p(z)+\theta_0)\alpha
					-\log\bigl(\bar p(z)e^\alpha+1-\bar p(z)\bigr)
					\right]
					\right\}\\
					&\leq e^{-nf(\theta_0)}.
				\end{aligned}
			\end{equation}
			The last inequality follows from the definition of \(f\), by
			optimizing over \(\alpha>0\) and using the fact that
			\(\bar p(z)\in[0,1]\).
			
			We also need to control deviations in the opposite direction.
			For this purpose, apply the same exponential Markov argument to
			the indicators \(\mathbf 1_{\{Z_t\neq z\}}\). This gives
			\begin{equation}
				\Pr\left\{
				N(z\mid Z^n)-n\bar p(z)\leq-\theta_0n
				\right\}
				\leq e^{-nf(\theta_0)}.
			\end{equation}
			Taking the union bound over all \(z\in\mathbbmss Z\) and both
			deviation directions, we conclude that
			\begin{equation}
				p^n(B_n^c)
				\leq 2|\mathbbmss Z|e^{-nf(\theta_0)}.
			\end{equation}
			Since \(B_n\subseteq S_n\), this yields
			\begin{equation}
				\begin{aligned}
					p^n(S_n)
					\geq p^n(B_n)
					\geq 1-2|\mathbbmss Z|e^{-nf(\theta_0)}.
				\end{aligned}
			\end{equation}
			
			\medskip
			\noindent
			\textbf{Step 4: Concentration under product distributions in
				\(\mathbbmss Q\).}
			Now consider an arbitrary product distribution
			\begin{equation}
				q^n=q_1\times\cdots\times q_n,
				\qquad q_t\in\mathbbmss Q,\quad t=1,\ldots,n,
			\end{equation}
			and define
			\begin{equation}
				\bar q=\frac1n\sum_{t=1}^nq_t.
			\end{equation}
			By the convexity of \(\mathbbmss Q\), we have
			\(\bar q\in\mathbbmss Q\). The disjointness established in
			Step 2 therefore implies
			\begin{equation}
				T(\bar q,\theta_0,n)\subseteq S_n^c.
			\end{equation}
			Applying the concentration argument from Step 3, now with
			\(q_t\) in place of \(p_t\), gives
			\begin{equation}
				q^n\bigl(T(\bar q,\theta_0,n)\bigr)
				\geq 1-2|\mathbbmss Z|e^{-nf(\theta_0)}.
			\end{equation}
			Consequently,
			\begin{equation}
				q^n(S_n^c)
				\geq 1-2|\mathbbmss Z|e^{-nf(\theta_0)}.
			\end{equation}
			
			\medskip
			\noindent
			\textbf{Step 5: Positivity and monotonicity of the exponent.}
			It remains to verify that \(f(\theta)>0\) for every
			\(\theta>0\). A Taylor expansion at \(\alpha=0\), uniformly
			over \(\beta\in[0,1]\), gives
			\begin{equation}
				\begin{aligned}
					(\beta+\theta)\alpha
					-\log(\beta e^\alpha+1-\beta)
					=
					\theta\alpha
					-\frac{\beta(1-\beta)}{2}\alpha^2
					+O(\alpha^3).
				\end{aligned}
			\end{equation}
			Since \(\beta(1-\beta)\leq1/4\), we have
			\begin{equation}
				(\beta+\theta)\alpha
				-\log(\beta e^\alpha+1-\beta)
				\geq
				\theta\alpha-\frac18\alpha^2+O(\alpha^3),
			\end{equation}
			uniformly over \(\beta\in[0,1]\). For every fixed
			\(\theta>0\), choosing \(\alpha>0\) sufficiently small makes
			the right-hand side strictly positive. Thus, by the definition
			of \(f\),
			\begin{equation}
				f(\theta)>0,\qquad \theta>0.
			\end{equation}
			
			Finally, note that \(f\) is nondecreasing in \(\theta\), since
			the expression inside the optimization defining \(f\) is
			nondecreasing in \(\theta\) for every \(\alpha>0\). Hence,
			replacing \(\theta_0\) by a smaller positive number can only
			decrease the exponent. This completes the proof.
		\end{proof}

		\bibliographystyle{IEEEtran}
		\bibliography{Lit}

	\end{document}

%% file: PKG.tex
\usepackage[dvipsnames,svgnames]{xcolor}
\usepackage[most]{tcolorbox}

\usepackage{amsmath,amssymb,amsfonts,amsthm}
\usepackage{mathtools}
\usepackage{algorithmic}
\usepackage{graphicx}
\usepackage{pgfplots}
\usepackage{pgfgantt}
\usepackage{pdflscape}
\usepackage{pst-plot}
\usepackage{xfrac}
\usepackage{colortbl}
\usepackage{cancel}
\usepackage[caption=false,font=normalsize,labelfont=sf,textfont=sf]{subfig}
\usepackage{bm}
\usepackage{float}
\usepackage{multirow}
\usepackage{tikz}
\usepackage{mathrsfs}
\usepackage[american,siunitx]{circuitikz}
\usepackage{bbm}
\usepackage{comment}
\usepackage{accents}

\usepackage{amsbsy}
\usepackage{nccmath}
\usepackage{fixmath}
\usepackage{upgreek}
\usepackage{mathdots}
\usepackage{commath}
\usepackage[thinc]{esdiff}
\usepackage{autobreak}
\usepackage{feyn}
\allowdisplaybreaks

\usepackage{pgfplotstable}
\usepackage{pst-node}
\usepackage{blochsphere}

\usepackage{silence}
\usepackage{ctable}
\usepackage{enumitem}
\usepackage{multicol}
\usepackage[bottom]{footmisc}

\usepackage{framed}
\usepackage{lipsum}
\usepackage{blindtext}

\usetikzlibrary{
	arrows,
	arrows.meta,
	backgrounds,
	calc,
	datavisualization.formats.functions,
	decorations.pathmorphing,
	decorations.pathreplacing,
	fit,
	intersections,
	math,
	matrix,
	patterns,
	positioning,
	shapes,
	shapes.geometric,
	shapes.misc,
	shapes.multipart,
	spy
}
\usepgfplotslibrary{dateplot,fillbetween,polar}

\pgfplotsset{
	compat=1.15
}

\usepackage[noadjust]{cite}

\usepackage[draft=false]{hyperref}
\usepackage{cleveref}
\crefname{equation}{Eq}{Eqs}
\crefformat{equation}{[#2#1#3]}
\crefrangelabelformat{equation}{[#3#1#4]--[#5#2#6]}

\newtheoremstyle{mybold}
{3pt}          
{3pt}          
{\normalfont}  
{}             
{\bfseries}    
{.}            
{.5em}         
{}             

\theoremstyle{mybold}
\ifdefined\theorem\else\newtheorem{theorem}{Theorem}\fi
\ifdefined\lemma\else\newtheorem{lemma}{Lemma}\fi
\ifdefined\corollary\else\newtheorem{corollary}{Corollary}\fi
\ifdefined\proposition\else\newtheorem{proposition}{Proposition}\fi
\ifdefined\definition\else\newtheorem{definition}{Definition}\fi
\ifdefined\remark\else\newtheorem{remark}{Remark}\fi
\ifdefined\example\else\newtheorem{example}{Example}\fi

\definecolor{blau_1a}{RGB}{93,133,195}
\definecolor{blau_2a}{RGB}{0,156,218}
\definecolor{gruen_3a}{RGB}{80,182,149}
\definecolor{gruen_4a}{RGB}{175,204,80}
\definecolor{gruen_5a}{RGB}{221,223,72}
\definecolor{orange_6a}{RGB}{255,224,92}
\definecolor{orange_7a}{RGB}{248,186,60}
\definecolor{rot_8a}{RGB}{238,122,52}
\definecolor{rot_9a}{RGB}{233,80,62}
\definecolor{lila_10a}{RGB}{201,48,142}
\definecolor{lila_11a}{RGB}{128,69,151}

\definecolor{blau_1b}{RGB}{0,90,169}
\definecolor{blau_2b}{RGB}{0,131,204}
\definecolor{gruen_3b}{RGB}{0,157,129}
\definecolor{gruen_4b}{RGB}{153,192,0}
\definecolor{gruen_5b}{RGB}{201,212,0}
\definecolor{orange_6b}{RGB}{253,202,0}
\definecolor{orange_7b}{RGB}{245,163,0}
\definecolor{rot_8b}{RGB}{236,101,0}
\definecolor{rot_9b}{RGB}{230,0,26}
\definecolor{lila_10b}{RGB}{166,0,132}
\definecolor{lila_11b}{RGB}{114,16,133}

\definecolor{mycolor1}{RGB}{249,245,233}
\definecolor{mycolor2}{RGB}{87,108,67}
\definecolor{mycolor3}{RGB}{8,133,161}
\definecolor{mycolor4}{RGB}{80,91,161}
\definecolor{mycolor5}{RGB}{98,122,157}
\definecolor{mycolor6}{RGB}{255,163,67}
\definecolor{mycolor7}{RGB}{152,205,225}
\definecolor{mycolor8}{RGB}{242,204,48}
\definecolor{mycolor9}{rgb}{0,.5,0}
\definecolor{mycolor10}{rgb}{.59,.44,.09}
\definecolor{mycolor11}{RGB}{231,199,31}
\definecolor{mycolor12}{RGB}{8,133,161}
\definecolor{mycolor13}{RGB}{157,188,64}
\definecolor{mycolor14}{RGB}{194,150,130}
\definecolor{mycolor15}{RGB}{98,122,157}
\definecolor{mycolor16}{RGB}{160,160,160}
\definecolor{mycolor17}{RGB}{115,82,68}
\definecolor{mycolor18}{RGB}{94,60,108}
\definecolor{mycolor19}{RGB}{115,82,68}
\definecolor{mycolor20}{RGB}{255,183,30}
\definecolor{mycolor21}{HTML}{679877}
\definecolor{mycolor22}{HTML}{547D62}
\definecolor{mycolor23}{HTML}{679877}
\definecolor{mycolor24}{HTML}{15A5BA}
\definecolor{mycolor25}{HTML}{12949B}
\definecolor{mycolor26}{HTML}{8BC0B5}
\definecolor{mycolor27}{HTML}{B98B45}
\definecolor{mycolor28}{HTML}{073316}
\definecolor{mycolor29}{HTML}{508568}
\definecolor{mycolor30}{HTML}{316666}
\definecolor{mycolor31}{HTML}{1C7293}
\definecolor{mycolor32}{HTML}{CCDBE2}
\definecolor{mycolor33}{HTML}{738A9A}
\definecolor{mycolor34}{HTML}{697773}

\definecolor{Orange Yellow}{RGB}{224,163,46}
\definecolor{Cyan}{RGB}{8,133,161}
\definecolor{Foliage}{RGB}{87,108,67}
\definecolor{cambridgeblue}{rgb}{0.64,0.76,0.68}
\definecolor{darkturquoise}{rgb}{0.0,0.81,0.82}
\definecolor{turquoiseblue}{rgb}{0.0,1.0,0.94}
\definecolor{turquoisegreen}{rgb}{0.63,0.84,0.71}
\definecolor{turquoise}{rgb}{0.19,0.84,0.78}
\definecolor{verdigris}{rgb}{0.26,0.7,0.68}
\definecolor{wheat}{rgb}{0.96,0.87,0.7}

\definecolor{cBlue}{HTML}{3B82F6}
\definecolor{cAmber}{HTML}{F59E0B}
\definecolor{cSlate}{HTML}{64748B}
\definecolor{cCoral}{HTML}{F97316}
\definecolor{cGreen}{HTML}{22C55E}
\definecolor{cViolet}{HTML}{8B5CF6}
\definecolor{cTeal}{HTML}{14B8A6}
\definecolor{cRose}{HTML}{E11D48}
\definecolor{cOk}{HTML}{2E9E5B}
\definecolor{cErrI}{HTML}{FB8C00}
\definecolor{cErrII}{HTML}{D32F2F}
\definecolor{skyA}{HTML}{9CCBF2}
\definecolor{skyD}{HTML}{2F6FA8}
\definecolor{lavA}{HTML}{B9BBF2}
\definecolor{lavD}{HTML}{5558B0}
\definecolor{goldL}{HTML}{F8E3A0}

\definecolor{mist}{HTML}{B9B4D9}
\definecolor{dusk}{HTML}{34305A}
\definecolor{fern}{HTML}{6FA58A}
\definecolor{lagoon}{HTML}{5B6FB5}
\definecolor{amber}{HTML}{E0A458}
\definecolor{skyline}{HTML}{9B8FD1}
\definecolor{wine}{HTML}{B03A64}
\definecolor{petal}{HTML}{E8A0B4}
\definecolor{panelbg}{HTML}{E9EFF8}
\definecolor{periwinkle}{HTML}{8F9BFF}
\definecolor{lilac}{HTML}{D2B8FF}
\definecolor{rosequartz}{HTML}{FFD3E0}
\definecolor{peach}{HTML}{FFE6CC}
\definecolor{dawnrose}{HTML}{D9487A}
\definecolor{ember}{HTML}{FF7A59}
\definecolor{honey}{HTML}{F7B538}
\definecolor{skyveil}{HTML}{CFE8FA}
\definecolor{sage}{HTML}{C6EBC9}
\definecolor{meadow}{HTML}{E4F5C8}
\definecolor{inkblue}{HTML}{3A4C9B}
\definecolor{leaf}{HTML}{CBEBC5}
\definecolor{violet}{HTML}{7B6FD0}
\definecolor{violetveil}{HTML}{ECE6FF}

\tcbset{
	on line,
	boxsep=4pt, left=0pt, right=0pt, top=0pt, bottom=0pt,
	colframe=white, colback=gray!10,
	highlight math style={enhanced}
}

\def\nudge{.5}

\tikzset{
	axis/.style={ultra thick, Red!75!black, -latex,
		shorten <=-\nudge cm, shorten >=-2*\nudge cm},
	line/.style={thick, Green},
	side/.style={rounded corners=14pt, thick},
	pill/.style={draw, fill=white, rounded corners=7pt, inner sep=4pt},
	ar/.style={-latex, shorten >=-1pt, shorten <=-1pt}
}

\pgfmathsetseed{1}
\pgfdeclarelayer{background}
\pgfsetlayers{background,main}

\let\svtikzpicture\tikzpicture
\def\tikzpicture{\noindent\svtikzpicture}

\def\BibTeX{{\rm B\kern-.05em{\sc i\kern-.025em b}\kern-.08em
		T\kern-.1667em\lower.7ex\hbox{E}\kern-.125emX}}

\newcommand{\axes}{%
	\draw[->,mist,thick] (0,0) -- (4.7,0) node[right,dusk] {$R_1$};
	\draw[->,mist,thick] (0,0) -- (0,3.3) node[above,dusk] {$R_2$};%
}

\newcommand{\Dd}[2]{\mathbbmss{D}_{#1}^{(#2)}}

\newcommand{\Xs}{\mathbbmss{X}}
\newcommand{\Ys}{\mathbbmss{Y}}

\def\M{\mathcal{M}}

\def\fa{\mathbf{a}}
\def\fb{\mathbf{b}}
\def\fc{\mathbf{c}}

\def\fu{\mathbf{u}}
\def\fv{\mathbf{v}}
\def\fx{\mathbf{x}}
\def\fy{\mathbf{y}}

\def\fU{\mathbf{U}}
\def\fV{\mathbf{V}}

\def\fX{\mathbf{X}}
\def\fY{\mathbf{Y}}

\def\f0{\mathbf{0}}

\usepackage{xcolor,tikz,pgfornament,multicol}
\definecolor{blau_2b}{RGB}{0,84,159}



%% file: BCC.tex
\definecolor{encColor}{HTML}{4C78A8}   
\definecolor{chColor}{HTML}{54A24B}    
\definecolor{decColor}{HTML}{F58518}   
\definecolor{lineColor}{HTML}{3B3B3B}  

\tikzset{
	>={Stealth[length=2.2mm]},
	every node/.style={text=lineColor},
	base/.style={
		draw=#1!80!black, fill=#1!12, thick, rounded corners=3pt,
		minimum height=2.2em, minimum width=3em, align=center,
		inner sep=5pt
	},
	base/.default=gray,
	enc/.style  = {base=mycolor7},
	chan/.style = {base=mycolor9, minimum height=6.5em, minimum width=4.5em},
	dec/.style  = {base=mycolor7},
	wire/.style = {thick, draw=lineColor, ->},
	lbl/.style  = {font=\small, inner sep=2pt},
}

	\begin{tikzpicture}[node distance=1.4cm and 1.3cm]
		
		\node (M) {};
		\node[enc,  right=1.8cm of M]    (enc)     {Enc};
		\node[chan, right=of enc]        (channel) {$W_{Y_1,Y_2|X}^{\otimes n}
			(\fy_1,\fy_2\mid\fx)$};
		
		\coordinate (out1) at ([yshift= 1.5em]channel.east);
		\coordinate (out2) at ([yshift=-1.5em]channel.east);
		
		\node[dec, anchor=west] (dec1) at ([xshift=1.8cm]out1) {Dec$_1$};
		\node[dec, anchor=west] (dec2) at ([xshift=1.8cm]out2) {Dec$_2$};
		
		\node[above=5mm of dec1] (t1) {$(j_1,j_2)$};
		\node[below=5mm of dec2] (t2) {$j_2$};
		
		\node[right=1cm of dec1] (o1) {\small Yes/No};
		\node[right=1cm of dec2] (o2) {\small Yes/No};
		
		\draw[wire] (M)   -- node[lbl, above] {$(i_1,i_2)$} (enc);
		\draw[wire] (enc) -- node[lbl, above] {$\fX$}       (channel);
		
		\draw[wire] (out1) -- node[lbl, above] {$\fY_1$} (dec1);
		\draw[wire] (out2) -- node[lbl, below] {$\fY_2$} (dec2);
		
		\draw[wire] (dec1) -- (o1);
		\draw[wire] (dec2) -- (o2);
		\draw[wire] (t1)   -- (dec1);
		\draw[wire] (t2)   -- (dec2);
		
	\end{tikzpicture}

%% file: Code.tex
\begin{tikzpicture}[
	space/.style={draw=gray!65, dashed, thick, fill=gray!7},
	region/.style={thick, fill opacity=.25},
	cloud/.style={thick, dashed, draw=gray!70!black, fill=gray, fill opacity=.08},
	cw/.style={circle, line width=2.5pt, inner sep=4pt},
	dot/.style={circle, draw=white, line width=.7pt, inner sep=2.2pt},
	clab/.style={font=\small, above=4pt},
	flow/.style={-{Stealth[length=2.5mm]}, line width=1.1pt},
	flab/.style={midway, sloped, font=\footnotesize, inner sep=2pt},
	title/.style={font=\small\bfseries, text=gray!60!black, align=left}
	]
	\draw[space,rounded corners=16pt] (-4.0,-2.6) rectangle (1.3,3.2);
	\draw[-{Stealth[length=2.5mm]},thick,gray!70!black]
	(-1.5,3.2)--(-1.5,4.1)
	node[above] {$\Xs^n$};
	\draw[cloud] (-.85,.8) ellipse (.85 and 1.75);
	\node[cw,fill=cBlue, draw=cGreen]  (c11) at (-3.1,1.8)  {};
	\node[cw,fill=cAmber,draw=cViolet] (c22) at (-1.0,1.8)  {};
	\node[cw,fill=cSlate,draw=cTeal]   (c33) at (-3.0,-1.6) {};
	\node[cw,fill=cCoral,draw=cRose]   (c24) at (-.7,-.2)   {};
	\node[clab] at (c11) {$\fc_{1,1}$};
	\node[clab] at (c22) {$\fc_{2,2}$};
	\node[clab] at (c33) {$\fc_{3,3}$};
	\node[font=\small,left=5pt] at (c24) {$\fc_{2,4}$};
	\draw[black!75,dash dot,thick] (c24) circle (5mm);
	
	\begin{scope}[shift={(7.5,3.1)}]
		\draw[space,rounded corners=16pt] (-3.3,-2.3) rectangle (3.4,2.5);
		\draw[cloud, rotate around={-50:(1.4,.4)}] (1.4,.4) ellipse (1.9 and 1.25);
		\draw[region,draw=cBlue!80!black,fill=cBlue]   (-2.0,.6)  circle (.9cm);
		\draw[region,draw=cSlate!80!black,fill=cSlate] (-.7,-1.0) circle (.9cm);
		\draw[region,draw=cAmber!80!black,fill=cAmber] (.9,1.0)   circle (.9cm);
		\draw[region,draw=cCoral!80!black,fill=cCoral] (1.9,-.2)  circle (.9cm);
		\node[text=cBlue!50!black]  at (-2.5,1.4)  {$\Dd{1,1}{1}$};
		\node[text=cSlate!50!black] at (-1.3,-1.8) {$\Dd{3,3}{1}$};
		\node[text=cAmber!50!black] at (-.1,1.75)  {$\Dd{2,2}{1}$};
		\node[text=cCoral!50!black] at (2.5,.3)    {$\Dd{2,4}{1}$};
		\begin{scope}
			\clip (1.9,-.2) circle (.9cm);
			\fill[cErrII,fill opacity=.4] (.9,1.0) circle (.9cm);
		\end{scope}
		\coordinate (t1ok) at (2.2,-.5);   
		\coordinate (t1I)  at (2.5,-1.4);  
		\coordinate (t1II) at (1.4,.4);    
		\draw[-{Stealth[length=2.5mm]},thick,gray!70!black]
		(1.5,2.5)--(1.5,3.4) node[above] {$\Ys_1^n$};
		\node[title,anchor=south west] at (-3.3,2.9) {Receiver 1};
	\end{scope}
	
	\begin{scope}[shift={(7.5,-3.7)}]
		\draw[space,rounded corners=16pt] (-3.3,-2.5) rectangle (3.4,2.3);
		\draw[region,draw=cGreen!80!black,fill=cGreen]   (-1.6,.8)  circle (1.15cm);
		\draw[region,draw=cViolet!80!black,fill=cViolet] (-.5,-.7)  circle (1.1cm);
		\draw[region,draw=cTeal!80!black,fill=cTeal]     (.6,1.0)   circle (1.05cm);
		\draw[region,draw=cRose!80!black,fill=cRose]     (1.8,-.3)  circle (1.1cm);
		\node[text=cGreen!50!black]  at (-2.1,1.3) {$\Dd{1}{2}$};
		\node[text=cViolet!50!black] at (-.8,-1.1) {$\Dd{2}{2}$};
		\node[text=cTeal!50!black]   at (.4,1.55)  {$\Dd{3}{2}$};
		\node[text=cRose!50!black]   at (2.3,-.9)  {$\Dd{4}{2}$};
		\begin{scope}
			\clip (1.8,-.3) circle (1.1cm);
			\fill[cErrII,fill opacity=.4] (.6,1.0) circle (1.05cm);
		\end{scope}
		\coordinate (t2ok) at (2.2,-.7);   
		\coordinate (t2I)  at (2.5,-1.7);  
		\coordinate (t2II) at (1.18,.36);  
		\draw[-{Stealth[length=2.5mm]},thick,gray!70!black]
		(.5,-2.5)--(.5,-3.3) node[below] {$\Ys_2^n$};
		\node[title,anchor=north west] at (-3.3,-2.9) {Receiver 2};
	\end{scope}
	
	\draw[flow,cErrII,bend left=22]
	(c24) to node[flab,above,pos=.38] {$P_{\mathrm{II},1}^{(2,4)\to(2,2)}$} (t1II);
	\draw[flow,cOk,bend left=4]
	(c24) to node[flab,below,pos=.55] {correct} (t1ok);
	\draw[flow,cErrI,bend right=14,dashed]
	(c24) to node[flab,below,pos=.6] {$P_{\mathrm I,1}^{(2,4)}$} (t1I);
	\draw[flow,cErrII,bend left=12]
	(c24) to node[flab,above,pos=.4] {$P_{\mathrm{II},2}^{(4) \to (3)}$} (t2II);
	\draw[flow,cOk,bend right=8]
	(c24) to node[flab,below,pos=.78] {correct} (t2ok);
	\draw[flow,cErrI,bend right=28,dashed]
	(c24) to node[flab,below,pos=.5] {$P_{\mathrm I,2}^{(4)}$} (t2I);
	
	\node[dot,fill=cOk] at (t1ok) {};
	\node[dot,fill=cErrI] at (t1I) {};
	\node[dot,fill=cErrII] at (t1II) {};
	\node[dot,fill=cOk] at (t2ok) {};
	\node[dot,fill=cErrI] at (t2I) {};
	\node[dot,fill=cErrII] at (t2II) {};
\end{tikzpicture}

%% file: DMC.tex
\def\cellw{2.8cm}   

\begin{tikzpicture}[
	font=\small,
	cell/.style={
		draw=gray!45,
		fill=gray!5,
		minimum width=\cellw,
		minimum height=0.68cm,
		inner sep=2pt
	},
	supportcell/.style={
		draw=teal!65!black,
		fill=teal!15,
		minimum width=\cellw,
		minimum height=0.68cm,
		inner sep=2pt
	},
	inputlabel/.style={text=black},
	outputlabel/.style={text=black},
	heading/.style={font=\small\bfseries, text=gray!70!black},
	annotation/.style={text=teal!65!black, align=left}
	]
	\matrix (M) [
	matrix of nodes,
	nodes in empty cells,
	column sep=-\pgflinewidth,
	row sep=-\pgflinewidth,
	nodes={cell},
	row 4/.style={nodes={supportcell}},
	row 5/.style={nodes={supportcell}},
	row 6/.style={nodes={supportcell}},
	row 7/.style={nodes={supportcell}}
	] {
		$W(y_1|x_1)$ & $\cdots$ & $W(y_B|x_1)$ \\
		$W(y_1|x_2)$ & $\cdots$ & $W(y_B|x_2)$ \\
		$\vdots$     & $\ddots$ & $\vdots$     \\
		$W(y_1|x_{i_1})$ & $\cdots$ & $W(y_B|x_{i_1})$ \\
		$W(y_1|x_{i_2})$ & $\cdots$ & $W(y_B|x_{i_2})$ \\
		$\vdots$     & $\ddots$ & $\vdots$     \\
		$W(y_1|x_{i_s})$ & $\cdots$ & $W(y_B|x_{i_s})$ \\
		$\vdots$     & $\ddots$ & $\vdots$     \\
		$W(y_1|x_A)$ & $\cdots$ & $W(y_B|x_A)$ \\
	};
	
	\node[
	fit=(M-4-1)(M-7-3),
	draw=teal!65!black,
	line width=1.2pt,
	rounded corners=2pt,
	inner sep=0pt
	] (support) {};
	
	\node[inputlabel,left=0.5cm of M-1-1] {$x_1$};
	\node[inputlabel,left=0.5cm of M-2-1] {$x_2$};
	\node[inputlabel,left=0.5cm of M-4-1] {$x_{i_1}$};
	\node[inputlabel,left=0.5cm of M-5-1] {$x_{i_2}$};
	\node[inputlabel,left=0.5cm of M-7-1] {$x_{i_s}$};
	\node[inputlabel,left=0.5cm of M-9-1] {$x_A$};
	
	\node[outputlabel,above=0.3cm of M-1-1] {$y_1$};
	\node[outputlabel,above=0.3cm of M-1-2] {$\cdots$};
	\node[outputlabel,above=0.3cm of M-1-3] {$y_B$};
	
	\node[heading, rotate=90]
	at ([xshift=-2.6cm]M.west)
	{Input alphabet $\mathbbmss X$ ($|\mathbbmss X|=A$)};
	
	\node[heading]
	at ([yshift=1.7cm]M.north)
	{Output alphabet $\mathbbmss Y$ ($|\mathbbmss Y|=B$)};
	
	\draw[
	teal!65!black,
	line width=1pt,
	decorate,
	decoration={brace,amplitude=6pt}
	]
	([xshift=0.15cm]support.north east)
	--
	([xshift=0.15cm]support.south east)
	node[midway, right=12pt, annotation] {
		$\mathbf W_+$\\[2pt]
		$s\times B$\\
		Support-restricted\\
		channel matrix
	};
	
	\node[below=0.55cm of M-9-2, text=gray!70!black]
	{$\mathbf W\in\mathbb R^{A\times B}$};

\end{tikzpicture}

%% file: Time_Sharing.tex
	\begin{tikzpicture}[scale=1, every node/.append style={transform shape},
	axis/.style={-{Stealth[length=2.5mm]}, thick, gray!70!black},
	rect/.style={thick, draw=cBlue!80!black, fill=cBlue, fill opacity=.12},
	tick/.style={font=\small}
	]
	\def\a{7}\def\b{4.2}
	
	\draw[gray!25, thin, xstep={\a/5}, ystep={\b/5}] (0,0) grid (\a,\b);
	\draw[gray!40, thin] (0,0) rectangle (\a,\b);
	
	\draw[axis] (0,0) -- (\a+1,0) node[right] {$R_1$};
	\draw[axis] (0,0) -- (0,\b+1) node[above] {$R_2$};
	
	\foreach \l in {.2,.4,.8}{
		\draw[rect] (0,0) rectangle ({\l*\a},{(1-\l)*\b});
	}
	
	\fill[cBlue,fill opacity=.10] (0,0) -- (\a,0) -- (0,\b) -- cycle;
	\draw[very thick,cBlue!80!black] (\a,0) -- (0,\b);
	
	\draw[thick,cViolet!80!black,fill=cViolet,fill opacity=.12]
	(0,0) rectangle ({.6*\a},{.4*\b});
	\foreach \l in {.2,.4,.8}{
		\fill[cBlue!80!black] ({\l*\a},{(1-\l)*\b}) circle (1.6pt);
	}
	\fill[cViolet!80!black] ({.6*\a},{.4*\b}) circle (2.2pt);
	
	\draw[dotted,cViolet!80!black] ({.6*\a},0) -- ({.6*\a},{.4*\b});
	\draw[dotted,cViolet!80!black] (0,{.4*\b}) -- ({.6*\a},{.4*\b});
	\node[below,tick,cViolet!80!black] at ({.6*\a},0) {$\lambda\log r_1$};
	\node[left,tick,cViolet!80!black] at (0,{.4*\b}) {$(1-\lambda)\log r_2$};
	
	\draw (\a,.08) -- (\a,-.08) node[below,tick] {$\log r_1$};
	\draw (.08,\b) -- (-.08,\b) node[left,tick] {$\log r_2$};
	
	\node[cBlue!60!black] at (1.0,.42) {$\mathsf R_{\mathrm{in}}^{\mathrm{TS}}$};
	\node[font=\normalsize,cBlue!70!black,anchor=south west,
	fill=white,fill opacity=.85,text opacity=1,inner sep=3pt] at (3.4,2.7)
	{$\displaystyle\frac{R_1}{\log r_1}+\frac{R_2}{\log r_2}=1$};
\end{tikzpicture}

%% file: Pentagon.tex
\begin{tikzpicture}[scale=1.65,>=Stealth,font=\small]
	\draw[->,mist,thick] (0,0) -- (4.7,0) node[right,dusk] {$R_1$};
	\draw[->,mist,thick] (0,0) -- (0,4.2) node[above,dusk] {$R_2$};
	\draw[skyline,dash pattern=on 4pt off 2.5pt,thick] (0,0)--(3.3,0)--(3.3,1.8)--(2.1,3)--(0,3)--cycle;
	\fill[mycolor7!40] (0,0)--(3.03,0)--(3.03,1.71)--(2.01,2.73)--(0,2.73)--cycle;
	\draw[fern,line width=1.1pt] (0,2.73)--(0,0)--(3.03,0);
	\draw[lagoon,line width=1.8pt,line cap=round] (0,2.73)--(2.01,2.73);
	\draw[amber,line width=1.8pt,line cap=round] (2.01,2.73)--(3.03,1.71);
	\draw[inkblue,line width=1.8pt,line cap=round] (3.03,1.71)--(3.03,0);
	\draw[mist] (0.05,3)--(-0.05,3) node[left,dusk] {$H(U)$};
	\draw[mist] (3.3,0.05)--(3.3,-0.05) node[below,dusk] {$H(X|U)$};
	\node[fern] at (1.4,1.3) {$\mathcal R_{\mathrm{pack}}(P_{UX})$};
	\node[lagoon,anchor=south] at (1.35,3.35) {$R_2<H(U)-3\theta_U$};
	\draw[lagoon,->,thick] (1.35,3.33)--(1.35,2.79);
	\node[inkblue,anchor=west] at (3.85,0.9) {$R_1<H(X|U)-3\theta_X$};
	\draw[inkblue,->,thick] (3.83,0.9)--(3.09,0.9);
	\node[amber!85!black,anchor=west] at (3.85,2.5) {$R_1+R_2<H(X)-3\theta_X$};
	\draw[amber!85!black,->,thick] (3.83,2.5)--(2.6,2.2);
	\draw[fern,line width=1.1pt] (0.3,-1.0)--(1.0,-1.0) node[right,dusk] {finite $\epsilon_U,\epsilon_X$};
	\draw[skyline,dash pattern=on 4pt off 2.5pt,thick] (3.4,-1.0)--(4.1,-1.0) node[right,dusk] {$\epsilon_U,\epsilon_X\to0$};
\end{tikzpicture}

%% file: Trap_NoFlat.tex
\begin{tikzpicture}[scale=1.65,>=Stealth,font=\small]
	\draw[->,mist,thick] (0,0) -- (4.7,0) node[right,dusk] {$R_1$};
	\draw[->,mist,thick] (0,0) -- (0,4.8) node[above,dusk] {$R_2$};
	\draw[skyline,dash pattern=on 4pt off 2.5pt,thick] (0,0)--(2.5,0)--(2.5,1.7)--(0,4.2)--cycle;
	\fill[mycolor7!40] (0,0)--(2.23,0)--(2.23,1.61)--(0,3.84)--cycle;
	\draw[fern,line width=1.1pt] (0,3.84)--(0,0)--(2.23,0);
	\draw[inkblue,line width=1.8pt,line cap=round] (2.23,1.61)--(2.23,0);
	\node[inkblue,anchor=west] at (4.3,0.81) {$R_1<H(X|U)-3\theta_X$};
	\draw[inkblue,->,thick] (4.28,0.81)--(2.29,0.81);
	\draw[amber,line width=1.8pt,line cap=round] (0,3.84)--(2.23,1.61);
	\node[amber!85!black,anchor=west] at (3.3,3.58) {$R_1+R_2<H(X)-4\theta_X$};
	\draw[amber!85!black,->,thick] (3.28,3.58)--(1.17,2.78);
	\draw[mist] (2.5,0.05)--(2.5,-0.05) node[below,dusk] {$H(X|U)$};
	\draw[mist] (4.2,0.05)--(4.2,-0.05) node[below,dusk] {$H(X)$};
	\draw[mist] (0.05,4.2)--(-0.05,4.2) node[left,dusk] {$H(X)$};
	\node[fern] at (0.89,1.34) {$\mathcal R_{\mathrm{pack}}(P_{UX})$};
	\draw[fern,line width=1.1pt] (0.3,-0.8)--(1.0,-0.8) node[right,dusk] {finite $\epsilon_U,\epsilon_X$};
	\draw[skyline,dash pattern=on 4pt off 2.5pt,thick] (3.4,-0.8)--(4.1,-0.8) node[right,dusk] {$\epsilon_U,\epsilon_X\to0$};
\end{tikzpicture}

%% file: Trap_NoVert.tex
\begin{tikzpicture}[scale=1.65,>=Stealth,font=\small]
	\draw[->,mist,thick] (0,0) -- (4.7,0) node[right,dusk] {$R_1$};
	\draw[->,mist,thick] (0,0) -- (0,4.8) node[above,dusk] {$R_2$};
	\draw[skyline,dash pattern=on 4pt off 2.5pt,thick] (0,0)--(4.2,0)--(1.8,2.4)--(0,2.4)--cycle;
	\fill[mycolor7!40] (0,0)--(3.84,0)--(1.71,2.13)--(0,2.13)--cycle;
	\draw[fern,line width=1.1pt] (0,2.13)--(0,0)--(3.84,0);
	\draw[lagoon,line width=1.8pt,line cap=round] (0,2.13)--(1.71,2.13);
	\node[lagoon,anchor=south] at (1,2.73) {$R_2<H(U)-3\theta_U$};
	\draw[lagoon,->,thick] (0.86,2.73)--(0.86,2.19);
	\draw[amber,line width=1.8pt,line cap=round] (1.71,2.13)--(3.84,0);
	\node[amber!85!black,anchor=west] at (3.3,2.7) {$R_1+R_2<H(X)-4\theta_X$};
	\draw[amber!85!black,->,thick] (3.28,2.7)--(2.83,1.11);
	\draw[mist] (4.2,0.05)--(4.2,-0.05) node[below,dusk] {$H(X)$};
	\draw[mist] (0.05,2.4)--(-0.05,2.4) node[left,dusk] {$H(U)$};
	\draw[mist] (0.05,4.2)--(-0.05,4.2) node[left,dusk] {$H(X)$};
	\node[fern] at (1.54,0.75) {$\mathcal R_{\mathrm{pack}}(P_{UX})$};
	\draw[fern,line width=1.1pt] (0.3,-0.8)--(1.0,-0.8) node[right,dusk] {finite $\epsilon_U,\epsilon_X$};
	\draw[skyline,dash pattern=on 4pt off 2.5pt,thick] (3.4,-0.8)--(4.1,-0.8) node[right,dusk] {$\epsilon_U,\epsilon_X\to0$};
\end{tikzpicture}

%% file: Triangle.tex
\begin{tikzpicture}[scale=1.65,>=Stealth,font=\small]
	\draw[->,mist,thick] (0,0) -- (4.7,0) node[right,dusk] {$R_1$};
	\draw[->,mist,thick] (0,0) -- (0,4.8) node[above,dusk] {$R_2$};
	\draw[skyline,dash pattern=on 4pt off 2.5pt,thick] (0,0)--(4.2,0)--(0,4.2)--cycle;
	\fill[mycolor7!40] (0,0)--(3.84,0)--(0,3.84)--cycle;
	\draw[fern,line width=1.1pt] (0,3.84)--(0,0)--(3.84,0);
	\draw[amber,line width=1.8pt,line cap=round] (0,3.84)--(3.84,0);
	\node[amber!85!black,anchor=west] at (3.3,2.77) {$R_1+R_2<H(X)-4\theta_X$};
	\draw[amber!85!black,->,thick] (3.28,2.77)--(1.97,1.97);
	\draw[mist] (4.2,0.05)--(4.2,-0.05) node[below,dusk] {$H(X)$};
	\draw[mist] (0.05,4.2)--(-0.05,4.2) node[left,dusk] {$H(X)$};
	\node[fern] at (1.54,1.34) {$\mathcal R_{\mathrm{pack}}(P_{UX})$};
	\draw[fern,line width=1.1pt] (0.3,-0.8)--(1.0,-0.8) node[right,dusk] {finite $\epsilon_U,\epsilon_X$};
	\draw[skyline,dash pattern=on 4pt off 2.5pt,thick] (3.4,-0.8)--(4.1,-0.8) node[right,dusk] {$\epsilon_U,\epsilon_X\to0$};
\end{tikzpicture}

%% file: Rectangle.tex
\begin{tikzpicture}[scale=1.65,>=Stealth,font=\small]
	\draw[->,mist,thick] (0,0) -- (6.6,0) node[right,dusk] {$R_1$};
	\draw[->,mist,thick] (0,0) -- (0,3.9) node[above,dusk] {$R_2$};
	\draw[skyline,dash pattern=on 4pt off 2.5pt,thick] (0,0)--(3.4,0)--(3.4,2.8)--(0,2.8)--cycle;
	\fill[mycolor7!40] (0,0)--(3.13,0)--(3.13,2.53)--(0,2.53)--cycle;
	\draw[fern,line width=1.1pt] (0,2.53)--(0,0)--(3.13,0);
	\draw[lagoon,line width=1.8pt,line cap=round] (0,2.53)--(3.13,2.53);
	\draw[inkblue,line width=1.8pt,line cap=round] (3.13,2.53)--(3.13,0);
	\node[lagoon,anchor=south] at (1.55,3.15) {$R_2<H(U)-3\theta_U$};
	\draw[lagoon,->,thick] (1.55,3.15)--(1.55,2.59);
	\node[inkblue,anchor=west] at (3.9,1.3) {$R_1<H(X|U)-3\theta_X$};
	\draw[inkblue,->,thick] (3.88,1.3)--(3.19,1.3);
	\draw[mist] (3.4,0.05)--(3.4,-0.05) node[below,dusk] {$H(X|U)$};
	\draw[mist] (6.2,0.05)--(6.2,-0.05) node[below,dusk] {$H(X)$};
	\draw[mist] (0.05,2.8)--(-0.05,2.8) node[left,dusk] {$H(U)$};
	\node[fern] at (1.55,1.2) {$\mathcal R_{\mathrm{pack}}(P_{UX})$};
	\draw[fern,line width=1.1pt] (0.6,-0.8)--(1.3,-0.8) node[right,dusk] {finite $\epsilon_U,\epsilon_X$};
	\draw[skyline,dash pattern=on 4pt off 2.5pt,thick] (3.8,-0.8)--(4.5,-0.8) node[right,dusk] {$\epsilon_U,\epsilon_X\to0$};
\end{tikzpicture}

%% file: Exp_Superposition.tex
\resizebox{0.92\textwidth}{!}{%
	\begin{tikzpicture}[scale=2,transform shape,>=Stealth,font=\footnotesize,
		ret/.style={circle,fill=fern,inner sep=1.7pt},
		retB/.style={circle,fill=amber,inner sep=1.7pt},
		disc/.style={circle,draw=petal,fill=white,inner sep=1.7pt},
		xx/.style={cross out,draw=wine,line width=1.2pt,minimum size=8pt,inner sep=0pt},
		ctr/.style={diamond,fill=lagoon,inner sep=2pt},
		ball/.style={skyline,dash pattern=on 3pt off 2pt,thick},
		badball/.style={wine,dash pattern=on 3pt off 2pt,thick},
		frame/.style={mist,fill=panelbg!30,rounded corners=5pt,thick}]
		
		\begin{scope}[shift={(0,5.9)}]
			\draw[frame] (-0.25,-0.25) rectangle (4.65,3.55);
			\node[dusk,anchor=south west,font=\scriptsize] at (0.1,0.05) {$\mathbbmss T(Q_U^{(n)})$};
			\node[dusk,anchor=south,align=center,font=\scriptsize] at (2.2,3.68) {(a) $M_n^{(2)}$ clouds drawn i.i.d.\\ uniformly from $\mathbbmss T(Q_U^{(n)})$};
			\draw[badball] (0.8,2.3) circle (0.4);  \draw[badball] (1.35,2.0) circle (0.4);
			\node[disc] at (0.8,2.3) {};  \node[xx] at (0.8,2.3) {};
			\node[disc] at (1.35,2.0) {}; \node[xx] at (1.35,2.0) {};
			\node[wine,font=\scriptsize,anchor=south] at (1.05,2.75) {$d_H<n\epsilon_U$};
			\foreach \x/\y in {3.0/2.5, 2.0/1.2, 2.8/0.9, 1.0/0.8, 3.5/1.7, 0.5/1.5}{
				\draw[ball] (\x,\y) circle (0.4); \node[ret] at (\x,\y) {};}
		\end{scope}
		
		\begin{scope}[shift={(6.9,5.9)}]
			\draw[frame] (-0.25,-0.25) rectangle (4.65,3.55);
			\node[dusk,anchor=south west,font=\scriptsize] at (0.1,0.05) {$\mathbbmss T(Q_U^{(n)})$};
			\node[dusk,anchor=south,align=center,font=\scriptsize] at (2.2,3.68) {(b) cloud expurgation: retained set $\bar{\M}_n^{(2)}$\\ pairwise $d_H(\fu_{i_2},\fu_{i_2'})\ge n\epsilon_U$};
			\foreach \x/\y in {3.0/2.5, 2.8/0.9, 1.0/0.8, 3.5/1.7, 0.5/1.5}{
				\draw[ball] (\x,\y) circle (0.4); \node[ret] at (\x,\y) {};}
			\draw[lagoon,very thick] (2.0,1.2) circle (0.4); \node[ret] at (2.0,1.2) {};
			\node[lagoon,anchor=north,font=\scriptsize] at (2.0,0.75) {$\fu_{i_2}$};
			\node[skyline,font=\scriptsize,anchor=south east] at (4.3,0.05) {balls disjoint};
		\end{scope}
		\draw[->,thick,dusk] (4.75,7.55)--(6.65,7.55) node[midway,above,font=\scriptsize]{expurgate};
		
		\begin{scope}[shift={(0,0)}]
			\draw[frame] (-0.25,-0.25) rectangle (4.65,3.55);
			\node[dusk,anchor=south,align=center,font=\scriptsize] at (2.2,3.68) {(c) $M_n^{(1)}$ satellites per cloud, uniform on\\[-1pt] $\mathbbmss T(Q_{X|U}^{(n)}\mid\fu_{i_2})$ (green), $\mathbbmss T(Q_{X|U}^{(n)}\mid\fu_{i_2'})$ (amber)};
			\draw[lagoon,dotted,very thick] (1.4,1.6) circle (1.25);
			\draw[amber!80!black,dotted,very thick] (3.2,1.6) circle (1.0);
			\node[ctr] at (1.4,1.6) {};  \node[ctr,fill=amber!80!black] at (3.2,1.6) {};
			\node[lagoon,font=\scriptsize,anchor=east] at (1.25,1.6) {$\fu_{i_2}$};
			\node[amber!80!black,font=\scriptsize,anchor=west] at (3.3,1.6) {$\fu_{i_2'}$};
			\foreach \x/\y in {0.7/2.4, 1.0/2.65}{
				\draw[badball] (\x,\y) circle (0.3); \node[disc] at (\x,\y) {}; \node[xx] at (\x,\y) {};}
			\draw[badball] (2.0,1.1) circle (0.3); \draw[badball] (2.35,1.25) circle (0.3);
			\node[disc] at (2.0,1.1) {};  \node[xx] at (2.0,1.1) {};
			\node[disc] at (2.35,1.25) {}; \node[xx] at (2.35,1.25) {};
			\foreach \x/\y in {1.1/0.7, 2.1/2.3, 0.6/1.3, 1.8/0.5}{
				\draw[ball] (\x,\y) circle (0.3); \node[ret] at (\x,\y) {};}
			\foreach \x/\y in {3.6/2.4, 3.5/0.7, 3.0/2.0}{
				\draw[ball] (\x,\y) circle (0.3); \node[retB] at (\x,\y) {};}
		\end{scope}
		
		\begin{scope}[shift={(6.9,0)}]
			\draw[frame] (-0.25,-0.25) rectangle (4.65,3.55);
			\node[dusk,anchor=south,align=center,font=\scriptsize] at (2.2,3.68) {(d) satellite expurgation: retained $\bar{\M}_n^{(1)}(i_2)$\\ all pairs, also across clouds: $d_H> n\epsilon_X$};
			\draw[lagoon,dotted,very thick] (1.4,1.6) circle (1.25);
			\draw[amber!80!black,dotted,very thick] (3.2,1.6) circle (1.0);
			\node[ctr] at (1.4,1.6) {};  \node[ctr,fill=amber!80!black] at (3.2,1.6) {};
			\foreach \x/\y in {1.1/0.7, 2.1/2.3, 0.6/1.3, 1.8/0.5}{
				\draw[ball] (\x,\y) circle (0.3); \node[ret] at (\x,\y) {};}
			\foreach \x/\y in {3.6/2.4, 3.5/0.7, 3.0/2.0}{
				\draw[ball] (\x,\y) circle (0.3); \node[retB] at (\x,\y) {};}
			\node[fern,font=\scriptsize,anchor=north west] at (-0.2,-0.35) {$\mathcal C_n=\{(\fu_{i_2},\fx_{i_1,i_2})\}$};
		\end{scope}
		\draw[->,thick,dusk] (4.75,1.65)--(6.65,1.65) node[midway,above,font=\scriptsize]{expurgate};
		
		\node[ret] at (0.3,-1.35) {};  \node[dusk,anchor=west] at (0.45,-1.35) {retained};
		\node[disc] at (2.6,-1.35) {}; \node[xx] at (2.6,-1.35) {}; \node[dusk,anchor=west] at (2.75,-1.35) {discarded};
		\draw[ball] (5.7,-1.35) circle (0.15); \node[dusk,anchor=west] at (5.95,-1.35) {ball of radius $n\epsilon/2$};
		\node[ctr] at (9.6,-1.35) {};  \node[dusk,anchor=west] at (9.75,-1.35) {cloud center};
\end{tikzpicture}}

%% file: Outer_Trapezoid1.tex
\begin{tikzpicture}[scale=2,>=Stealth,font=\small]
	\axes
	\filldraw[fill=mycolor9!30,draw=violet,thick] (0,0)--(4,0)--(1.5,2.5)--(0,2.5)--cycle;
	\filldraw[fill=skyveil,draw=inkblue,very thick] (0,0)--(3.4,0)--(1.6,1.8)--(0,1.8)--cycle;
	\draw[mist] (4,0.04)--(4,-0.04) node[below right=-1pt,dusk] {$\mathsf C_D$};
	\draw[mist] (3.4,0.04)--(3.4,-0.04) node[below left=-1pt,dusk] {$H(X)$};
	\draw[mist] (0.04,2.5)--(-0.04,2.5) node[left,dusk] {$\mathsf C_D^{(2)}$};
	\draw[mist] (0.04,1.8)--(-0.04,1.8) node[left,dusk] {$H(g(X))$};
	\node[inkblue,align=center] at (1.3,0.7) {one fixed $P_X$};
	\node[violet!85!black] at (0.75,2.15) {$\mathcal R_{\mathrm{out}}$};
	\node[violet!85!black,anchor=west,align=left] at (3.0,2.4) {$R_1+R_2=\mathsf C_D$};
	\draw[violet,->,thick] (3.0,2.3)--(2.78,1.28);
	\node[violet!85!black,anchor=south] at (1.05,2.58) {$R_2=\mathsf C_D^{(2)}$};
\end{tikzpicture}

%% file: Outer_Triangle.tex
\begin{tikzpicture}[scale=1.65,>=Stealth,font=\small]
	\draw[->,mist,thick] (0,0) -- (4.9,0) node[right,dusk] {$R_1$};
	\draw[->,mist,thick] (0,0) -- (0,4.8) node[above,dusk] {$R_2$};
	\fill[mycolor7!40] (0,0)--(4.2,0)--(0,4.2)--cycle;
	\draw[fern,line width=1.1pt] (0,4.2)--(0,0)--(4.2,0);
	\draw[amber,line width=1.8pt,line cap=round] (0,4.2)--(4.2,0);
	\node[amber!85!black,anchor=west] at (2.4,2.9) {$R_1+R_2\le H(X)$};
	\draw[amber!85!black,->,thick] (2.38,2.9)--(2.15,2.15);
	\draw[mist] (4.2,0.05)--(4.2,-0.05) node[below,dusk] {$H(X)$};
	\draw[mist] (0.05,4.2)--(-0.05,4.2) node[left,dusk] {$H(X)$};
	\node[fern] at (1.2,0.8) {$\mathcal R(P_X)$};
\end{tikzpicture}

%% file: Outer_Trapezoid2.tex
\begin{tikzpicture}[scale=1.65,>=Stealth,font=\small]
	\draw[->,mist,thick] (0,0) -- (4.9,0) node[right,dusk] {$R_1$};
	\draw[->,mist,thick] (0,0) -- (0,4.8) node[above,dusk] {$R_2$};
	\fill[mycolor7!40] (0,0)--(4.2,0)--(1.8,2.4)--(0,2.4)--cycle;
	\draw[fern,line width=1.1pt] (0,2.4)--(0,0)--(4.2,0);
	\draw[lagoon,line width=1.8pt,line cap=round] (0,2.4)--(1.8,2.4);
	\draw[amber,line width=1.8pt,line cap=round] (1.8,2.4)--(4.2,0);
	\node[lagoon,anchor=south] at (0.9,3.0) {$R_2\le H(g(X))$};
	\draw[lagoon,->,thick] (0.9,3.0)--(0.9,2.46);
	\node[amber!85!black,anchor=west] at (3.3,2.2) {$R_1+R_2\le H(X)$};
	\draw[amber!85!black,->,thick] (3.28,2.2)--(3.05,1.25);
	\fill[dusk] (1.8,2.4) circle (1.2pt) node[above right] {$A$};
	\fill[dusk] (4.2,0) circle (1.2pt) node[above right] {$B$};
	\draw[mist] (1.8,0.05)--(1.8,-0.05) node[below,dusk] {$H(X|g(X))$};
	\draw[mist] (4.2,0.05)--(4.2,-0.05) node[below,dusk] {$H(X)$};
	\draw[mist] (0.05,2.4)--(-0.05,2.4) node[left,dusk] {$H(g(X))$};
	\node[fern] at (1.2,0.8) {$\mathcal C(P_X)$};
\end{tikzpicture}

%% file: Inner_vs_Outer.tex
\begin{tikzpicture}[scale=2,>=Stealth,font=\small]
	\axes
	\draw[inkblue,thick,dash pattern=on 4pt off 2.5pt]
	(0,0)--(3.4,0)--(1.6,1.8)--(0,1.8)--cycle;
	\fill[skyveil] (1.6,0)--(3.4,0)--(1.6,1.8)--cycle;
	\fill[pattern=north east lines,pattern color=skyline!70]
	(1.6,0)--(3.4,0)--(1.6,1.8)--cycle;
	\draw[inkblue,thick] (1.6,1.8)--(3.4,0);
	\filldraw[fill=leaf,draw=fern,line width=1.3pt,rounded corners=1.5pt]
	(0,0)--(1.6,0)--(1.6,1.8)--(0,1.8)--cycle;
	\draw[honey,opacity=0.35,line width=7pt,line cap=round] (0,0)--(3.4,0);
	\draw[lagoon,line width=2.4pt,line cap=round] (0,0)--(3.4,0);
	\fill[honey] (3.4,0) circle (1.7pt);
	\draw[lagoon,thin] (3.4,0) circle (1.7pt);
	\draw[mist] (0.04,1.8)--(-0.04,1.8) node[left,dusk] {$H(g(X))$};
	\draw[mist] (1.6,0.04)--(1.6,-0.04) node[below,dusk] {$H(X|g(X))$};
	\node[below=5pt,dusk] at (3.4,0) {$H(X)$};
	\node[fern,align=center] at (0.8,0.95) {\itshape inner\\[-1pt]$U=g(X)$};
	\node[skyline!80!black,font=\footnotesize\itshape] at (2.05,0.35) {gap};
	\node[inkblue,anchor=west,align=left] at (2.4,2.4)
	{\itshape outer bound, fixed $P_X$\\[-1pt]$R_2\le H(g(X))$\\[-1pt]$R_1+R_2\le H(X)$};
	\draw[inkblue,->,thick] (2.45,2.05)--(2.17,1.15);
	\node[lagoon,anchor=west,align=left] at (3.7,0.65)
	{$U=\text{const}$:\\[-1pt]$(H(X),0)$};
	\draw[lagoon,->,thick] (3.7,0.52)--(3.46,0.1);
\end{tikzpicture}

%% file: Int_Lem_Test1.tex
\begin{tikzpicture}[x=1.15cm,y=1cm,font=\small,text=black!70]
	\draw[side,skyD,fill=skyA!15] (0,0)    rectangle (4.95,3.8);
	\draw[side,lavD,fill=lavA!15] (5.05,0) rectangle (10,3.8);
	\draw[line width=1pt,skyD,fill=skyA,fill opacity=.6]
	(0.4,0.4) .. controls (1.5,0.4) and (2.2,3) .. (3,3)
	.. controls (3.8,3) and (4.4,0.4) .. (5.6,0.4) -- cycle;
	\draw[line width=1pt,lavD,fill=lavA,fill opacity=.6]
	(9.6,0.4) .. controls (8.5,0.4) and (7.8,3) .. (7,3)
	.. controls (6.2,3) and (5.6,0.4) .. (4.4,0.4) -- cycle;
	\node[pill,draw=skyD,text=skyD] at (2.5,4.4) {$S_m$};
	\node[pill,draw=lavD,text=lavD] at (7.5,4.4) {$S_m^c$};
	\node[above=1pt,skyD] at (3,3) {$\bigl(W^*_{Y|X}(\cdot|a)\bigr)^{\otimes m}$};
	\node[above=1pt,lavD] at (7,3) {$\bigl(W^*_{Y|X}(\cdot|b)\bigr)^{\otimes m}$};
	\node[below,align=center,skyD] at (2.5,-0.1)
	{\footnotesize mass on $S_m$ $\geq 1-|\mathbbmss Y|e^{-mf(\theta_0)}$};
	\node[below,align=center,lavD] at (7.5,-0.1)
	{\footnotesize mass on $S_m^c$ $\geq 1-|\mathbbmss Y|e^{-mf(\theta_0)}$};
\end{tikzpicture}

%% file: Int_Lem_Test2.tex
\begin{tikzpicture}[x=1.15cm,y=1cm,font=\small,text=black!70]
	\draw[side,skyD,fill=skyA!15] (0,0)    rectangle (4.95,4.6);
	\draw[side,lavD,fill=lavA!15] (5.05,0) rectangle (10,4.6);
	\fill[skyA,opacity=.55] (3.6,2.3) ellipse (2.6 and 1.5);
	\fill[lavA,opacity=.55] (6.4,2.3) ellipse (2.6 and 1.5);
	\begin{scope}
		\clip (3.6,2.3) ellipse (2.6 and 1.5);
		\fill[goldL] (6.4,2.3) ellipse (2.6 and 1.5);
	\end{scope}
	\draw[skyD,thick] (3.6,2.3) ellipse (2.6 and 1.5);
	\draw[lavD,thick] (6.4,2.3) ellipse (2.6 and 1.5);
	\node[pill,draw=skyD,text=skyD] at (2.5,5.2) {$A_n=\{\fy\mid\fy_T\in S_m\}$};
	\node[pill,draw=lavD,text=lavD] at (7.5,5.2) {$A_n^c$};
	\node[skyD] at (2.5,2.3) {$G_{\fx}$};
	\node[lavD] at (7.5,2.3) {$G_{\fx'}$};
	\node       at (5,2.3)   {\footnotesize $G_{\fx}\cap G_{\fx'}$};
	\node[below,align=center] at (5,-0.15)
	{\footnotesize $Q_{\fx}(A_n^c)\leq\eta_n$ \quad and \quad $Q_{\fx'}(A_n)\leq\eta_n$};
\end{tikzpicture}